\documentclass[a4paper,11pt]{article}
\pdfoutput=1 % if your are submitting a pdflatex (i.e. if you have
\usepackage{jcappub} % for details on the use of the package, please
\usepackage{siunitx}
\usepackage{soul}

\usepackage{lipsum}
\usepackage{url}
\usepackage{comment}
\usepackage{multirow}
\usepackage[dvipsnames]{xcolor}

\usepackage[T1]{fontenc} % if needed

\def\setsymbol#1#2{\expandafter\def\csname #1\endcsname{#2}}
\def\getsymbol#1{\csname #1\endcsname}

\newbox\tablebox    \newdimen\tablewidth
\def\leaderfil{\leaders\hbox to 5pt{\hss.\hss}\hfil}
\def\tablenote#1 #2\par{\begingroup \parindent=0.8em
    \abovedisplayshortskip=0pt\belowdisplayshortskip=0pt
    \noindent
    $$\hss\vbox{\hsize\tablewidth \hangindent=\parindent \hangafter=1 \noindent
    \hbox to \parindent{$^#1$\hss}\strut#2\strut\par}\hss$$
    \endgroup}

\def\L2{\ifmmode L_2\else $L_2$\fi}

\def\DeltaT{\ifmmode \Delta T\else $\Delta T$\fi}
\def\deltat{\ifmmode \Delta t\else $\Delta t$\fi}
\def\fknee{\ifmmode f_{\rm knee}\else $f_{\rm knee}$\fi}
\def\Fmax{\ifmmode F_{\rm max}\else $F_{\rm max}$\fi}
\def\solar{\ifmmode{\rm M}_{\mathord\odot}\else${\rm M}_{\mathord\odot}$\fi}
\def\Msolar{\ifmmode{\rm M}_{\mathord\odot}\else${\rm M}_{\mathord\odot}$\fi}
\def\Lsolar{\ifmmode{\rm L}_{\mathord\odot}\else${\rm L}_{\mathord\odot}$\fi}
\def\inv{\ifmmode^{-1}\else$^{-1}$\fi}
\def\mo{\ifmmode^{-1}\else$^{-1}$\fi}
\def\sup#1{\ifmmode ^{\rm #1}\else $^{\rm #1}$\fi}
\def\expo#1{\ifmmode \times 10^{#1}\else $\times 10^{#1}$\fi}
\def\,{\thinspace}
\def\lsim{\mathrel{\raise .4ex\hbox{\rlap{$<$}\lower 1.2ex\hbox{$\sim$}}}}
\def\gsim{\mathrel{\raise .4ex\hbox{\rlap{$>$}\lower 1.2ex\hbox{$\sim$}}}}

\def\simprop{\mathrel{\raise .4ex\hbox{\rlap{$\propto$}\lower 1.2ex\hbox{$\sim$}}}}
\def\deg{\ifmmode^\circ\else$^\circ$\fi}
\def\pdeg{\ifmmode $\setbox0=\hbox{$^{\circ}$}\rlap{\hskip.11\wd0 .}$^{\circ}
          \else \setbox0=\hbox{$^{\circ}$}\rlap{\hskip.11\wd0 .}$^{\circ}$\fi}
\def\arcs{\ifmmode {^{\scriptstyle\prime\prime}}
          \else $^{\scriptstyle\prime\prime}$\fi}
\def\arcm{\ifmmode {^{\scriptstyle\prime}}
          \else $^{\scriptstyle\prime}$\fi}
\newdimen\sa  \newdimen\sb
\def\parcs{\sa=.07em \sb=.03em
     \ifmmode \hbox{\rlap{.}}^{\scriptstyle\prime\kern -\sb\prime}\hbox{\kern -\sa}
     \else \rlap{.}$^{\scriptstyle\prime\kern -\sb\prime}$\kern -\sa\fi}
\def\parcm{\sa=.08em \sb=.03em
     \ifmmode \hbox{\rlap{.}\kern\sa}^{\scriptstyle\prime}\hbox{\kern-\sb}
     \else \rlap{.}\kern\sa$^{\scriptstyle\prime}$\kern-\sb\fi}
\def\ra[#1 #2 #3.#4]{#1\sup{h}#2\sup{m}#3\sup{s}\llap.#4}
\def\dec[#1 #2 #3.#4]{#1\deg#2\arcm#3\arcs\llap.#4}
\def\deco[#1 #2 #3]{#1\deg#2\arcm#3\arcs}
\def\rra[#1 #2]{#1\sup{h}#2\sup{m}}

\def\dots{\relax\ifmmode \ldots\else $\ldots$\fi}
\def\WHzsr{\ifmmode $W\,Hz\mo\,sr\mo$\else W\,Hz\mo\,sr\mo\fi}
\def\mHz{\ifmmode $\,mHz$\else \,mHz\fi}
\def\GHz{\ifmmode $\,GHz$\else \,GHz\fi}
\def\mKs{\ifmmode $\,mK\,s$^{1/2}\else \,mK\,s$^{1/2}$\fi}
\def\muKs{\ifmmode \,\mu$K\,s$^{1/2}\else \,$\mu$K\,s$^{1/2}$\fi}
\def\muKRJs{\ifmmode \,\mu$K$_{\rm RJ}$\,s$^{1/2}\else \,$\mu$K$_{\rm RJ}$\,s$^{1/2}$\fi}
\def\muKHz{\ifmmode \,\mu$K\,Hz$^{-1/2}\else \,$\mu$K\,Hz$^{-1/2}$\fi}
\def\MJysr{\ifmmode \,$MJy\,sr\mo$\else \,MJy\,sr\mo\fi}
\def\MJysrmK{\ifmmode \,$MJy\,sr\mo$\,mK$_{\rm CMB}\mo\else \,MJy\,sr\mo\,mK$_{\rm CMB}\mo$\fi}
\def\microns{\ifmmode \,\mu$m$\else \,$\mu$m\fi}

\def\muK{\ifmmode \,\mu$K$\else \,$\mu$\hbox{K}\fi}
\def\microK{\ifmmode \,\mu$K$\else \,$\mu$\hbox{K}\fi}
\def\muW{\ifmmode \,\mu$W$\else \,$\mu$\hbox{W}\fi}
\def\kms{\ifmmode $\,km\,s$^{-1}\else \,km\,s$^{-1}$\fi}
\def\kmsMpc{\ifmmode $\,\kms\,Mpc\mo$\else \,\kms\,Mpc\mo\fi}
\providecommand{\sorthelp}[1]{}

\newcommand{\bdd}{{\bf d }}
\newcommand{\bda}{{\bf a }}

\newcommand{\bdn}{{\bf n }}
\newcommand{\bds}{{\bf s }}

\newcommand{\bdt}{{\bf t }}

\newcommand{\tA}{{\bf \rm A}}

\newcommand{\tC}{{\bf \rm C}}
\newcommand{\tD}{{\bf \rm D}}

\newcommand{\tI}{{\bf \rm I}}

\newcommand{\tM}{{\bf \rm M}}

\newcommand{\tN}{{\bf \rm N}}
\newcommand{\tO}{{\bf \rm O}}

\newcommand{\tR}{{\bf \rm R}}
\newcommand{\tT}{{\bf \rm T}}
\newcommand{\tU}{{\bf \rm U}}

\newcommand{\tW}{{\bf \rm W}}

\def\creff@jnl#1{{\rm#1\/}}

\def\aj{\creff@jnl{AJ}}                  % Astronomical Journal
\def\araa{\creff@jnl{ARA\&A}}            % Annual Review of Astron and Astrophys
\def\apj{\creff@jnl{ApJ}}                % Astrophysical Journal
\def\apjl{\creff@jnl{ApJ}}               % Astrophysical Journal, Letters
\def\apjs{\creff@jnl{ApJS}}              % Astrophysical Journal, Supplement
\def\ao{\creff@jnl{Appl.Optics}}         % Applied Optics
\def\apss{\creff@jnl{Ap\&SS}}            % Astrophysics and Space Science
\def\aap{\creff@jnl{A\&A}}               % Astronomy and Astrophysics
\def\aapr{\creff@jnl{A\&A~Rev.}}         % Astronomy and Astrophysics Reviews
\def\aaps{\creff@jnl{A\&AS}}             % Astronomy and Astrophysics, Supplement
\def\azh{\creff@jnl{AZh}}                % Astronomicheskii Zhurnal
\def\baas{\creff@jnl{BAAS}}              % Bulletin of the AAS
\def\jcap{\creff@jnl{JCAP}}              % Journal of Cosmology and Astroparticle Physics
\def\jrasc{\creff@jnl{JRASC}}            % Journal of the RAS of Canada
\def\memras{\creff@jnl{MmRAS}}           % Memoirs of the RAS
\def\mnras{\creff@jnl{MNRAS}}            % Monthly Notices of the RAS
\def\pra{\creff@jnl{Phys.Rev.A}}         % Physical Review A: General Physics
\def\prb{\creff@jnl{Phys.Rev.B}}         % Physical Review B: Solid State
\def\prc{\creff@jnl{Phys.Rev.C}}         % Physical Review C
\def\prd{\creff@jnl{Phys.Rev.D}}         % Physical Review D
\def\prl{\creff@jnl{Phys.Rev.Lett}}      % Physical Review Letters
\def\physrep{\creff@jnl{Phys.Rep.}}      % Physics Report
\def\pasp{\creff@jnl{PASP}}              % Publications of the ASP
\def\pasj{\creff@jnl{PASJ}}              % Publications of the ASJ
\def\qjras{\creff@jnl{QJRAS}}            % Quarterly Journal of the RAS
\def\skytel{\creff@jnl{S\&T}}            % Sky and Telescope
\def\solphys{\creff@jnl{Solar~Phys.}}    % Solar Physics
\def\sovast{\creff@jnl{Soviet~Ast.}}     % Soviet Astronomy
\def\ssr{\creff@jnl{Space~Sci.Rev.}}     % Space Science Reviews
\def\zap{\creff@jnl{ZAp}}                % Zeitschrift fuer Astrophysik
\def\nat{\creff@jnl{Nature}}             % Nature 

\title{Blind full-sky reconstruction of Galactic synchrotron polarization from Planck PR4 data with GNILC}

\author{Md Ishaque Khan,}
\author{Mathieu Remazeilles,}
\author{R.B. Barreiro}

\affiliation{Instituto de Física de Cantabria (IFCA-CSIC-UC),\\ Avda. de los Castros s/n, 39005 Santander, Spain}

\emailAdd{khan@ifca.es}
\emailAdd{remazeilles@ifca.es}
\emailAdd{barreiro@ifca.es}

\abstract{We apply the Generalized Needlet Internal Linear Combination (GNILC) method, a blind needlet-based technique that suppresses noise and the CMB, to the seven polarized \textit{Planck} PR4 channels (30--353\,GHz) to reconstruct diffuse Galactic polarized synchrotron emission at 30 and 44\,GHz. This is the first application of GNILC to polarized synchrotron, and it yields blind, non-parametric templates that assume no foreground spectral model. Before applying GNILC, we mask and inpaint 26 bright polarized compact sources in the LFI maps. The resulting full-sky $Q$ and $U$ maps have a uniform resolution of $34'$ and come with pixel-wise uncertainty maps. They reduce the noise power by one to two orders of magnitude at $\ell>100$ relative to the PR4 maps while preserving the large-scale synchrotron signal. Residual CMB contamination is consistent with zero in $B$ modes and suppressed by $\sim 48\%$ in $E$ modes. From the 30 and 44\,GHz GNILC maps we derive a full-sky map of the synchrotron spectral index in 48 regions (with coarse $\sim 29^\circ$ resolution), in which every region is constrained by \textit{Planck} data alone, without priors on the spectral index or ancillary data. The recovered values range from $-3.56$ to $-2.73$, with a sky-averaged value of $\bar\beta = -3.20 \pm 0.01\,(\mathrm{stat}) \pm 0.05\,(\mathrm{sys})$ and a region-to-region scatter of $0.20$, indicating genuine spatial variations. The spectrum is flatter along the Galactic plane and steeper at high latitudes, in the Spur and towards the Galactic centre. The synchrotron $B$-to-$E$ ratio is \(\simeq 0.21\) and remains stable across different sky regions. We also find a synchrotron $EB$ correlation that departs from zero over nearly the full sky but is concentrated in the Galactic centre. The GNILC maps, their uncertainties and 600 realizations of the projected residuals will be made public.}

\begin{document}
\maketitle
\flushbottom

\section{Introduction}

The primordial \(B\)-mode polarisation of the Cosmic Microwave Background (CMB) \citep{PhysRevLett.78.2054, PhysRevD.55.7368} is a distinctive signature of primordial gravitational waves predicted by models of cosmic inflation \citep{PhysRevD.23.347, STAROBINSKY198099, LINDE1982389, MUKHANOV1992203}, and its detection would provide a direct probe of the physics of the very early Universe. Accurate recovery of this signal requires a thorough characterisation and removal of polarized Galactic foreground emission \citep{planck2014-a31, planck2014-a12, planck2016-l04}. At frequencies below approximately \(70\)\,GHz, polarized Galactic synchrotron emission is the dominant foreground, while polarised thermal dust emission dominates at higher frequencies. Anomalous microwave emission (AME) may also contribute at intermediate frequencies, although its degree of polarisation remains uncertain, with existing observations placing upper limits on the polarised fraction. Since the primordial \(B\)-mode signal is expected to be extremely faint, even small residual foreground contributions due to slightly incorrect foreground modelling can bias its measurement and compromise constraints on the tensor-to-scalar ratio \(r\) \cite{Remazeilles2016}. A reliable determination of the properties and spatial variations of polarised Galactic emission is therefore essential for current and future CMB polarisation experiments \citep{Ade_2019, 10.1093/ptep/ptac150, PICO, PICOBmode, FOSSIL}.

Polarised synchrotron emission is produced by relativistic cosmic-ray electrons spiralling in the Galactic magnetic field \citep{annurev:/content/journals/10.1146/annurev.aa.03.090165.001501,1986rpa..book.....R}. Although its frequency dependence is often approximated by a power law, several physical effects can lead to departures from this simple description. Line-of-sight and beam averaging, spatial variations in the cosmic-ray electron spectrum and magnetic-field structure, spectral curvature due to electron ageing, and Faraday rotation and depolarisation at low frequencies can all introduce spectral complexity \citep{refId0_Krachmalnicoff, 10.1093/mnras/stac3020, refId0_Ritacco_2023,10.1093/mnras/stag1432}. In particular, Faraday rotation acts directly on the Stokes \(Q\) and \(U\) parameters, producing a frequency-dependent polarisation angle that complicates the extrapolation of synchrotron templates to CMB frequencies \citep{refId0_Fuskeland_2021}. Observations have also established that the synchrotron spectral index varies substantially across the sky \citep{refId0_Miville_Deschenes_2008, refId0_Krachmalnicoff, refId0_Fuskeland_2021}. These properties make it difficult to describe the polarised synchrotron sky accurately using a single global spectral model.

Measurements at low frequencies are particularly valuable for characterising synchrotron emission and its spectral behaviour. For example, combining S-PASS observations at \(2.3\)\,GHz with \textit{WMAP} and \textit{Planck} data has enabled constraints on the polarised synchrotron spectrum over \(2.3\)--\(33\)\,GHz \citep{refId0_Krachmalnicoff}. Similarly, QUIJOTE-MFI observations at \(11\) and \(13\)\,GHz, combined with \textit{WMAP} and \textit{Planck}, have improved constraints on the synchrotron spectral index \citep{10.1093/mnras/stac3020} and the characterisation of its power spectra \citep{Vansyngel2026}. C-BASS observations further indicate that measurements over approximately \(5\)--\(30\)\,GHz are particularly informative for characterising synchrotron spectral curvature \citep{10.1093/mnras/stz2697}. Complementary studies using WMAP and Planck polarisation data at 23 and 30 GHz have also characterised the angular power spectra, spectral behaviour, and morphological properties of polarised synchrotron emission, including its filamentary structures \citep{Martire_2022, Martire_2023}.
Despite this progress, reconstructing the polarised synchrotron emission over the full sky and characterising its spatially varying spectral properties remain challenging, particularly when the available frequency maps have limited signal-to-noise ratio.

Recovering the synchrotron emission from multifrequency observations requires component separation techniques that distinguish it from the CMB, thermal dust emission, instrumental noise and other contributions. Existing approaches can be broadly divided into parametric and blind methods. Parametric methods assume prescribed frequency spectra for the different sky components and jointly estimate their spectral parameters and amplitudes. Examples include the Bayesian \texttt{Commander} framework \citep{Eriksen_2008} and \texttt{B-SeCRET} \citep{delahoz2020}, which have been used to analyse \textit{Planck} and QUIJOTE polarization data \citep{planck2014-a12,planck2016-l04,10.1093/mnras/stac3020}. Such methods provide physically interpretable constraints on foreground spectral parameters, but their reconstructions depend on the assumed spectral models and on the ability of the data to constrain their parameters. Blind methods, in contrast, make fewer assumptions about the foreground frequency dependence and instead exploit the statistical properties of the multifrequency data. These include Internal Linear Combination (ILC) methods such as GNILC \citep{10.1111/j.1365-2966.2011.19497.x,planck2016-XLVIII,planck2016-l11B} as well as Independent Component Analysis (ICA) methods such as SMICA \citep{10.1111/j.1365-2966.2003.07069.x, 4703509}. These methods offer complementary advantages in terms of flexibility, robustness to foreground complexity and physical interpretability. More recently, neural-network-based approaches have also been explored for component separation. For instance, \cite{Casas2026} applied a neural-network-based method to QUIJOTE-MFI data to study the polarised synchrotron emission.

The Generalised Needlet Internal Linear Combination (GNILC) is a blind, needlet-based component-separation method that exploits the frequency covariance structure of multifrequency data and its spatial and angular-scale dependence to distinguish the foreground signal from instrumental noise and other nuisance contributions \citep{10.1111/j.1365-2966.2011.19497.x}. By estimating the local dimensionality of the foreground signal subspace, GNILC identifies the frequency modes associated with the components of interest and suppresses those dominated by noise and other nuisance signals, including the CMB. Its use of spatial and angular-scale information, rather than a prescribed foreground spectral energy distribution (SED), makes it particularly suitable for reconstructing diffuse Galactic emission with poorly known and spatially varying frequency dependence, as well as for separating components with similar or degenerate spectral behaviour \citep{planck2016-XLVIII}.

GNILC has previously been applied to \textit{Planck} intensity data to recover Galactic thermal dust emission with reduced cosmic infrared background (CIB) contamination \citep{planck2016-XLVIII}. It was also used in the \textit{Planck} 2018 polarisation analysis to reconstruct polarised thermal dust maps from the seven polarisation-sensitive frequency channels between 30 and 353\,GHz \citep{planck2016-l04,planck2016-l11B}. However, the blind, non-parametric GNILC method has not previously been applied to the reconstruction of polarised synchrotron emission. Most publicly available synchrotron polarisation maps have instead been produced using model-dependent, parametric component-separation methods \citep{planck2014-a12,10.1093/mnras/stac3020,refId0_BeyondPlanck_Synchrotron}, with a few recent exceptions \citep{Delabrouille2024}.

In this work, we apply GNILC to the seven polarisation-sensitive \textit{Planck} Public Release 4 (PR4) frequency channels \citep{planck2020-LVII}, spanning \(30\)--\(353\)\,GHz, to reconstruct the diffuse Galactic polarized synchrotron emission, with significantly suppressed CMB and noise contamination. GNILC returns foreground maps at all seven input frequencies, thereby providing a multi-frequency, data-driven reconstruction without requiring an assumed synchrotron SED to extrapolate between channels. We focus in particular on the reconstructed maps at \(30\) and \(44\)\,GHz, where synchrotron polarisation is the dominant diffuse foreground. By exploiting the spatial and angular-scale dependence of the multi-frequency covariance, GNILC suppresses noise-dominated modes and reduces contamination from the CMB and other components, enabling a more robust characterisation of the synchrotron signal than is possible from the raw frequency maps alone. This is especially relevant for estimating the polarised synchrotron spectral index: the \textit{Planck} 2018 component-separation analysis found that polarisation data alone provided only weak constraints, with the inferred spectral index posterior remaining broad and largely driven by the adopted prior \citep{planck2016-l04}. The improved signal-to-noise ratio of the GNILC maps allows us to derive a full-sky spectral-index map using \textit{Planck} polarisation data alone, without imposing an informative prior on the spectral index.

This paper is organised as follows. Section~\ref{sec:data} describes the \textit{Planck} PR4 data and the simulations used in this work. Section~\ref{sec:gnilc} presents the GNILC methodology and its implementation for polarised synchrotron reconstruction. Section~\ref{sec:results} presents the reconstructed synchrotron maps at \(30\) and \(44\)\,GHz, their uncertainty estimates, the angular power spectrum analysis, the \(B\)-to-\(E\) and \(EB\) statistics, and the inferred polarised synchrotron spectral index map. Finally, Section~\ref{sec:conclusions} summarizes our main results and conclusions.
\section{Data and simulations}
\label{sec:data}

We use the \textit{Planck} Public Release 4 (PR4) frequency maps processed with the NPIPE pipeline \citep{planck2020-LVII}, which jointly processes the time-ordered data from the Low Frequency Instrument (LFI) and High Frequency Instrument (HFI) within a common framework to produce calibrated full-sky frequency maps. Of the nine PR4 frequency channels, we use the seven polarization-sensitive channels at 30, 44, 70, 100, 143, 217 and 353\,GHz. For each channel, we use the Stokes \(Q\) and \(U\) maps from the full-mission data and the two half-ring data splits. We collectively refer to these as the `PR4' maps. The half-ring maps are used to estimate the local noise covariance from their half-difference (see Section~\ref{sec:mixing}). Before component separation, all frequency maps are brought to a common angular resolution of \(34'\) FWHM.

We also mask and inpaint 26 bright, strongly polarized compact objects in the LFI maps (30, 44 and 70\,GHz): 25 extragalactic radio sources selected from the PCCS2 catalogue \citep{planck2014-a35} and the supernova remnant W63 \citep{1958BAN....14..215W}. This preprocessing is restricted to the LFI channels, where the steep spectra of these sources make their polarized emission most prominent relative to the diffuse synchrotron emission. At HFI frequencies, their polarized emission is small compared with the noise and thermal dust emission. The source masks and inpainting procedure are described in Appendix~\ref{apndxA}.

To validate the component separation pipeline, characterize the residual CMB, noise and systematics, and estimate the uncertainties, we use two sets of simulations for different purposes throughout the analysis. The first consists of 600 end-to-end NPIPE simulations \citep{planck2020-LVII}, which are processed in the same way as the data. At each frequency, these simulations provide half-ring split maps for a hundred of them, residual maps containing instrumental noise and residual systematics, and CMB maps, together with a model of the Galactic foreground emission. The same Galactic foreground model is used in all 600 realizations, whereas the CMB, noise and residual-systematic contributions vary between realizations. We refer to these as the `NPIPE simulations'.

The second set consists of foreground skies generated using the \texttt{PySM} \texttt{d1s1} model of polarized thermal dust and synchrotron emission \citep{PySM2017,PySM2025}. For the synchrotron component, we replace the original PySM spectral-index template with the GNILC-based spectral-index map derived in this work and use the resulting power-law spectral scaling to generate the synchrotron emission across the \textit{Planck} frequency channels. These foreground skies are then combined with NPIPE realizations of the CMB, noise and instrumental systematics. Section~\ref{sec:beta} describes the construction of the PySM-based simulations and the allocation of the 600 NPIPE realizations to the different analyses. Appendix~\ref{apndxB} presents the validation of the GNILC pipeline using the NPIPE simulations.

\section{GNILC methodology}\label{sec:gnilc} 

We apply the Generalized Needlet Internal Linear Combination (GNILC) method \citep{10.1111/j.1365-2966.2011.19497.x} to the seven \textit{Planck} PR4 Stokes \(Q\) and \(U\) maps spanning frequencies from \(30\) to \(353\)\,GHz. GNILC is a blind, non-parametric component-separation method that does not require explicit foreground SED models. It exploits the spatial and angular-scale dependence of the frequency-frequency data and noise covariance matrices to identify foreground-dominated modes and suppress noise-dominated modes, while deprojecting the CMB using its known frequency dependence. This yields CMB-deprojected, noise-suppressed foreground polarization maps at all input frequencies, without requiring foreground extrapolation based on assumed SEDs.

GNILC has been used in a range of component-separation problems. In total intensity, it was applied to \textit{Planck} PR2 data to separate Galactic thermal dust emission from the cosmic infrared background (CIB), overcoming their spectral degeneracy by exploiting the different spatial and scale dependence of the CIB and noise covariances relative to that of thermal dust, thereby producing full-sky dust maps with reduced CIB and noise contamination \citep{planck2016-XLVIII}. The method was subsequently applied to \textit{Planck} PR3 polarization data to produce CMB-deprojected, noise-reduced maps of Galactic thermal dust polarization \citep{planck2016-l11B,planck2016-l04}. The present work extends this approach to Galactic synchrotron polarization using the latest \textit{Planck} PR4 data. Other applications of GNILC include denoising \textit{Planck} Galactic CO line-emission maps \citep{Ghosh2024}, blind diagnostics of foreground complexity for CMB \(B\)-mode searches \citep{Carones2024}, and constructing data-driven foreground templates for modelling and marginalizing over residual foreground contamination in estimates of the tensor-to-scalar ratio \citep{Carones2026,Mustafa2026}. Beyond CMB analysis, GNILC has also been adapted to line-intensity mapping to mitigate radio foreground contamination \citep{Olivari2016} and investigate the recovery of redshifted 21-cm emission with future experiments \citep{Fornazier2022,DeCaro2026,Ruiz-Granda2026}.

We describe hereafter the main steps of the GNILC method and our implementation choices, and refer to \citep{10.1111/j.1365-2966.2011.19497.x,planck2016-XLVIII} for further details.

\subsection{Needlet decomposition}\label{sec:needlets}

As a first step, we decompose the \textit{Planck} PR4 Stokes \(Q\) and \(U\) polarization maps across the \(N_f=7\) frequency channels into a needlet frame \citep{Narcowich2006,Marinucci2008}. Needlets are spherical wavelets with excellent localization properties in both pixel and harmonic space. This joint localization allows needlet-based component-separation methods to adapt to variations in foreground complexity and contamination across both the sky and angular scales \citep{refId0_NILC}.

\begin{figure}
    \centering
    \includegraphics[width=0.85\linewidth]{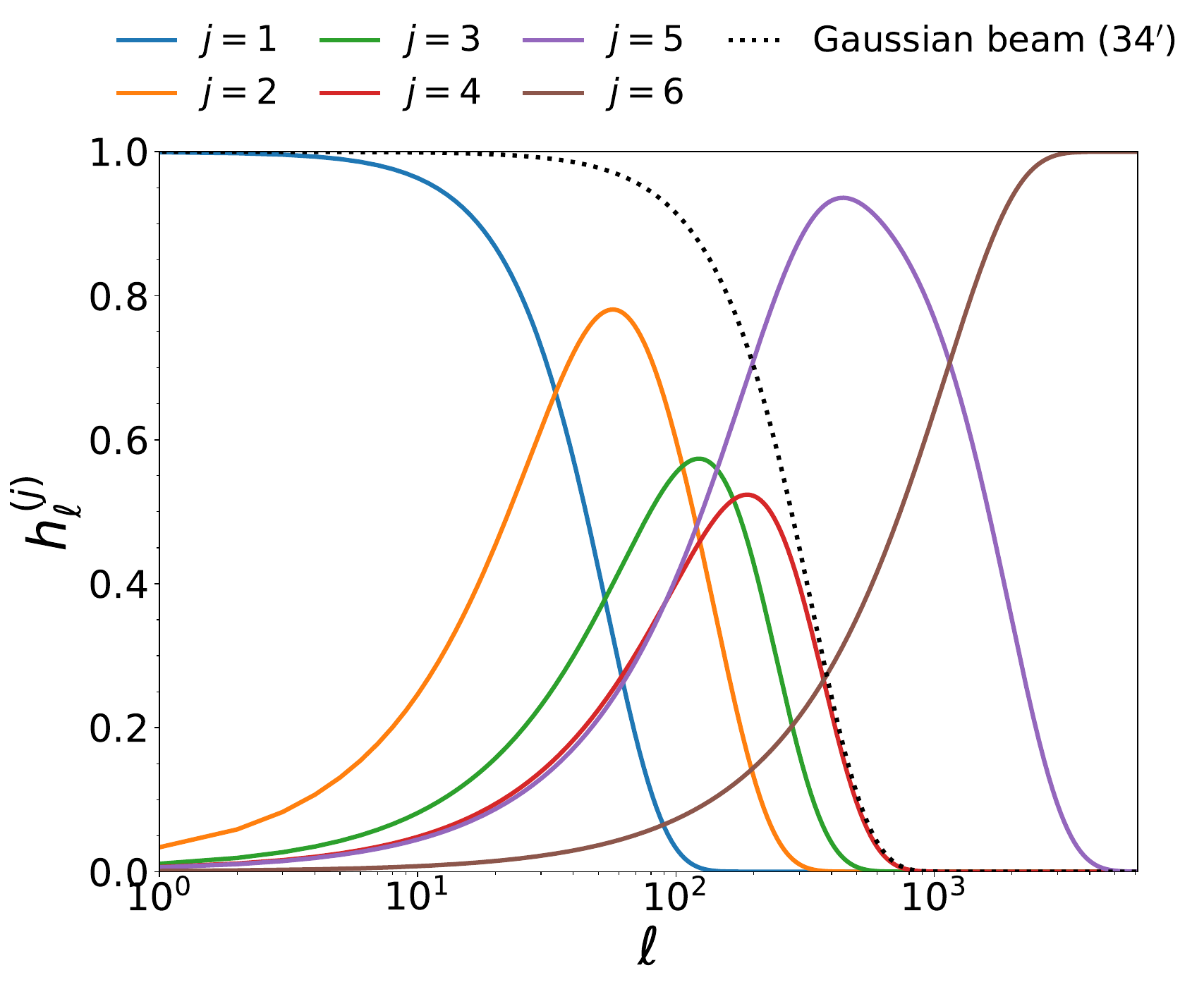}
    \caption{The six needlet windows used in this work, together with the output Gaussian beam transfer function corresponding to an FWHM of $34'$.}
    \label{fig:needlets}
\end{figure}

As needlet decomposition is naturally suited for scalar fields on the sphere, we first transform the Stokes \(Q\) and \(U\) frequency maps into full-sky \(E\)- and \(B\)-mode maps. Hereafter, \(d_\nu(\hat{n})\) denotes either the \(E\)- or \(B\)-mode map at frequency \(\nu\), where \(\hat{n}\) is the sky direction. We then define six needlet windows in harmonic space using the following Gaussian-shaped bandpasses:
\begin{align}
\label{eq:needletbands}
    h_\ell^{(j)} =
\left\{
	\begin{array}{ll}
		\exp\left[-\frac{\ell(\ell+1) \theta_1^2}{16 \ln 2}\right]  & j = 1\\
		\sqrt{\exp\left[-\frac{\ell(\ell+1) \theta_j^2}{8  \ln 2}\right] - \exp\left[-\frac{\ell(\ell+1) \theta_{j-1}^2}{8 \ln 2}\right]} & 1 < j < 6 \\
        \sqrt{1 - \exp\left[-\frac{\ell(\ell+1) \theta_5^2}{8 \ln 2}\right]} & j = 6 \\
	\end{array}
\right.
\end{align}
where the five full widths at half maximum (FWHM) are chosen to be \(\{\theta_j\}_{1\leq j \leq 5}\) \(=\) \(\{300',\) \(120',\)  \(80',\)  \(60',\)  \(35'\}\). The resulting six needlet windows are shown in Figure~\ref{fig:needlets}. 

For each frequency \(\nu\) and needlet scale \(j\), we compute the corresponding needlet-coefficient map as
\begin{align}\label{eq:needletcoeff}
d^{(j)}_\nu(\hat{n}) = \sum_{\ell, m} h_\ell^{(j)} a_{\ell m}^\nu Y_{\ell m}(\hat{n})\,,
\end{align}
where \(a_{\ell m}^\nu\) are the spherical harmonic coefficients of the \(E\)- or \(B\)-mode frequency map \(d_\nu(\hat{n})\). By construction, the squared needlet windows (Eq.~\ref{eq:needletbands}) sum to unity:
\begin{align}\label{eq:sum}
\sum_{j=1}^{6} \left(h_\ell^{(j)}\right)^2 = 1\,,
\end{align}
ensuring the conservation of the total power in the data after forward and inverse needlet transformations by Eq.~\eqref{eq:needletcoeff}. 

Our dataset, \(d^{(j)}_\nu(\hat{n})\) in Eq.~\eqref{eq:needletcoeff}, therefore consists of \(7\times 6 = 42\) full-sky \(E\)-mode needlet maps and \(7\times 6 = 42\)  full-sky \(B\)-mode needlet maps,  one for each combination of frequency and needlet scale, for both the full-mission PR4 data and the two half-ring data splits, hence a total of \(42\times 2 \times 3 = 252\) needlet maps.

\subsection{Blind foreground model}\label{sec:model}

At each needlet scale \(j\), the observed data at the \(N_f=7\) frequencies $\nu$, for either \(E\)- or \(B\)-mode polarization, can be written as
\begin{align}\label{eq:data}
d^{(j)}_\nu\left(\hat{n}\right) = s^{(j)}_\nu\left(\hat{n}\right) + n^{(j)}_\nu\left(\hat{n}\right)\,,
\end{align}
where \(s^{(j)}_\nu\) denotes the sky signal, including Galactic foregrounds and CMB anisotropies, and \(n^{(j)}_\nu\) is the instrumental noise. For compactness, we collect the quantities at all frequencies into \(N_f\)-dimensional vectors:
\begin{align}\label{eq:datavector}
\bdd^{(j)}\left(\hat{n}\right) = \bds^{(j)}\left(\hat{n}\right) + \bdn^{(j)}\left(\hat{n}\right)\,,
\end{align}
where \(\bdd^{(j)}\), \(\bds^{(j)}\), and \(\bdn^{(j)}\) denote the data, sky-signal, and noise vectors, respectively.

For denoising, the key idea behind GNILC is that, at a given sky location, the sky signal can be represented by a relatively small number \(N_c\) of statistically independent spatial templates \(t^{(j)}_i(\hat{n})\), because the CMB and foreground emission is highly correlated across the frequencies, unlike the noise which is mostly decorrelated. These templates need not correspond to individual physical components: they may instead represent independent combinations of the underlying, potentially correlated, sky components. We therefore write
\begin{align}\label{eq:templates}
 s^{(j)}_\nu\left(\hat{n}\right) = \sum_{i=1}^{N_c} A^{(j)}_{\nu i}(\hat{n})\, t^{(j)}_i(\hat{n})\,,
\end{align}
or, in matrix-vector notation,
 \begin{align}\label{eq:templatevector}
 \bds^{(j)}\left(\hat{n}\right) = \tA^{(j)}(\hat{n})\, \bdt^{(j)}(\hat{n})\,,
\end{align}
where \(\tA^{(j)}(\hat{n})\) is an \(N_f\times N_c\) mixing matrix describing the frequency response of each template. In the blind GNILC approach, this mixing matrix is not assumed to be known in advance, but instead estimated from the data.
 
 If the mixing matrix \(\tA^{(j)}(\hat{n})\) were known, the total sky signal \(\widehat{\bds}^{\,(j)}(\hat{n})\) could be estimated at each pixel and needlet scale \(j\) using the multidimensional ILC \citep{10.1111/j.1365-2966.2011.19497.x}:
 \begin{align}\label{eq:multi-ilc}
  \widehat{\bds}^{\,(j)}(\hat{n}) = \tA^{(j)}(\hat{n}) \left(\tA^{(j)}(\hat{n})^\top \widehat{\tC}^{(j)}(\hat{n})^{-1} \tA^{(j)}(\hat{n}) \right)^{-1} \tA^{(j)}(\hat{n})^\top \widehat{\tC}^{(j)}(\hat{n})^{-1} \bdd^{(j)}(\hat{n})\,, 
 \end{align}
where the superscript \(\top\) denotes matrix transposition and \(\widehat{\tC}^{(j)}\) is the \(N_f\times N_f\) data covariance matrix. Its elements are estimated locally for each pair of frequency channels \((\nu,\nu')\):
 \begin{align}\label{eq:datacov}
\widehat{\tC}^{(j)}_{\nu\nu'}(\hat{n}) = \sum_{\hat{n}'} G^{(j)}\left(\hat{n},\hat{n}'\right)d^{(j)}_\nu\left(\hat{n}'\right) d^{(j)}_{\nu'}\left(\hat{n}'\right)\,,
 \end{align}
 where \(G^{(j)}(\hat{n},\hat{n}')\) is a normalized Gaussian kernel that defines the local pixel domain around \(\hat{n}\) over which the covariance is estimated. The FWHM of the convolution kernel depends on the needlet scale and is set to \(4.1\), \(1.7\), \(1.3\), \(0.94\), \(0.18\), and \(0.32\) radians for the six needlet scales, respectively.

 Given Eqs.~\eqref{eq:datavector} and \eqref{eq:templatevector}, if the assumed mixing matrix correctly describes the signal subspace, the multidimensional ILC (Eq.~\ref{eq:multi-ilc}) preserves the sky signal without multiplicative bias:
 \begin{eqnarray}\label{eq:multi-ilc2}
  \widehat{\bds}^{\,(j)}(\hat{n}) &= &\bds^{(j)}(\hat{n}) \cr
  & &+ \tA^{(j)}(\hat{n}) \left(\tA^{(j)}(\hat{n})^\top \widehat{\tC}^{(j)}(\hat{n})^{-1} \tA^{(j)}(\hat{n}) \right)^{-1} \tA^{(j)}(\hat{n})^\top \widehat{\tC}^{(j)}(\hat{n})^{-1} \hat{\bdn}^{(j)}(\hat{n})\,,
 \end{eqnarray}
 while providing minimum noise sample variance in the map. The residual noise covariance of this estimate is \(\tA^{(j)}(\hat{n})(\tA^{(j)}(\hat{n})^\top \tN^{(j)}(\hat{n})^{-1} \tA^{(j)}(\hat{n}) )^{-1}\tA^{(j)}(\hat{n})^\top\), assuming that \(N^{(j)}(\hat{n})=\langle \bdn^{(j)}(\hat{n})\bdn^{(j)}(\hat{n})^\top\rangle\) is the instrumental noise covariance matrix.\footnote{The expression of the residual noise covariance can be derived using that \(\tA \left(\tA^\top \widehat{\tC}^{-1} \tA \right)^{-1} \tA^\top \widehat{\tC}^{-1} \equiv \tA \left(\tA^\top \tN^{-1} \tA \right)^{-1} \tA^\top \tN^{-1}\) when \(\tC = \tA \tT\tA^\top + \tN\) according to the Woodbury matrix identity.}

 \subsection{Foreground mixing matrix estimation and denoising via local PCA}\label{sec:mixing}
 
Thereafter, we omit the needlet scale index \((j)\) from vectors and matrices for brevity.

The multidimensional ILC estimate (Eq.~\ref{eq:multi-ilc}) depends on the mixing matrix \(\tA\) only through its column space. In particular, the transformation \(\tA\rightarrow\widetilde{\tA}=\tA\tM^{-1}\), where \(\tM\) is any invertible \(N_c\times N_c\) matrix, leaves the ILC estimate unchanged. It corresponds to a change of basis in the space of independent templates, \(\widetilde{\bdt}=\tM\bdt\), without changing the total sky signal. Thus, GNILC does not need to recover the exact mixing matrix; it only needs to estimate the subspace spanned by its columns to reconstruct the total sky signal \(\bds = \tA\, \bdt\).

GNILC estimates this signal subspace (i.e., a basis of independent templates \(t_i\) with their mixing matrix \(\tA\)) through a principal component analysis (PCA) of the noise-whitened data covariance matrix:
\begin{align}
\label{eq:whitecov}
\widehat{\tN}^{-1/2}(\hat{n})\widehat{\tC}(\hat{n})\widehat{\tN}^{-1/2}(\hat{n}).
\end{align}
Here, \(\widehat{\tN}\) is the noise covariance matrix, estimated from the half-difference of the two PR4 half-ring maps, \(d_\nu^{\rm HR1}\) and \(d_\nu^{\rm HR2}\). Following the same local covariance-estimation procedure as for the data covariance (Eq.~\ref{eq:datacov}), we compute
\begin{align}
\label{eq:noisecov}
\widehat N_{\nu\nu'}(\hat{n}) = \sum_{\hat{n}'} G(\hat{n},\hat{n}') \widetilde n_\nu(\hat{n}') \widetilde n_{\nu'}(\hat{n}'),
\end{align}
where
\begin{align}
\label{eq:halfdiffhr}
\widetilde n_\nu(\hat{n}) =\frac{d_\nu^{\rm HR1}(\hat{n}) - d_\nu^{\rm HR2}(\hat{n})}{2}.
\end{align}
The sky signal, which is common to the two half-ring maps, cancels in this difference, leaving an estimate of the noise fluctuations with the correct statistics.

 The data covariance contains contributions from both the sky signal and instrumental noise. Consequently, the noise-whitened data covariance matrix reads as
 \begin{align}\label{eq:whitecov-dec}
 \widehat{\tN}^{-1/2}(\hat{n}) \widehat{\tC}(\hat{n}) \widehat{\tN}^{-1/2}(\hat{n}) \simeq  \widehat{\tN}^{-1/2}(\hat{n}) \tA(\hat{n})\tT(\hat{n}) \tA(\hat{n})^\top \widehat{\tN}^{-1/2}(\hat{n}) + \tI\,,
 \end{align}
where \(\tT=\langle\bdt\bdt^\top\rangle\) is the full-rank \(N_c\times N_c\) covariance matrix of the independent signal templates and \(\tI\) is the identity matrix. Diagonalizing the noise-whitened covariance therefore separates eigenmodes associated with the sky signal from those consistent with noise:
 \begin{align}
 \widehat{\tN}^{-1/2}(\hat{n}) \widehat{\tC}(\hat{n}) \widehat{\tN}^{-1/2}(\hat{n}) &\simeq \tU(\hat{n}) \tD(\hat{n}) \tU(\hat{n})^\top \cr
 &\simeq  \begin{pmatrix}
        \tU_{S}(\hat{n})\ \ \tU_{N}(\hat{n})
    \end{pmatrix}
    \left(\begin{array}{ccc|ccc}
        1 + \lambda_{1}(\hat{n}) & & & & &\\
        & \ddots & & & & \\
        & & 1 + \lambda_{m(\hat{n})}(\hat{n})  & & &\\
        \hline
        & & & 1 & &\\
        & & & & \ddots &\\
        & & & & & 1
   \end{array}\right)
   \left(\begin{array}{c}
        \tU_{S}(\hat{n})^\top \\
        \tU_{N}(\hat{n})^\top
    \end{array}\right)\cr
    &\simeq
\begin{pmatrix}
\tU_S(\hat{n}) & \tU_N(\hat{n})
\end{pmatrix}
\begin{pmatrix}
\tD_S(\hat{n}) & 0\\
0 & \tI_{N_f-m}
\end{pmatrix}
\begin{pmatrix}
\tU_S(\hat{n})^\top\\
\tU_N(\hat{n})^\top
\end{pmatrix}
\cr
    &\simeq \tU_{S}(\hat{n}) \left(\tD_S(\hat{n}) - \tI_m\right) \tU_{S}(\hat{n})^\top+ \tI\,,
\label{eq:eigen}
\end{align}
where the final line follows from the orthogonality of the eigenvectors, \(\tU\tU^\top = \tU_S\tU_S^\top +  \tU_N\tU_N^\top = \tI\). Here, \(\tI\), \(\tI_m\), and \(\tI_{N_f-m}\) denote the \(N_f\)-,  \(m(\hat{n})\)-, and \((N_f - m(\hat{n}))\)-dimensional identity matrices, respectively. The \(m(\hat{n})\times m(\hat{n})\) diagonal matrix \(\tD_S\) contains the eigenvalues \(\mu_i(\hat{n})=1+\lambda_i(\hat{n})\) that depart from unity due to the presence of sky signal. The corresponding \(N_f\times m(\hat{n})\) submatrix \(\tU_S\) contains the \(m(\hat{n})\) eigenvectors spanning the signal subspace. The remaining \(N_f-m(\hat{n})\) eigenvectors, collected in the \(N_f\times (N_f-m(\hat{n}))\) matrix \(\tU_N\), span the noise subspace, whose eigenvalues are approximately unity after noise whitening.

This eigendecomposition identifies \(N_c=m(\hat{n})\) signal eigenmodes. The corresponding principal components are obtained by projecting the noise-whitened data onto the signal eigenvectors,
\begin{align}
\widehat{\bdt}(\hat{n}) = \tU_S(\hat{n})^\top\widehat{\tN}^{-1/2}(\hat{n})\bdd(\hat{n})\,,
\end{align}
and have covariance \(\tD_S(\hat{n})\). These principal components, \(\widehat{\bdt}\), however, also contain the contribution from noise projected onto the signal subspace. By comparing the last line of Eq.~\eqref{eq:eigen} with Eq.~\eqref{eq:whitecov-dec}, we can identify the covariance of the underlying signal templates \(\bdt\) and the corresponding mixing matrix \(\tA\). Specifically, after subtracting the unit noise contribution introduced by whitening, the signal-template covariance is given by the full-rank \(m(\hat{n})\times m(\hat{n})\) diagonal matrix
\begin{align}
\label{eq:pc}
\tT(\hat{n}) = \langle\bdt(\hat{n})\bdt(\hat{n})^\top\rangle = \tD_S(\hat{n})-\tI_m\,.
\end{align}
where \(\bdt(\hat{n})\) denotes the underlying signal-template coefficients, excluding the projected noise contribution. The corresponding estimate of the \(N_f\times m(\hat{n})\) signal mixing matrix is therefore
\begin{align}
\label{eq:mixing-matrix}
\tA(\hat{n}) = \widehat{\tN}^{1/2}(\hat{n})\tU_S(\hat{n})\,.
\end{align}
This is the only information required by the multidimensional ILC (Eq.~\ref{eq:multi-ilc}).

\subsection{Data-driven estimation of the local signal subspace dimension}\label{sec:dimension}

In GNILC, the number of principal components \(N_c=m^{(j)}(\hat{n})\), and hence the dimension of the signal mixing matrix \(\tA\) (Eq.~\ref{eq:mixing-matrix}), is not fixed globally. Instead, it is allowed to vary with sky position and needlet scale, reflecting changes in the spatial complexity of the foreground signal and in the local signal-to-noise ratio. These variations are traced by the noise-whitened covariance matrix \(\widehat{\tN}^{-1/2}(\hat{n})\widehat{\tC}(\hat{n})\widehat{\tN}^{-1/2}(\hat{n})\).

Unlike conventional PCA approaches, in which the number of retained components is often arbitrarily fixed in advance, GNILC estimates the local dimension \(N_c = m^{(j)}(\hat{n})\) of the signal subspace from the data using statistical model selection based on the Akaike Information Criterion (AIC) \citep{planck2016-XLVIII}. This procedure is applied independently at each sky position \(\hat{n}\) and needlet scale \(j\).

The empirical noise-whitened data covariance is \(\tR=\tU\tD\tU^\top\), where \(\tD=\tD_S\oplus\tD_N\) contains all \(N_f\) eigenvalues \(\{\mu_i\}_{1\leq i\leq N_f}\), ordered from largest to smallest. To determine the appropriate number of signal eigenmodes, we consider a model covariance \(\tR_m\) containing \(m\) principal components:
\begin{align}
\tR_m = \tU \left(\tD_S\oplus\tI_{N_f-m}\right)\tU^\top\,,
\end{align}
where the first \(m\) eigenvalues are treated as free parameters, while the remaining \(N_f-m\) eigenvalues, associated with the noise subspace, are fixed to unity, as expected for noise-whitened data (see Eq.~\ref{eq:eigen}).

Up to an additive constant independent of \(m\), the log-likelihood is
\begin{align}
-2\ln \mathcal{L}(m) = \ln \det \tR_m + {\rm tr} \left(\tR_m^{-1}\tR\right)\,.
\end{align}
The maximum-likelihood solution \(\tR_m\) has the same eigenvectors as \(\tR\), with its first \(m\) eigenvalues set to the corresponding data eigenvalues \(\mu_i\), and the remaining \(N_f - m\) eigenvalues fixed to unity. It follows that
\begin{align}
\tR_m^{-1}\tR = \tU (\tI_m \oplus \tD_N) \tU^\top\,,
\end{align}
and hence
\begin{align}
-2\ln \mathcal{L}(m) = \sum_{i=1}^m \ln \mu_i + m + \sum_{i=m+1}^{N_f} \mu_i\,,
\end{align}
since the determinant and trace of a matrix are the product and the sum of its eigenvalues, respectively.

The most complex, saturated model, corresponding to \(m=N_f\), has the largest likelihood because it allows all eigenvalues to vary freely. This is evident from the positive difference in log-likelihood between a model with \(m\) components and the saturated model:
\begin{align}
\Delta\chi^2 \equiv -2\ln\mathcal{L}(m) + 2\ln\mathcal{L}(N_f) = \sum_{i=m+1}^{N_f} \left(\mu_i - \ln \mu_i - 1\right) \geq 0\,.
\end{align}
Since the saturated model will always provide the best likelihood, a penalty for model complexity is required to avoid overfitting. GNILC introduces this penalty through the AIC.

\begin{figure*}
    \centering
    \includegraphics[width=0.32\textwidth]{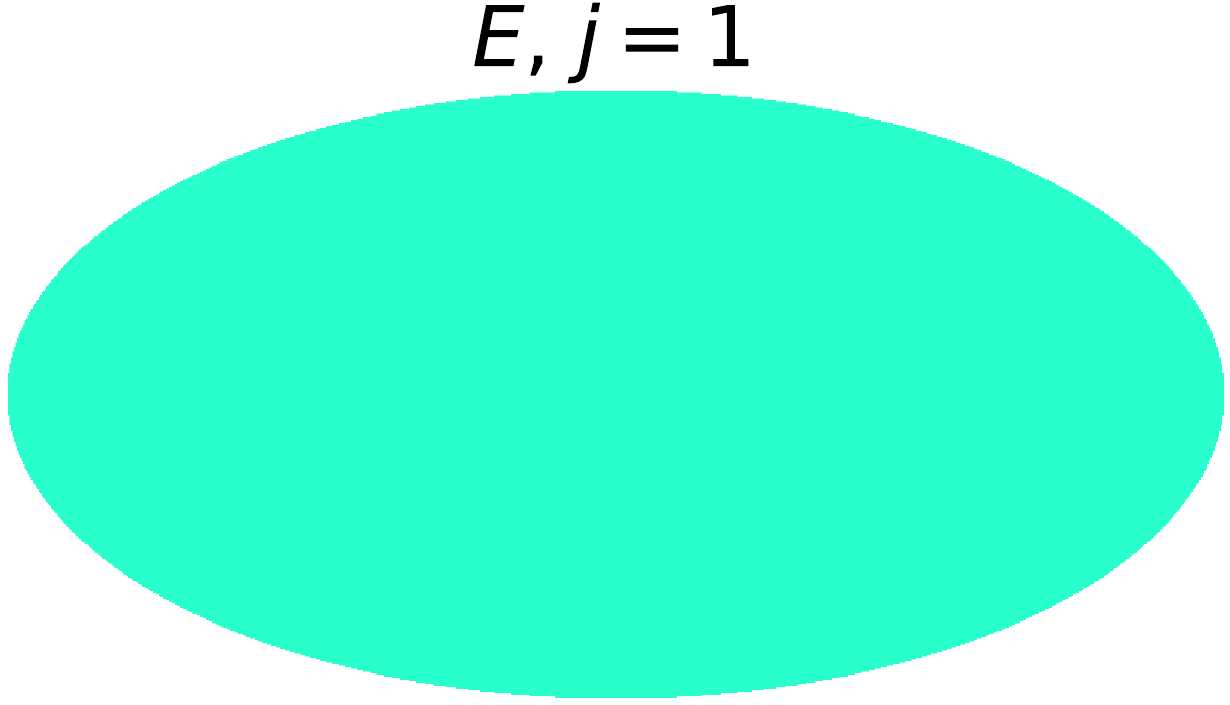}\hfill
    \includegraphics[width=0.32\textwidth]{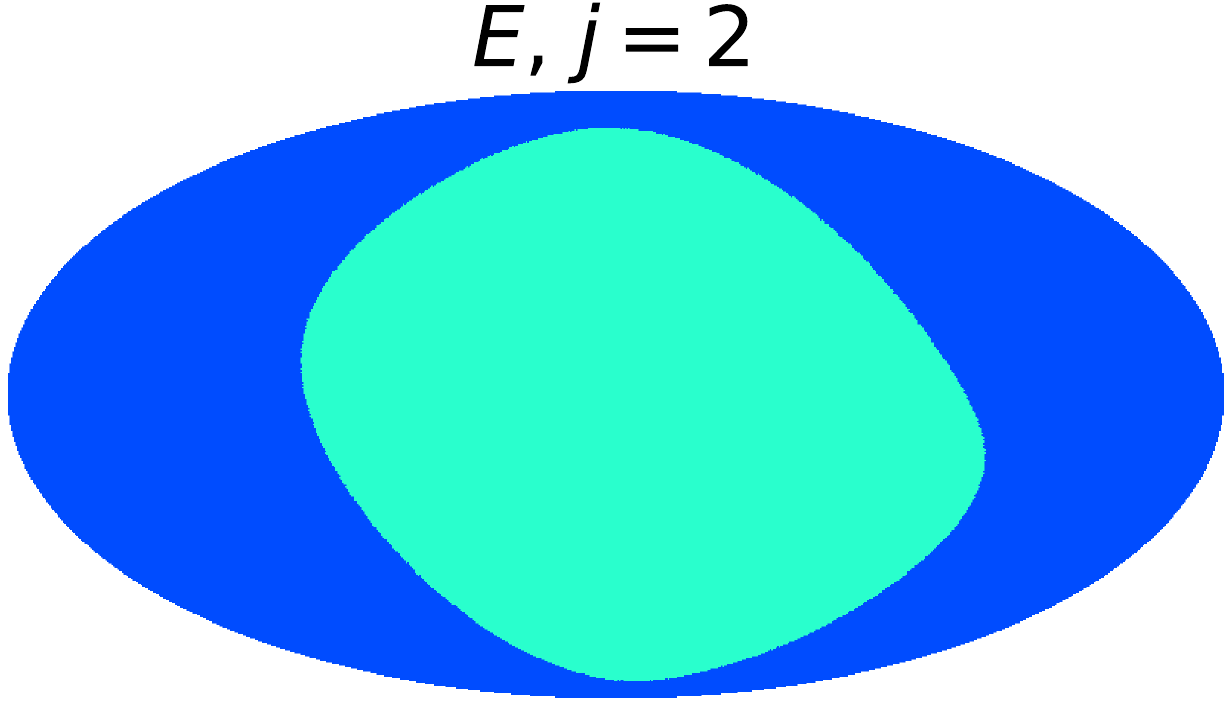}\hfill
    \includegraphics[width=0.32\textwidth]{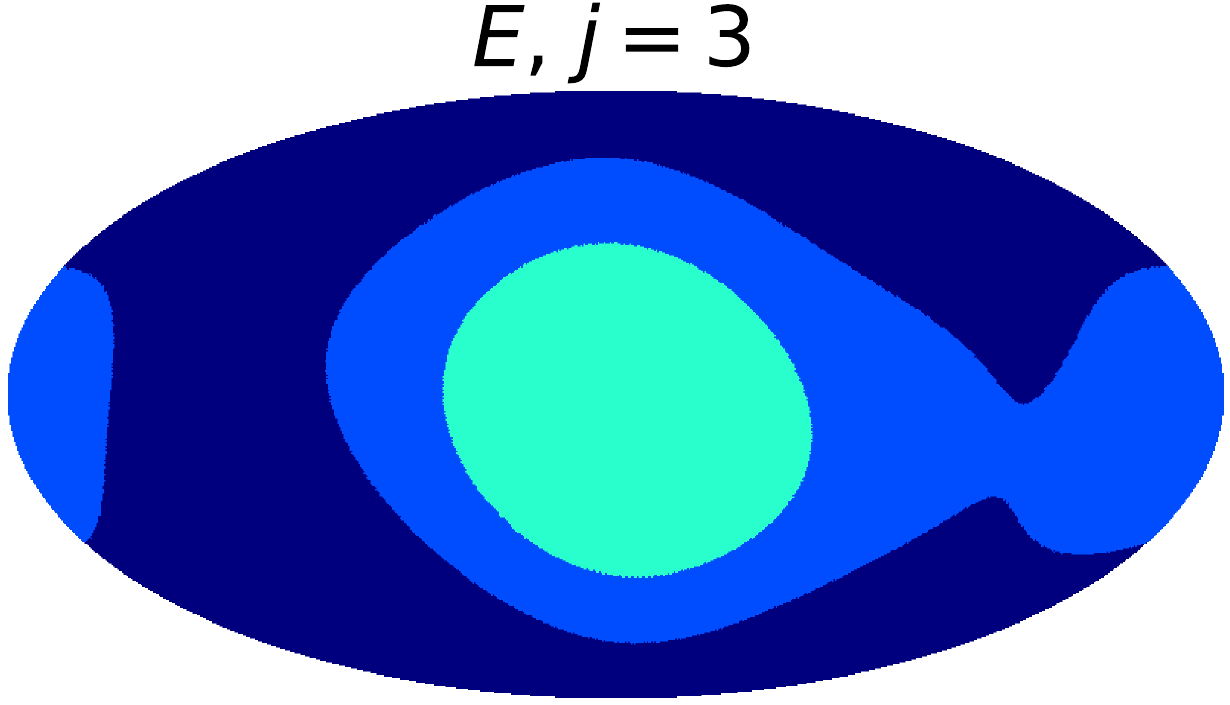}\\[2pt]
    \includegraphics[width=0.32\textwidth]{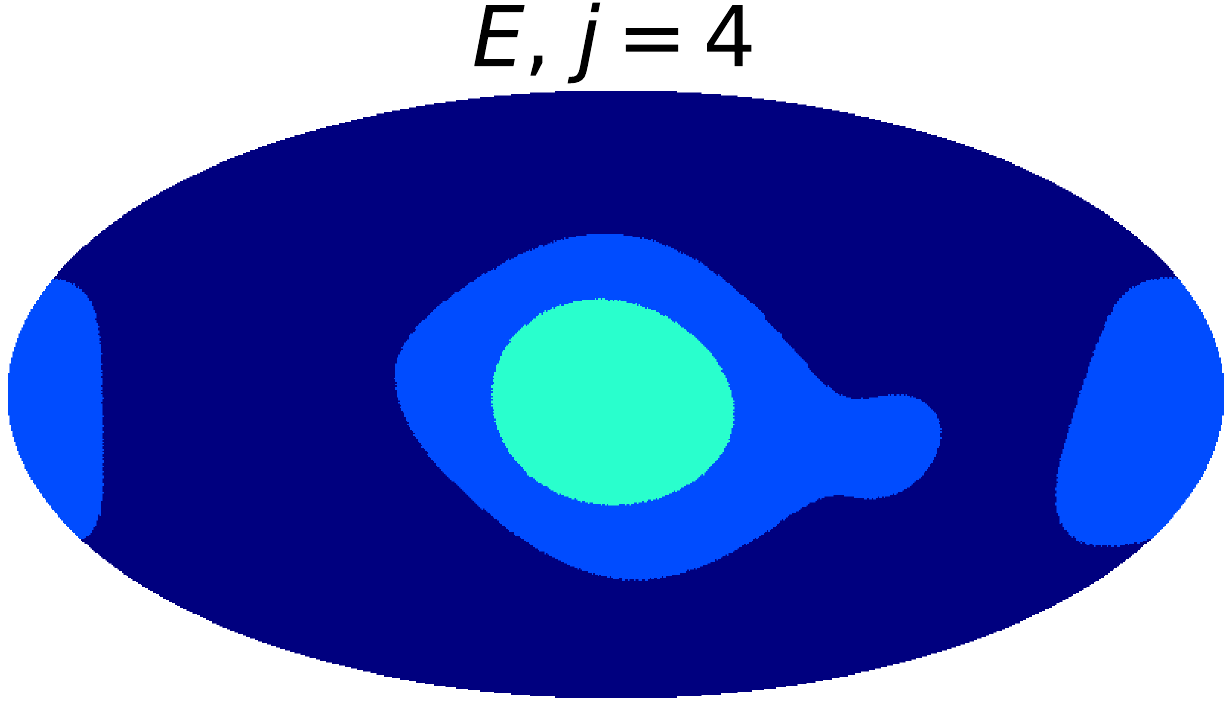}\hfill
    \includegraphics[width=0.32\textwidth]{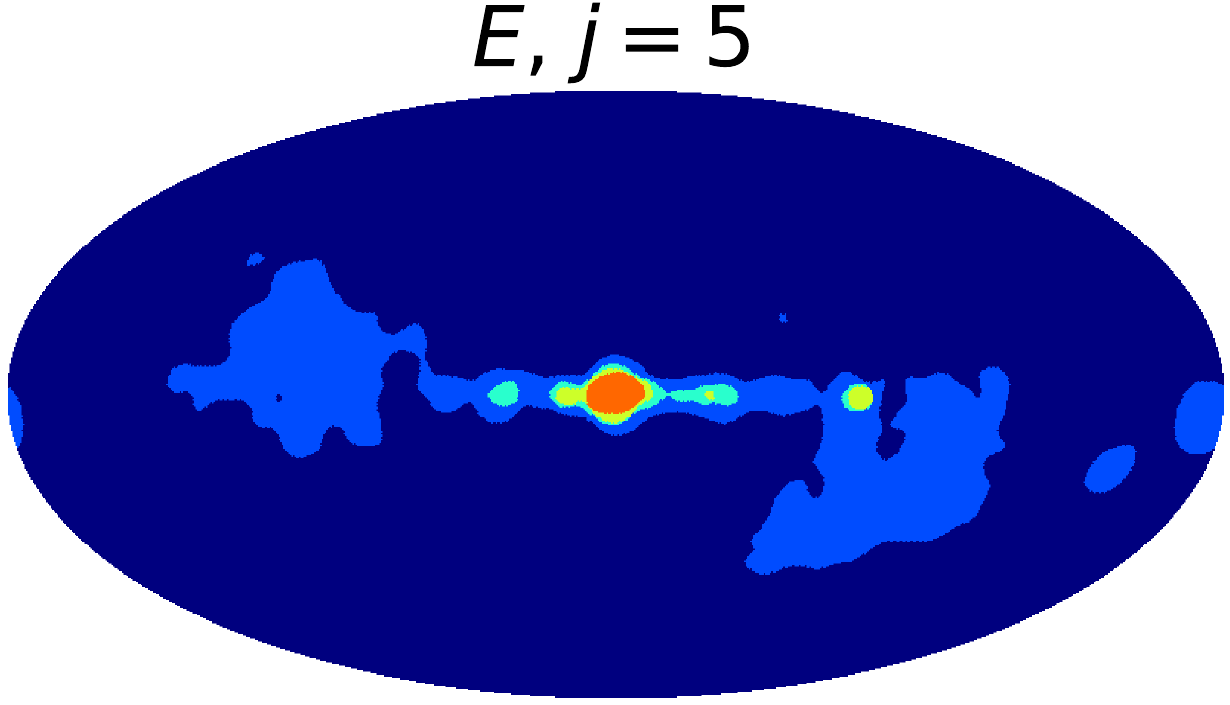}\hfill
    \includegraphics[width=0.32\textwidth]{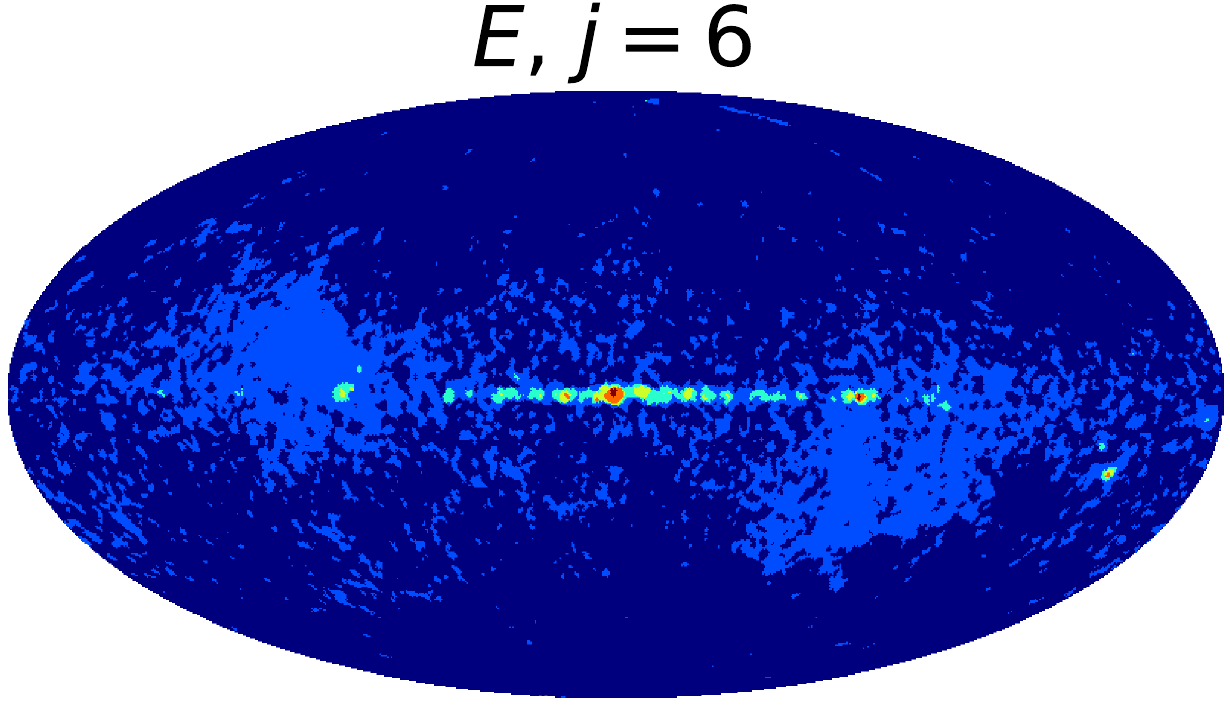}\\[6pt]
    \includegraphics[width=0.32\textwidth]{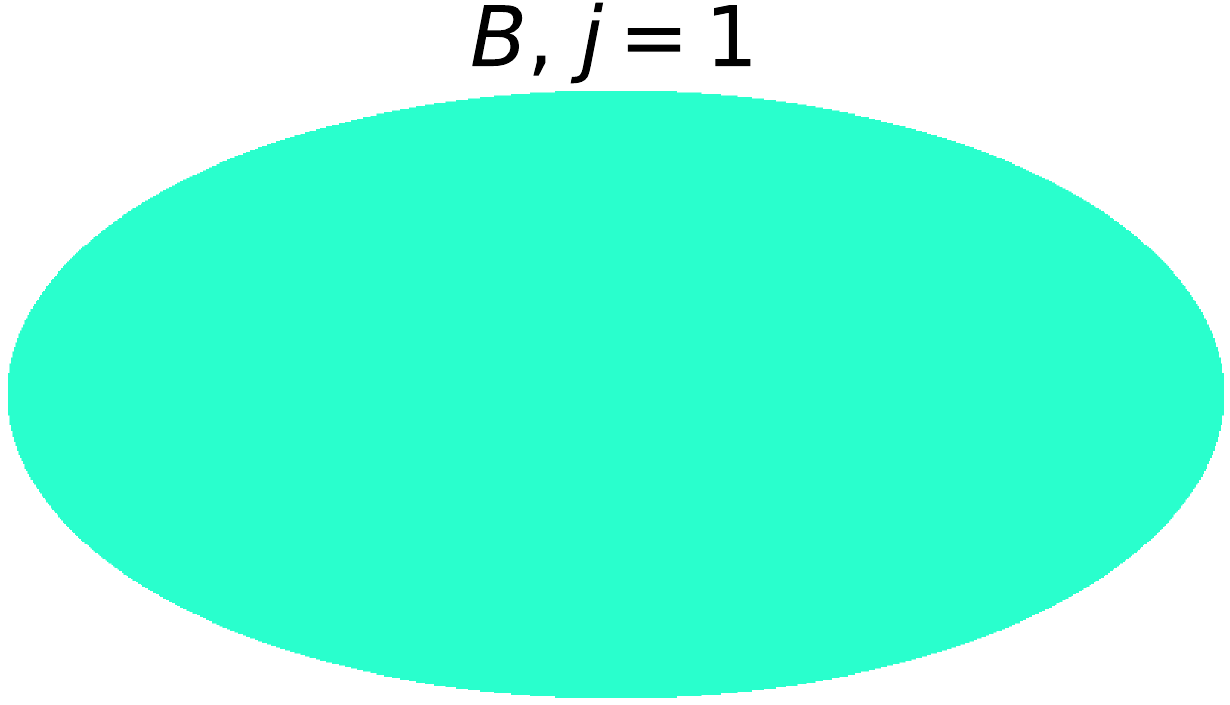}\hfill
    \includegraphics[width=0.32\textwidth]{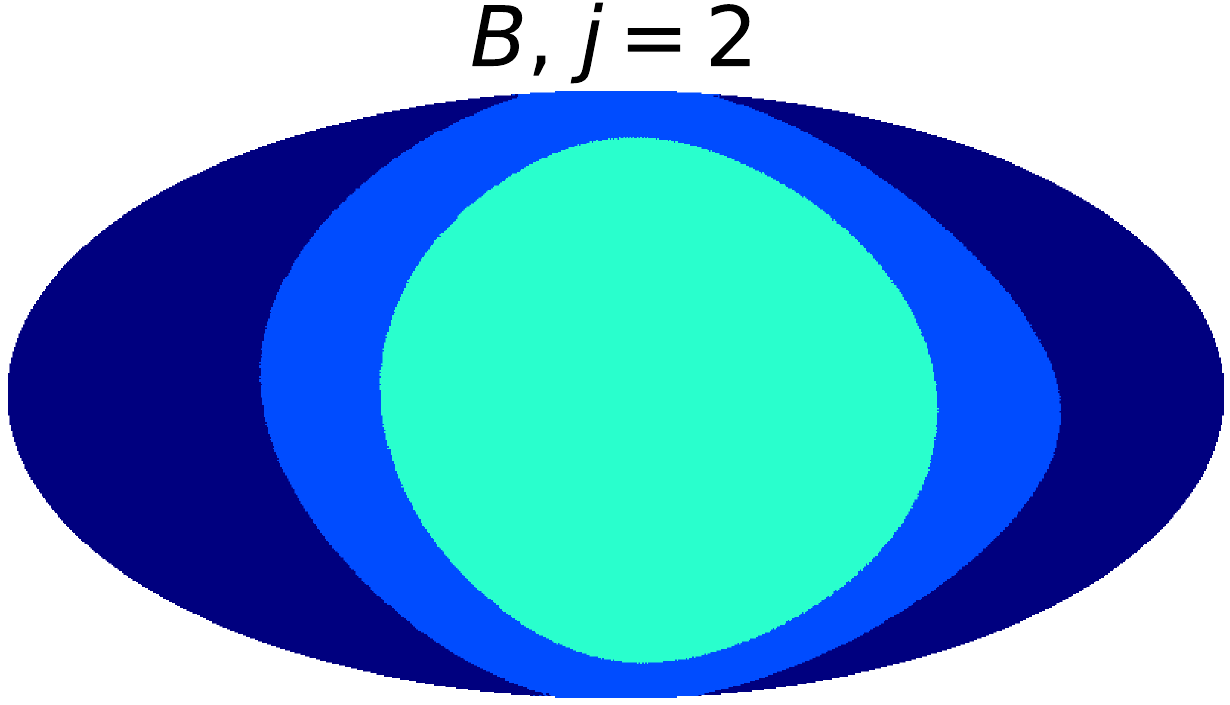}\hfill
    \includegraphics[width=0.32\textwidth]{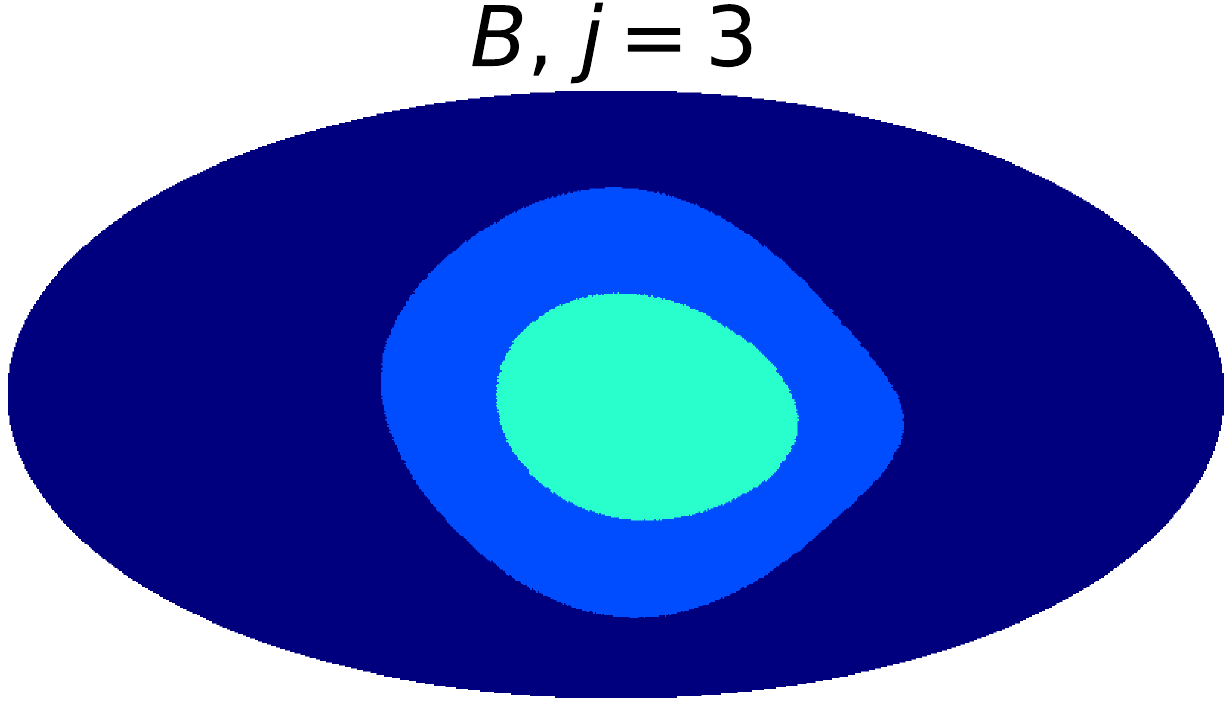}\\[2pt]
    \includegraphics[width=0.32\textwidth]{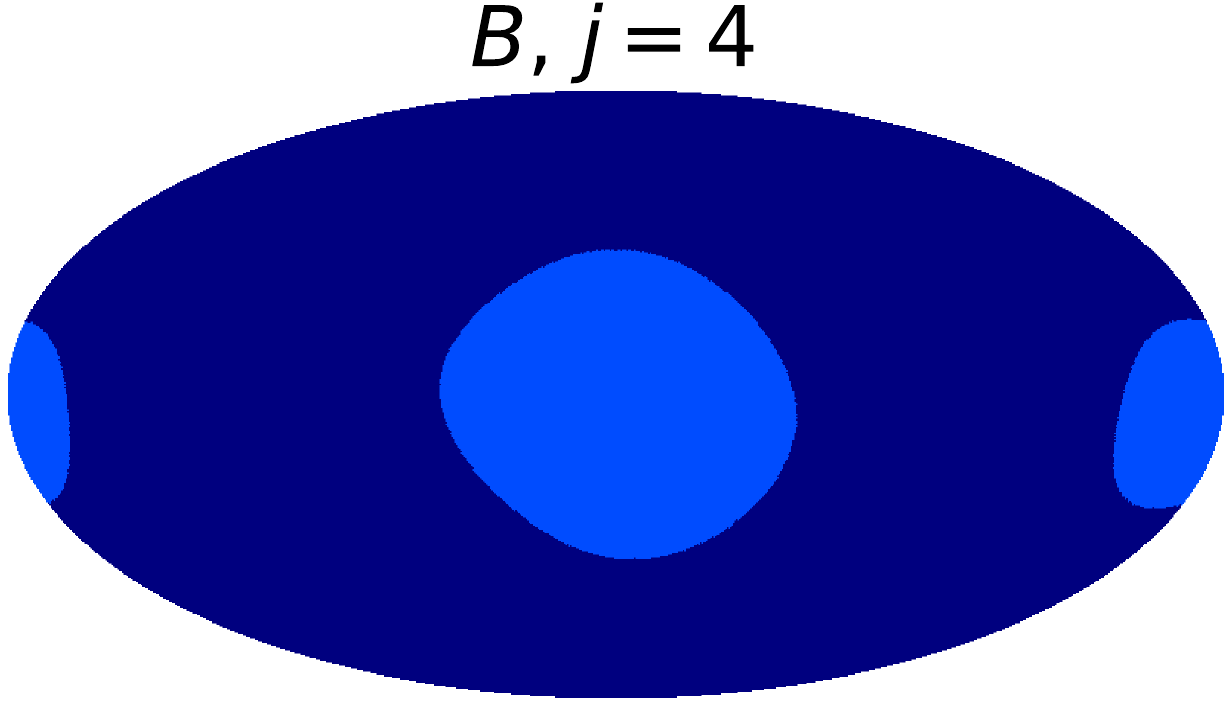}\hfill
    \includegraphics[width=0.32\textwidth]{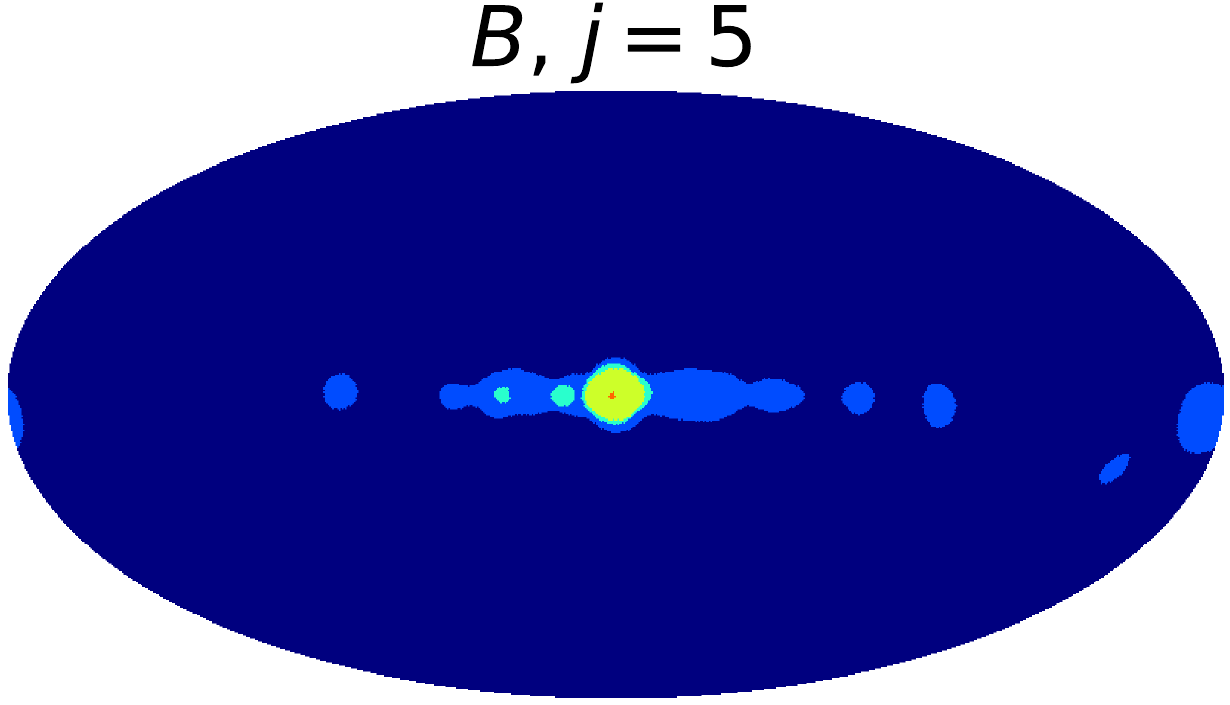}\hfill
    \includegraphics[width=0.32\textwidth]{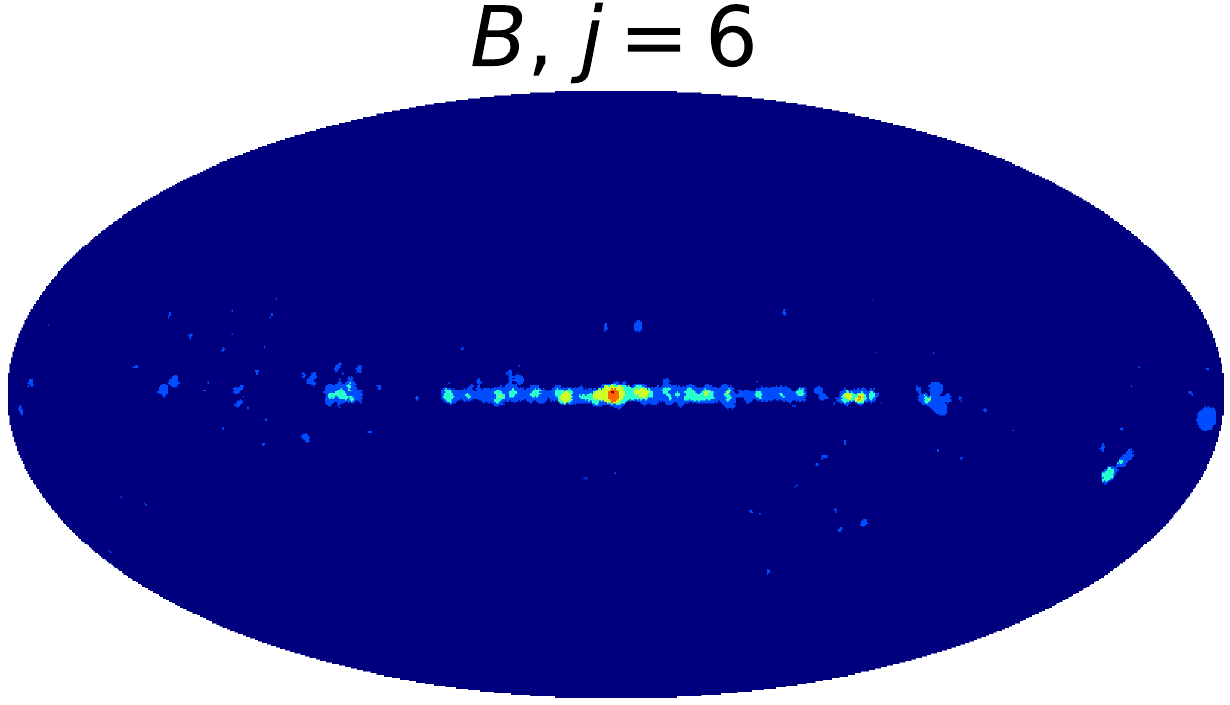}\\[4pt]
    \includegraphics[width=0.30\textwidth]{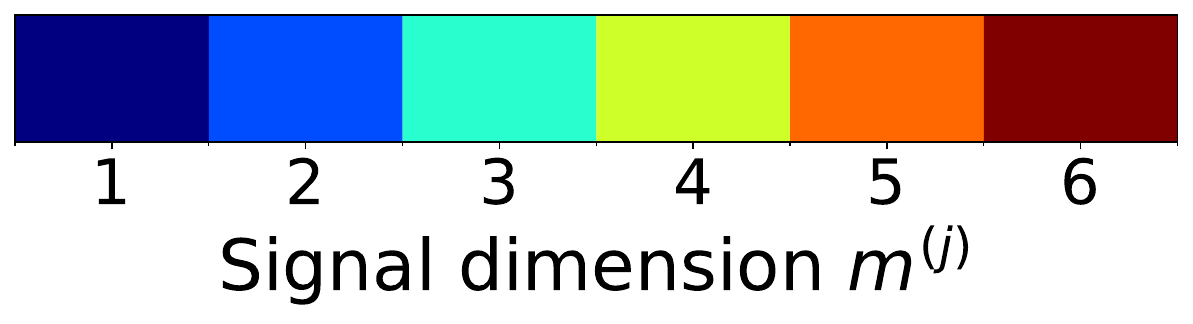}
 \caption{Signal-subspace dimension maps derived from the \textit{Planck} PR4 data, showing the number of eigenmodes \(m^{(j)}(\hat{n})\) retained by the AIC at each sky location and needlet scale \(j=1,\dots,6\), representing the effective number of independent foreground and CMB components. The top two rows show the \(E\)-mode results, and the bottom two rows show the \(B\)-mode results.}
    \label{fig:dimensionsky_maps}
\end{figure*}

The local dimension of the signal subspace, including both foreground and CMB contributions, is therefore determined by minimizing the AIC
\begin{align}\label{eq:aic}
\text{AIC}(m) = 2m + \sum_{i=m+1}^{N_f} \left(\mu_i - \ln \mu_i - 1\right)\,.
\end{align}
The minimizing value gives \(N_c = m^{(j)}(\hat{n})\), the statistically-selected number of eigenmodes retained as signal at position \(\hat{n}\) and needlet scale \(j\). The corresponding signal-subspace dimension maps obtained from the \textit{Planck} PR4 data are shown in Figure~\ref{fig:dimensionsky_maps}. The corresponding \(m^{(j)}(\hat{n})\) leading eigenvectors are collected in the \(N_f\times m^{(j)}(\hat{n})\) matrix \(\tU_S\), which enters the mixing matrix estimate in Eq.~\eqref{eq:mixing-matrix}.

In our implementation, we impose the constraint \(m^{(j)}(\hat{n}) \geq 1\), so that at least one eigenmode is retained at every sky location and needlet scale. This differs from previous \textit{Planck} GNILC analyses \citep{planck2016-XLVIII,planck2016-l11B} in which the signal-subspace dimension was allowed to reach zero in regions and at angular scales where the data are fully consistent with the noise and nuisance contributions. In those cases, the corresponding needlet coefficients were discarded, resulting in a spatially varying effective angular resolution. By enforcing a minimum signal-subspace dimension of one, we ensure that no needlet scale is entirely removed at any sky location, thereby preserving the common nominal angular resolution of the reconstructed GNILC maps. This is particularly important for the finest needlet scales, whose removal could suppress the high-multipole content of the reconstructed maps and broaden their effective angular resolution. We note that, in regions where the synchrotron signal is weak, the retained eigenmode may be noise-dominated.

\subsection{CMB deprojection with constrained multidimensional ILC}\label{sec:cilc}

Inserting the mixing matrix estimate \(\tA(\hat{n})\) from Eq.~\eqref{eq:mixing-matrix} into the multidimensional ILC of Eq.~\eqref{eq:multi-ilc} yields a denoised estimate of the sky signal at each frequency. This estimate, however, contains both Galactic foreground emission and CMB anisotropies. Since our aim is to reconstruct the polarized foreground emission alone, the CMB contribution must also be deprojected.

We achieve this with a constrained-ILC extension of GNILC \citep{10.1111/j.1365-2966.2010.17624.x}, which imposes zero response of the weights to the known CMB SED vector \(\bda\), i.e.\ \(\tW\bda=0\). In practice, the signal mixing matrix \(\tA=\widehat{\tN}^{1/2}\tU_S\) in the multidimensional ILC weights is replaced by a reduced mixing matrix
\begin{align}
\widetilde{\tA} = \tA\,\tO = \widehat{\tN}^{1/2}\tU_S\,\tO\,,
\end{align}
where \(\tO\) is an \(m(\hat{n})\times[m(\hat{n})-1]\) matrix with orthonormal columns, so that \(\widetilde{\tA}\) contains \(m(\hat{n})-1\) linear combinations of the columns of \(\tA\), chosen so as to remove the CMB direction from the signal subspace. The resulting constrained GNILC weights are
\begin{align}\label{eq:cgnilc}
\tW = \widetilde{\tA}\left(\widetilde{\tA}^\top\widehat{\tC}^{-1}\widetilde{\tA}\right)^{-1}
\widetilde{\tA}^\top\widehat{\tC}^{-1}\,,
\end{align}
where \(\widehat{\tC}\simeq \widehat{\tN}^{1/2}\,\tU(\tD_S\oplus\tI)\,\tU^\top\,\widehat{\tN}^{1/2}\) (Eq.~\ref{eq:eigen}).

The CMB nulling condition \(\tW\bda=0\) therefore requires that
\begin{align}\label{eq:cmbconstraint}
\widetilde{\tA}^\top\widehat{\tC}^{-1}\bda=0\,,
\end{align}
i.e.\ the columns of \(\widetilde{\tA}\) are orthogonal to the CMB SED vector \(\bda\) under the \(\widehat{\tC}^{-1}\)-weighted inner product. Using \(\widehat{\tN}^{1/2}\widehat{\tC}^{-1}\widehat{\tN}^{1/2} \simeq \tU_S\tD_S^{-1}\tU_S^\top+\tU_N\tU_N^\top\) (Eq.~\ref{eq:eigen}) and the orthogonality relation \(\tU_S^\top\tU_N=0\), the constraint becomes
\begin{align}
\label{eq:gram-schmidt}
\widetilde{\tA}^\top\widehat{\tC}^{-1}\bda
&= \tO^\top\tU_S^\top\widehat{\tN}^{1/2}\widehat{\tC}^{-1}\widehat{\tN}^{1/2}\widehat{\tN}^{-1/2}\bda\cr
&\simeq \tO^\top\tU_S^\top\left(\tU_S\tD_S^{-1}\tU_S^\top+\tU_N\tU_N^\top\right)\widehat{\tN}^{-1/2}\bda\cr
&\simeq \tO^\top\tD_S^{-1}\tU_S^\top\widehat{\tN}^{-1/2}\bda = 0\,.
\end{align}
The CMB-deprojection condition is therefore satisfied by choosing the \(m(\hat{n})-1\) columns of \(\tO\) to form an orthonormal basis for the subspace orthogonal to the \(m(\hat{n})\)-dimensional vector \(\tD_S^{-1}\tU_S^\top\widehat{\tN}^{-1/2}\bda\). We construct this basis, and hence \(\tO\), using Gram--Schmidt orthogonalization.

Using \(\widetilde{\tA}=\widehat{\tN}^{1/2}\tU_S\tO\) as the \(N_f\times[m(\hat{n})-1]\) foreground mixing matrix, with \(\tO\) chosen such that Eq.~\eqref{eq:gram-schmidt} is satisfied, the constrained GNILC weights of Eq.~\eqref{eq:cgnilc} provide CMB-deprojected, noise-suppressed estimates of the polarized foreground emission at all input frequencies. The reconstruction does not depend on the particular choice of \(\tO\): two admissible choices are related by \(\tO'=\tO\,\tM\), where \(\tM\) is an orthogonal \([m(\hat{n})-1]\times[m(\hat{n})-1]\) matrix, which leaves \(\tW\) in Eq.~\eqref{eq:cgnilc} unchanged.

Finally, the reconstructed GNILC foreground maps at each input frequency \(\nu\) are obtained by synthesizing the contributions from all needlet scales:
\begin{align}
\widehat{s}_\nu(\hat{n}) = \sum_{\ell, m}\left(\sum_j \widehat{s}_{\ell m; \nu}^{\,(j)}\, h_\ell^{(j)}\right)Y_{\ell m}(\hat{n})\,,
\end{align}
where \(\widehat{s}_{\ell m;\nu}^{\,(j)}\) are the spherical-harmonic coefficients of the reconstructed GNILC foreground needlet maps \(\widehat{s}_\nu^{\,(j)}(\hat{n})\) at frequency \(\nu\) and needlet scale \(j\), and \(h_\ell^{(j)}\) are the corresponding needlet windows. Applying this synthesis separately to the \(E\)- and \(B\)-mode components yields the full-sky reconstructed GNILC foreground maps \(\widehat{s}_\nu(\hat{n})\) in both modes at all input frequencies. These GNILC maps are then transformed back into the corresponding Stokes \(Q\) and \(U\) maps.

\section{Analysis and results}\label{sec:results}

We apply the GNILC pipeline to the full-sky \textit{Planck} PR4 Stokes \(Q\) and \(U\) maps at seven frequencies spanning 30--353\,GHz. While GNILC returns processed full-sky maps at all seven frequencies, in this work we release only the reconstructed GNILC maps at 30 and 44\,GHz, where the signal is fully dominated by synchrotron polarization. In addition to the full-mission PR4 frequency maps, which are used as inputs to GNILC and from which the data covariance matrix is computed (Eq.~\ref{eq:datacov}), the corresponding PR4 maps from the half-ring data splits and their half-difference are used to estimate the noise covariance matrix (Eqs.~\ref{eq:noisecov}--\ref{eq:halfdiffhr}). All PR4 frequency maps are brought to a common angular resolution of \(34'\) by correcting for their native instrumental beams in harmonic space. Specifically, the spherical-harmonic coefficients of each map are multiplied by the ratio of the target Gaussian beam transfer function, corresponding to an FWHM of \(34'\), to the respective native PR4 beam transfer function.  In addition, our GNILC implementation imposes a minimum signal-subspace dimension of one at every sky location and needlet scale (see Section~\ref{sec:dimension}). This ensures that no needlet scale is discarded anywhere on the sky, even in noise-dominated regions, so the reconstructed GNILC synchrotron polarization maps at 30 and 44\,GHz have a uniform nominal angular resolution of \(34'\) across the full sky.

As we are interested in diffuse Galactic synchrotron emission, a set of 26 polarized compact radio sources were identified, masked, and inpainted in the PR4 LFI frequency maps as a preprocessing step prior to running GNILC. The identification, masking, and inpainting of these 26 radio sources, together with their impact on the reconstructed GNILC synchrotron maps, are discussed in Appendix~\ref{apndxA}. 

We present the PR4 GNILC synchrotron polarization maps at $30$ and $44$\,GHz in Section~\ref{subR1}, together with their associated pixel-wise uncertainty maps, enabling a visual comparison with the raw \textit{Planck} PR4 maps. A characterization of the noise and residual CMB contamination in both the PR4 and GNILC data is presented at the angular power spectrum level in Section~\ref{subR2}. The synchrotron $B$-to-$E$ mode ratio is estimated from the GNILC maps at both the map and power-spectrum levels in Section~\ref{B_to_E_ratio}, while the $EB$ angular cross-power spectrum of the GNILC synchrotron maps is computed in Section~\ref{EB_cross_power}. Finally, a full-sky map of the polarized synchrotron spectral index is derived from the GNILC maps in Section~\ref{sec:beta}.

\subsection{Reconstructed GNILC synchrotron maps with uncertainties}\label{subR1}

\begin{figure}
    \centering
     \includegraphics[width=0.5\linewidth]{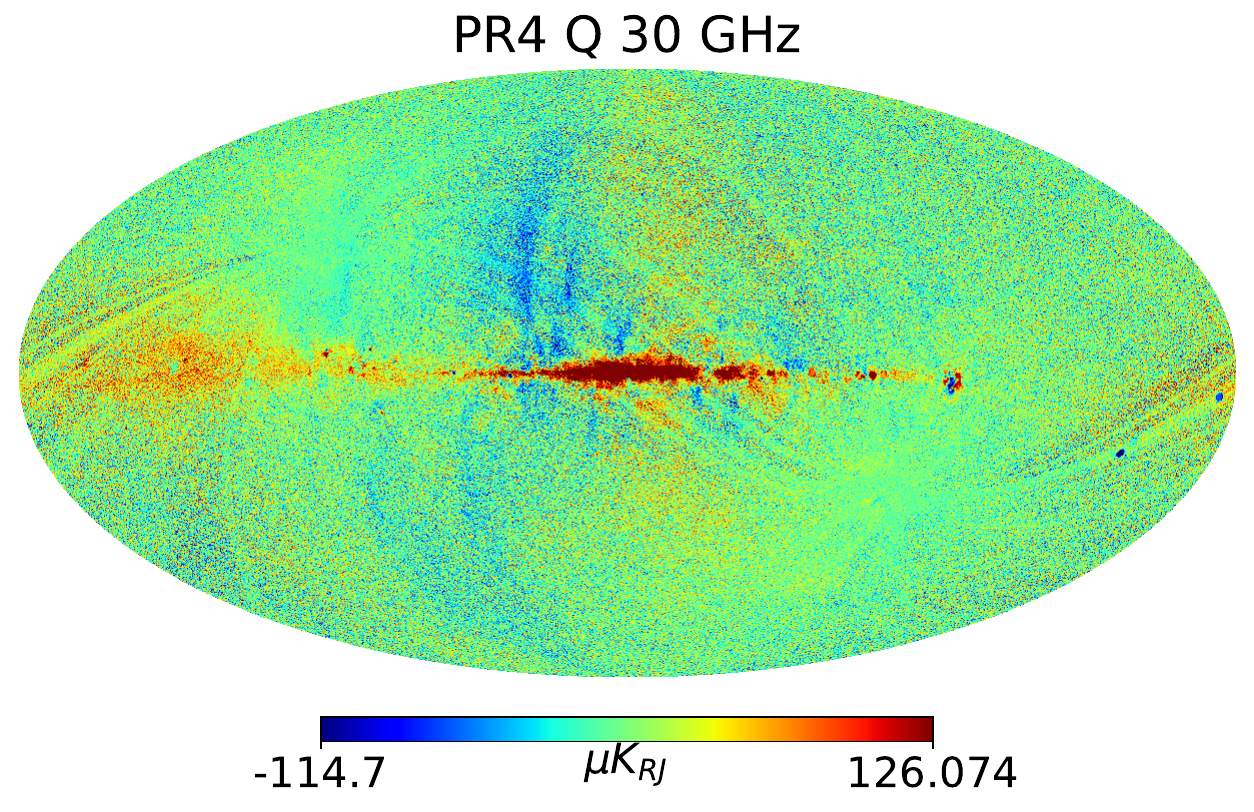}~
  \includegraphics[width=0.5\linewidth]{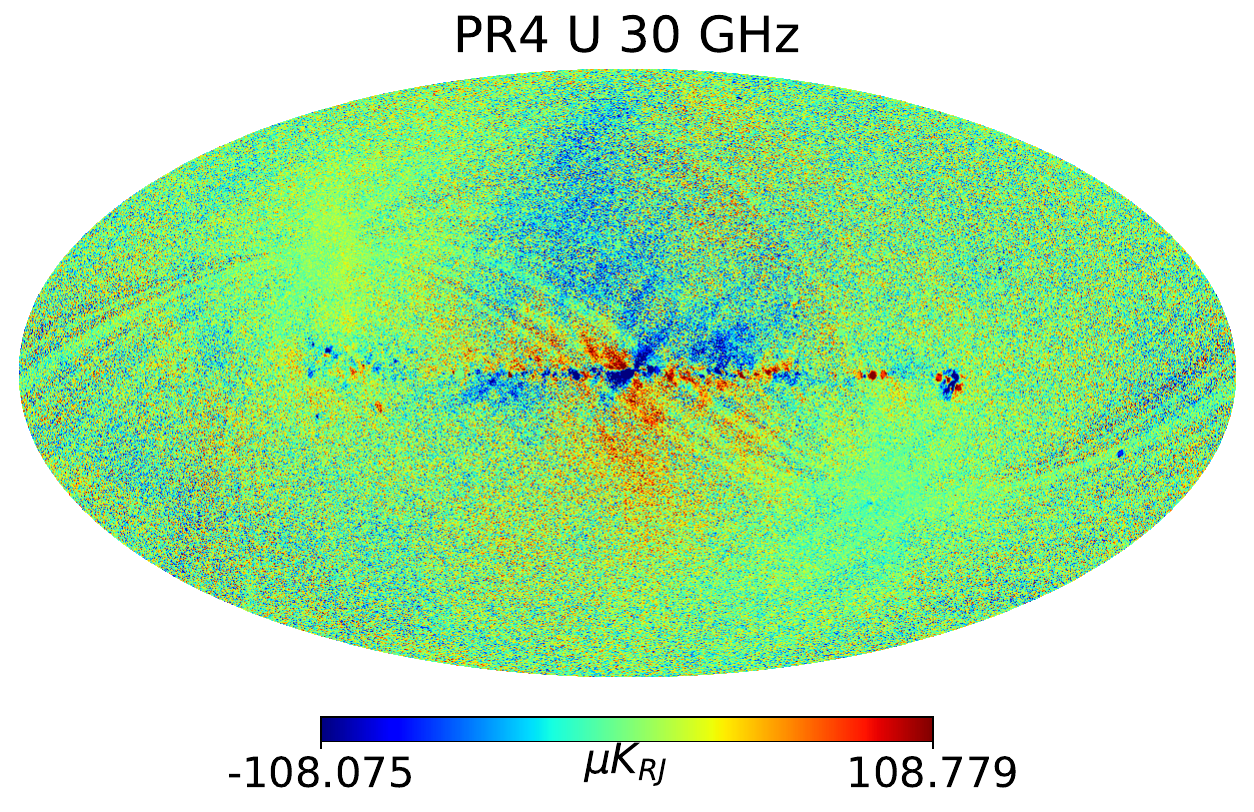}\\
  \includegraphics[width=0.5\linewidth]{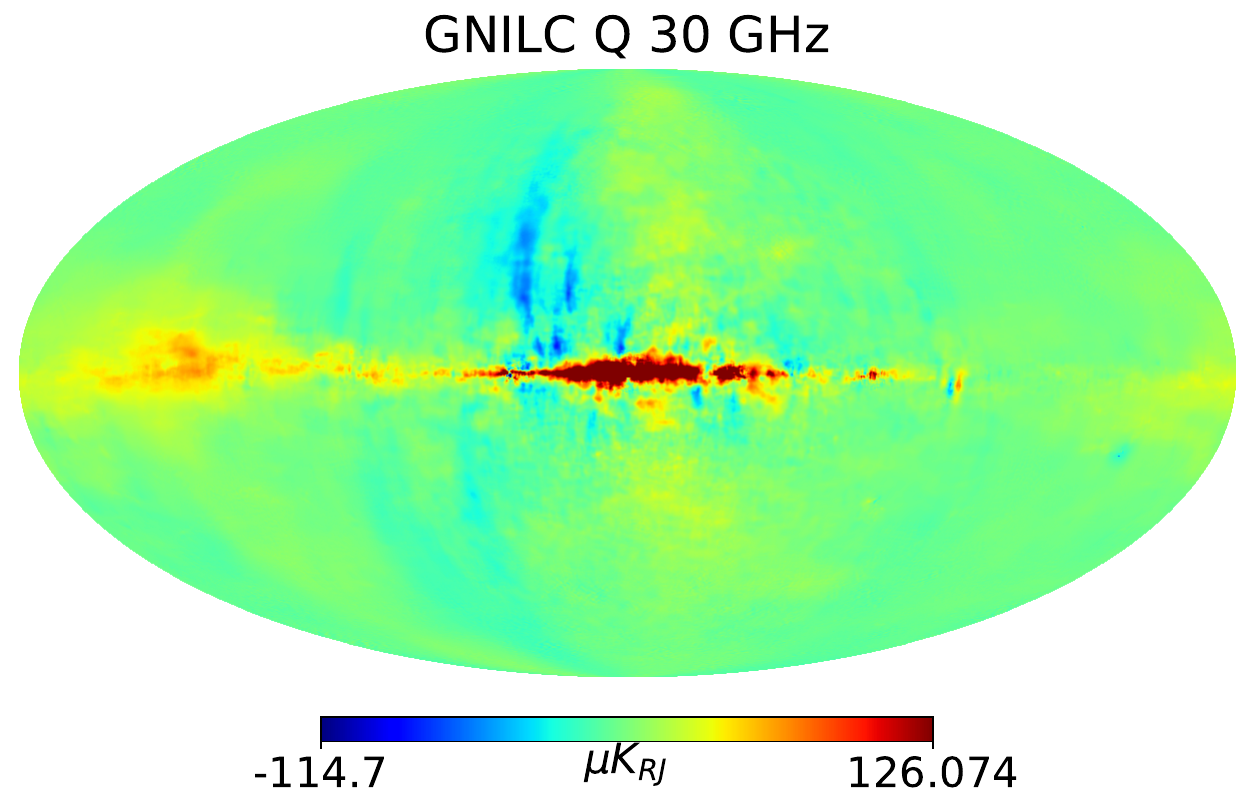}~
  \includegraphics[width=0.5\linewidth]{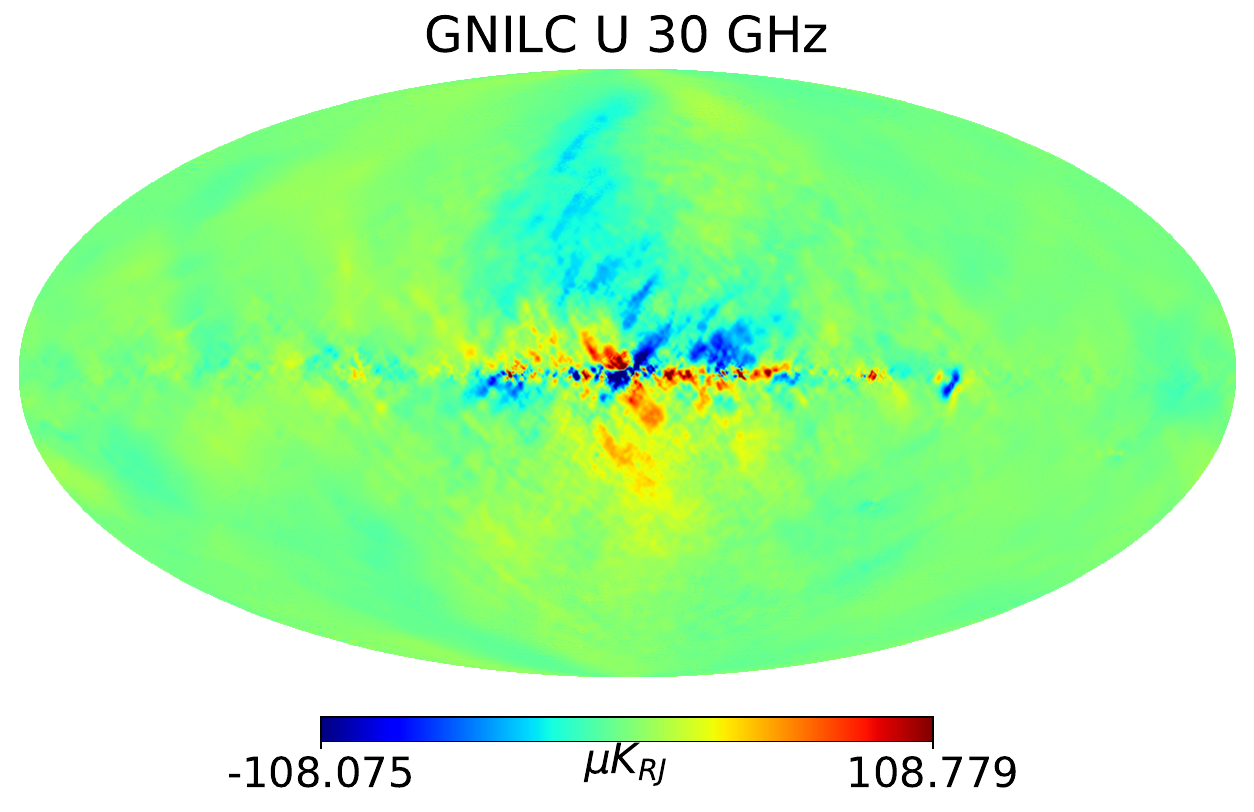}\\
  \includegraphics[width=0.5\linewidth]{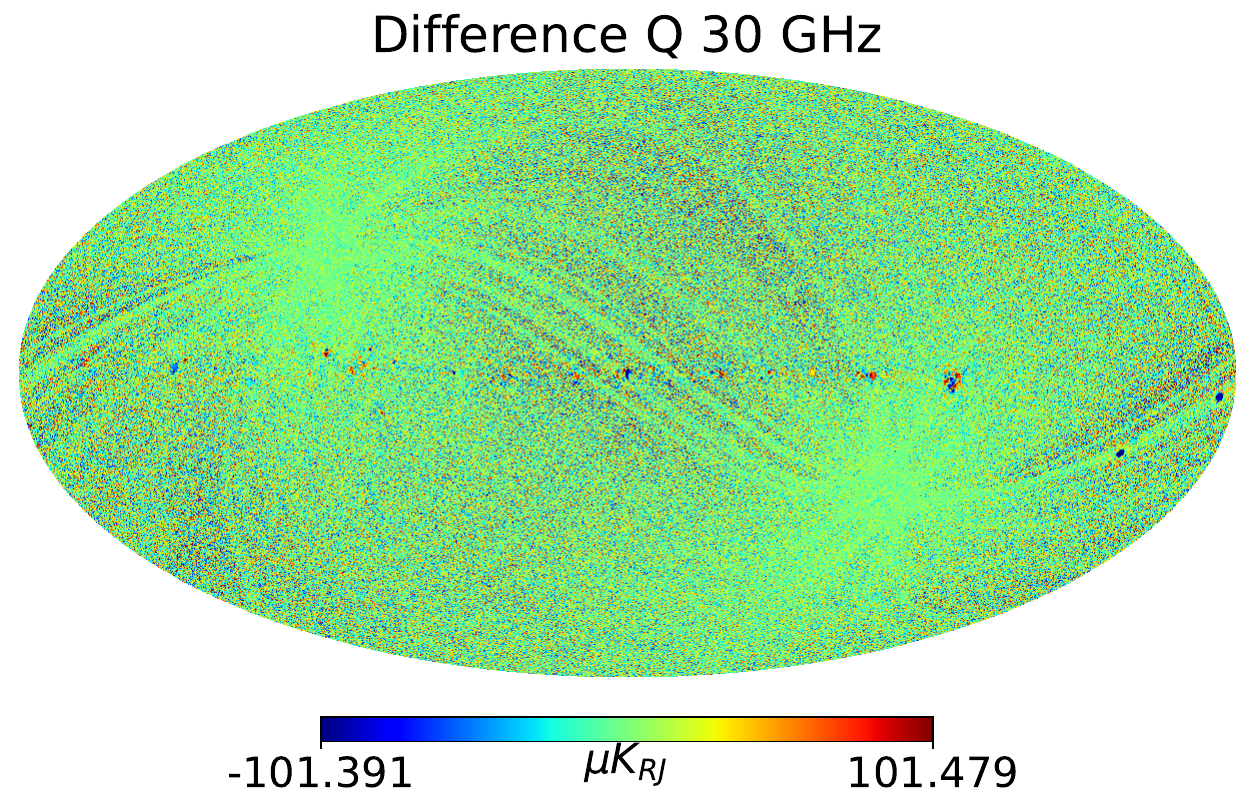}~
  \includegraphics[width=0.5\linewidth]{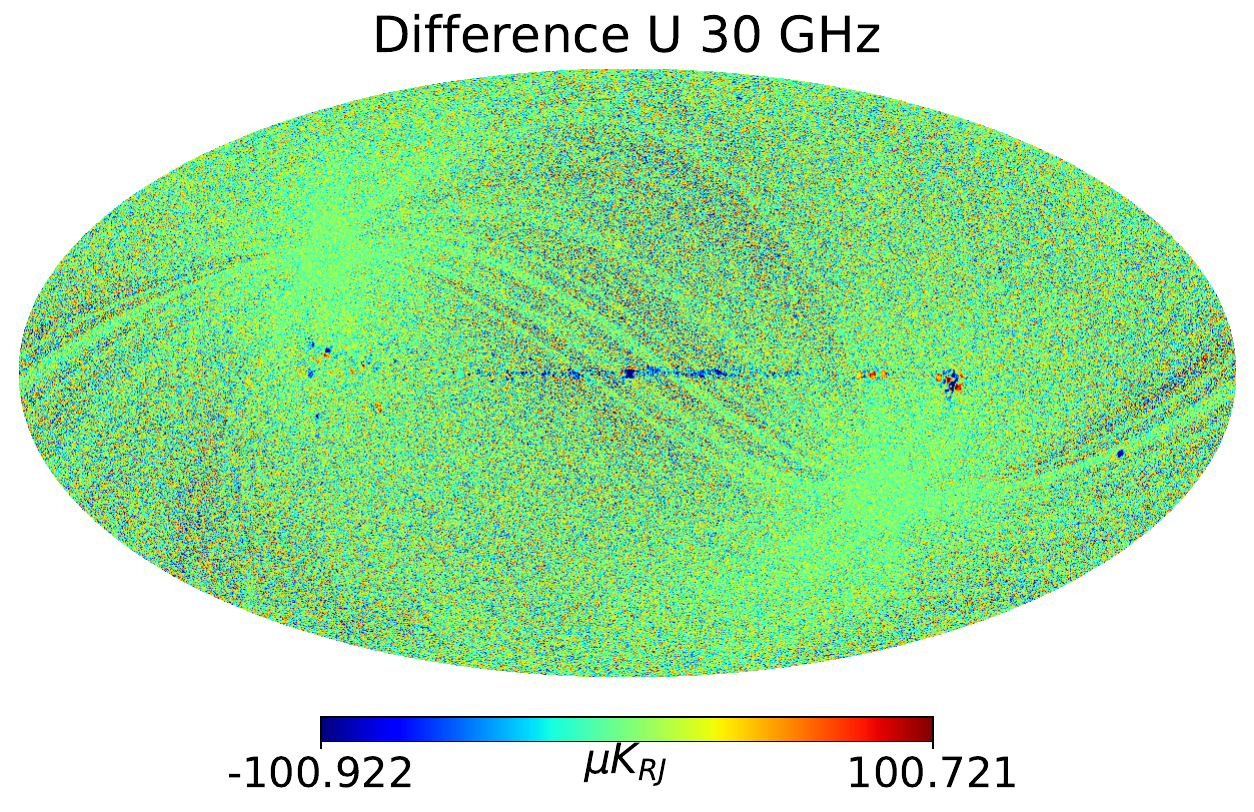}  
   \caption{Reconstruction of diffuse, CMB-deprojected, and noise-suppressed polarized Galactic synchrotron emission at \(30\)\,GHz using GNILC applied to the \textit{Planck} PR4 data. \emph{Top panels}: PR4 Stokes \(Q\) (left) and \(U\) (right) maps at \(30\)\,GHz smoothed to an angular resolution of \(34'\). \emph{Middle panels}: GNILC-reconstructed Stokes \(Q\) (left) and \(U\) (right) maps at \(30\)\,GHz and \(34'\) resolution (this work). \emph{Bottom panels}: Difference between the PR4 and GNILC maps, highlighting the suppression of inhomogeneous and anisotropic instrumental noise by GNILC.}
    \label{fig4}
\end{figure}

\begin{figure}
    \centering
     \includegraphics[width=0.5\linewidth]{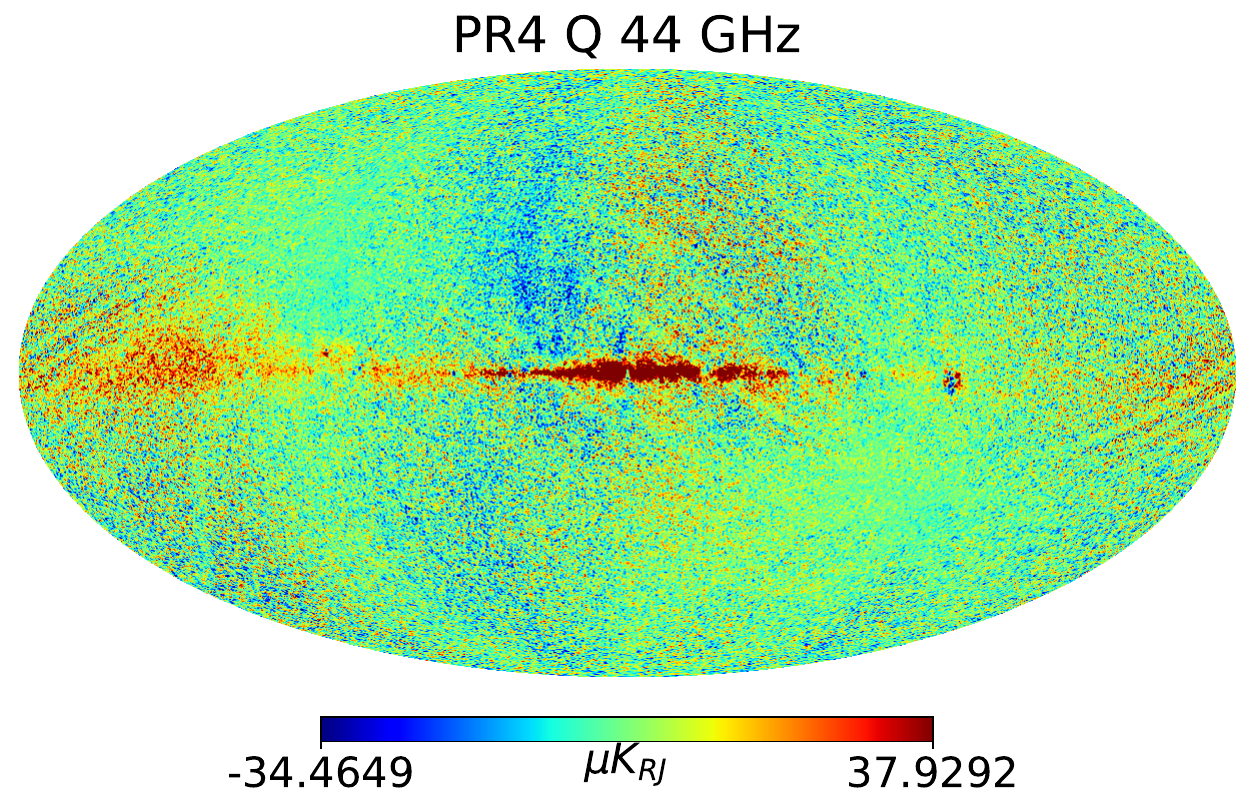}~
  \includegraphics[width=0.5\linewidth]{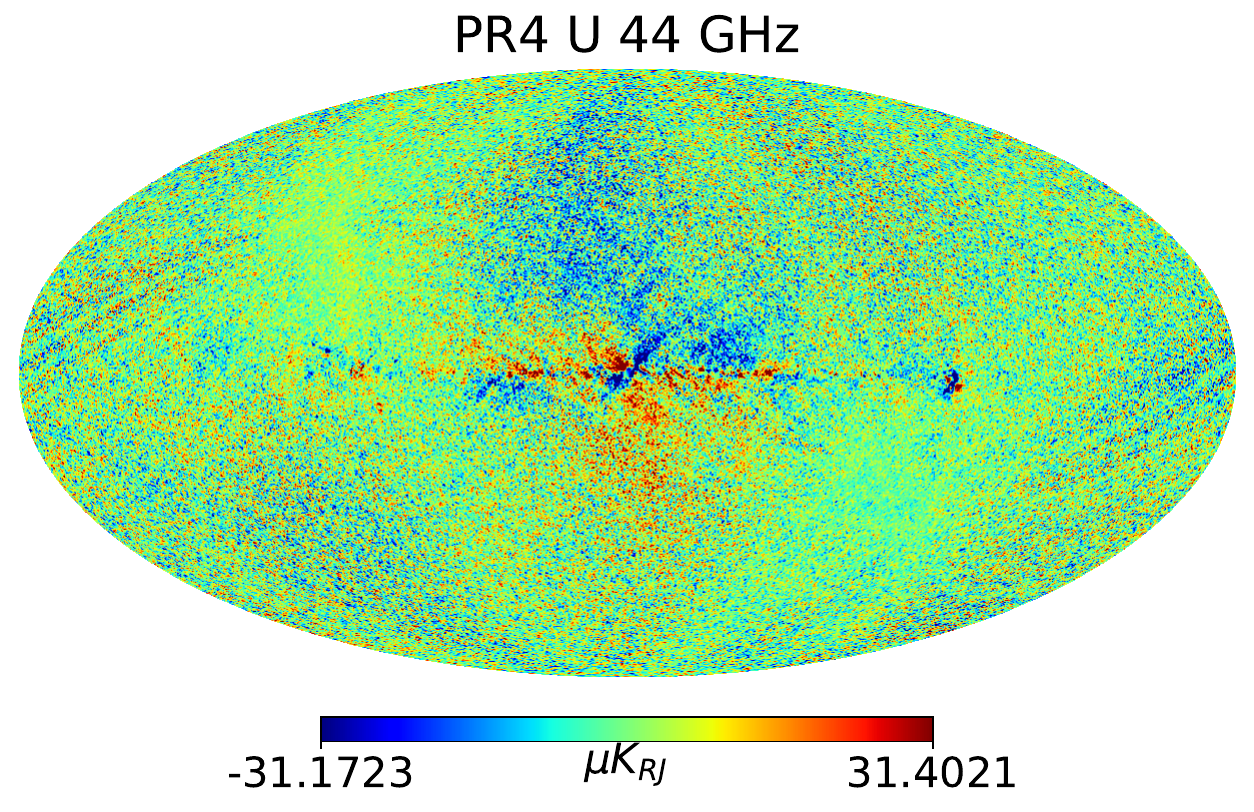}\\
  \includegraphics[width=0.5\linewidth]{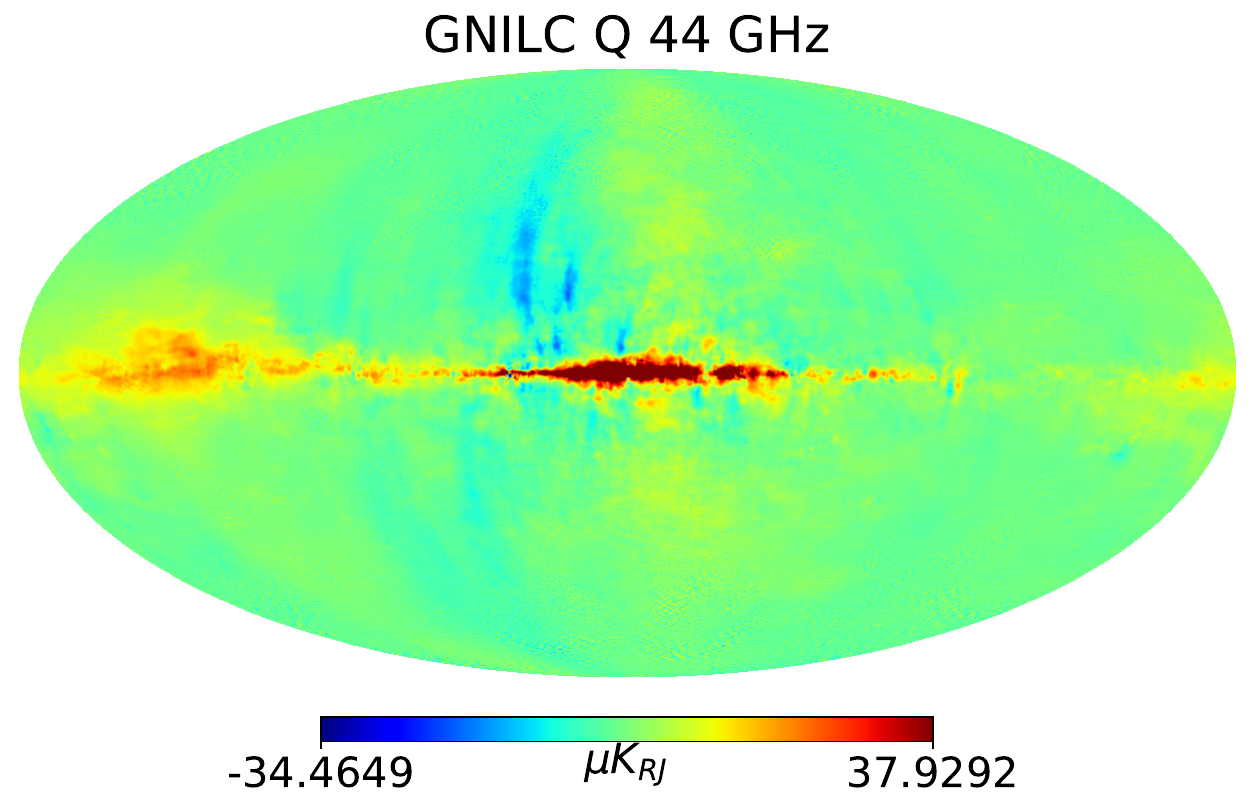}~
  \includegraphics[width=0.5\linewidth]{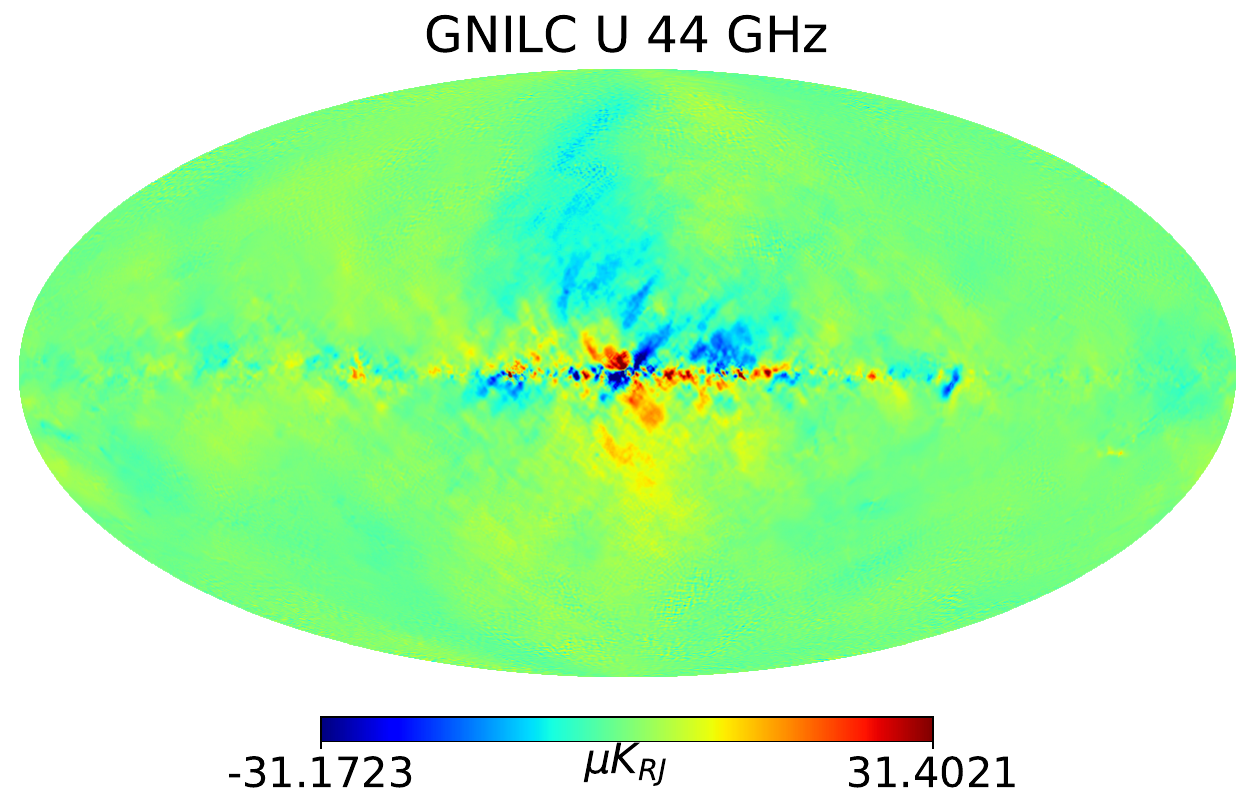}\\
  \includegraphics[width=0.5\linewidth]{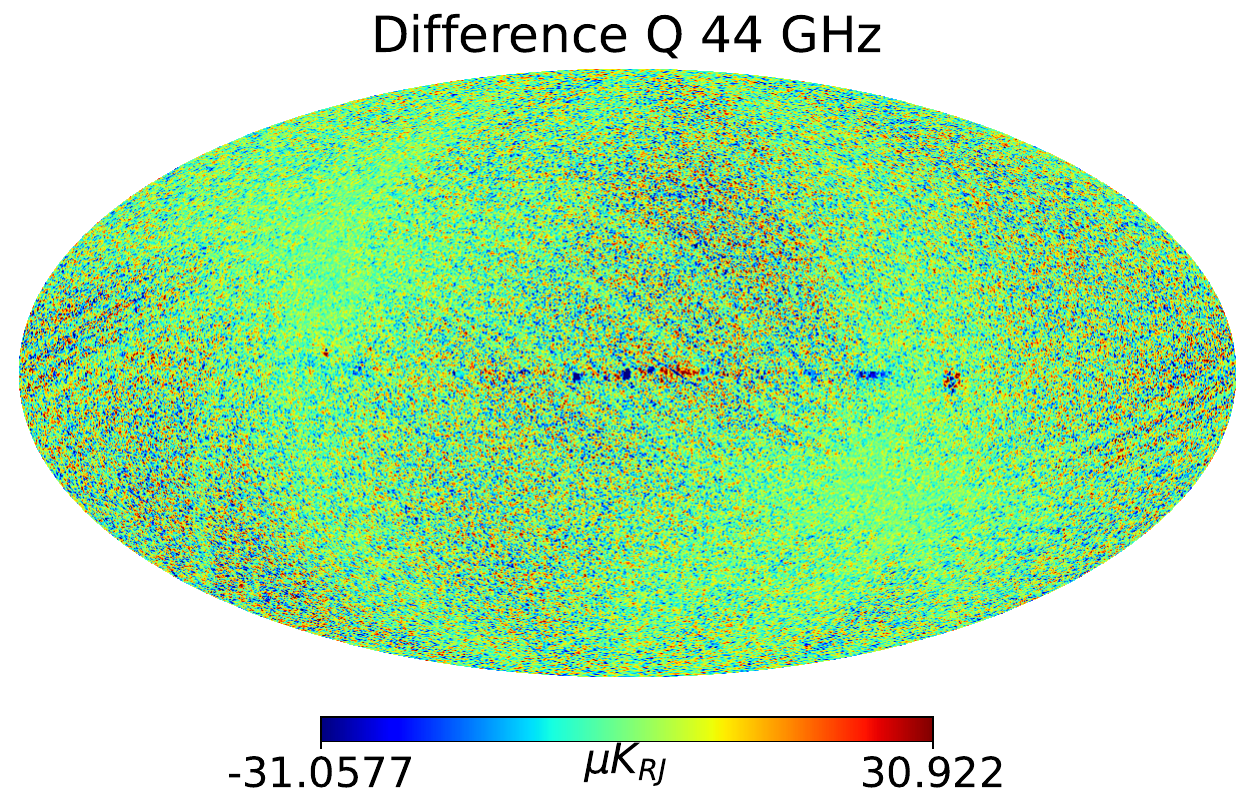}~
  \includegraphics[width=0.5\linewidth]{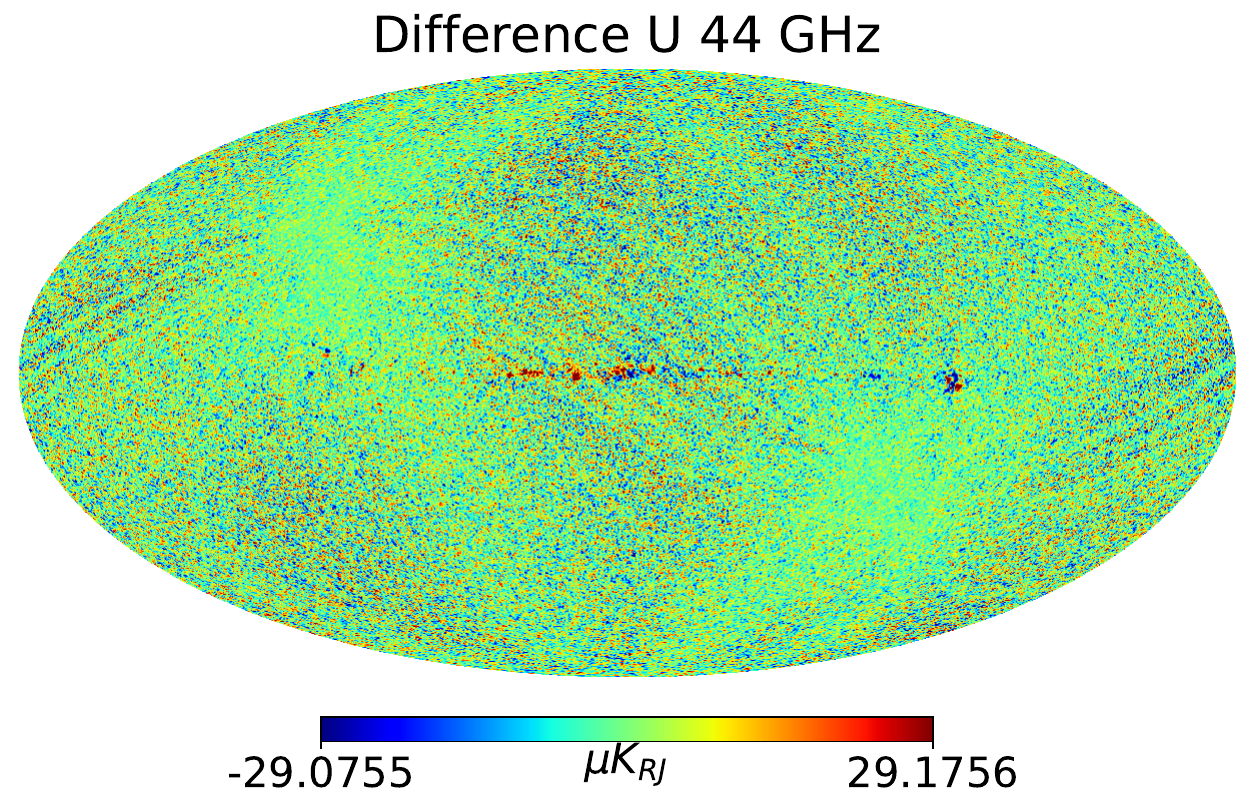}  
   \caption{Same as Figure~\ref{fig4}, but at \(44\)\,GHz.}
    \label{fig5}
\end{figure}

\begin{figure}
    \centering
     \includegraphics[width=0.5\linewidth]{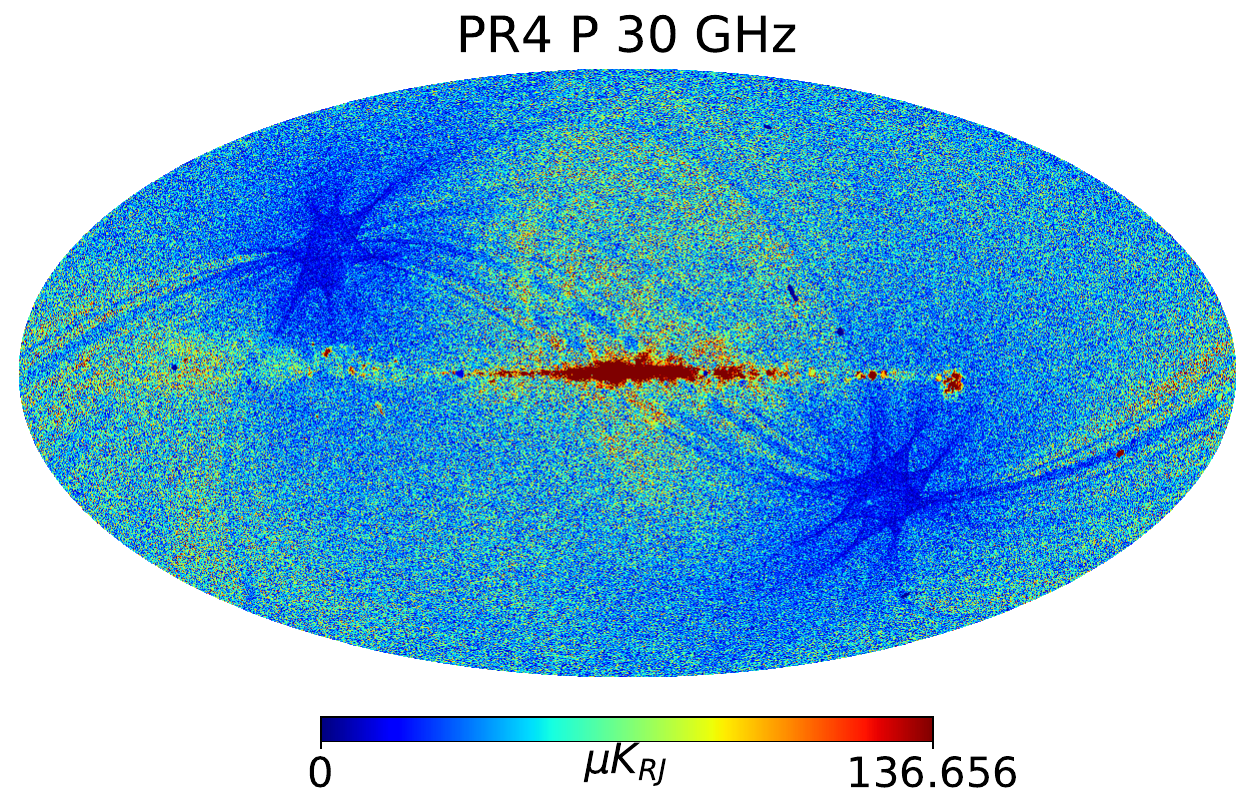}~
   \includegraphics[width=0.5\linewidth]{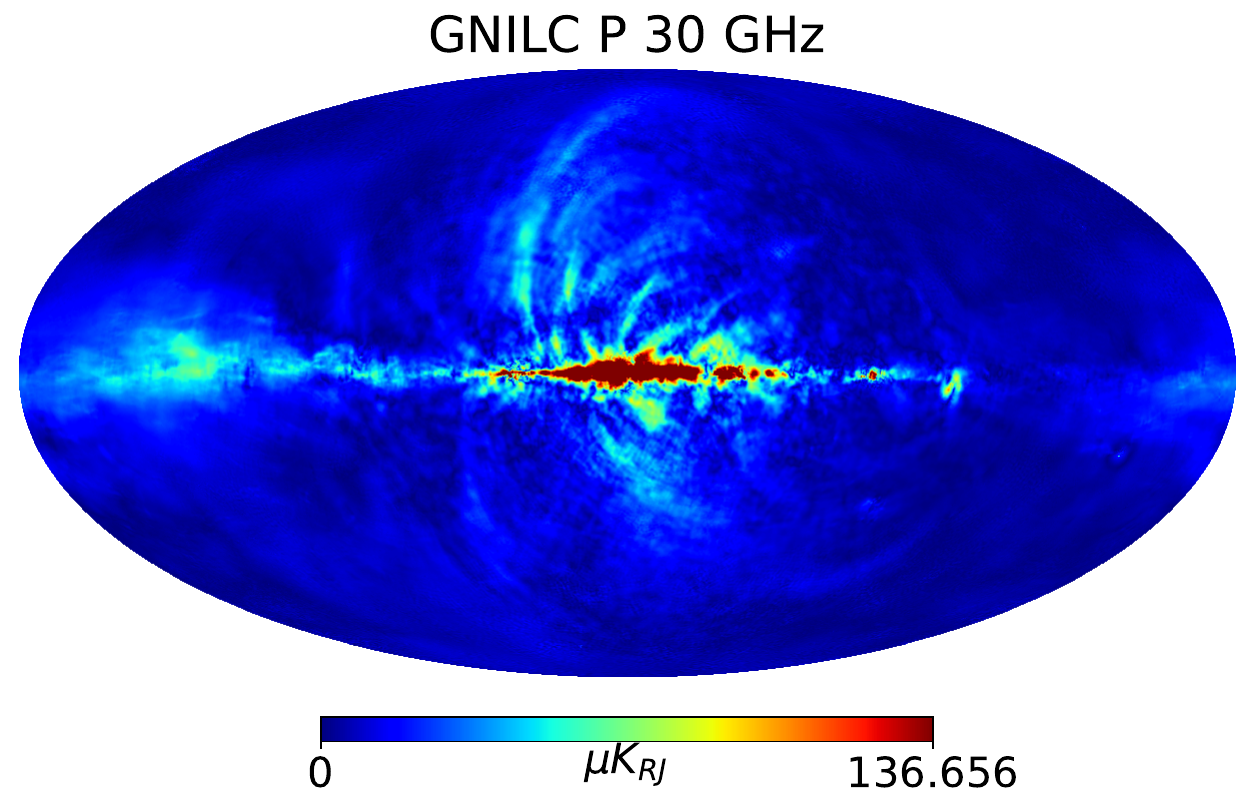}\\
  \includegraphics[width=0.5\linewidth]{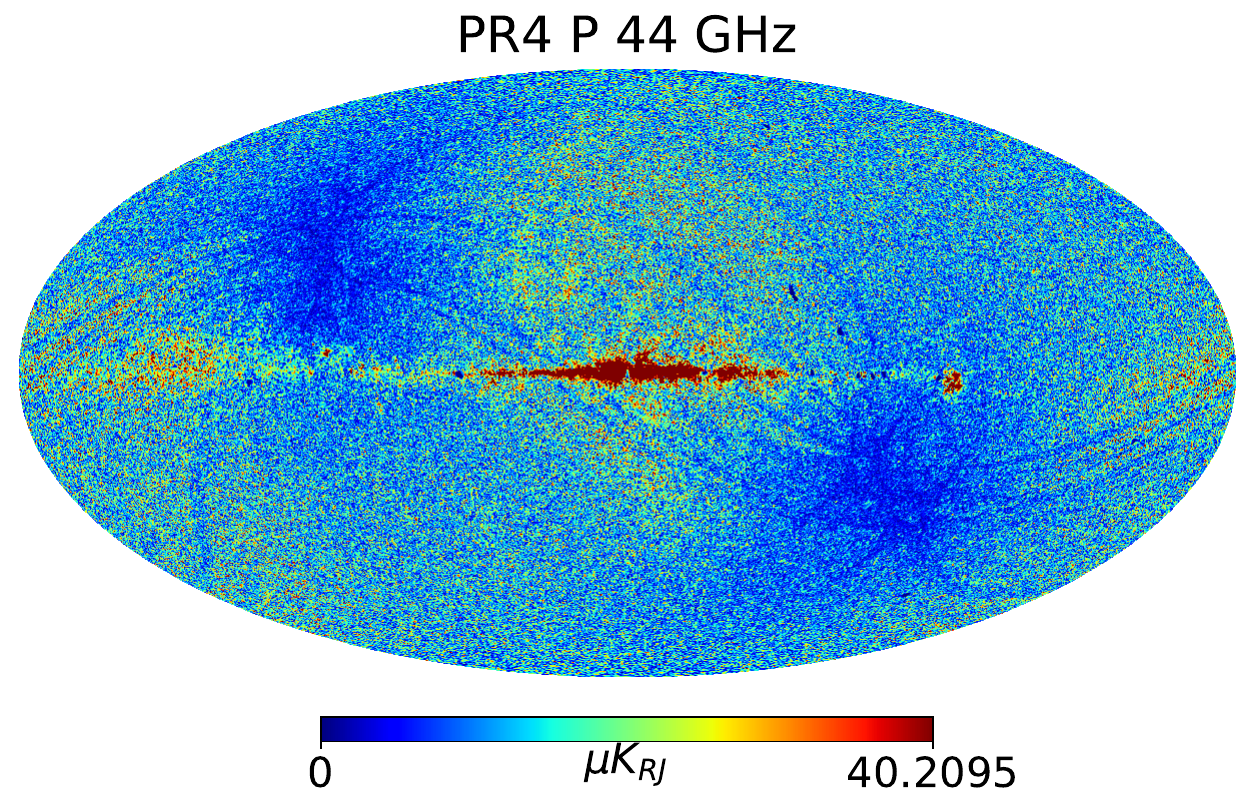}~
  \includegraphics[width=0.5\linewidth]{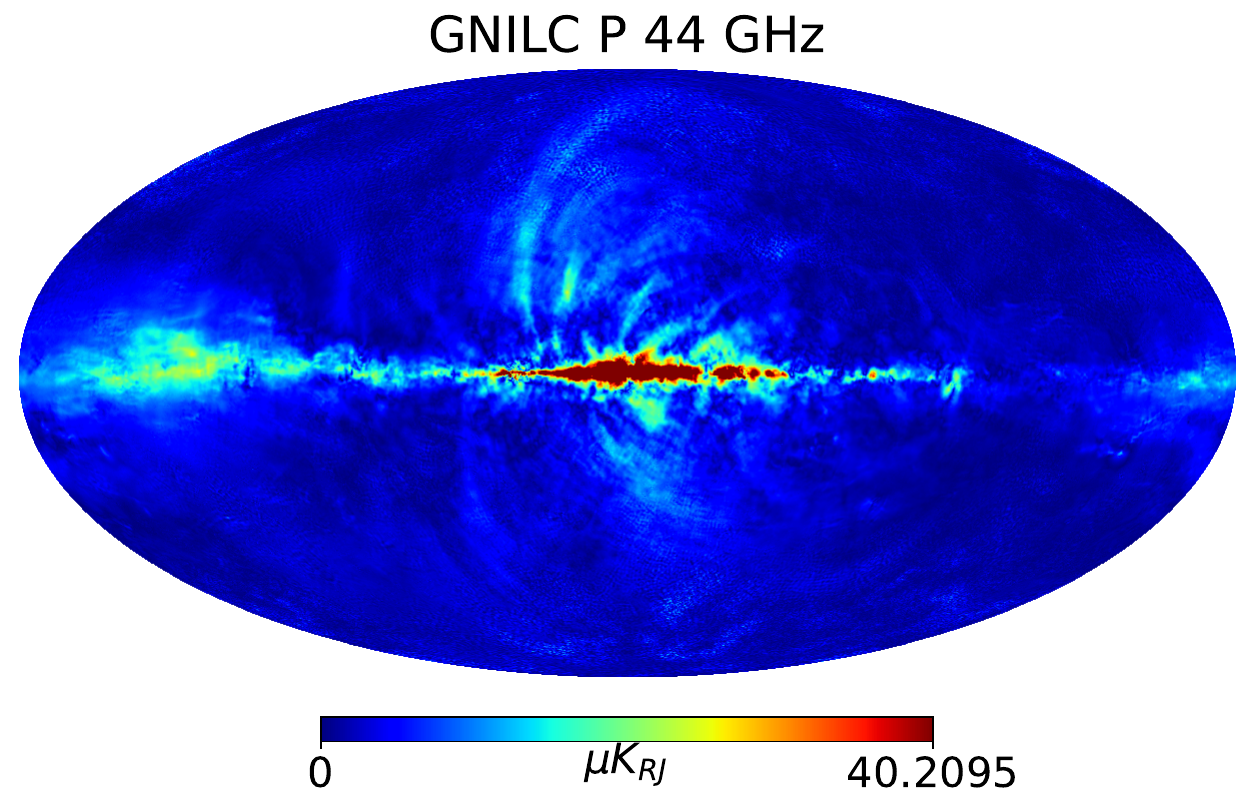}  
   \caption{Similar to Figures~\ref{fig4} and~\ref{fig5}, but for the polarized intensity \(P=\sqrt{Q^2+U^2}\) at \(30\)\,GHz (top row) and \(44\)\,GHz (bottom row). The left panels show the PR4 $P$ maps smoothed to an angular resolution of \(34'\) and the right panels the corresponding GNILC $P$ map reconstructions at the same angular resolution.}
    \label{figP}
\end{figure}

Figure~\ref{fig4} shows the Stokes \(Q\) (left) and \(U\) (right) maps at \(30\)\,GHz from the PR4 data, with the 26 compact sources inpainted and smoothed to an angular resolution of \(34'\) (top panels), together with the corresponding GNILC maps at the same angular resolution (middle panels). The difference between the PR4 and GNILC maps is shown in the bottom panels. The same Stokes maps at \(44\)\,GHz, are shown in Figure~\ref{fig5}, while Figure~\ref{figP} presents the polarized intensity field \(P=\sqrt{Q^2+U^2}\) at \(30\) and \(44\)\,GHz for both PR4 and GNILC. 

While the PR4 \(Q\), \(U\), and \(P\) maps at both frequencies exhibit significant inhomogeneous and anisotropic noise associated with the \textit{Planck} scanning pattern, the corresponding GNILC maps reveal the diffuse polarized Galactic synchrotron emission with greatly reduced noise contamination. The differences between the PR4 and GNILC maps in Figures~\ref{fig4} and~\ref{fig5} highlight the level of instrumental noise suppressed by GNILC. The improved signal-to-noise ratio in the GNILC \(P\) maps (right panels of Figure~\ref{figP}) enhances the visibility of large-scale synchrotron structures, including loops, spurs, arcs, and filamentary features, many of which are difficult to discern in the corresponding PR4 maps (left panels of Figure~\ref{figP}) at the same angular resolution because of the higher noise level.

Along with the GNILC synchrotron maps, we release the corresponding pixel-wise standard deviation maps that quantify the uncertainty arising from instrumental noise, systematic effects, and residual CMB contamination. These maps are obtained by applying the GNILC weights derived from the \textit{Planck} PR4 data to 600 coadded CMB and noise realizations from the \textit{Planck} NPIPE simulations \citep{planck2020-LVII}, including systematic effects.\footnote{The NPIPE simulations, which include foreground models, CMB, noise, and systematic effects, are also used to validate our GNILC pipeline, as described in Appendix~\ref{apndxB}.} The standard deviation is then computed in each pixel from the resulting ensemble of GNILC-projected realizations.

\begin{figure}
    \centering
    \includegraphics[width=0.49\linewidth]{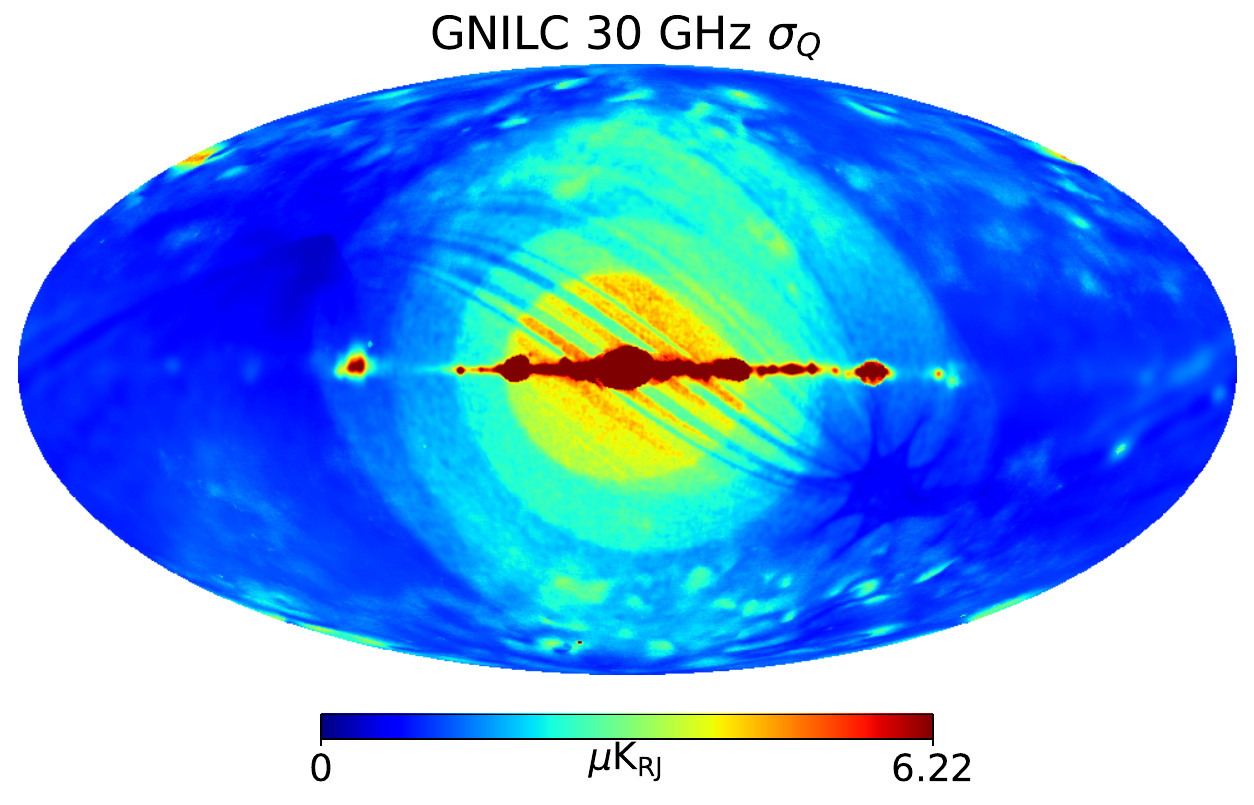}\hfill
    \includegraphics[width=0.49\linewidth]{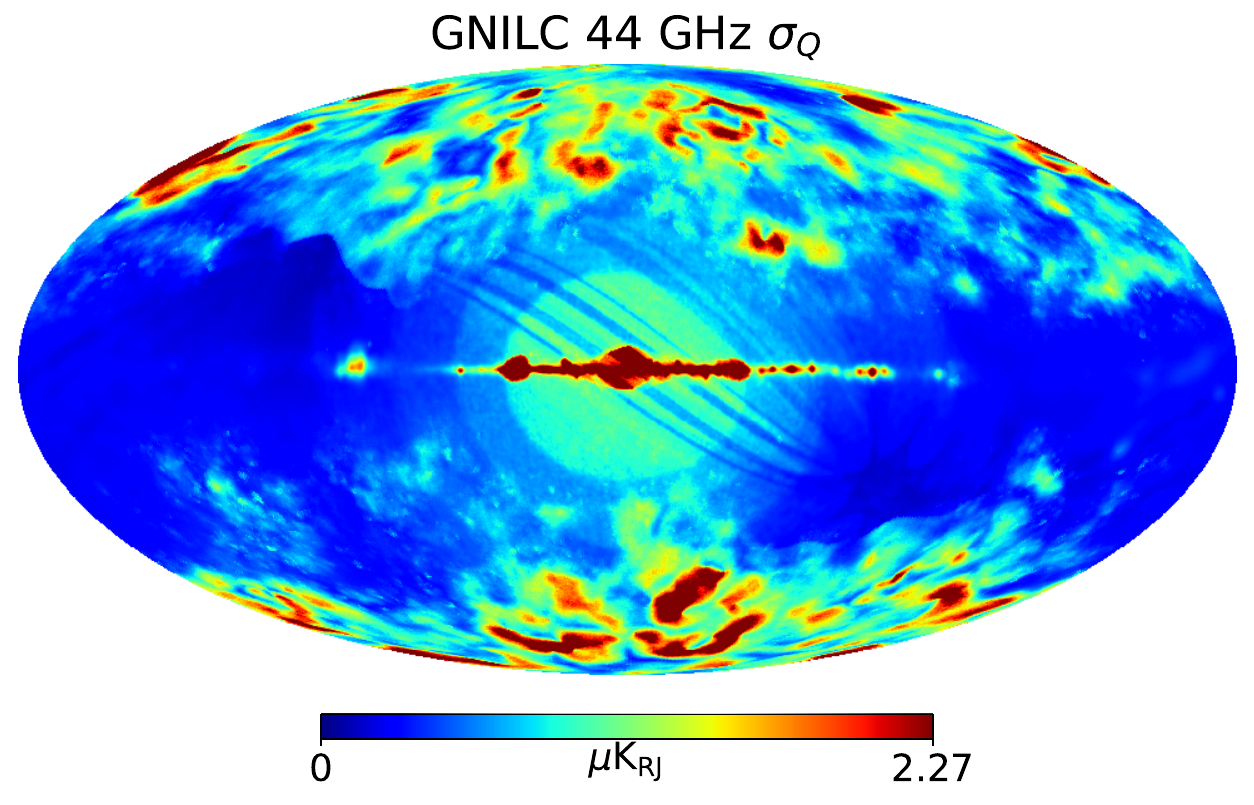}\\
    \includegraphics[width=0.49\linewidth]{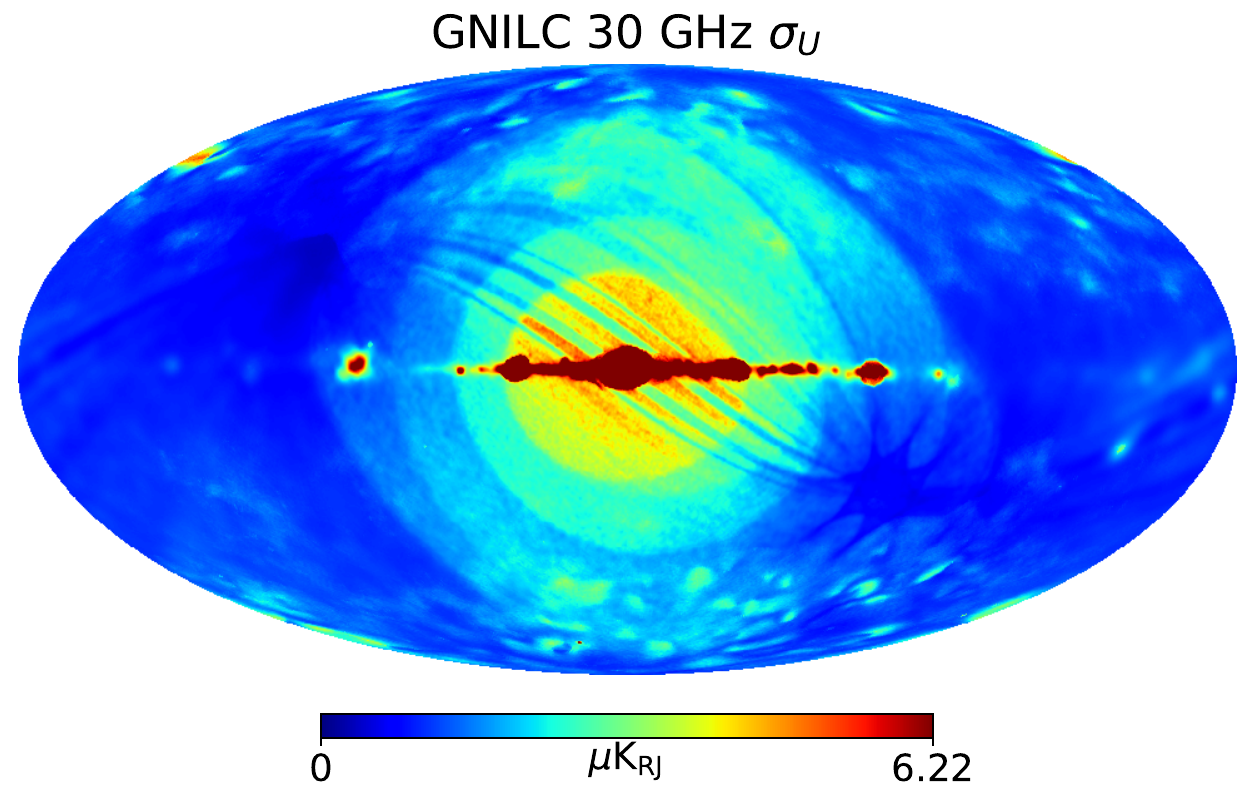}\hfill
    \includegraphics[width=0.49\linewidth]{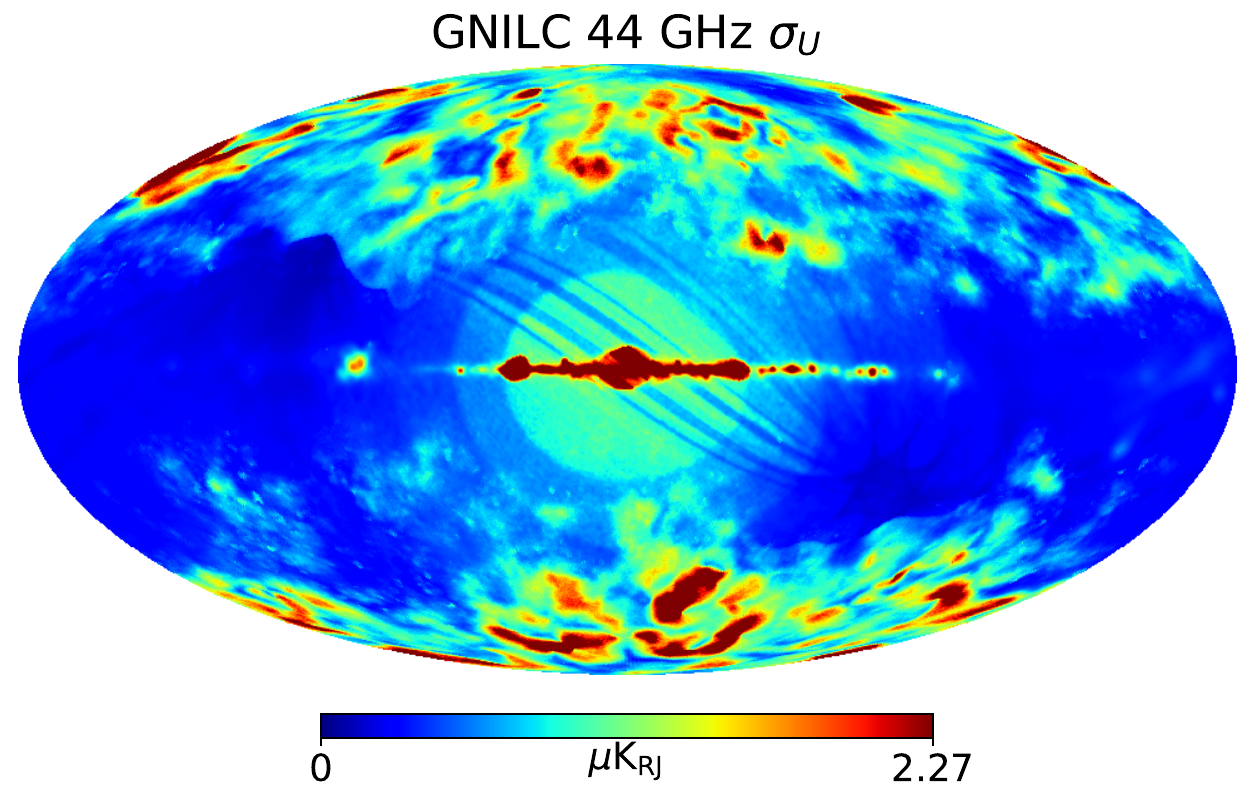}\\
    \includegraphics[width=0.49\linewidth]{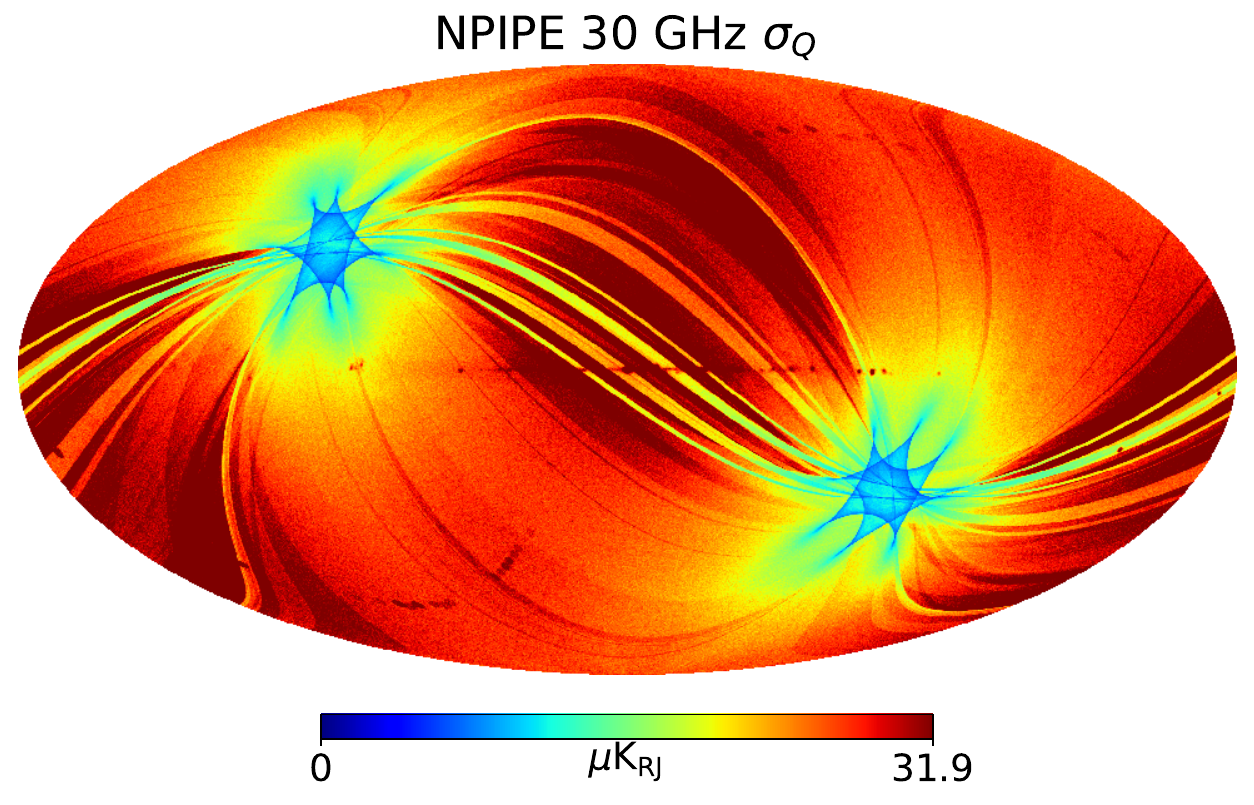}\hfill
    \includegraphics[width=0.49\linewidth]{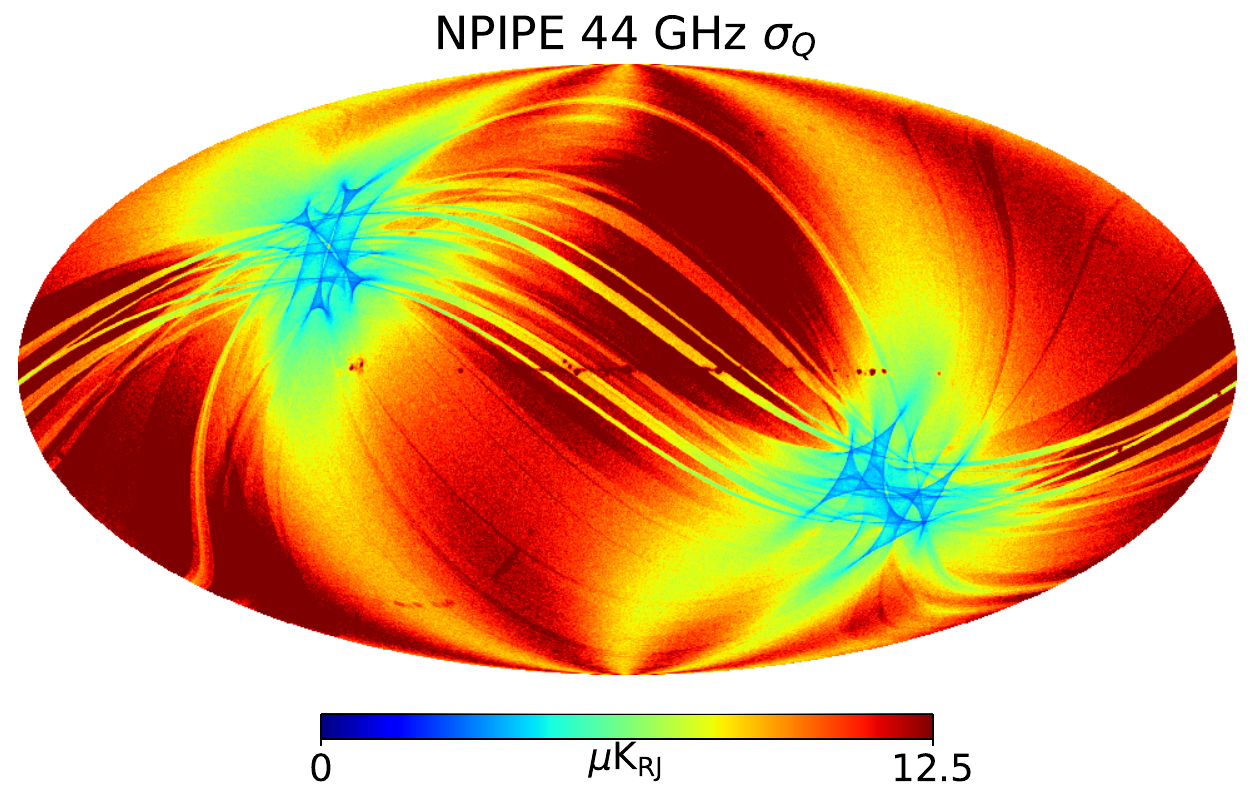}
    \caption{Pixel-wise standard deviation maps at \(30\) (left) and \(44\)\,GHz (right). \emph{Top and middle rows}: GNILC Stokes \(Q\) and \(U\), obtained by applying the GNILC weights derived from the point-source inpainted \textit{Planck} PR4 data to 600 NPIPE realizations (CMB, noise and systematics) and computing the standard deviation in each pixel. \emph{Bottom row}: the corresponding Stokes \(Q\) standard deviation derived directly from the NPIPE realizations, without projection through the GNILC weights (the Stokes \(U\) maps are very similar and not shown).}
    \label{fig6}
\end{figure}

The resulting GNILC standard deviation maps for both \(Q\) and \(U\) at \(30\) and \(44\)\,GHz are presented in Figure~\ref{fig6}. For comparison, the corresponding standard deviation maps obtained directly from the NPIPE realizations, without projection through the GNILC weights, are also shown for the \(Q\) field. The GNILC uncertainty is largest along the Galactic ridge, where the high signal-to-noise ratio reduces the need for aggressive noise suppression by GNILC. The standard deviation maps retain also an imprint of the \textit{Planck} scanning pattern and of the dimensions kept by GNILC at the different wavelet scales. Nevertheless, the uncertainties in the GNILC maps are substantially lower, being approximately \(7\)\,\% of those in the unprojected NPIPE maps on average, demonstrating the significant noise suppression achieved by GNILC. 

\subsection{Power-spectrum characterization of the synchrotron maps and residuals}\label{subR2}

To assess the quality of the diffuse synchrotron polarization maps across angular scales, we compute the \(EE\) and \(BB\) angular power spectra of the PR4 and GNILC \(Q\) and \(U\) maps over the full sky using HEALPix\footnote{\url{https://healpix.sourceforge.io/}} \texttt{anafast} \citep{Gorski_2005}. To quantify the noise contribution in the PR4 and GNILC maps, we also compute the power spectra of the PR4 half-ring half-difference maps and of the corresponding half-difference maps projected through the GNILC weights.

\begin{figure}
    \centering
    \includegraphics[width=0.75\linewidth]{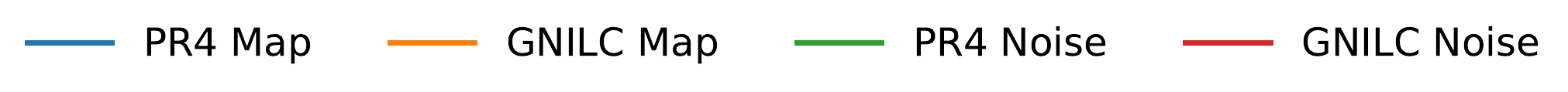}\\[2pt]
    \includegraphics[width=0.49\linewidth]{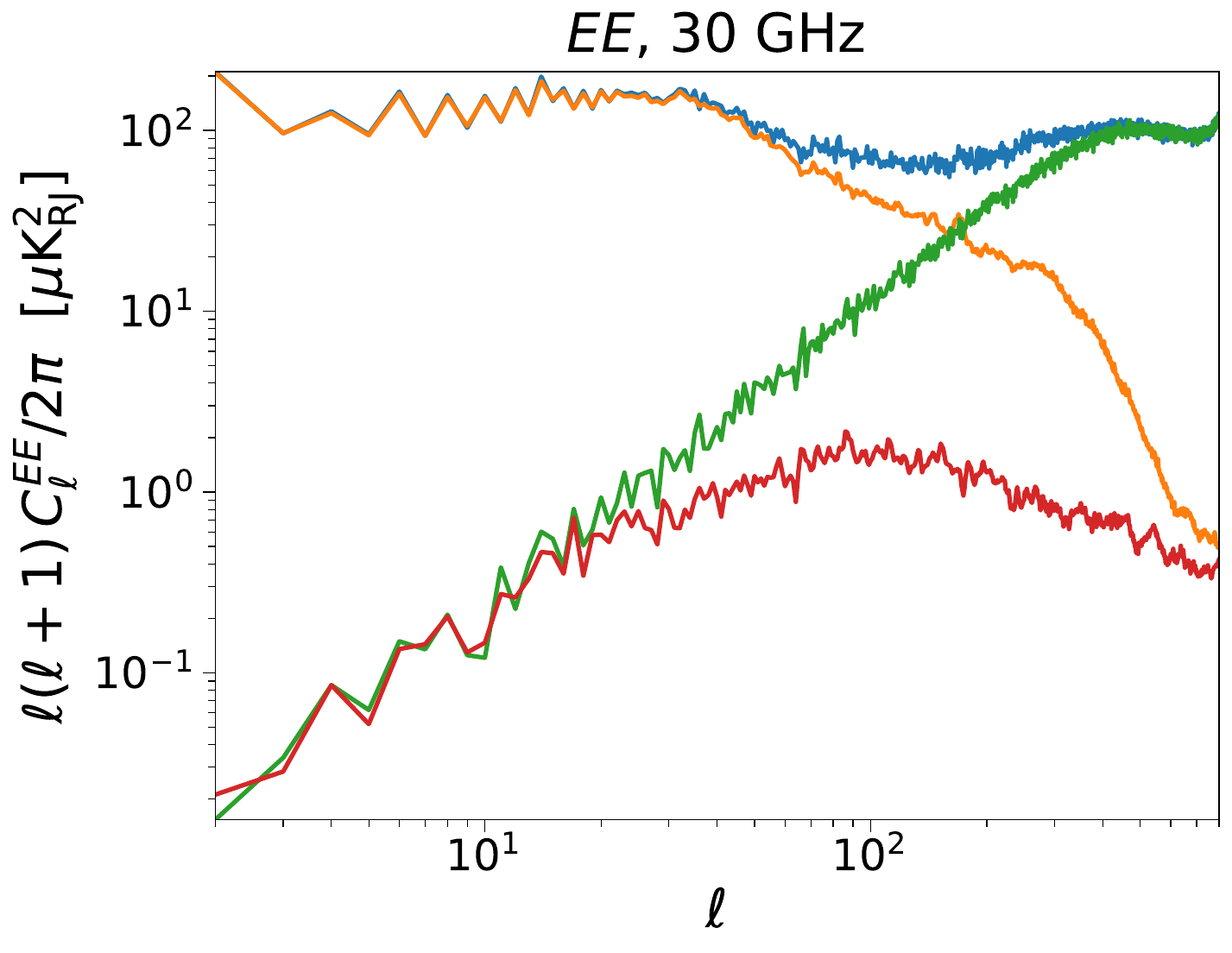}\hfill
    \includegraphics[width=0.49\linewidth]{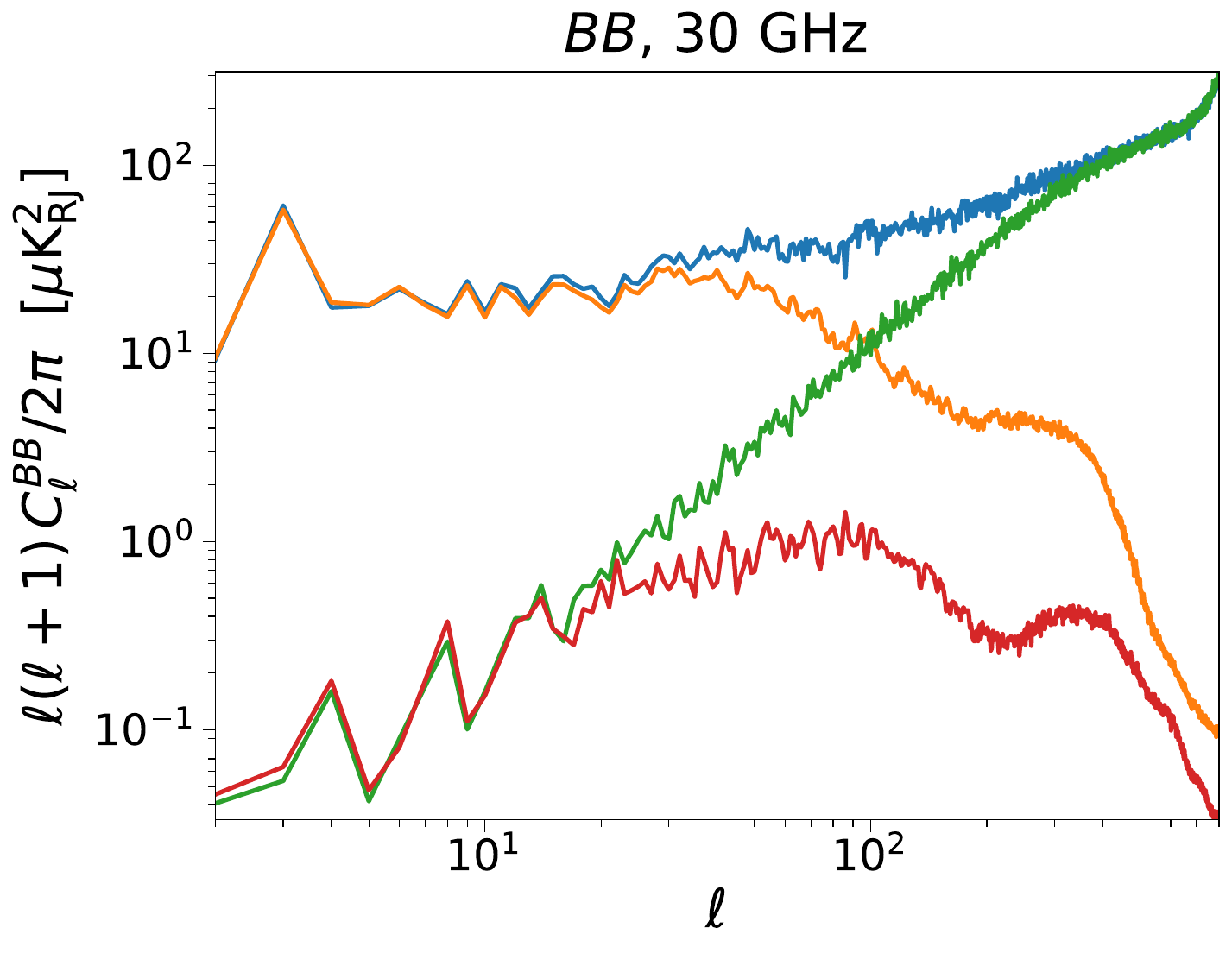}\\[4pt]
    \includegraphics[width=0.49\linewidth]{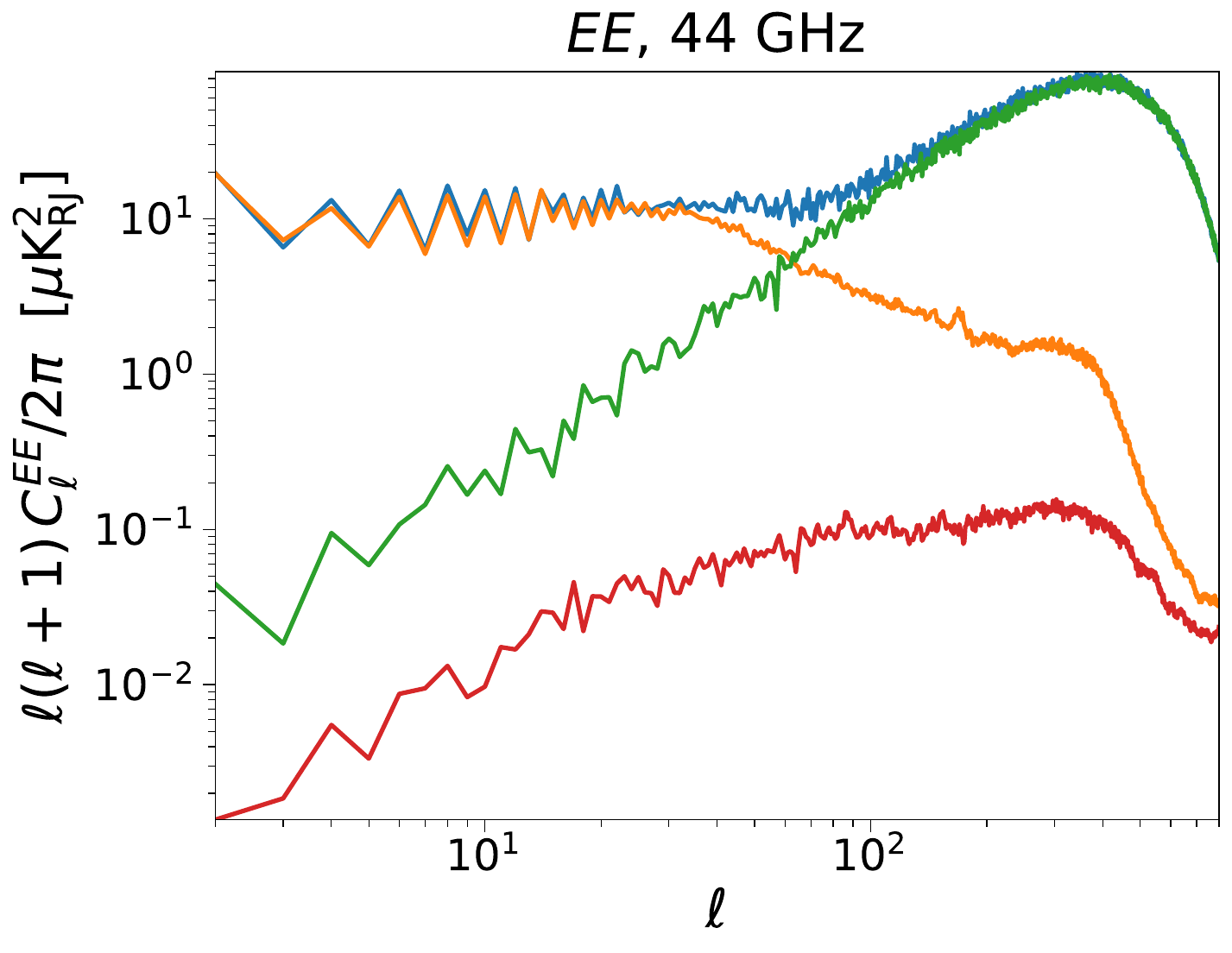}\hfill
    \includegraphics[width=0.49\linewidth]{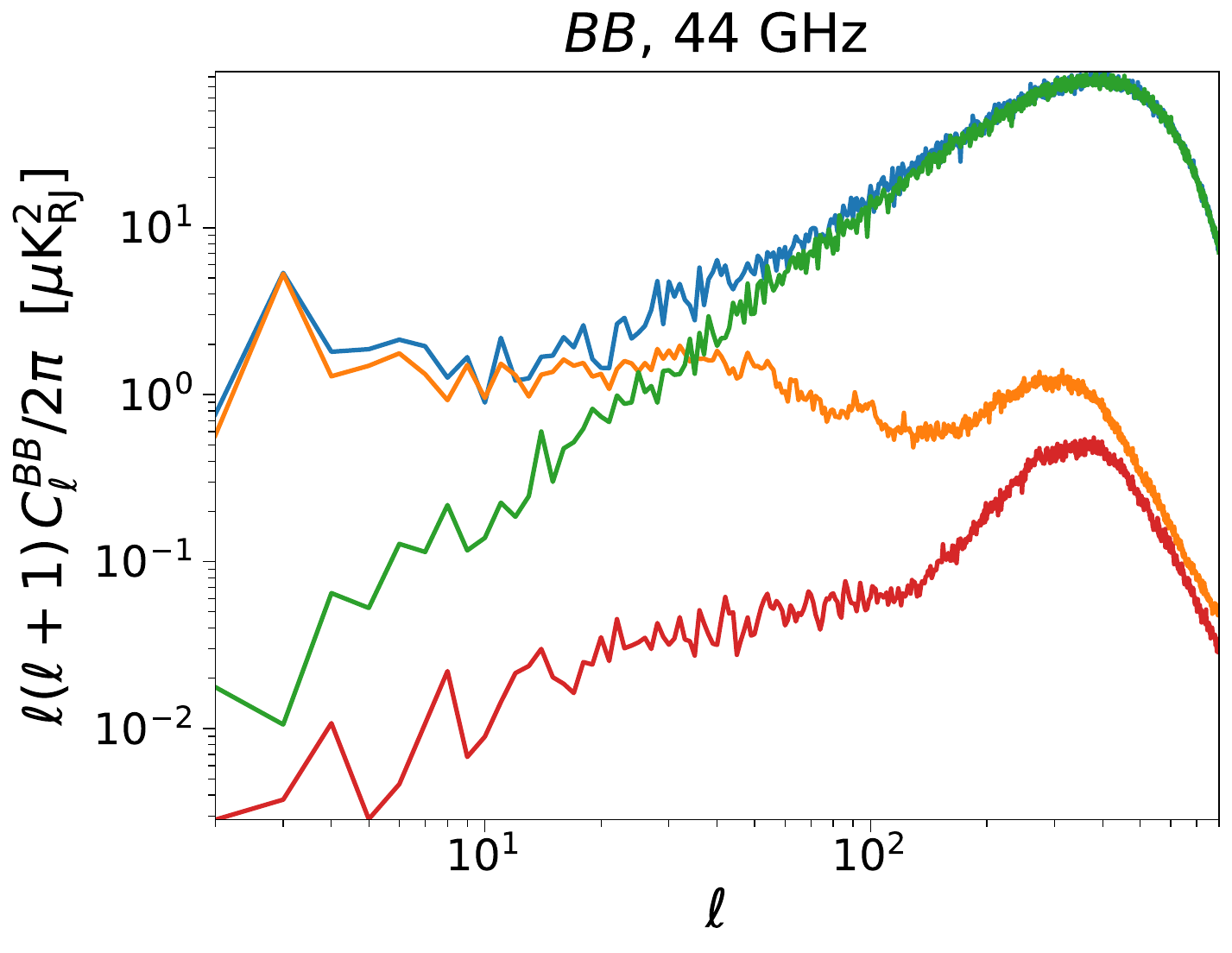}
    \caption{ \(EE\) (left panels) and \(BB\) (right panels) angular power spectra at \(30\)\,GHz (top panels) and \(44\)\,GHz (bottom panels): PR4 map power spectra after point-source inpainting (blue), GNILC map power spectra (orange), PR4 half-ring half-difference map power spectra (green), providing an estimate of the instrumental noise, and the corresponding GNILC noise power spectra (red), obtained by projecting the PR4 half-ring half-difference maps through the GNILC weights. The comparison illustrates the preservation of the large-scale synchrotron signal and the suppression of noise power by GNILC across multipoles.}
    \label{fig7}
\end{figure}

Figure~\ref{fig7} shows the \(EE\) (left panels) and \(BB\) (right panels) angular power spectra at \(30\)\,GHz (top panels) and \(44\)\,GHz (bottom panels). The blue and orange curves correspond to the PR4 maps (after point-source inpainting) and the GNILC-reconstructed maps, respectively. The green curve shows the power spectrum of the PR4 noise estimate, obtained from the half-difference of the half-ring maps, while the red curve shows the power spectrum of the same noise realization after projection through the GNILC weights.

At large angular scales, where polarized synchrotron emission dominates, the GNILC power spectra closely follow those of the input PR4 maps, demonstrating that GNILC preserves the synchrotron signal over the relevant multipole range. At higher multipoles, the PR4 map spectra gradually approach the PR4 noise spectra, indicating the onset of noise domination. In this regime, the GNILC spectra exhibit a marked reduction in power relative to the PR4 spectra, reflecting the suppression of noise by the GNILC reconstruction. This behaviour is further confirmed by the GNILC-projected noise spectra (red curves), which show a substantial reduction in noise power compared to the corresponding PR4 noise spectra (green curves) over the multipole range where GNILC filtering is most effective. For multipoles \(\ell > 100\), the noise power is reduced by more than one order of magnitude at \(30\)\,GHz and by more than two orders of magnitude at \(44\)\,GHz.

Although the cross-power spectrum of the PR4 half-ring maps would provide an unbiased estimate of the synchrotron power spectrum by removing the noise bias, it would remain affected by the large sample variance associated with the instrumental noise. This is evident from the high noise power levels shown by the green curves and from the strong noise fluctuations visible in the PR4 maps (Figures~\ref{fig4}--\ref{fig6}). By substantially reducing the noise variance in the maps, GNILC allows for a significantly more precise measurement of the synchrotron power spectrum, particularly at intermediate and small angular scales where the PR4 data become noise dominated.

Because GNILC suppresses noise in the maps, and hence the noise sample variance, the resulting uncertainties on the GNILC EE and BB spectra are substantially smaller than those on the PR4 spectra. This makes a simple power-law model a poor fit for GNILC, yielding high $\chi^2$ values. However, caution is warranted, since these uncertainties may be underestimated, as they do not account for the possible intrinsic statistical variance of the Galactic synchrotron emission. Quantifying this contribution is challenging in the absence of a well-established statistical model for Galactic synchrotron emission. The higher signal-to-noise ratio of the GNILC synchrotron maps therefore reveals possible departures of the synchrotron angular power spectra from simple power-law behaviour, highlighting the importance of accounting for such deviations in the analysis of future high-sensitivity experiments such as LiteBIRD \citep{vinzl2026galacticsciencelitebirdsatellite}.

We further assess the level of residual polarized CMB contamination in the GNILC synchrotron maps at \(30\) and \(44\)\,GHz by computing their cross-power spectra with the \textit{Planck} PR4 SEVEM and Commander CMB maps \citep{planck2020-LVII} smoothed to \(34'\). Since CMB maps obtained from component-separation methods may contain residual foreground emission or other systematic effects, particularly in the Galactic region, we apply an extended Galactic mask to avoid spurious correlations arising from such residual contamination. The mask is based on the \textit{Planck} 2018 PR3 common polarization mask \citep{planck2016-l04} and is smoothed to extend the masked region, resulting in a sky fraction of \(f_{\rm sky}=66\)\,\%. We compute the binned \(EE\) and \(BB\) cross-power spectra using \texttt{NaMaster} \citep{Alonso2019}, with bins \(\Delta\ell = 20\).

\begin{figure}
    \centering
    \includegraphics[width=0.7\linewidth]{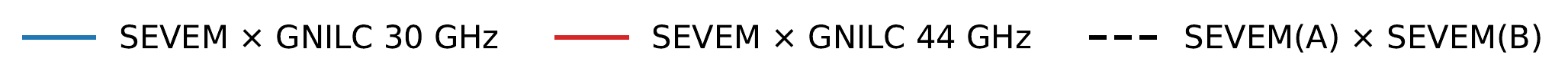}\\[2pt]
    \includegraphics[width=0.7\linewidth]{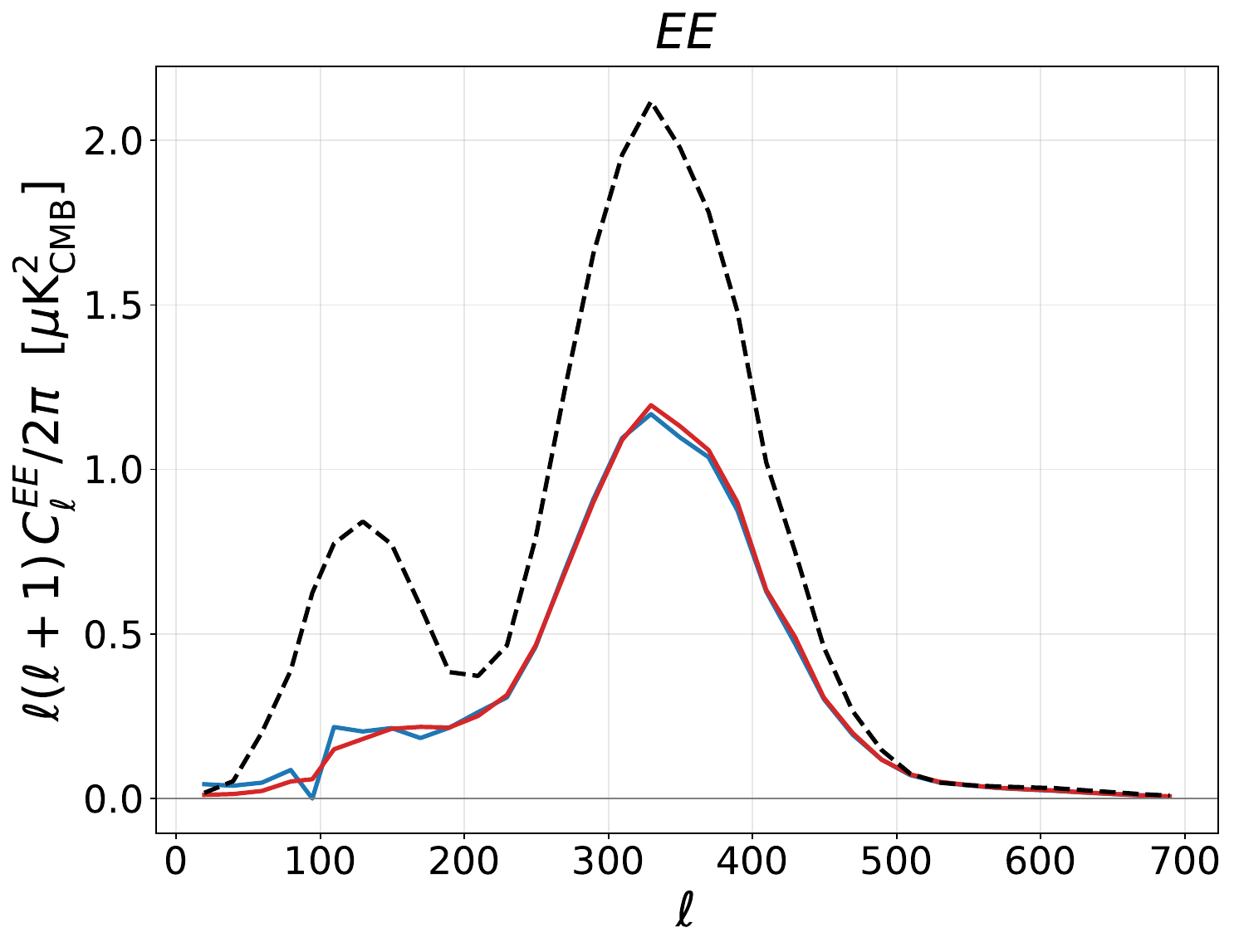}\hfill
  \caption{Cross-power spectra between the \textit{Planck} PR4 SEVEM CMB map and the GNILC synchrotron maps at \(30\)\,GHz (solid blue) and \(44\)\,GHz (solid red), compared with the corresponding cross-power spectrum of the SEVEM A and B detector-split maps (dashed line), for \(E\)-modes. All spectra are computed over \(f_{\rm sky}=66\)\,\% of the sky after masking the Galactic region to limit spurious correlations due to residual foreground contamination in the CMB maps. The comparison between the GNILC$\times$SEVEM and the SEVEM(A)$\times$SEVEM(B) cross-spectra illustrates the suppression of residual polarized CMB contamination in the GNILC synchrotron maps.}
    \label{fig9}
\end{figure}

Figure~\ref{fig9} compares the cross-power spectra between the GNILC maps and the \textit{Planck} PR4 SEVEM CMB map (solid lines) at \(30\)\,GHz (blue) and \(44\)\,GHz (red), with the SEVEM CMB power spectrum (dashed line). The CMB power spectrum is estimated from the cross-power spectrum of the SEVEM detector-split A and B maps, thereby avoiding noise bias. The results obtained using the PR4 Commander CMB map are qualitatively similar and are therefore not shown. For \(E\)-modes, the GNILC$\times$SEVEM cross-power spectra remain substantially below the SEVEM CMB power spectrum over the multipole range \(10\leq\ell\leq700\), reaching an average level of approximately \(52\%\) of the total CMB \(E\)-mode power.

Because we enforce a minimum signal-subspace dimension of one to preserve the common angular resolution (see Section~\ref{sec:dimension}), locations where only one signal eigenmode is identified are not subject to CMB deprojection. The retained eigenmode may therefore contain a residual CMB contribution, which could partly explain the residual E-mode cross-power between the SEVEM CMB and GNILC synchrotron maps. For \(B\)-modes, the residual CMB contamination is consistent with zero over the same multipole range, although the interpretation of the \(B\)-mode cross-power is limited by the high noise level of the \textit{Planck} CMB \(B\)-mode maps. Overall, these results indicate that the polarized CMB contribution is significantly suppressed in the GNILC synchrotron maps.

\begin{figure}
    \centering
    \includegraphics[width=0.7\linewidth]{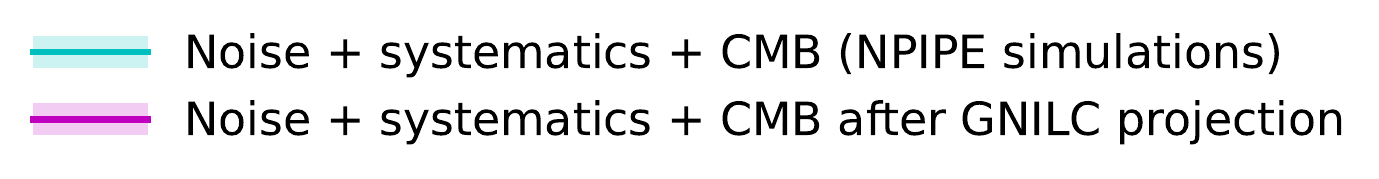}\\[2pt]
    \includegraphics[width=0.49\linewidth]{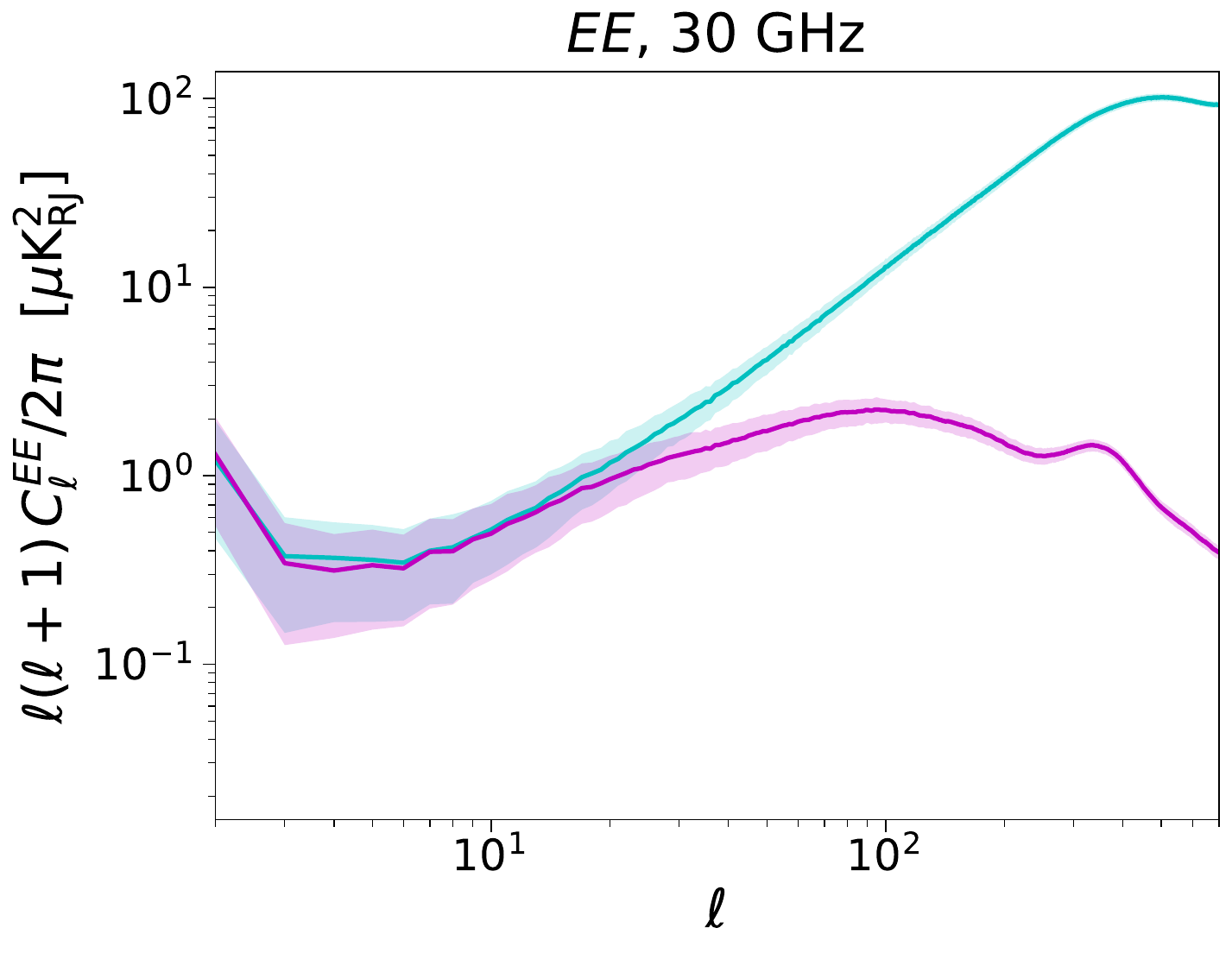}\hfill
    \includegraphics[width=0.49\linewidth]{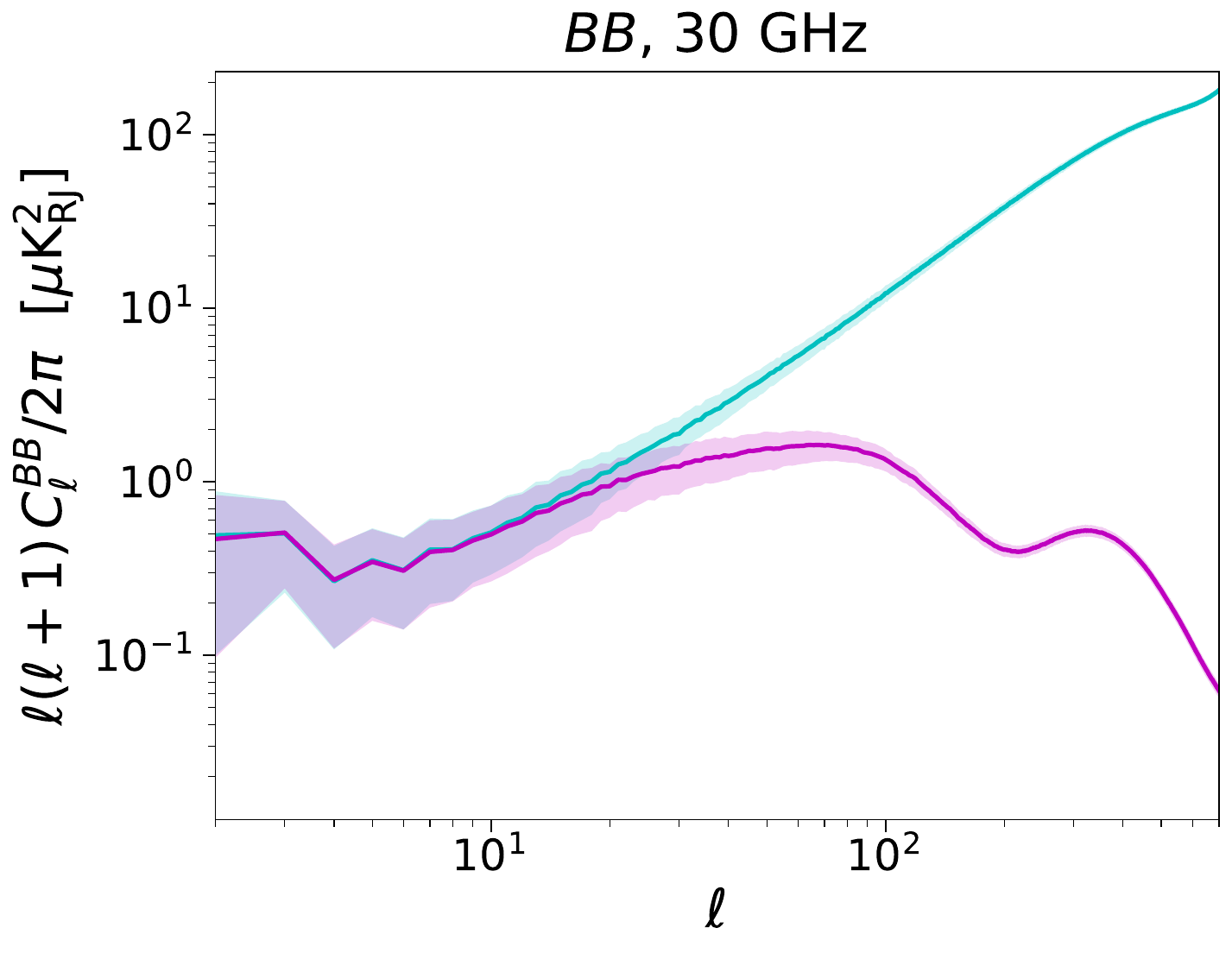}\\[4pt]
    \includegraphics[width=0.49\linewidth]{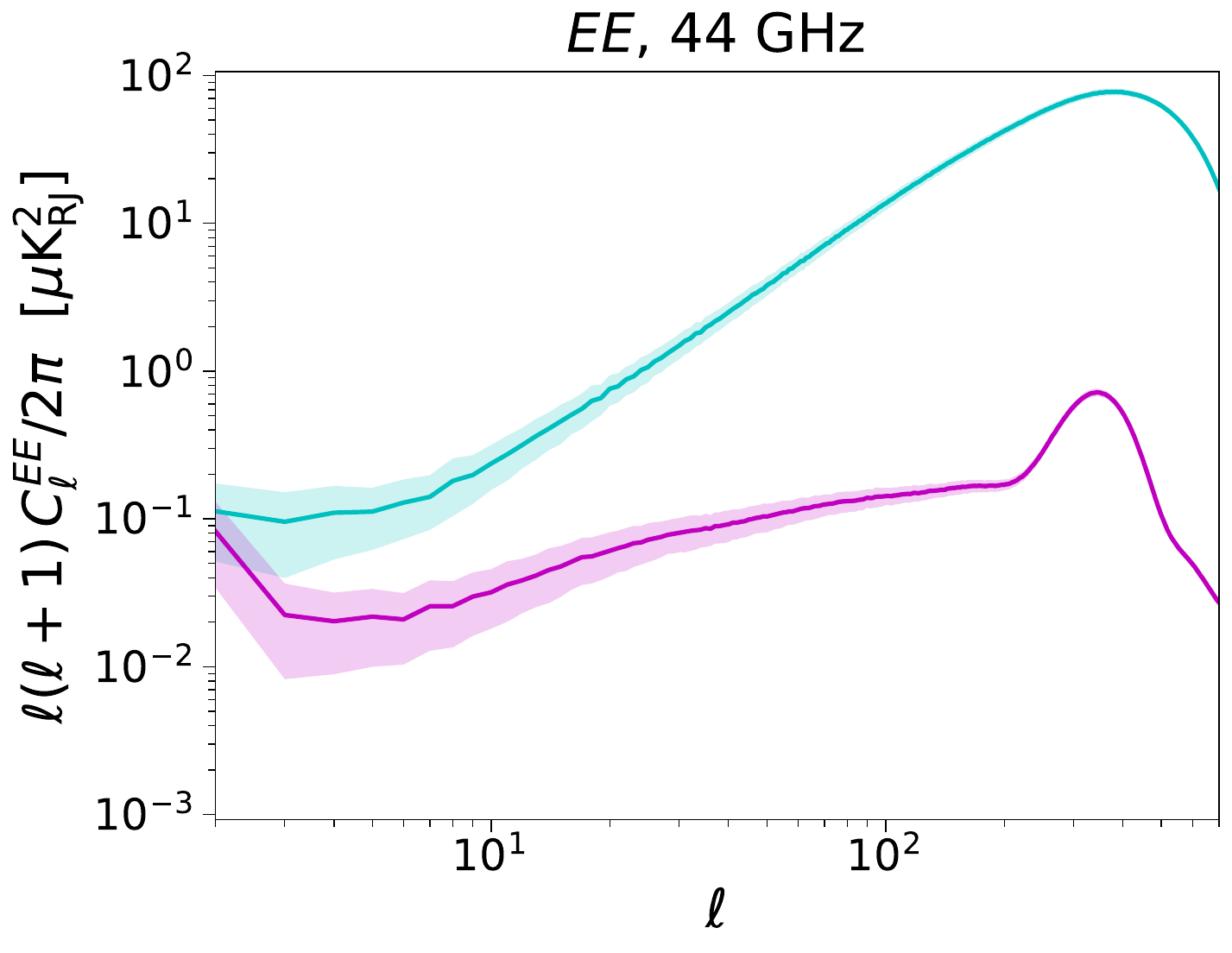}\hfill
    \includegraphics[width=0.49\linewidth]{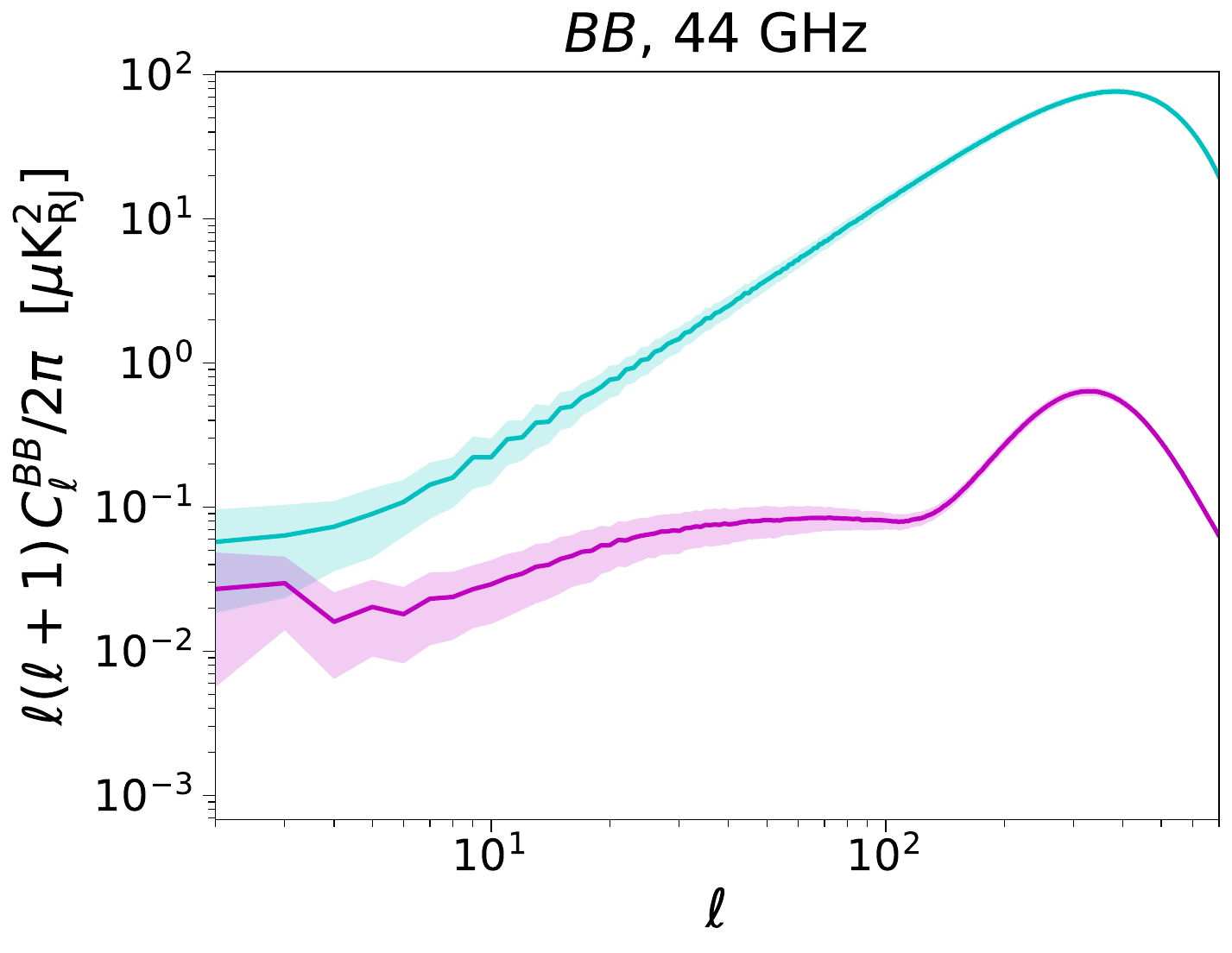}
\caption{Characterization of the combined CMB, noise, and systematic contributions: mean (bold lines) and standard deviation (shaded regions) of the angular power spectra computed from 600 coadded CMB and noise realizations from the \textit{Planck} NPIPE simulations, including systematic effects, before (cyan) and after (magenta) projection through the GNILC weights derived from the PR4 data. The left and right panels show the \(E\)- and \(B\)-mode power spectra, respectively, at \(30\)\,GHz (top panels) and \(44\)\,GHz (bottom panels). The GNILC projection substantially reduces the power associated with CMB, noise, and systematic effects over a broad range of multipoles.}
    \label{fig8}
\end{figure}

To further characterize the noise, systematic effects, and CMB contamination in the GNILC synchrotron polarization maps and compare them with those in the PR4 maps, Figure~\ref{fig8} shows the mean (bold lines) and standard deviation (shaded regions) of the angular power spectra computed from 600 coadded CMB and noise realizations from the \textit{Planck} NPIPE simulations, including systematic effects. The spectra are shown both before (cyan) and after (magenta) projection of the NPIPE realizations through the GNILC weights derived from the PR4 data. The total power associated with CMB, noise, and systematic effects is consistently reduced after GNILC projection (magenta) compared to the unprojected NPIPE realizations (cyan), for both \(E\)- and \(B\)-modes at \(30\) and \(44\)\,GHz.

\subsection{Synchrotron \texorpdfstring{\(B\)}{B}-to-\texorpdfstring{\(E\)}{E} mode ratio}\label{B_to_E_ratio}

The \(B\)-to-\(E\) mode ratio of Galactic synchrotron polarization is an important statistical property of the magnetized interstellar medium \citep{planck2016-l04}. It quantifies how the polarized synchrotron signal is distributed between the gradient-like \(E\)-mode and curl-like \(B\)-mode components. Since ordered magnetic fields tend to generate elongated, aligned filamentary structures that preferentially contribute to \(E\)-modes, whereas turbulent magnetic fields produce more disordered polarization patterns that increase the \(B\)-mode contribution, the \(B\)-to-\(E\) ratio provides insight into the geometry of the Galactic magnetic field and the nature of magnetohydrodynamic turbulence. It also provides a useful characterization of the morphology of polarized synchrotron emission relevant to foreground modelling in searches for primordial CMB \(B\)-modes \citep{10.1093/mnras/stag1432}.

The \(B\)-to-\(E\) ratio is commonly quantified from the relative amplitudes of the synchrotron \(BB\) and \(EE\) angular power spectra. Constraints have been obtained from earlier \textit{Planck} polarization data releases. In particular, a value of \(0.36\pm 0.06\) was measured from the \textit{Planck} PR2 Commander synchrotron maps \citep{planck2014-a12}, while a consistent value of \(0.34\) was subsequently obtained from both the PR3 Commander and PR3 SMICA synchrotron maps \citep{planck2016-l04}. Such values have been interpreted in terms of magnetohydrodynamic turbulence models, with the observed asymmetry between \(E\)- and \(B\)-modes being consistent with sufficiently sub-Alfv\'enic turbulence \citep{10.1093/mnras/sty1115}. More recently, a cross-correlation of the \textit{Planck} PR3 30 GHz and \textit{WMAP} K-band maps yielded a lower value of the \(B\)-to-\(E\) ratio of approximately \(0.22\pm 0.02\) at \(\ell = 80\) over $50\%$ of the sky \citep{Martire_2022}. 
These measurements consistently indicate an excess of \(E\)-mode over \(B\)-mode power, suggesting a preferential alignment of synchrotron polarization structures with the Galactic magnetic field.  In this section, we revisit the measurement of the \(B\)-to-\(E\) ratio in both power-spectrum and map spaces using the GNILC synchrotron polarization maps. 

We first compute the cumulative \(B\)-to-\(E\) power ratio, \(C_{B/E}\), as a function of maximum multipole, \(\ell_{\rm max}\), as
\begin{align}
\label{eq:cumulative_ratio}
C_{B/E}(\ell_{\rm max}) = \frac{\sigma^2_{B}(\ell_{\rm max})}{\sigma^2_E(\ell_{\rm max})}\,,
\end{align}
where the total variance of the fields \(X = E, B\) up to multipole \(\ell_{\rm max}\) is given by
\begin{align}
\sigma^2_{X}(\ell_{\rm max}) = \displaystyle\sum_{\ell=2}^{\ell_{\rm max}} \left(\frac{2\ell+1}{4\pi}\right)C_\ell^{XX}\,.
\end{align}

\begin{figure}
    \centering
    \includegraphics[width=0.85\linewidth]{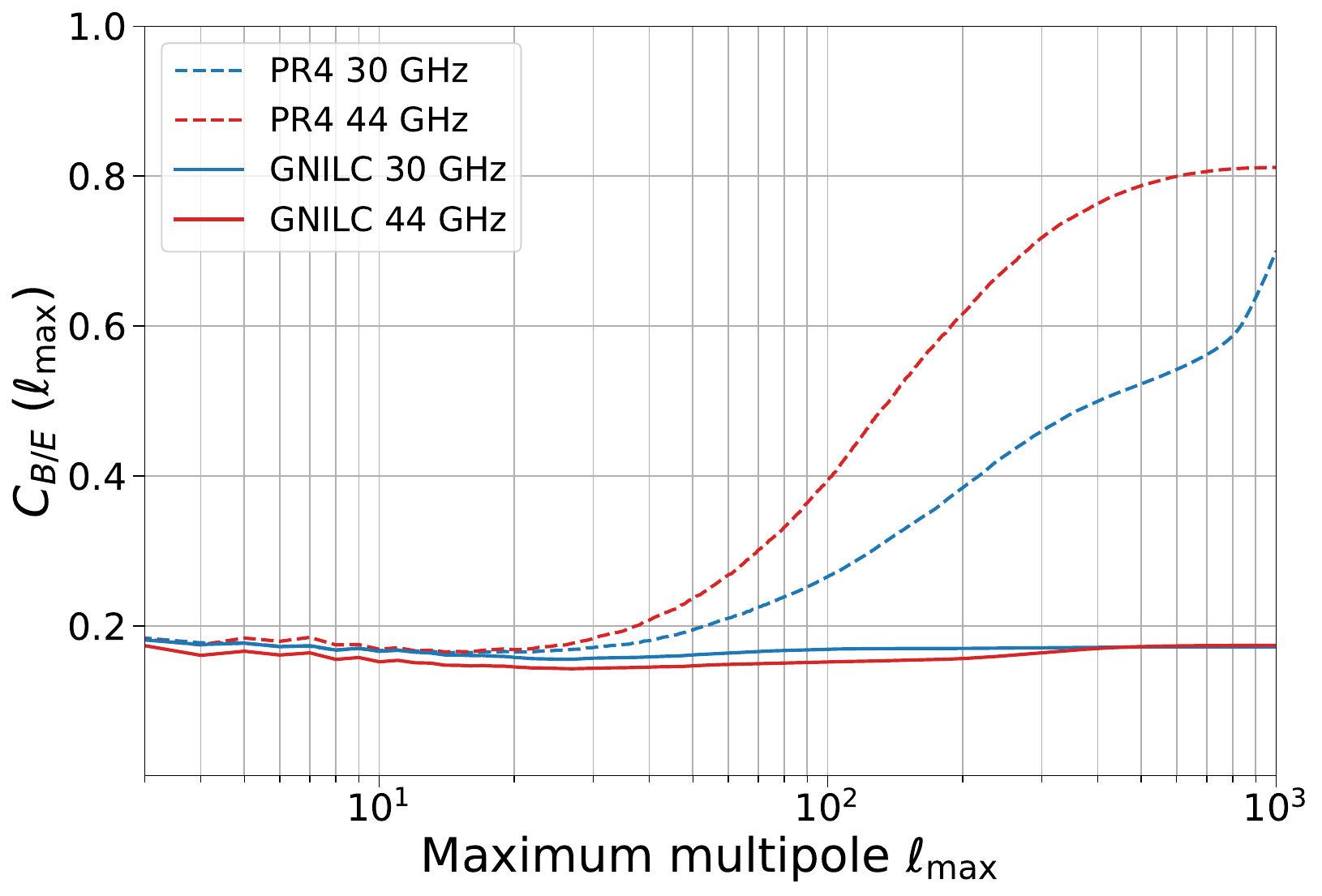}
    \caption{Evolution of the cumulative synchrotron \(B\)-to-\(E\)  power ratio, \(C_{B/E}\) (Eq.~\ref{eq:cumulative_ratio}), as a function of maximum multipole, \(\ell_{\rm max}\), for the \textit{Planck} PR4 maps at \(30\) and \(44\)\,GHz smoothed to $34'$ (dashed curves) and the GNILC maps at \(30\) and \(44\)\,GHz and $34'$ resolution (solid curves). The \textit{Planck} PR4 \(B\)-to-\(E\) ratios (dashed curves) are noise dominated and hence increase towards unity towards high \(\ell_{\rm max}\), while the GNILC \(B\)-to-\(E\) ratios (solid curves) are relatively stable across varying \(\ell_{\rm max}\) values, with \(C_{B/E}\simeq 0.17\) irrespective of \(\ell_{\rm max}\).}
    \label{C_BtoE}
\end{figure}

Figure~\ref{C_BtoE} shows the evolution of the cumulative \(B\)-to-\(E\) power ratio (Eq.~\ref{eq:cumulative_ratio}) as a function of \(\ell_{\rm max}\). For both the  \(30\) and \(44\)\,GHz GNILC maps, the ratio remains remarkably stable, with \(C_{B/E}(\ell_{\rm max}) \simeq 0.17\) over the full range of \(\ell_{\rm max}\) considered. In contrast, the corresponding ratios derived from the PR4 maps increase steadily towards unity as \(\ell_{\rm max}\) increases, reflecting the growing contribution of instrumental noise at small angular scales. At \(\ell_{\rm max} = 1000\), the cumulative ratios reach \(C_{B/E} \simeq 0.7\) at \(30\)\,GHz and \(C_{B/E} \simeq 0.8\) at \(44\)\,GHz for the PR4 maps. We restrict the analysis to \(\ell_{\rm max} \leq 1000\), as the signal is strongly attenuated at higher multipoles by the \(34'\) Gaussian beam. Since instrumental noise contributes nearly equally to the \(E\)- and \(B\)-mode maps, noise-dominated PR4 data naturally yield \(B\)-to-\(E\) ratios closer to unity. The stable values obtained from the GNILC maps therefore indicate that the reconstruction effectively recovers the intrinsic synchrotron \(B\)-to-\(E\) asymmetry. Interestingly, for \(\ell_{\rm max} \lesssim 400\), the cumulative ratio \(B\)-to-\(E\) power ratio from the GNILC synchrotron maps is slightly lower at 44 GHz than at 30 GHz. While this difference may not be statistically significant, such a trend could also be consistent with line-of-sight contributions with varying polarization angles, resulting in distinct effective SEDs for the \(E\)- and \(B\)-mode components and, hence, in frequency decorrelation effects, as has already been suggested for thermal dust polarization by \citep{Vacher2023}.

Discrepant values of the synchrotron  \(B\)-to-\(E\) ratio reported in the literature may partly arise from differences in sky masks, multipole ranges, and power-spectrum estimation methods \citep{refId0_Cosmoglobe_DR1}. To assess the robustness of our results, we therefore perform an independent estimation of the  \(B\)-to-\(E\) ratio directly in map space, taking advantage of the high signal-to-noise ratio of the GNILC synchrotron maps.
 We calculate the ratio of the weighted sample variance of the GNILC \(B\)-mode map to that of the GNILC \(E\)-mode map at $30$ and $44$ GHz for various sky regions of interest for the diffuse polarized synchrotron emission. Due to the anisotropic nature of residual error from noise, systematics and CMB in GNILC maps, we consider inverse error variance weighting to compute the sample variance of the GNILC maps, using as our pixel reliability weights the pixel-wise standard deviation maps derived from $600$ GNILC-projected NPIPE realizations of noise, systematics and CMB. Therefore, the \(B\)-to-\(E\) sample variance ratio in map space is computed as 
\begin{align}
\label{eq:var_ratio}
R_{B/E} =  \frac{V_B}{V_E}\,,
\end{align}
where the unbiased weighted sample variance of the field \(X = E, B\) is given by
\begin{align}
V_X = \frac{\sum_{p} w_X(p)}{\left(\sum_{p} w_X(p)\right)^2 - \sum_{p} w_X(p)^2}\sum_{p}w_X(p)(X(p)-\overline{X})^2 \,,
\end{align}
where 
\begin{align}
    \overline{X} = \frac{1}{\sum_{p} w_X(p)}\sum_{p}w_X(p) X(p)
\end{align}
is the weighted mean, and
\begin{align}
w_X(p) = \frac{1}{\sigma_X^2(p)}
\end{align}
are the inverse-variance weights, with \(\sigma_X(p)\) being the pixel values of the GNILC standard deviation maps shown in Figure~\ref{fig6}. All summations run over the observed pixels \(p\) within the considered sky region.

The uncertainty on \(R_{B/E}\) is estimated using the NPIPE simulations. We first compute a reference value \(R_{B/E}^{\rm model}\) from the NPIPE synchrotron foreground model using reliability weights derived from 400 GNILC-projected NPIPE realizations of CMB and noise. We then compute \(R_{B/E}^{(i)}\) from each of the remaining 200 NPIPE sky realizations, including foregrounds, CMB, and noise, after projection through the GNILC weights, using the reliability weights derived from the complementary 400 GNILC-projected NPIPE CMB and noise realizations. The uncertainty on \(R_{B/E}\) is taken as the standard deviation of the resulting \(R_{B/E}^{(i)}\) values around \(R_{B/E}^{\rm model}\).

We estimate the \(B\)-to-\(E\) sample variance ratio \(R_{B/E}\) from the GNILC maps in several sky regions defined by the synchrotron morphology masks introduced by \cite{Martire_2022}. Unlike that work, which excluded the central Galactic region, we include it in the present analysis based on GNILC maps. The four sky regions considered are the full sky, the Galactic centre, the spur-dominated region including the Galactic plane, and the high-latitude periphery.

\begin{figure}
    \centering
    \includegraphics[width=\linewidth]{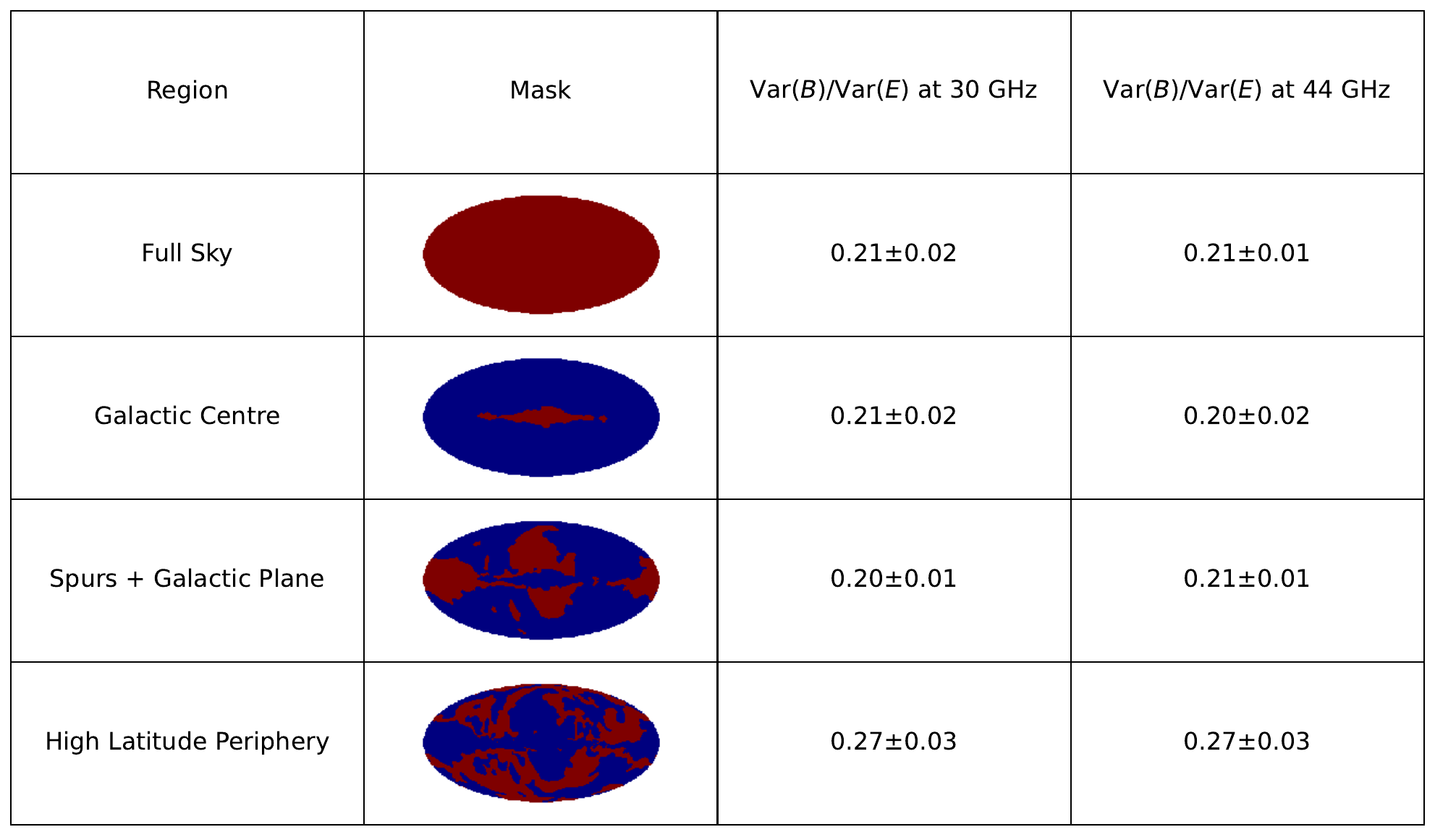}
    \caption{GNILC synchrotron \(B\)-to-\(E\) sample variance ratio, \(R_{B/E}\) (Eq.~\ref{eq:var_ratio}), for different sky areas. A stable value of $R_{B/E}\simeq 0.21$ is seen for both $30$ and $44$\,GHz GNILC maps in three of the considered regions. The slightly higher value measured in the peripheral high-latitude regions may reflect the lower synchrotron signal relative to noise. Red regions are included in the computation, while blue regions are excluded.}
    \label{fig_BToE_contours2}
\end{figure}

Figure~\ref{fig_BToE_contours2} shows the measured values of \(R_{B/E}\) and their uncertainties for these different sky regions. We find excellent agreement between the \(30\) and \(44\)\,GHz measurements. The \(B\)-to-\(E\) variance ratio from GNILC maps is remarkably stable across the full sky, the Galactic centre, and the spur-dominated regions, yielding \(R_{B/E} \simeq 0.21 \pm 0.02\) in all cases. These values are consistent within \(1\sigma\) with the estimate of \cite{Martire_2022}, obtained from the ratio of PR4--\textit{WMAP} \(BB\) and \(EE\) cross-spectra computed over \(50\,\%\) of the sky at \(\ell = 80\). The GNILC-derived ratios are, however, significantly lower than the values reported from the earlier \textit{Planck} PR2 and PR3 synchrotron maps \citep{planck2014-a12, planck2016-l04}, suggesting that residual noise and systematic effects may have biased previous estimates towards larger \(B\)-to-\(E\) ratios. At high Galactic latitudes, the GNILC  \(B\)-to-\(E\) ratio increases slightly to \(R_{B/E} \simeq 0.27 \pm 0.03\), which may partly reflect the lower synchrotron signal-to-noise ratio in these regions, where comparable residual noise levels in the \(E\)- and \(B\)-mode maps tend to drive the ratio towards unity.

\subsection{Synchrotron \texorpdfstring{\(EB\)}{EB} cross-power spectrum}\label{EB_cross_power}

In the standard \(\Lambda\)CDM cosmological model, parity symmetry implies a vanishing expectation value for the CMB \(EB\) cross-power spectrum \citep{PhysRevD.55.1830,PhysRevD.55.7368}. A non-zero CMB \(EB\) signal can nevertheless arise from parity-violating or polarization-rotation effects, such as Faraday rotation induced by primordial magnetic fields \citep{doi:10.1139/cjp-2012-0401} or cosmic birefringence associated with axion-like fields \citep{Komatsu2022}. Given recent findings suggestive of a non-zero CMB polarization-rotation angle in \textit{Planck}, \textit{WMAP}, and ACT data \citep{PR3_Minami2020,Diego-Palazuelos2022,DiegoPalazuelos2023,Eskilt2022b,Eskilt2023,Remazeilles2025,Diego-Palazuelos2025,Eskilt2026}, accurate characterization of potential contributions from polarized foregrounds and instrumental systematics that could contaminate the observed \(EB\) signal is essential when searching for such signatures. In particular, intrinsic foreground \(EB\) correlations could bias the inference of cosmic birefringence \citep{10.1093/ptep/ptaa130,Diego-Palazuelos2022}.

For Galactic synchrotron emission, intrinsic parity-odd structure in the Galactic magnetic field, such as magnetic helicity, may generate non-zero \(EB\) correlations \citep{Caprini2004,Bracco2019,Brandenburg2019,Brandenburg2020}. In addition, Faraday rotation induced by the Galactic magnetic field rotates the polarization angle of synchrotron emission and mixes the \(E\)- and \(B\)-mode polarization in a frequency-dependent manner \citep{10.1093/mnras/133.1.67,10.1046/j.1365-8711.1998.01782.x}, although this effect is expected to be negligible at \textit{Planck} frequencies. Observed \(EB\) correlations can also arise from observational and instrumental effects, including \(E\)-to-\(B\) leakage due to incomplete sky coverage \citep{Bunn2003,Smith2007_eb} and instrumental polarization-angle miscalibration \citep{Hu2003,Shimon2008,Yadav2010,Keating2013}.

Previous analyses of \textit{WMAP} and \textit{Planck} polarization data have found the synchrotron \(EB\) cross-correlation to be consistent with zero, with \(EB/EE<1.2\%\) at \(2\sigma\) \citep{Martire_2022}. Here, we revisit the \(EB\) correlation using the GNILC synchrotron polarization maps reconstructed from the \textit{Planck} PR4 data.

Because the PR4 maps were inpainted using a mask covering 26 point sources prior to GNILC processing, the resulting GNILC maps are largely free from point-source contamination, whereas the original PR4 maps are not. To enable a fair comparison between the GNILC and PR4 maps, and to verify that any departure of the \(EB\) cross-power spectrum from zero is not driven by point-source emission, we compute the \(EB\) cross-power spectrum outside the point-source mask.

This allows us to investigate the synchrotron \(EB\) correlation over nearly the full sky, in contrast to the analysis of \cite{Martire_2022}, which excluded the central Galactic region. For comparison with that work, and for fitting a constant-amplitude model to the \(EB\) cross-power spectrum, we also consider a more conservative sky mask that excludes the Galactic centre. We therefore analyse two sky fractions: (i) \(f_{\rm sky}=99.6\%\), obtained by applying only the point-source mask, corresponding to an almost full-sky analysis; and (ii) \(f_{\rm sky}=94.2\%\), obtained from the union of the point-source mask and the Galactic-centre mask. The Galactic-centre mask is identical to that used by \cite{Martire_2022} and is shown in Figure~\ref{fig_BToE_contours2}. The \(EB\) cross-power spectra are computed over the multipole range \(\ell=2\)--\(350\), where the signal remains only moderately affected by the \(34'\) Gaussian beam of the GNILC synchrotron maps, and are binned using multipole bins of width \(\Delta\ell=5\).

\begin{figure*}
    \centering
    \includegraphics[width=0.5\linewidth]{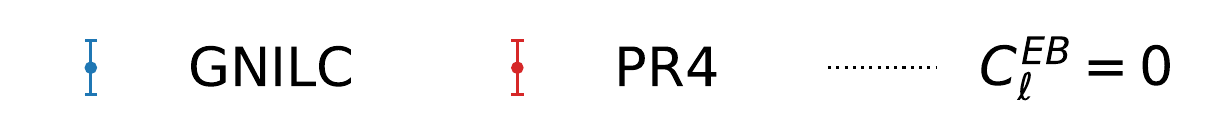}\\[2pt]
    \includegraphics[width=0.49\linewidth]{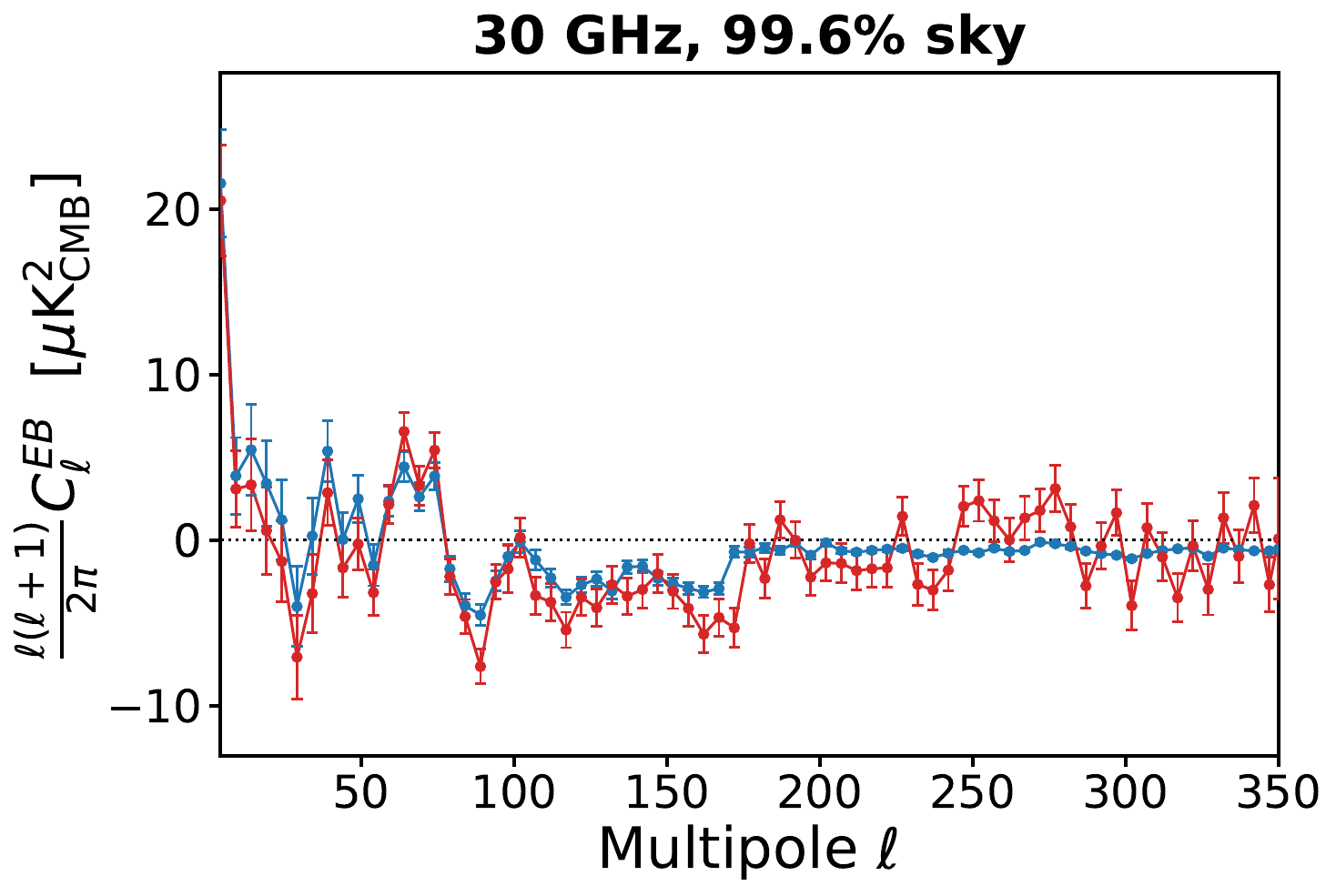}\hfill
    \includegraphics[width=0.49\linewidth]{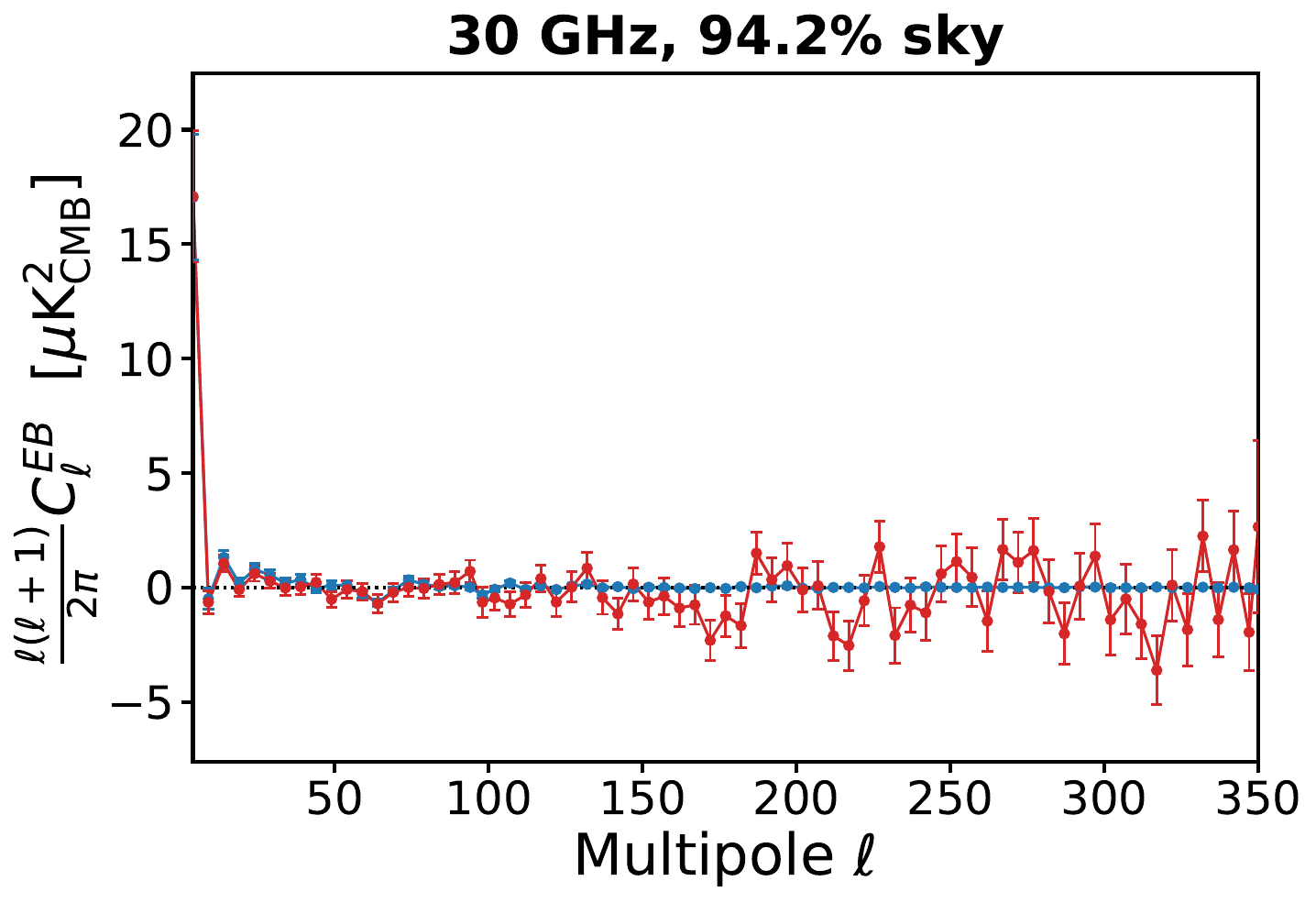}\\[2mm]
    \includegraphics[width=0.49\linewidth]{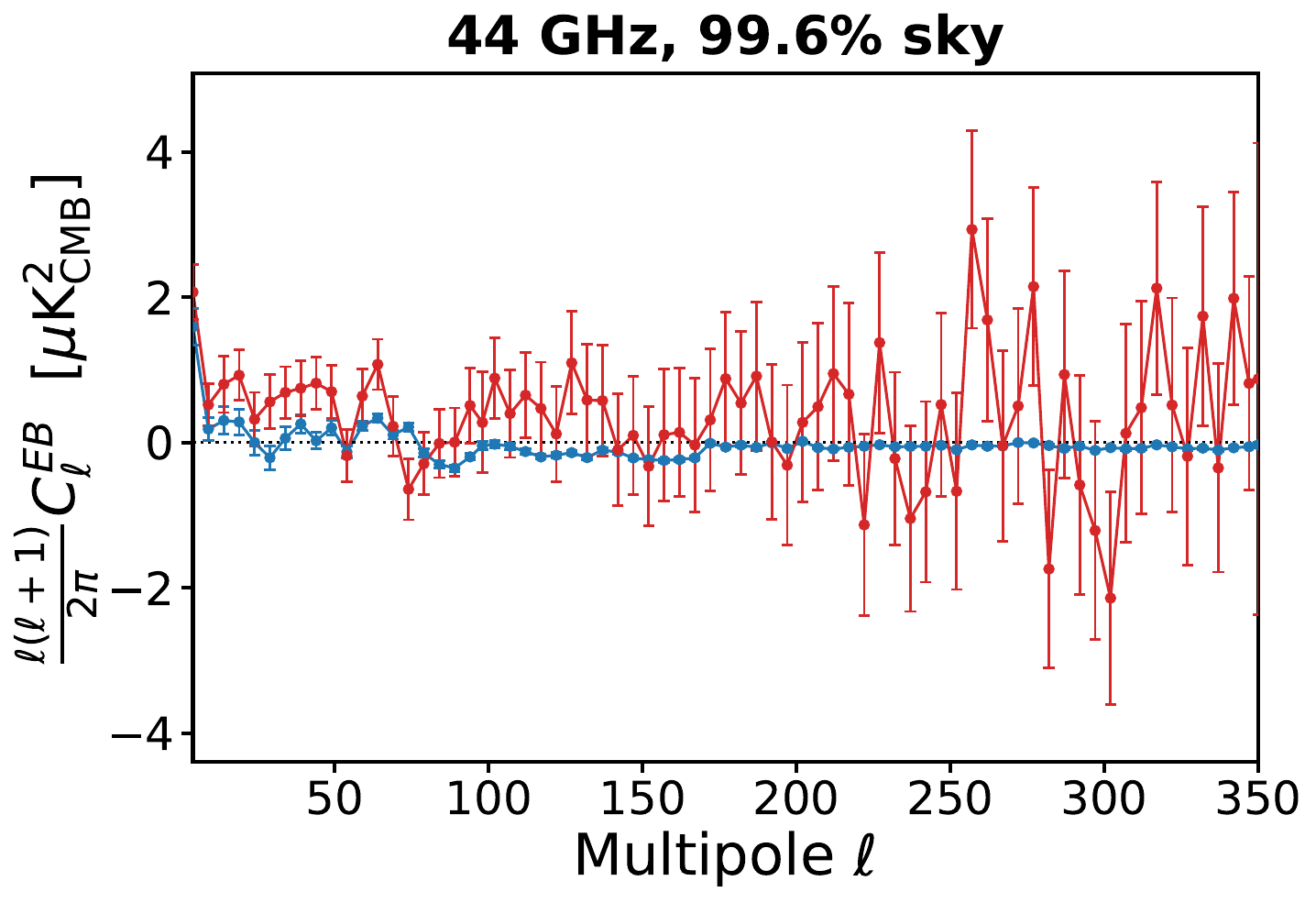}\hfill
    \includegraphics[width=0.49\linewidth]{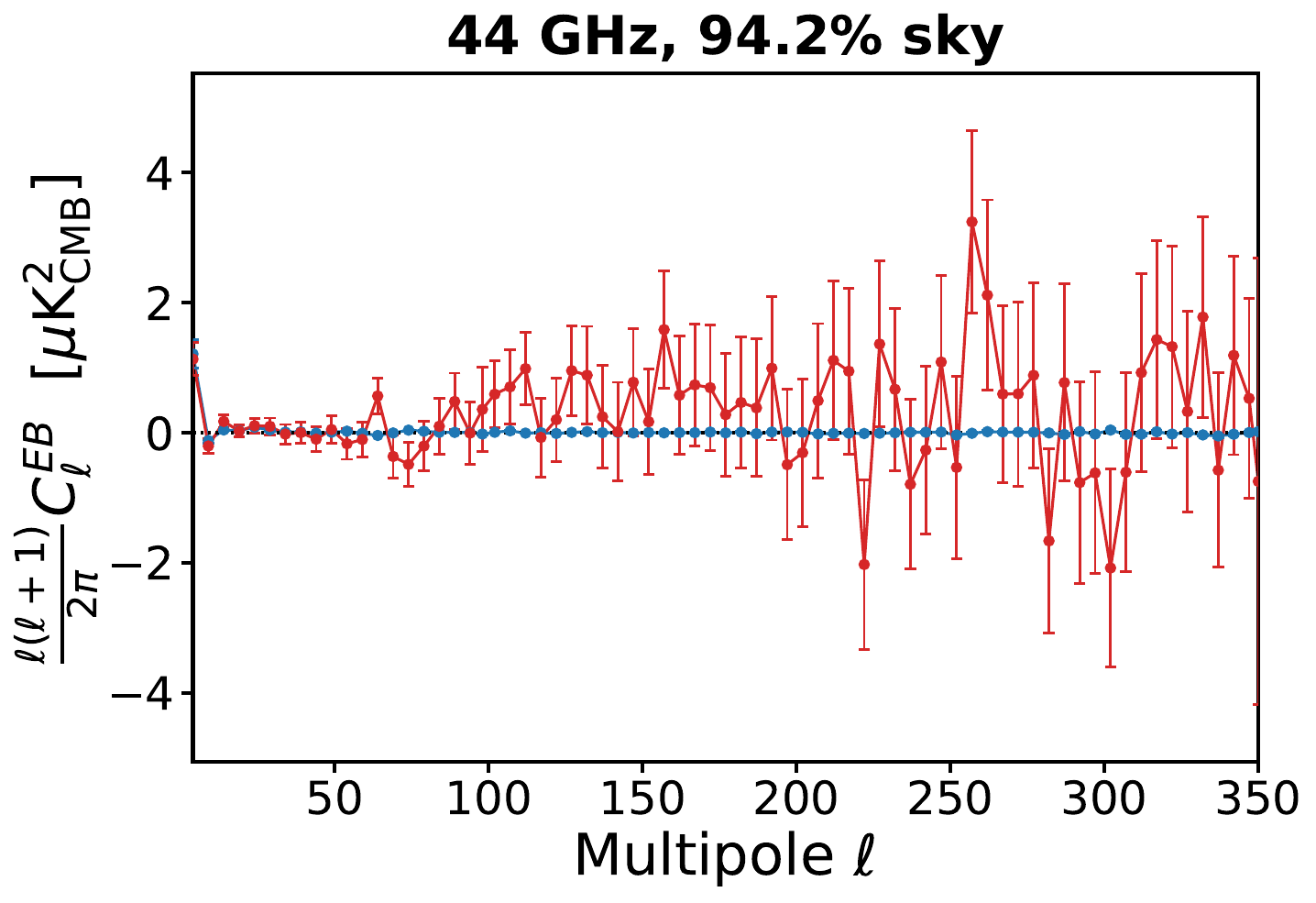}
    \caption{$EB$ cross-power spectra for the PR4 (red) and GNILC (blue) maps at \(30\) (top) and \(44\)\,GHz (bottom). \emph{Left panels}: spectra covering \(99.6\,\%\) of the sky, excluding the point-sources, for which a departure from a null \(EB\) spectrum is observed at both frequencies for GNILC and only at \(30\)\,GHz for PR4. \emph{Right panels}: spectra covering \(94.2\,\%\) of the sky, excluding the Galactic centre and the point sources, for which the \(EB\) cross-spectrum becomes consistent with zero.}
    \label{ClEB_GNILC_PR4}
\end{figure*}

The \(EB\) cross-power spectra and their associated error bars for the GNILC (blue) and PR4 (red) maps at \(30\)\,GHz (top panels) and \(44\)\,GHz (bottom panels) are shown in Figure~\ref{ClEB_GNILC_PR4}. The error bars are estimated from the corresponding ensembles of 600 NPIPE simulations and GNILC-projected NPIPE simulations. These NPIPE simulations contain noise, instrumental systematics, CMB and the NPIPE foreground model to account for chance correlations, and are analysed using the same sky masks as the data. Results are presented for the nearly full-sky analysis (\(f_{\rm sky}=99.6\%\); left panels) and for the more conservative sky coverage excluding the Galactic centre (\(f_{\rm sky}=94.2\%\); right panels). For the nearly full-sky case, where only the point-sources are masked, both the GNILC and PR4 maps exhibit a clear departure from a null \(EB\) spectrum at \(30\)\,GHz, while at \(44\)\,GHz a similar departure is observed only in the GNILC maps. In contrast, when the Galactic centre is masked in addition to the point sources, the \(EB\) cross-spectra become consistent with zero for both the PR4 and GNILC maps at both frequencies.

We quantify the average departure of the \(EB\) cross-power spectrum from the null hypothesis \(C_\ell^{EB}=0\) through the statistic
\begin{align}
\label{eq:snr}
 \mathcal{D}_{EB} = \sqrt{ \frac{1}{n_{\rm dof}} \sum_\ell \sum_{\ell'} C_\ell^{EB}\, \Sigma_{\ell \ell'}^{-1}\, C_{\ell'}^{EB} }\,,
\end{align}
where $\Sigma_{\ell \ell'} = \text{Cov}(C_\ell^{EB}, C_{\ell'}^{EB})$ is the covariance of the \(EB\) spectrum between the multipole bins \(\ell\) and \(\ell'\) estimated from the same 600 simulations. This quantity corresponds to the square root of the reduced \(\chi^2\) of the null \(EB\) hypothesis.

A comparison of the \(EB\) spectra derived from the \textit{Planck} PR3 and PR4 data shows good agreement for multipoles \(\ell \gtrsim 70\), while mild differences are observed at lower multipoles, likely reflecting differences in the respective data-processing pipelines. To assess the robustness of our conclusions, we therefore consider both the full multipole range, \(\ell=2\)--\(350\), and the restricted range, \(\ell=70\)--\(350\), for which the \(EB\) measurements are less sensitive to processing-specific details. The corresponding significance values computed from Eq.~\eqref{eq:snr} are summarized in Table~\ref{dep_ClEB}.

For the full multipole range, the results indicate evidence for a non-zero \(EB\) correlation in the nearly full-sky GNILC maps at both \(30\) and \(44\)\,GHz, with effective significances of \(4.5\sigma\) and \(3.6\sigma\), respectively. When the Galactic-centre region is excluded, however, the significance decreases to below \(2\sigma\) at both frequencies. Similar conclusions are obtained for the restricted multipole range \(\ell=70\)--\(350\). This suggests that the observed \(EB\) signal is largely associated with the Galactic-centre region, motivating further investigation of this synchrotron-bright part of the sky.

\begin{table}
\centering
\begin{tabular}{|l|l|c|c|c|c|}
\hline
 & & \multicolumn{2}{c|}{$2\leq\ell\leq350$} & \multicolumn{2}{c|}{$70\leq\ell\leq350$} \\
\cline{3-6}
Frequency & Mask & PR4 & GNILC & PR4 & GNILC \\
\hline
30 GHz & PS  & 2.83 & 4.50 & 2.56 & 4.71 \\
44 GHz & PS & 1.08 & 3.58 & 0.79 & 3.37 \\
\hline
30 GHz & GC+PS  & 1.41 & 1.65 & 1.16 & 1.24 \\
44 GHz & GC+PS  & 1.01 & 1.77 & 0.86 & 1.41 \\
\hline
\end{tabular}
\caption{Average departure from the null hypothesis \(C_\ell^{EB}=0\), quantified by the statistic \(\mathcal{D}_{EB}\) (Eq.~\ref{eq:snr}), corresponding to the square root of the reduced \(\chi^2\) statistic. The mask excluding the point sources is denoted by `PS' (\(f{\rm sky}=99.6\%\)), while the combined mask excluding the Galactic centre and the point sources is denoted by `GC+PS' (\(f_{\rm sky}=94.2\%\)).}
\label{dep_ClEB}
\end{table}

For direct comparison with \cite{Martire_2022}, we fit a constant-amplitude model, \(C_\ell^{EB}=A\,B_\ell^2P_\ell^2\), where \(B_\ell\) and \(P_\ell\) are the beam and pixel window functions, to the GNILC \(EB\) spectra over the \(94.2\%\) sky fraction excluding the Galactic centre and the point sources, using the full covariance matrix estimated from the simulations. Restricting the fit to \(\ell=70\)--\(350\), gives \(A=(1.10\pm1.17)\times10^{-6}\,\mu{\rm K}_{\rm CMB}^2\) at \(30\)\,GHz and \(A=(0.24\pm0.53)\times10^{-6}\,\mu{\rm K}_{\rm CMB}^2\) at \(44\)\,GHz, with \(\chi^2_{\rm red}=1.55\) and \(2.03\), respectively. We verified that including lower multipoles (\(\ell<70\)) does not improve the goodness of fit. Both amplitudes are consistent with zero, within \(1\sigma\), so no significant synchrotron \(EB\) correlation is detected outside the Galactic centre. Together with the results presented in Figure~\ref{ClEB_GNILC_PR4}, this suggests that any non-zero \(EB\) correlation detected in the nearly full-sky GNILC maps is primarily associated with the Galactic-centre region, while outside this region the synchrotron \(EB\) cross-power spectrum is consistent with zero.

\subsection{Spectral index of polarized synchrotron emission}\label{sec:beta}

The spectral index of polarized synchrotron emission is a key parameter for characterizing Galactic synchrotron radiation and extrapolating its contribution across microwave frequencies. Previous analyses based on polarization data from \textit{WMAP}, \textit{Planck}, QUIJOTE, C-BASS, S-PASS, or combinations thereof have reported significant spatial variations of the synchrotron spectral index across the sky \citep{Kogut_2007,Fuskeland_2014,refId0_Fuskeland_2021,10.1093/mnras/stac3020,10.1093/mnras/stac1210,refId0_Adak_2026,refId0_Krachmalnicoff,refId0_BeyondPlanck_Synchrotron}. Such variations are expected from spatial changes in the cosmic-ray electron population and Galactic magnetic-field structure. It has also been shown that low-frequency radio observations are not always reliable tracers of synchrotron emission at microwave frequencies, particularly at high Galactic latitudes \citep{10.1093/mnras/278.4.925}. Direct measurements of the synchrotron spectral index at frequencies of order tens of GHz are therefore important for accurate foreground modelling and for searches for primordial CMB \(B\)-modes.

The GNILC analysis provides clean, full-sky synchrotron polarization maps at individual frequencies in a largely model-independent manner, making it possible to investigate spectral-index variations directly from microwave observations. Previous spectral-index estimates based on \textit{Planck}-only polarization data were limited to a small number of large sky regions because of the low signal-to-noise ratio of the raw maps (e.g. \cite{refId0_BeyondPlanck_Synchrotron}). Conversely, analyses incorporating external low-frequency observations from ground-based experiments generally do not provide full-sky coverage and therefore miss the largest angular scales that are most relevant for primordial CMB \(B\)-mode searches. Using the GNILC synchrotron polarization maps at \(30\) and \(44\),GHz, we derive a full-sky estimate of the polarized synchrotron spectral index at \texttt{HEALPix} \(N_{\rm side}=2\) resolution (48 sky regions). This represents a substantially finer full-sky characterization than previously achieved using \textit{Planck} polarization data alone. We also compare our results with previous full-sky spectral-index measurements derived from \textit{Planck} data.

Denoting by \(Q_\nu(\hat n)\) and \(U_\nu(\hat n)\) the GNILC Stokes polarization maps at frequency \(\nu\), where \(\hat n\) labels the pixels at native \texttt{HEALPix} \(N_{\rm side}=1024\) resolution, and defining \(\nu_0=30\)\,GHz and \(\nu_1=44\)\,GHz, we estimate the synchrotron spectral index by performing a linear regression within lower-resolution \texttt{HEALPix} super-pixels \(p\). Assuming a power-law frequency dependence of the synchrotron emission, we write
\begin{align}
\label{eq:slopeforbeta}
y(\hat n_p) = m(p)\,x(\hat n_p)\,,
\end{align}
where \(\hat n_p\) denotes the subset of native-resolution pixels contained within the super-pixel \(p\), and 
\begin{align}
y(\hat n_p) =
\begin{pmatrix}
Q_{\nu_1}(\hat n_p)\\
U_{\nu_1}(\hat n_p)
\end{pmatrix}\,,
\qquad
x(\hat n_p) =
\begin{pmatrix}
Q_{\nu_0}(\hat n_p)\\
U_{\nu_0}(\hat n_p)
\end{pmatrix}\,,
\end{align}
with the regression coefficient related to the synchrotron spectral index through
\begin{align}
m(p)=\left(\frac{\nu_1}{\nu_0}\right)^{\beta(p)}\,.
\end{align}

To estimate $m(p)$, and hence the spectral index $\beta(p)= \frac{\ln{(m(p))}}{\ln(\nu_1/\nu_0)}$, in each super-pixel, we employ the effective variance method \citep{10.1119/1.12972} and minimize the modified \(\chi^2\) statistics
\begin{align}\label{eq:chi2}
    \chi^2(p)  =  \sum_{\hat{n}_p} \frac{\left(y(\hat{n}_p)-m(p)x(\hat{n}_p)\right)^2}{\sigma_{y}^2(\hat{n}_p)+m(p)^2\sigma_{x}^2(\hat{n}_p) }\,,
\end{align}
which properly accounts for uncertainties in both $x$ and $y$ variables. The uncertainty maps \(\sigma_x(\hat n)\) and \(\sigma_y(\hat n)\) are derived from 600 NPIPE CMB, noise, and systematic realizations projected through the GNILC weights (see Figure~\ref{fig6} in Section~\ref{subR1}). Since the minimization does not admit a closed-form solution, it is performed numerically. To improve computational efficiency, we impose broad bounds on the allowed values of \(m\), corresponding to a spectral-index range of \(\beta \in [-13.5,7.4]\). These limits are sufficiently wide to ensure that the recovered spectral indices remain entirely data driven and effectively independent of any informative prior.

Reliable full-sky estimates of the spectral index are obtained for \texttt{HEALPix} \(N_{\rm side}=2\) super-pixels, corresponding to 48 independent sky regions. Attempts to perform the analysis at higher resolution \((N_{\rm side}>2)\) lead to unstable estimates in a subset of super-pixels, with best-fit values of \(m\) that become either non-positive or converge to the imposed numerical bounds. We therefore restrict our spectral-index analysis to \(N_{\rm side}=2\).

The statistical and systematic uncertainties on the recovered spectral index are estimated from Monte-Carlo simulations including synchrotron emission, thermal dust, CMB, noise, and instrumental systematics. The statistical uncertainty is taken as the dispersion of the recovered spectral index in each super-pixel, while the systematic uncertainty is estimated from the bias between the recovered and input values:
\begin{subequations}
\begin{align}
\sigma_\beta^{\rm stat}(p) &= \sqrt{\frac{1}{N_{\rm sim}-1}\sum_{i}\left(\beta_{i}(p) - \bar{\beta}(p)\right)^2}\,,\label{eq:staterr}\\
\sigma_\beta^{\rm sys}(p) &= \left\vert \bar{\beta}(p) - \beta_{\rm in}(p) \right\vert\,,\label{eq:syserr}
\end{align}
\end{subequations}
where \(\bar{\beta}(p) = \frac{1}{N_{\rm sim}} \sum_{i}\beta_{i}(p)\) is the mean recovered spectral index over the \(N_{\rm sim}\) simulations in super-pixel $p$, and \(\beta_{\rm in}\) is the input spectral-index map of the simulations.

\begin{figure}
    \centering
    \includegraphics[width=1.\linewidth]{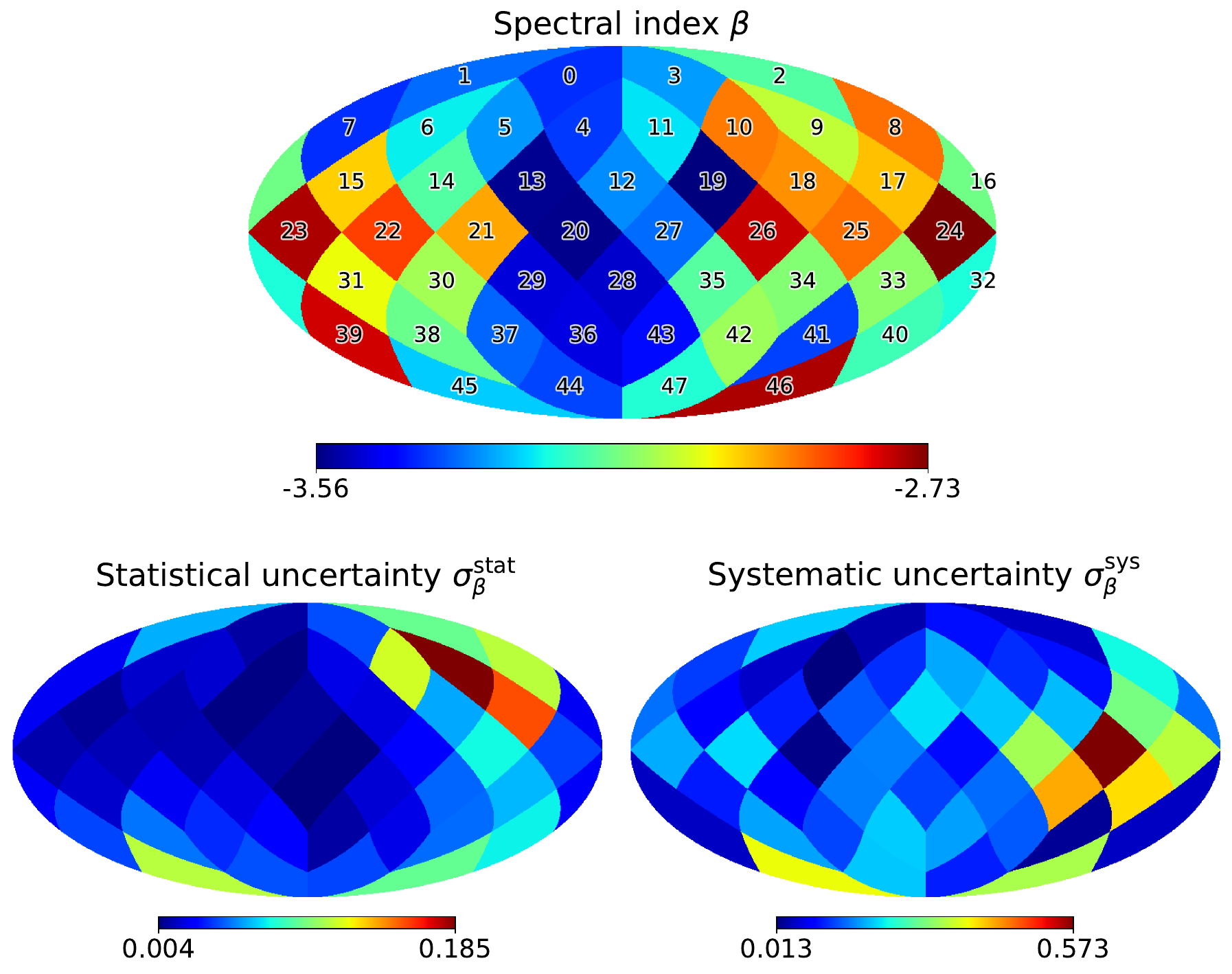}
    \caption{\emph{Top}: Full-sky map of the polarized synchrotron spectral index derived from the GNILC synchrotron polarization maps at \(30\) and \(44\)\,GHz. The values for each of the 48 \(N_{\rm side}=2\) numbered regions are listed in Table~\ref{tab_beta}. \emph{Bottom}: Corresponding maps of the statistical uncertainty (left) and systematic uncertainty (right).}
  \label{fig_beta}
\end{figure}

\begin{table}[ht]
\centering
\small
\begin{tabular}{| c | c | c | c |}
\hline
Pixel & $\beta\pm\sigma_\beta^{\rm stat}\pm\sigma_\beta^{\rm sys}$ & Pixel & $\beta\pm\sigma_\beta^{\rm stat}\pm\sigma_\beta^{\rm sys}$ \\
\hline
0 & $-3.42\pm0.01\pm0.04$ & 24 & $-2.73\pm0.04\pm0.34$ \\
1 & $-3.37\pm0.06\pm0.19$ & 25 & $-2.90\pm0.07\pm0.57$ \\
2 & $-3.19\pm0.09\pm0.05$ & 26 & $-2.78\pm0.03\pm0.32$ \\
3 & $-3.33\pm0.04\pm0.09$ & 27 & $-3.37\pm 0.004\pm0.09$ \\
4 & $-3.41\pm0.01\pm0.11$ & 28 & $-3.51\pm 0.004\pm0.12$ \\
5 & $-3.33\pm0.02\pm0.01$ & 29 & $-3.50\pm0.02\pm0.15$ \\
6 & $-3.26\pm0.02\pm0.05$ & 30 & $-3.10\pm0.02\pm0.09$ \\
7 & $-3.42\pm0.02\pm0.12$ & 31 & $-3.03\pm0.02\pm0.10$ \\
8 & $-2.90\pm0.11\pm0.22$ & 32 & $-3.24\pm0.02\pm0.05$ \\
9 & $-3.07\pm0.18\pm0.09$ & 33 & $-3.13\pm0.06\pm0.39$ \\
10 & $-2.91\pm0.11\pm0.11$ & 34 & $-3.14\pm0.04\pm0.42$ \\
11 & $-3.27\pm0.02\pm0.18$ & 35 & $-3.18\pm0.02\pm0.14$ \\
12 & $-3.34\pm0.01\pm0.21$ & 36 & $-3.49\pm0.03\pm0.20$ \\
13 & $-3.55\pm0.01\pm0.13$ & 37 & $-3.37\pm0.03\pm0.12$ \\
14 & $-3.19\pm0.01\pm0.10$ & 38 & $-3.16\pm0.05\pm0.17$ \\
15 & $-2.99\pm0.01\pm0.08$ & 39 & $-2.79\pm0.04\pm0.05$ \\
16 & $-3.16\pm0.02\pm0.15$ & 40 & $-3.20\pm0.07\pm0.05$ \\
17 & $-2.97\pm0.15\pm0.29$ & 41 & $-3.40\pm0.05\pm0.03$ \\
18 & $-2.93\pm0.06\pm0.19$ & 42 & $-3.11\pm0.02\pm0.13$ \\
19 & $-3.56\pm0.02\pm0.19$ & 43 & $-3.45\pm0.01\pm0.17$ \\
20 & $-3.55\pm0.01\pm0.15$ & 44 & $-3.40\pm0.04\pm0.19$ \\
21 & $-2.95\pm0.01\pm0.02$ & 45 & $-3.29\pm0.11\pm0.37$ \\
22 & $-2.86\pm0.01\pm0.21$ & 46 & $-2.76\pm0.09\pm0.32$ \\
23 & $-2.76\pm0.01\pm0.18$ & 47 & $-3.23\pm0.04\pm0.10$ \\
\hline
\end{tabular}
\caption{GNILC-derived polarized synchrotron spectral-index values, \(\beta\), for the 48 equal-area sky regions shown in Figure~\ref{fig_beta}, with the corresponding statistical and systematic uncertainties.}
\label{tab_beta}
\end{table}

To evaluate these uncertainties, we construct simulations based on the \texttt{PySM d1s1} model for polarized thermal dust and synchrotron emission \citep{PySM2017,PySM2025}. For the synchrotron component, however, the \texttt{PySM} \(23\)\,GHz template is scaled across the seven \textit{Planck} frequency channels assuming a power-law SED with input spectral index \(\beta_{\rm in}(p)\) given by our \(N_{\rm side}=2\) spectral-index map \(\beta(p)\) estimated from the GNILC synchrotron maps. The resulting foreground model is then combined with 200 NPIPE realizations of the CMB, noise, and instrumental systematics at each frequency.\footnote{As discussed in Appendix~\ref{apndxB}, the pixels of the Galactic centre covering $3\%$ of the simulated sky are replaced with real PR4 data pixels to compensate for the lack of signal-to-noise and complexity observed in the PySM model compared to the actual PR4 data.}

The GNILC algorithm is applied to one of these simulations to derive a nominal set of GNILC weights, using an independent NPIPE realization for the estimation of the noise covariance matrix entering the GNILC processing. The remaining 198 simulated skies are then projected through these weights to produce \(N_{\rm sim}=198\) GNILC synchrotron maps at \(30\) and \(44\)\,GHz. Applying the regression procedure described above to each pair of maps yields 198 independent spectral-index estimates \(\beta_i(p)\), from which the statistical and systematic uncertainties, \(\sigma_\beta^{\rm stat}\) and \(\sigma_\beta^{\rm sys}\) (Eqs~\ref{eq:staterr}--\ref{eq:syserr}), are computed. The uncertainty maps \(\sigma_x\) and \(\sigma_y\) entering Equation~\eqref{eq:chi2} are obtained separately by projecting 400 additional NPIPE CMB, noise, and systematic realizations through the same GNILC weights.

\begin{figure}
    \centering
    \includegraphics[width=0.7\linewidth]{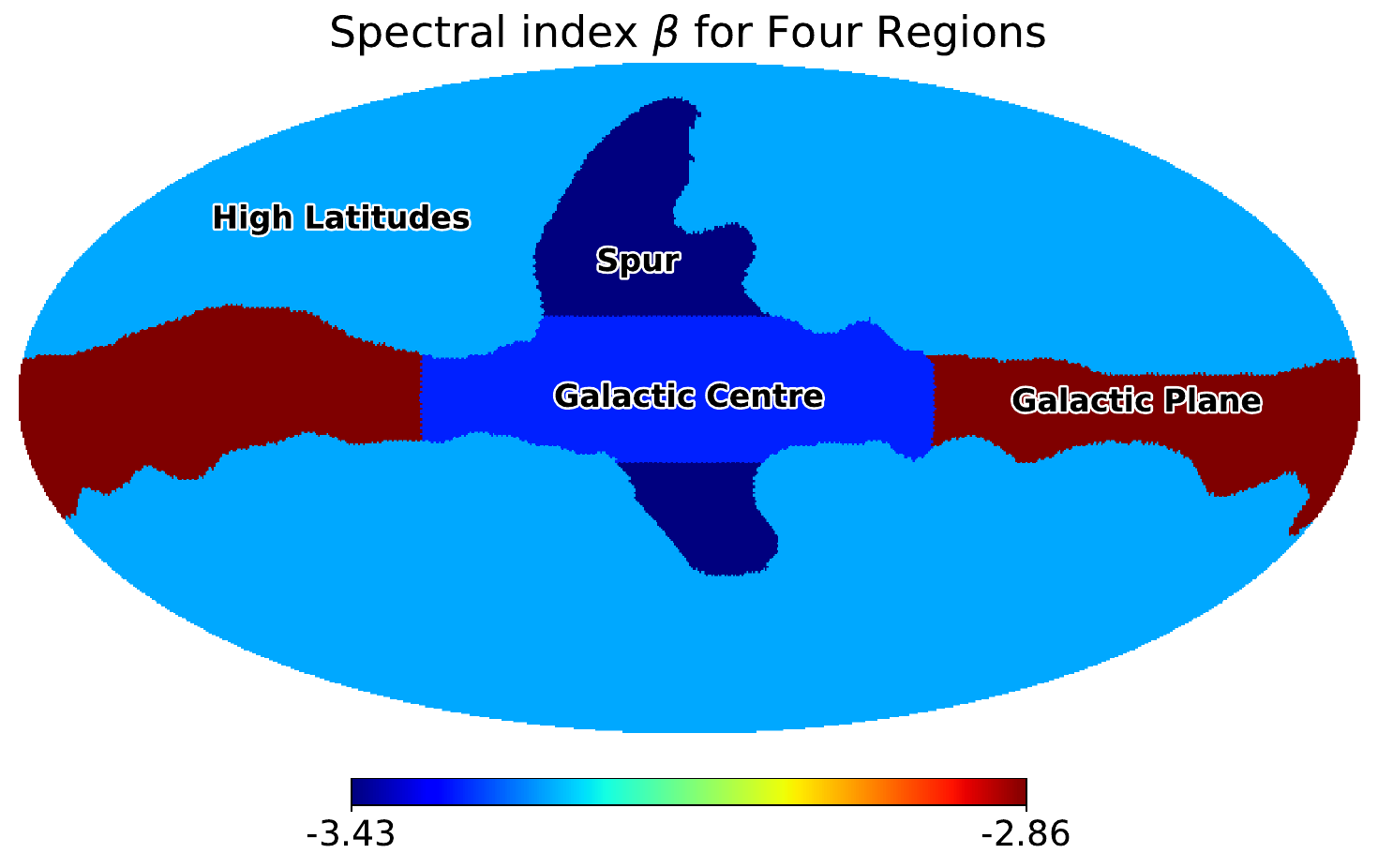}
    \caption{GNILC-derived polarized synchrotron spectral index in the four sky regions defined in \cite{refId0_BeyondPlanck_Synchrotron}: the Galactic plane, Galactic centre, spur region, and high Galactic latitudes. The corresponding spectral-index estimates are reported in Table~\ref{tab_beta_BP}.}
    \label{fig_beta_BP}
\end{figure}

The resulting full-sky spectral-index map at \(N_{\rm side}=2\), derived from the PR4 GNILC synchrotron polarization maps, is shown in Figure~\ref{fig_beta}, together with the corresponding statistical and systematic uncertainty estimates across the 48 sky regions. The recovered spectral indices span \(-3.56 \lesssim \beta \lesssim -2.73\). We calculate the inverse-total-variance-weighted sky average, using weights \(w(p)\propto [\sigma^{\rm stat}_\beta(p)^2+\sigma^{\rm sys}_\beta(p)^2]^{-1}\), and obtain \(\bar{\beta}=-3.20\pm0.01\,(\mathrm{stat})\pm0.05\,(\mathrm{sys})\).\footnote{The statistical uncertainty on the weighted mean is estimated as \(\sigma^{\rm stat}_{\bar{\beta}}=[\sum_p w(p)^2\sigma^{\rm stat}_\beta(p)^2]^{1/2}\), assuming independent statistical errors between pixels. The systematic uncertainty is conservatively estimated as \(\sigma^{\rm sys}_{\bar{\beta}}=\sum_p w(p)\sigma^{\rm sys}_\beta(p)\), assuming fully correlated systematic errors. Here, the weights are normalized such that \(\sum_p w(p)=1\).} The weighted pixel-to-pixel scatter about this mean is \(0.20\), which far exceeds the uncertainty on \(\bar\beta\), indicating genuine spatial variation of the synchrotron spectral index.

The observed spatial variations are broadly consistent with previous studies of polarized synchrotron emission. Authors of \cite{Fuskeland_2014} find a spectrum that steepens from the Galactic plane towards high Galactic latitudes, as well as a steeper index towards the Galactic centre than along the spiral arms, both of which we also observe. A similar latitude trend is reported at lower frequencies by \cite{refId0_Fuskeland_2021}, although there the flattening at low latitudes is partly attributed to Faraday depolarization. The steeper index in the Spur region is consistent with the steeper synchrotron spectra found towards radio loops by \cite{10.1093/mnras/stac2825}, and with BeyondPlanck, which finds the Spur steeper than the Galactic plane \citep{refId0_BeyondPlanck_Synchrotron}. Our sky-averaged spectral index is also in good agreement with previous large-area estimates of \(\beta \simeq -3.22 \pm 0.08\) \citep{refId0_Krachmalnicoff} and \(\beta = -3.07 \pm 0.07\) \citep{refId0_Cosmoglobe_DR1}.

As noted by \cite{planck2016-l04}, the raw \textit{Planck} polarization data alone have limited constraining power on the polarized synchrotron spectral index, leading to posterior distributions that remain broad (\(-4 \le \beta \le -1.5\)) and largely prior driven. Thanks to the improved signal-to-noise ratio of the GNILC synchrotron maps, we constrain the spectral index to the much narrower range \(-3.56 \le \beta \le -2.73\), while remaining effectively independent of any imposed prior. To our knowledge, this is the highest-resolution full-sky map of the polarized synchrotron spectral index derived solely from \textit{Planck} polarization data, without relying on informative priors on \(\beta\) or on a parametric foreground model for the GNILC synchrotron reconstruction. The numerical values of the spectral index and associated uncertainties for each of the 48 sky regions are listed in Table~\ref{tab_beta}. Overall, GNILC enables us to recover the large-scale spatial variations of the polarized synchrotron spectral index over the full sky using \textit{Planck} polarization data alone.

For comparison with previous work based on \textit{Planck} data, we also estimate the synchrotron spectral index in the four large sky regions adopted by the BeyondPlanck analysis \citep{refId0_BeyondPlanck_Synchrotron}: the Galactic plane, the Galactic centre, the spur region, and high Galactic latitudes. These regions are shown in Figure~\ref{fig_beta_BP}, and the corresponding spectral-index estimates are summarized in Table~\ref{tab_beta_BP}. In the BeyondPlanck analysis, only the Galactic plane and spur regions are constrained by the data. In the high-latitude region the signal-to-noise ratio is low, and the Galactic Centre is affected by residual instrumental systematics, so the results in both regions are driven by the informative prior \citep{refId0_BeyondPlanck_Synchrotron}.

We find good agreement between our GNILC-based estimate and the BeyondPlanck result in the Galactic Plane, which exhibits the flattest spectrum in both analyses, even though no prior is imposed on the synchrotron spectral index in our analysis. Both analyses also find steeper spectra in the Spur and high-latitude regions than in the Galactic Plane. The Galactic Centre yields \(\beta_{\rm s} = -3.34 \pm 0.004\,(\mathrm{stat}) \pm 0.17\,(\mathrm{sys})\), steeper than in the rest of the Galactic Plane, with the error budget dominated by systematics. Whereas BeyondPlanck had to draw the spectral index in this region from their prior \(\beta_{\rm s} = -3.3 \pm 0.1\) \citep{refId0_BeyondPlanck_Synchrotron}, our analysis recovers a data-driven value that is consistent with this prior and with the steepening towards the Galactic Centre reported by \cite{Fuskeland_2014}, although this region remains among those with the largest systematic uncertainty.

The largest difference between the two analyses is found in the Spur, where our estimate favours a steeper spectrum at the \(\simeq 1.8\sigma\) level. This may reflect differences in frequency coverage, since the BeyondPlanck spectral-index fit also includes the \(70\)\,GHz channel and \textit{WMAP} data, whereas our estimate is derived from the \(30\) and \(44\)\,GHz GNILC maps, as well as differences in methodology, namely a parametric Bayesian analysis with prior information versus the blind GNILC approach adopted here. Overall, the results of the two analyses are consistent, which supports the robustness of the GNILC synchrotron reconstruction and of the large-scale spectral index variations recovered from it.

\begin{table}
\centering
\small
\begin{tabular}{| c | c | c |}
\hline
Region Name  & GNILC : $ \beta \pm \sigma_\beta^{\rm stat} \pm \sigma_\beta^{\rm sys} $ & BeyondPlanck : $\beta \pm \sigma_\beta$ \\
\hline
Galactic Plane  & $-2.86 \pm 0.008 \pm 0.24$ & $-3.03 \pm 0.07$ \\
Spur            & $-3.43 \pm 0.004 \pm 0.13$ & $-3.17 \pm 0.06$ \\
Galactic Centre & $-3.34 \pm 0.004 \pm 0.17$ & $-3.30 \pm 0.10^{*}$ \\
High Latitudes  & $-3.26 \pm 0.007 \pm 0.02$ & $-3.30 \pm 0.10^{*}$ \\
\hline
\end{tabular}
\caption{Polarized synchrotron spectral index, \(\beta\), from GNILC maps in the four
BeyondPlanck sky regions shown in Figure~\ref{fig_beta_BP}, compared with the
BeyondPlanck estimates \citep{refId0_BeyondPlanck_Synchrotron}. For the blind,
prior-free GNILC estimates, the statistical and systematic uncertainties are quoted, while for the Bayesian BeyondPlanck
estimates a single uncertainty is quoted, given by the full posterior standard
deviation. Asterisks (\(^{*}\)) mark BeyondPlanck values that are driven by the adopted prior (\(\beta=-3.3\pm0.1\)) rather than constrained by the data,
namely in the High Latitudes (prior-dominated) and in the Galactic Centre (affected
by residual instrumental systematics).}
\label{tab_beta_BP}
\end{table}
 
\section{Discussion and conclusions}\label{sec:conclusions}

We have applied the Generalized Needlet Internal Linear Combination (GNILC) method to the seven polarized \textit{Planck} PR4 frequency channels between 30 and 353\,GHz, after masking and inpainting 26 bright, strongly polarized compact sources in the LFI maps. This yields full-sky, CMB-deprojected and noise-suppressed maps of diffuse polarized Galactic synchrotron emission at 30 and 44\,GHz, at a uniform angular resolution of \(34'\), together with pixel-wise uncertainty maps derived by projecting 600 NPIPE realizations of CMB, noise, and instrumental systematics through the GNILC weights. We have also validated the pipeline on NPIPE simulations, where GNILC recovers the input foreground power while suppressing CMB and noise. This is the first application of GNILC to the reconstruction of polarized synchrotron emission, previous \textit{Planck} GNILC polarization products having targeted thermal dust \citep{planck2016-l04,planck2016-l11B}. Our GNILC maps thus provide model-independent (non-parametric) templates of polarized synchrotron emission, contrasting with most other templates in the literature that rely on parametric component-separation methods \citep[e.g.][]{planck2014-a12,10.1093/mnras/stac3020,refId0_BeyondPlanck_Synchrotron}.

The GNILC reconstruction preserves the synchrotron signal on large angular scales, where the GNILC and PR4 power spectra agree, while strongly suppressing instrumental noise where the PR4 data become noise dominated: at \(\ell>100\), the noise power is reduced by more than one order of magnitude at 30\,GHz and by more than two orders of magnitude at 44\,GHz, and the pixel-wise uncertainties of the GNILC maps are on average about \(7\,\%\) of those of the PR4 maps. As a result, large-scale structures such as loops, spurs, and filaments are clearly visible in the GNILC polarized intensity maps. Cross-correlation with the \textit{Planck} PR4 CMB maps outside the Galactic plane shows that residual CMB contamination in \(E\) modes is substantially suppressed by around \(48\)\,\% in the GNILC map, while in \(B\) modes it is consistent with zero.

The GNILC maps also allow a cleaner measurement of the synchrotron \(B\)-to-\(E\) asymmetry. The cumulative \(B\)-to-\(E\) power ratio of the GNILC maps remains stable at \(\simeq 0.17\) up to \(\ell_{\rm max}=1000\), whereas the corresponding PR4 ratios increase towards unity as noise starts to dominate. In map space, we find \(R_{B/E}\simeq 0.21\) consistently over the full sky, the Galactic centre, and the spur-dominated regions, at both 30 and 44\,GHz, in agreement with \cite{Martire_2022} and lower than the values of \(0.34\)--\(0.36\) derived from earlier \textit{Planck} synchrotron products \citep{planck2014-a12,planck2016-l04}. Finally, the synchrotron \(EB\) cross-power spectrum departs from zero over the nearly full sky in the GNILC maps at both frequencies, but becomes consistent with zero once the Galactic-centre region is masked, indicating that any synchrotron \(EB\) correlation in \textit{Planck} data is concentrated in this region. This is relevant for cosmic-birefringence analyses, which commonly assume vanishing foreground \(EB\) correlations at low frequencies.

Taking advantage of the improved signal-to-noise ratio of the GNILC maps, we derived a full-sky map of the polarized synchrotron spectral index between 30 and 44\,GHz in the 48 \(N_{\rm side}=2\) regions, without imposing any prior on \(\beta\) and with statistical and systematic uncertainties estimated from end-to-end simulations propagated through the component separation. The recovered values range from \(-3.56\) to \(-2.73\), with a sky-averaged value of \(\bar\beta = -3.20 \pm 0.01\,(\mathrm{stat}) \pm 0.05\,(\mathrm{sys})\) and a pixel-to-pixel scatter of \(0.20\), indicating genuine spatial variation. The spectrum is flatter along the Galactic plane, steeper at high latitudes and in the Spur, and steeper towards the Galactic centre than along the rest of the plane, in line with previous studies \citep{Fuskeland_2014,10.1093/mnras/stac2825}. In the BeyondPlanck regions \citep{refId0_BeyondPlanck_Synchrotron}, our estimate agrees with BeyondPlanck in the Galactic plane and favours a steeper spectrum in the Spur at the \(\simeq 1.8\sigma\) level, while in the Galactic centre, where BeyondPlanck relied on its prior, we obtain a data-driven value. In contrast with previous \textit{Planck}-based analyses, which fixed or strongly constrained the spectral index \citep{planck2016-l04,refId0_BeyondPlanck_Synchrotron} or relied on informative priors and ancillary data \citep{10.1093/mnras/staa1233}, every region of our map is constrained by the \textit{Planck} data alone. The price is a coarse angular resolution of \(\approx 29^\circ\) for the spectral index map, set by the requirement of stable estimates in all regions.

Our analysis has some limitations. The short frequency lever arm between 30 and 44\,GHz available from \textit{Planck} alone constrains only an effective power-law index and cannot probe spectral curvature, and the simulations indicate a small bias of the recovered spectral index, which we include in the systematic uncertainty. The Galactic centre remains the region with the largest systematic uncertainties, and the simulation-based validation there relies on replacing the inner part of the simulated sky with PR4 data (Appendix~\ref{apndxB}), owing to the limited realism of current foreground models in the Galactic ridge.

Several extensions follow naturally from this work. Adding all \textit{WMAP} frequency channels (K, Ka, Q, V and W bands), QUIJOTE-MFI at 11--19\,GHz \citep{10.1093/mnras/stac3439,10.1093/mnras/stac3020}, C-BASS at 5\,GHz \citep{10.1093/mnras/stz2697}, and S-PASS at 2.3\,GHz \citep{refId0_Krachmalnicoff} to the \textit{Planck} channels in the GNILC pipeline should further improve the blind reconstruction of polarized synchrotron emission by exploiting the frequency coherence of the signal over a much wider range, and would allow the release of noise-suppressed GNILC polarized synchrotron templates at several frequencies spanning 2.3 to 44\,GHz. Extending the frequency leverage by more than an order of magnitude would also enable constraints on spectral curvature and higher-order moments \citep{refId0_Adak_2026}, and on the frequency dependence of the synchrotron polarization angle, at higher angular resolution than is possible with \textit{Planck} alone. This follow-up analysis is in preparation.

The GNILC polarized synchrotron data products, derived from the \textit{Planck} PR4 data, will be made publicly available at the RadioForegroundsPlus webpage\footnote{\href{https://research.iac.es/proyecto/radioforegroundsplus/pages/data-products.php}{https://research.iac.es/proyecto/radioforegroundsplus/pages/data-products.php}} upon acceptance of the paper. They comprise:
\begin{itemize}
    \item the GNILC synchrotron \(Q\) and \(U\) full-mission maps at 30 and 44\,GHz (\(N_{\rm side}=1024\), \(34'\) angular resolution), together with their pixel-wise uncertainty maps;
    \item the GNILC synchrotron \(Q\) and \(U\) half-ring maps at 30 and 44\,GHz (\(N_{\rm side}=1024\), \(34'\) angular resolution);
    \item the mask of the 26 compact sources that were inpainted in the LFI maps (\(N_{\rm side}=1024\));
    \item the GNILC synchrotron spectral-index full-sky map (\(N_{\rm side}=2\), i.e. 48 regions), together with its statistical and systematic uncertainty maps;
    \item the 600 realizations of the GNILC-projected residual CMB, noise and instrumental systematics (\(N_{\rm side}=1024\)).
\end{itemize}

\appendix 
\section{Preprocessing of polarized radio sources in the PR4 LFI maps} \label{apndxA}

Before applying GNILC, we preprocess the \textit{Planck} PR4 Low Frequency Instrument (LFI) polarization maps to reduce contamination from bright polarized compact sources and other localized structures that are not representative of diffuse Galactic synchrotron emission. Initial tests using the original PR4 maps without source inpainting revealed residual structures around several bright polarized sources in the reconstructed GNILC maps. These structures are spatially localized and distinct from the diffuse synchrotron signal, and can consequently affect its characterization. Repeating the analysis after inpainting selected sources in the LFI maps substantially improves the resulting GNILC reconstruction in the vicintiy of these sources.

\subsection{Source identification and mask construction} 

We identified polarized sources potentially affecting the GNILC reconstruction by visually inspecting the original PR4 maps and the corresponding GNILC reconstructions across all seven frequency channels between 30 and 353 GHz, with particular emphasis on the 30 GHz maps, where polarized radio sources are more prominent. Candidate sources were selected based on localized positive or negative features in the Stokes Q and U maps, as well as characteristic “butterfly” patterns in the E- and B-mode maps. Their positions were then cross-checked against the Planck Second Catalogue of Compact Sources (PCCS2, \cite{planck2014-a35}). This catalogue was constructed by detecting sources in total intensity using the Mexican Hat Wavelet 2 (MHW2, \cite{Lopez-Caniego2006}), followed by a non-blind analysis in polarization at the positions of the intensity detections. By comparing the original PR4 maps with the GNILC reconstructions, we identified a total of 25 sources exhibiting residual structures or other indications of imperfect reconstruction, which were subsequently selected for inpainting in the PR4 LFI input maps.

Starting from the PR4 point-source mask at 30 GHz, kindly provided by M. López-Caniego (priv. comm.), we retained only the mask holes corresponding to the sources selected for inpainting. The final source mask was then constructed according to the morphology of each source, using the 30 GHz maps as the main visual reference. For approximately circular sources, we enlarged the corresponding source-mask holes by smoothing their boundaries. For irregularly shaped sources, we constructed masks by thresholding the \(Q\) and \(U\) maps relative to the local background and combining the resulting regions, since a polarized source need not occupy identical pixels in the two Stokes parameters. We smoothed the mask boundaries to reduce sharp edges that could introduce unwanted features in spherical-harmonic transforms. In three cases, pairs of nearby sources have overlapping mask holes, resulting in a single masked region for each pair.

One additional object required special treatment: the supernova remnant W63, located at Galactic coordinates \((l,b)=(82.15^\circ,5.25^\circ)\). W63 is not detected in total intensity in the PCCS2 and, consequently, is also absent from its polarization detections. Although it exhibits prominent polarized emission, as observed by QUIJOTE \citep{10.1093/mnras/stac3439}, its signature in total intensity is less apparent against the unpolarized background emission in the Cygnus region. This, together with its extended nature, may explain why it is not identified by the PCCS2 compact-source detection algorithm. In our analysis, its polarized emission produces localized structures in the GNILC reconstruction that can interfere with the reconstruction of diffuse synchrotron emission in the Cygnus region. We therefore included W63 in the final source mask, defining its extent by thresholding the polarization maps and smoothing the resulting mask boundaries.

\begin{figure}
    \centering
    \includegraphics[width=0.9\linewidth]{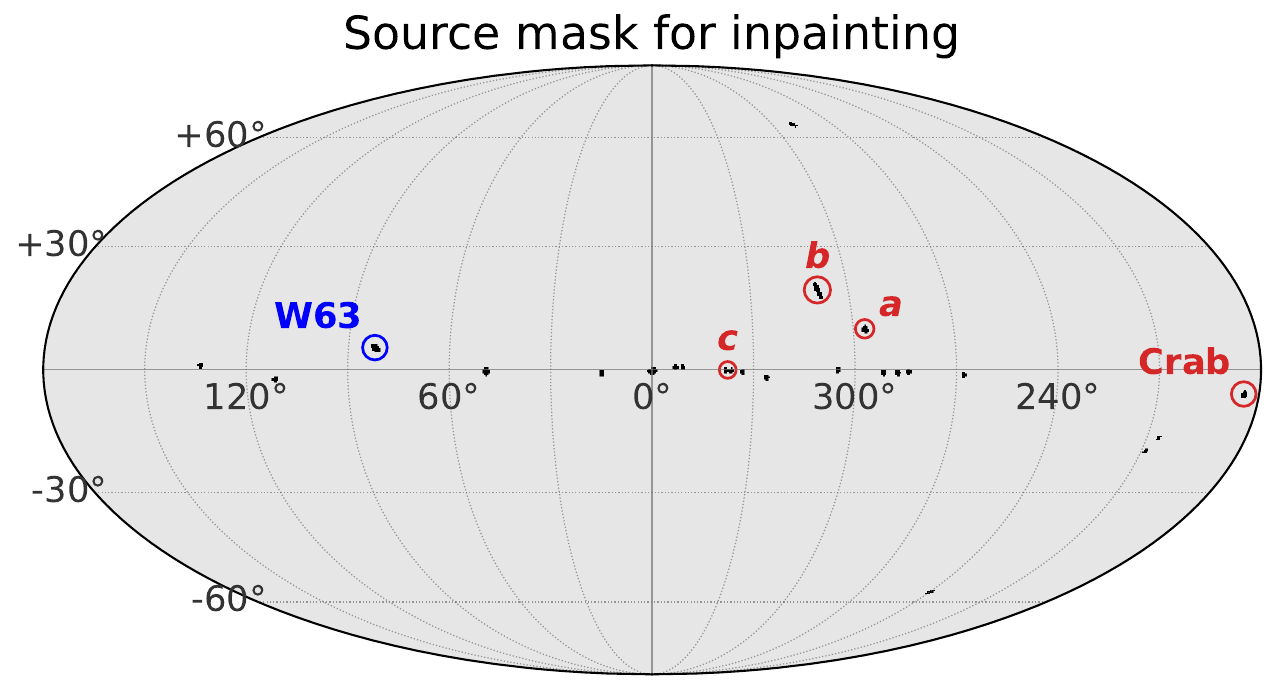}
    \caption{Mask covering the 26 polarized radio sources selected for inpainting in the PR4 LFI maps (black pixels): 25 compact sources from the PCCS2 catalogue and the supernova remnant W63. Red circles mark the Crab nebula and the pairs of sources sharing a common masked region (\(a\), \(b\) and \(c\)) \; the blue circle marks W63. All source positions are listed in Table~\ref{tab_apdxA}.}
    \label{fig2}
\end{figure}

This procedure resulted in a mask covering 26 polarized sources, including W63. The sources were inpainted in the PR4 LFI maps at \(30\), \(44\), and \(70\)\,GHz before GNILC was applied to these maps together with the original, unmodified PR4 HFI maps. The resulting mask is shown in Figure~\ref{fig2}, and the source list is provided in Table~\ref{tab_apdxA}.

\begin{table}
\small
\centering
\begin{tabular}{l|l|c|l}
\hline
PCCS2 No. & PCCS2 ID & Galactic \((\ell,b)\) & Common name\\
\hline
1 & PCCS2 030 G000.07$-$00.06 & \((0.07^\circ, -0.06^\circ)\) & Sgr A \\
50 & PCCS2 030 G015.06$-$00.70 & \((15.06^\circ, -0.70^\circ)\) & M17 \\
194 & PCCS2 030 G049.36$-$00.37 & \((49.36^\circ, -0.37^\circ)\) & W51 \\
489 & PCCS2 030 G111.74$-$02.13 & \((111.74^\circ, -2.13^\circ)\) & Cas A (3C 461) \\
587 & PCCS2 030 G133.75+01.23 & \((133.75^\circ, 1.23^\circ)\) & W3 \\
807 & PCCS2 030 G184.54$-$05.78 & \((184.54^\circ, -5.78^\circ)\) & Crab Nebula (3C 144) \\
899 & PCCS2 030 G206.52$-$16.36 & \((206.52^\circ, -16.36^\circ)\) & NGC 2024 \\
908 & PCCS2 030 G209.02$-$19.39 & \((209.02^\circ, -19.39^\circ)\) & Orion Nebula (M42) \\
1034 & PCCS2 030 G240.09$-$56.90 & \((240.09^\circ, -56.90^\circ)\) & Fornax A (NGC 1316) \\
1144 & PCCS2 030 G267.94$-$01.05 & \((267.94^\circ, -1.05^\circ)\) & RCW 38 \\
1227 & PCCS2 030 G284.30$-$00.30 & \((284.30^\circ, -0.30^\circ)\) & RCW 49 \\
1245 & PCCS2 030 G287.51$-$00.65 & \((287.51^\circ, -0.65^\circ)\) & Carina Nebula (NGC 3372) \\
1260 & PCCS2 030 G289.94+64.37 & \((289.94^\circ, 64.37^\circ)\) & 3C 273 \\
1266 & PCCS2 030 G291.54$-$00.57 & \((291.54^\circ, -0.57^\circ)\) & NGC 3603 \\
1283$^{a}$ & PCCS2 030 G295.92+10.16 & \((295.92^\circ, 10.16^\circ)\) & -- \\
1285$^{a}$ & PCCS2 030 G296.88+09.71 & \((296.88^\circ, 9.71^\circ)\) & -- \\
1334 & PCCS2 030 G305.30+00.13 & \((305.30^\circ, 0.13^\circ)\) & -- \\
1353$^{b}$ & PCCS2 030 G308.71+17.89 & \((308.71^\circ, 17.89^\circ)\) & Centaurus A (southern outer lobe) \\
1356$^{b}$ & PCCS2 030 G309.54+19.44 & \((309.54^\circ, 19.44^\circ)\) & Centaurus A (NGC 5128) \\
1422 & PCCS2 030 G326.24$-$01.74 & \((326.24^\circ, -1.74^\circ)\) & -- \\
1462 & PCCS2 030 G333.52$-$00.25 & \((333.52^\circ, -0.25^\circ)\) & -- \\
1477$^{c}$ & PCCS2 030 G336.86$-$00.04 & \((336.86^\circ, -0.04^\circ)\) & -- \\
1478$^{c}$ & PCCS2 030 G338.29+00.01 & \((338.29^\circ, 0.01^\circ)\) & -- \\
1527 & PCCS2 030 G351.29+00.69 & \((351.29^\circ, 0.69^\circ)\) & NGC 6334 \\
1538 & PCCS2 030 G353.17+00.76 & \((353.17^\circ, 0.76^\circ)\) & NGC 6357 \\
-- & -- & \((82.15^\circ, 5.25^\circ)\) & W63 (G82.2+5.3)\\
\hline
\end{tabular}
\caption{List of the 26 polarized radio sources selected for inpainting. Superscripts (\(a\), \(b\) and \(c\)) indicate sources that share a common masked region. PCCS2 identifiers are from the \(30\)\,GHz second \textit{Planck} Catalogue of Compact Sources \citep{planck2014-a35}. Common names correspond to the NASA/IPAC Extragalactic Database (NED) \citep{NED2019}, except W3, W51 and W63, which are from the Westerhout catalogue \citep{1958BAN....14..215W}; G82.2+5.3 is the designation of W63 in Green's catalogue of Galactic supernova remnants \citep{Green2019}.}
\label{tab_apdxA}
\end{table}

\subsection{Inpainting procedure}

Before inpainting, the LFI maps were brought to a common angular resolution of \(34\) arcmin FWHM and converted to Rayleigh-Jeans temperature units, \(\mu\mathrm{K}_{\mathrm{RJ}}\), consistent with the maps used to construct the original source mask. We then applied the mask to the \(Q\) and \(U\) maps at \(30\), \(44\), and \(70\)\,GHz and replaced the masked pixels using an iterative diffusive-inpainting procedure. Each Stokes parameter was inpainted independently. The masked pixels are first set to zero; at each iteration, every masked pixel is replaced by the median of its (up to eight) nearest HEALPix neighbours, using the most recent available values: those already updated in the current pass for pixels visited earlier, and those from the previous pass otherwise (Gauss--Seidel scheme). Taking the median rather than the mean makes the update less sensitive to residual bright pixels at the edge of the holes. We performed 1000 iterations, after which the relative change of the inpainted pixels between successive iterations, \(\|m^{(k)}-m^{(k-1)}\|/\|m^{(k-1)}\|\), was \(\simeq 10^{-5}\) (i.e.\ \(\simeq 10^{-3}\)\,\%), where \(m^{(k)}\) is the vector of inpainted pixel values after iteration \(k\) and \(\|\cdot\|\) is the Euclidean norm. This preprocessing step suppresses localized source contamination before component separation, preventing a small number of bright pixels from biasing the local covariance estimates derived from neighbouring pixels.

\begin{figure}
    \centering
    \includegraphics[width=\linewidth]{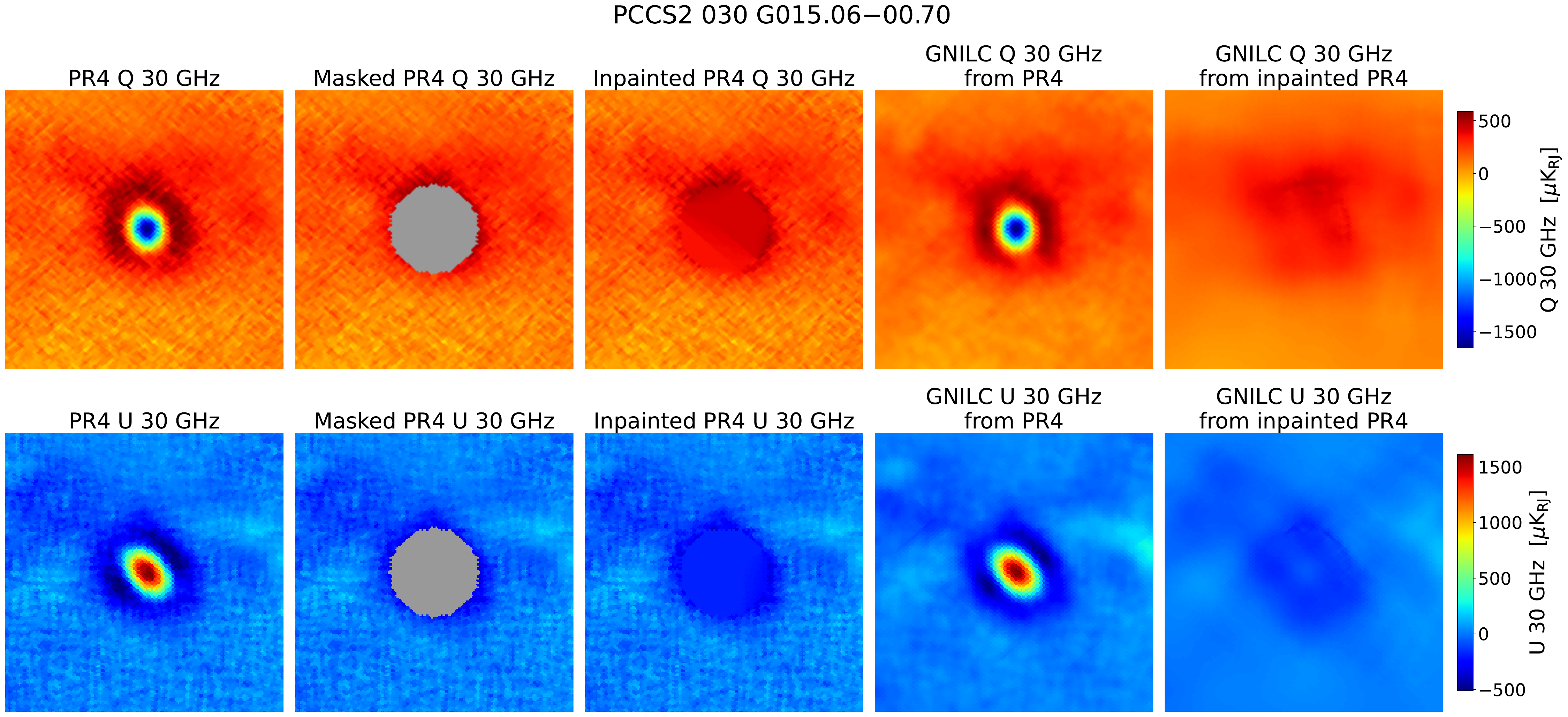}
    \caption{Source inpainting for PCCS2 030 G015.06\(-\)00.70 at \(30\)\,GHz, for Stokes \(Q\) (top row) and \(U\) (bottom row). From left to right: PR4 LFI map, the same map with the masked source region in grey, the map after inpainting, and the GNILC maps obtained from the original and from the inpainted PR4 maps. All panels in a row share the same colour scale.}
    \label{fig1and3}
\end{figure}

Figure~\ref{fig1and3} illustrates the procedure for an example source, showing the original Stokes \(Q\) and \(U\) maps, the masked region, and the maps after inpainting. The reconstructed GNILC synchrotron map from the original and inpainted PR4 data are also shown.

\subsection{Impact on the GNILC reconstruction} 

\begin{figure*}
    \centering
    \includegraphics[width=0.49\linewidth]{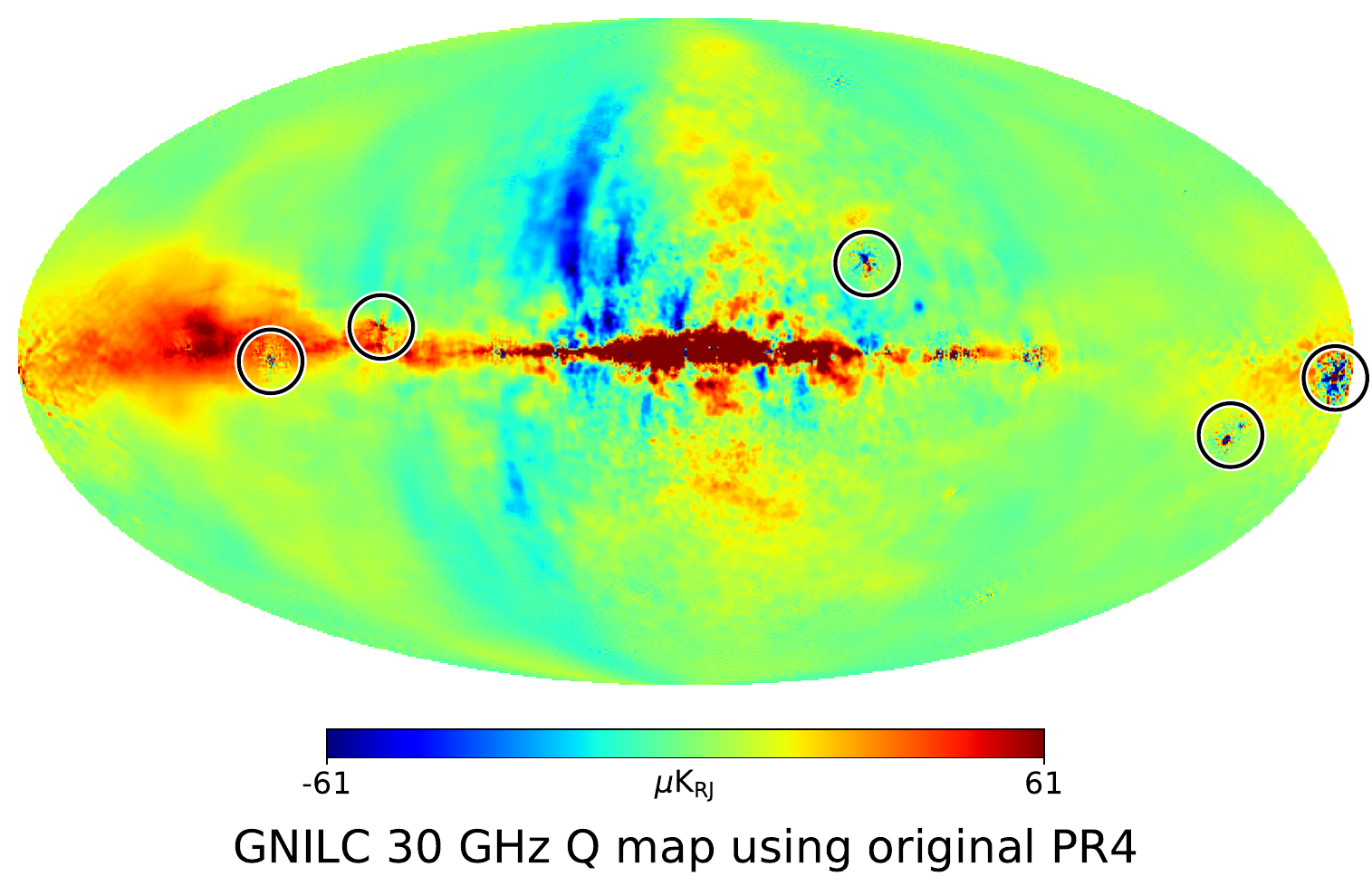}\hfill
    \includegraphics[width=0.49\linewidth]{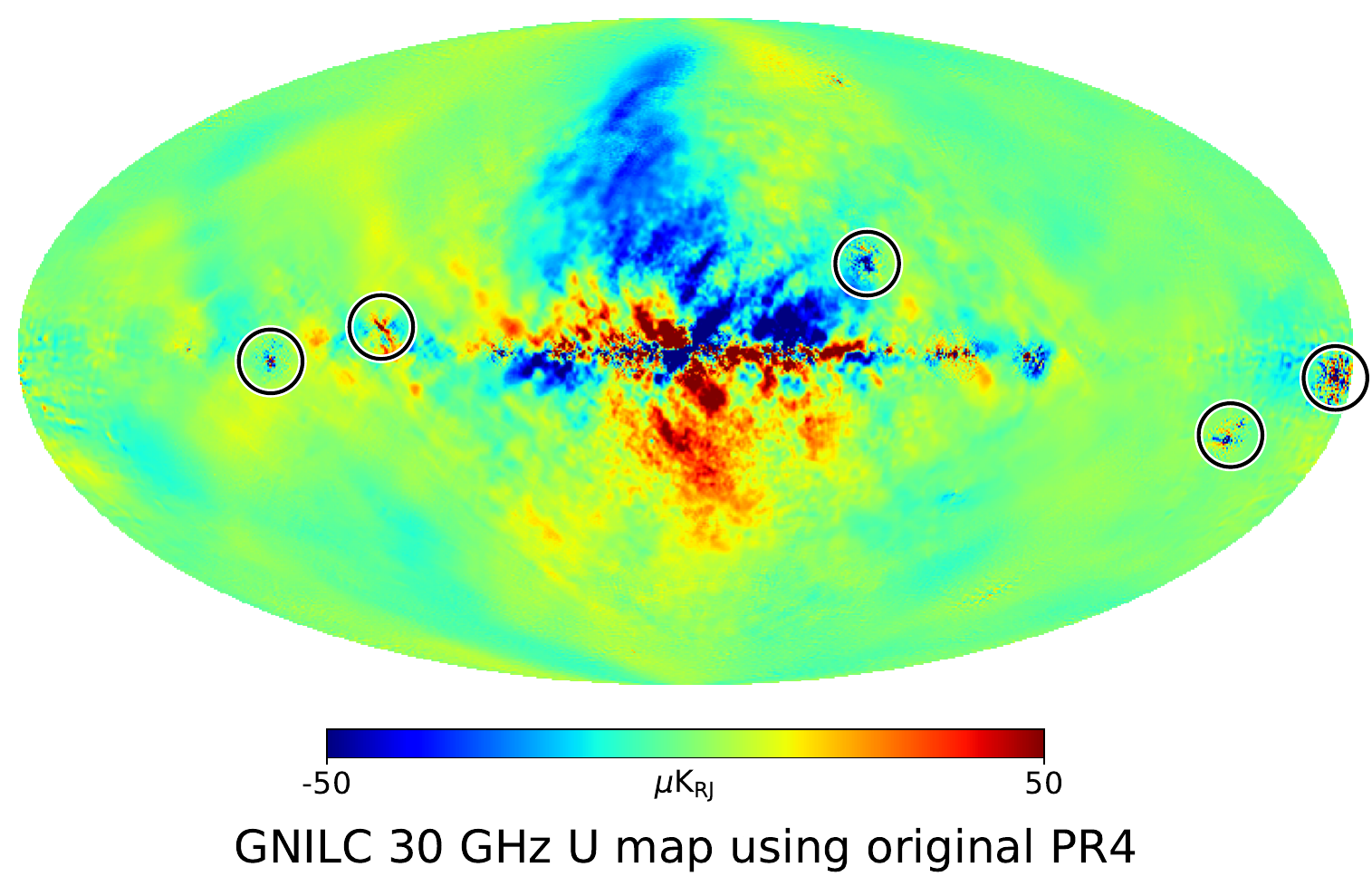}\\[2mm]
    \includegraphics[width=0.49\linewidth]{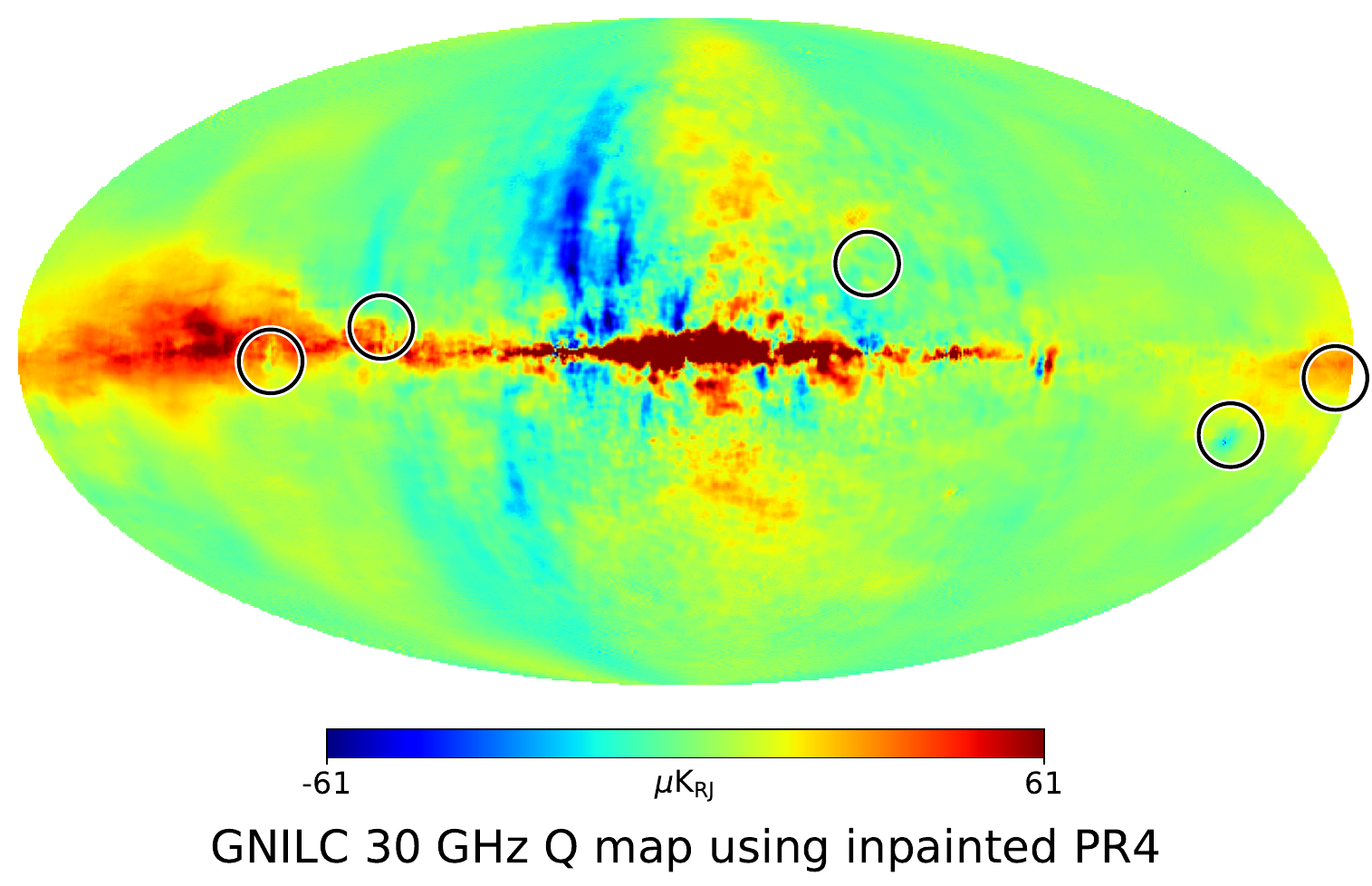}\hfill
    \includegraphics[width=0.49\linewidth]{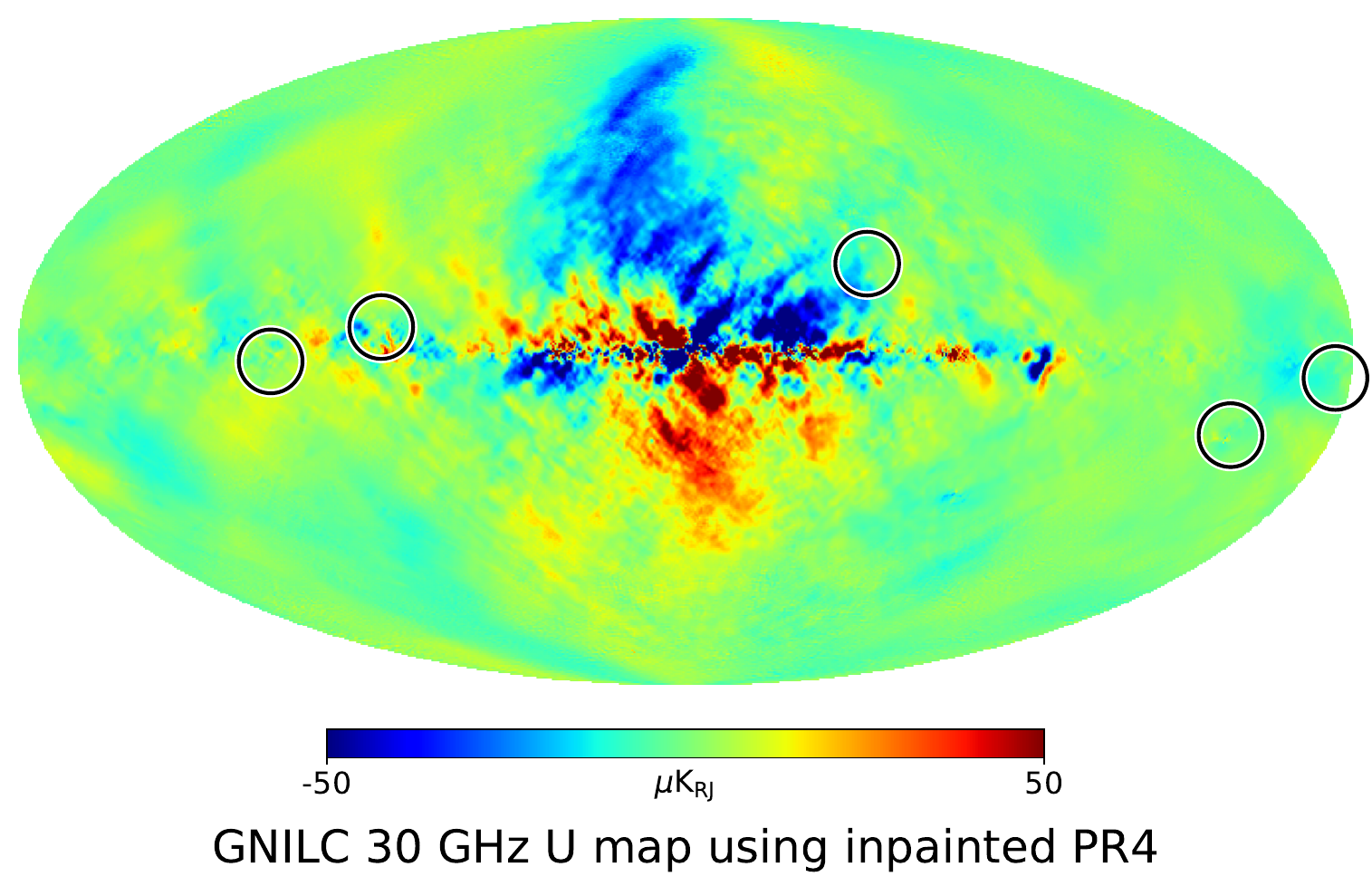}
    \caption{GNILC \(Q\) (left) and \(U\) (right) maps at \(30\)\,GHz obtained using the original PR4 frequency maps (top) and the PR4 frequency maps with the selected sources inpainted in the LFI channels (bottom), shown on the same colour scale. Circles mark five regions containing prominent polarized sources. Inpainting the LFI maps prior to running GNILC reduces localized structures that would otherwise contaminate the reconstructed diffuse synchrotron emission.
    }
\label{fig_compare_before_after_inpainting}
\end{figure*}

To assess the impact of the preprocessing, we compare GNILC reconstructions obtained from the original PR4 maps with those obtained after inpainting the selected sources in the LFI maps. Figure~\ref{fig_compare_before_after_inpainting} shows five examples of sources that produce prominent localized structures in the GNILC maps when no inpainting is applied. The upper panels show the reconstructions obtained from the original PR4 maps, while the lower panels show the corresponding results after source inpainting. The reduced source-related structures demonstrate the improvement obtained by preprocessing the LFI maps. The location of W63 is indicated by the blue circle.

The source identifications and Galactic coordinates are summarized in Table~\ref{tab_apdxA}. For reference, the catalogue identifiers are reported at \(30\)\,GHz, which was also used as the primary frequency for mask construction, particularly for sources with irregular morphologies.

\section{Validation on simulations}\label{apndxB}

We validate the GNILC pipeline using the NPIPE simulation suite \citep{planck2020-LVII},  designed to reproduce the statistical properties of the \textit{Planck} PR4 observations. The NPIPE simulations suite provides frequency-dependent realizations of the CMB and instrumental noise, together with a fixed foreground sky model. The simulated co-added maps are processed with GNILC, using the half-ring half-difference of an independent noise realization to estimate the nuisance covariance used by GNILC (Eqs.~\ref{eq:noisecov}--\ref{eq:halfdiffhr}). We then apply the resulting GNILC weights separately to the foreground, CMB, and noise components to assess foreground recovery and the suppression of unwanted contributions.

\subsection{Signal loss in the original NPIPE simulations}

The original NPIPE simulations exhibit a lower RMS in the central Galactic region than the PR4 data, with differences reaching approximately \(14\%\) in the Stokes Q and U parameters. This mismatch is likely related to limitations in the simulated foreground model, whose morphological templates are based on processed maps and frequency dependence is constructed using approximate emission laws. Because the local signal-to-noise ratio influences the noise-whitened covariance matrix used by GNILC, the mismatch affects the local identification of foreground signal modes.

\begin{figure}
    \centering
    \includegraphics[width=\linewidth]{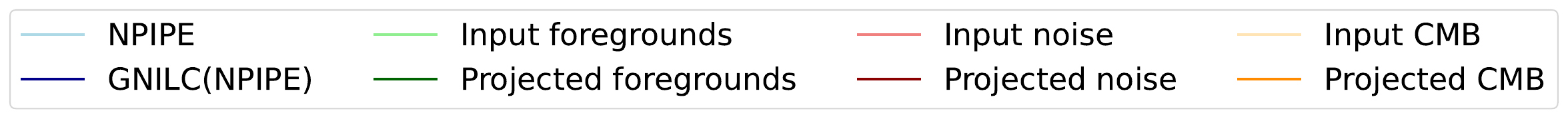}\\[2pt]
    \includegraphics[width=0.49\linewidth]{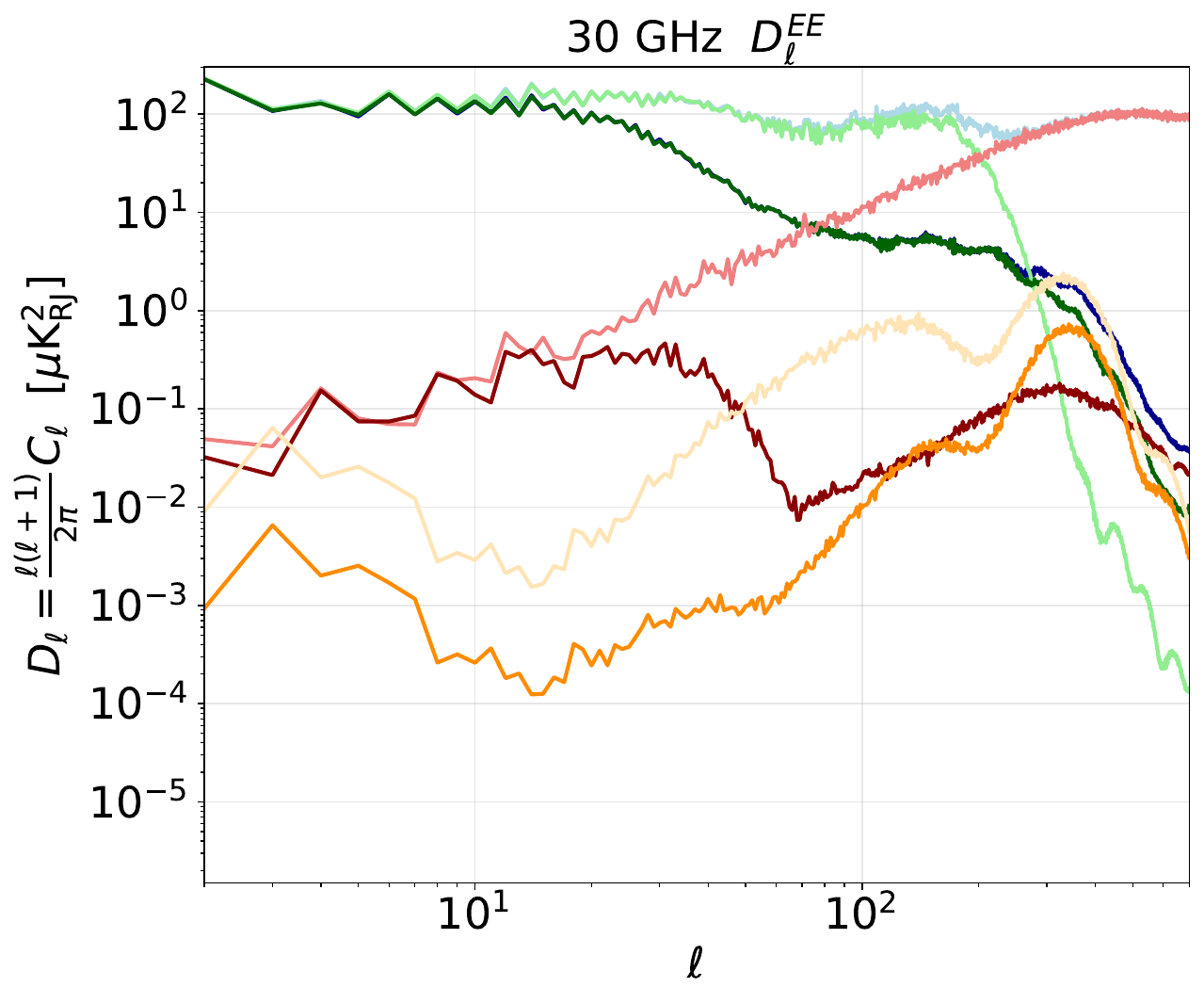}\hfill
    \includegraphics[width=0.49\linewidth]{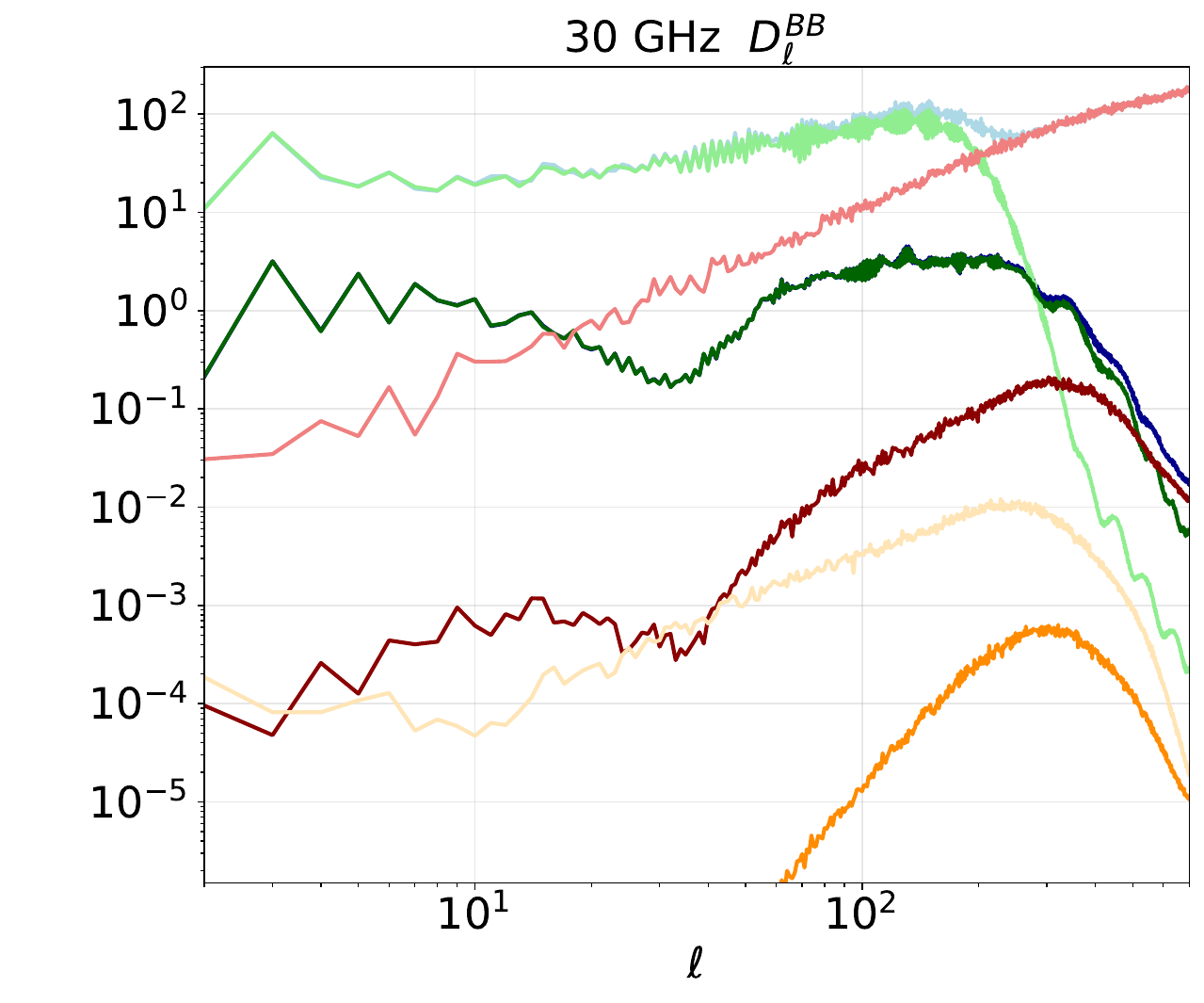}\\[4pt]
    \includegraphics[width=0.49\linewidth]{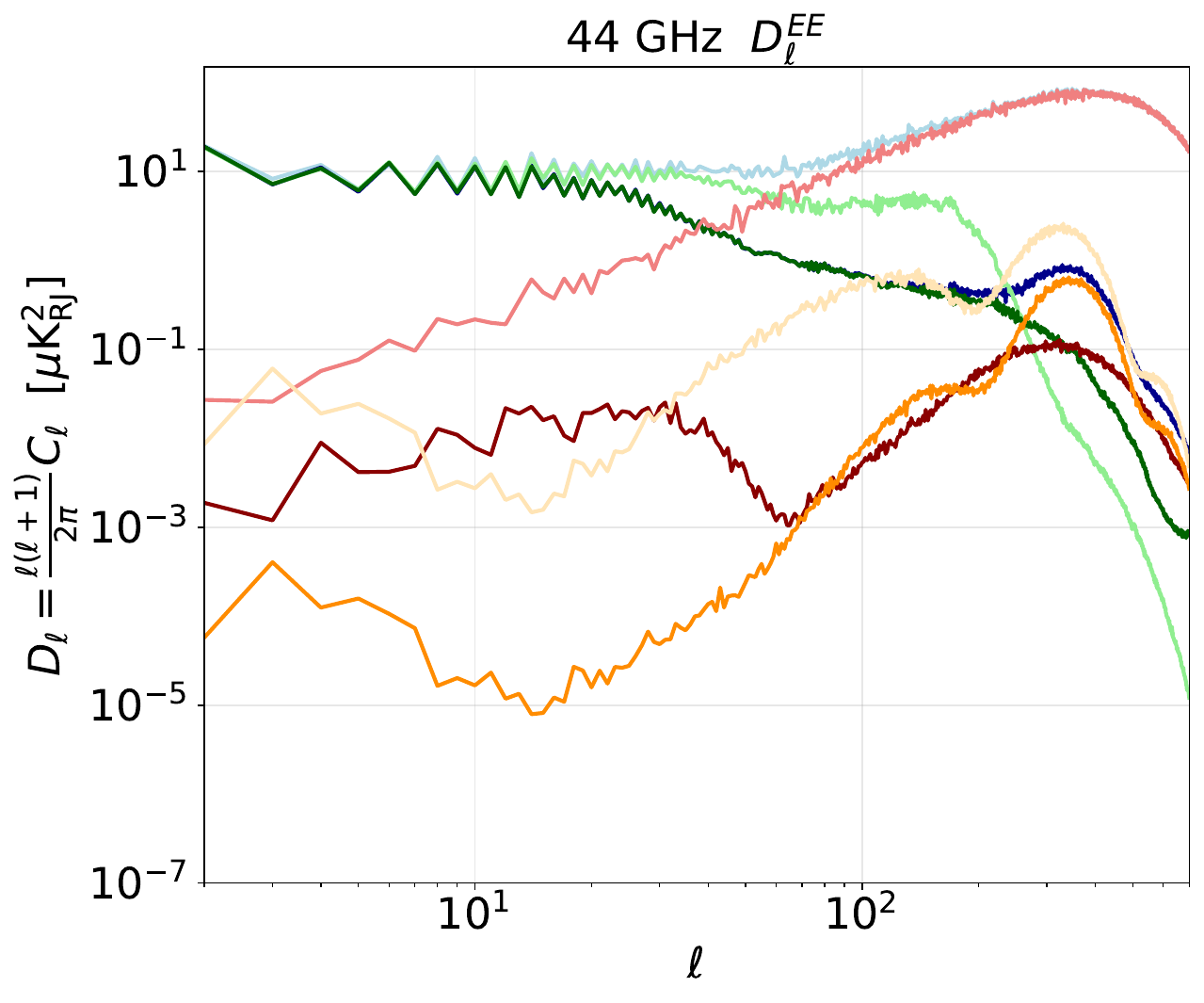}\hfill
    \includegraphics[width=0.49\linewidth]{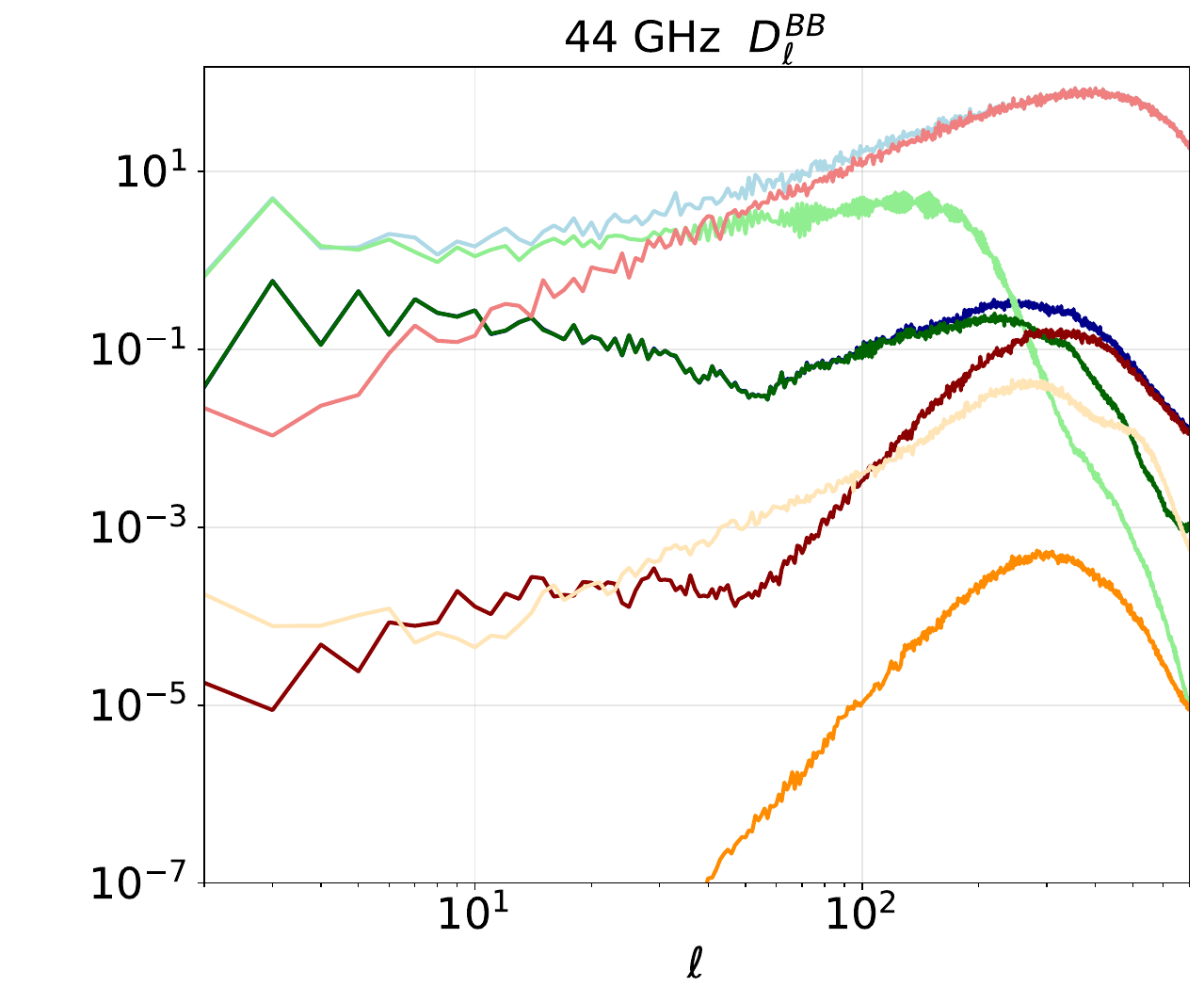}
  \caption{Angular power spectra illustrating foreground signal loss when GNILC is applied to the original NPIPE simulations. The input foreground spectrum (light green) is compared with the recovered foreground component (dark green) obtained by applying the GNILC weights to the simulated components. The discrepancy arises from the approximately 14\% lower RMS of the original NPIPE simulations at LFI frequencies in the Galactic ridge compared with the PR4 observations. This substantial mismatch limits the ability of the original simulations to provide a faithful validation of GNILC foreground recovery over the full sky.}
    \label{fig_NPIPE_NoReplacement}
\end{figure}

When applied to the original simulations, GNILC consequently underestimates the recovered foreground emission in the Galactic ridge, as illustrated in Fig.~\ref{fig_NPIPE_NoReplacement}. The recovered \(EE\) power is suppressed for \(\ell \gtrsim 10\), while the \(BB\) power is substantially underestimated across the full multipole range. This behaviour indicates that the mismatch in signal-to-noise properties can lead GNILC to assign too few degrees of freedom to the foreground signal.

We performed additional tests to determine whether residual instrumental systematics in the co-added maps or residual sky signal in the nuisance maps could explain this loss. These tests included using NPIPE residual maps in the nuisance covariance and repeating the analysis with independent white-noise realizations based on \textit{Planck} sensitivity and the PR4 and NPIPE half-ring splits. The signal loss persisted across these tests, indicating that it is primarily associated with the mismatch between the simulated and observed signal-to-noise properties in the Galactic ridge.

\subsection{Validation using simulations matched to the PR4 data}

To mitigate this mismatch, we replace approximately \(3\%\) of the sky around the Galactic centre in the simulated co-added maps and foreground model maps with the corresponding PR4 data maps at each frequency. The replacement region is defined by the \textit{Planck} GAL097 mask.\footnote{\textit{Planck} \(f_{\rm sky}=97\,\%\) Galactic mask available on the Planck Legacy Archive: \url{https://pla.esac.esa.int/pla} (\texttt{HFI\_Mask\_GalPlane-apo0\_\allowbreak 2048\_R2.00.fits}).} We tested progressively larger regions, beginning with a disc of radius \(2^\circ\) centred on {\((l,b)=(0^\circ,0^\circ)\)}, and then using the GAL099 and GAL097 masks, corresponding to approximately \(1\%\) and \(3\%\) of the sky, respectively. The GAL097 replacement yields close agreement between the number of signal dimensions identified by GNILC in the modified simulations and in the PR4 data.

\begin{figure}
    \centering
    \includegraphics[width=\linewidth]{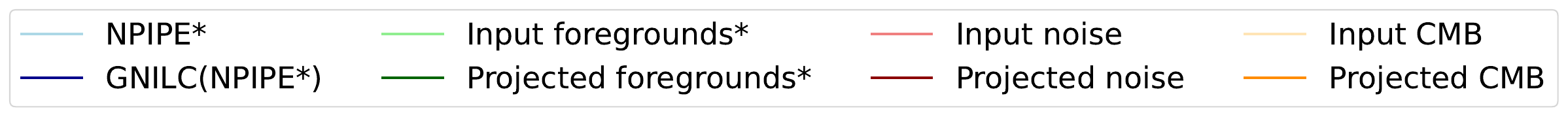}\\[2pt]
    \includegraphics[width=0.49\linewidth]{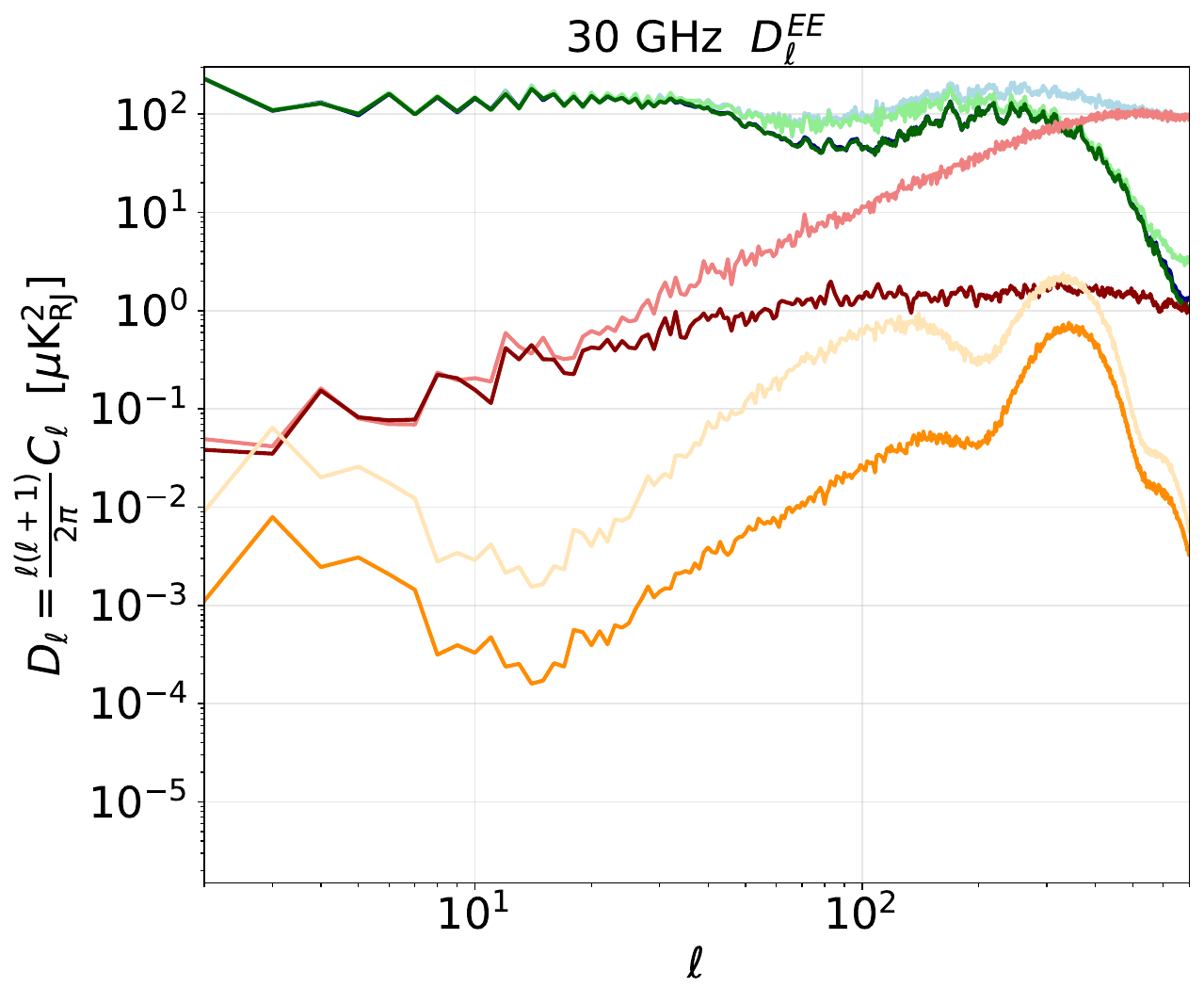}\hfill
    \includegraphics[width=0.49\linewidth]{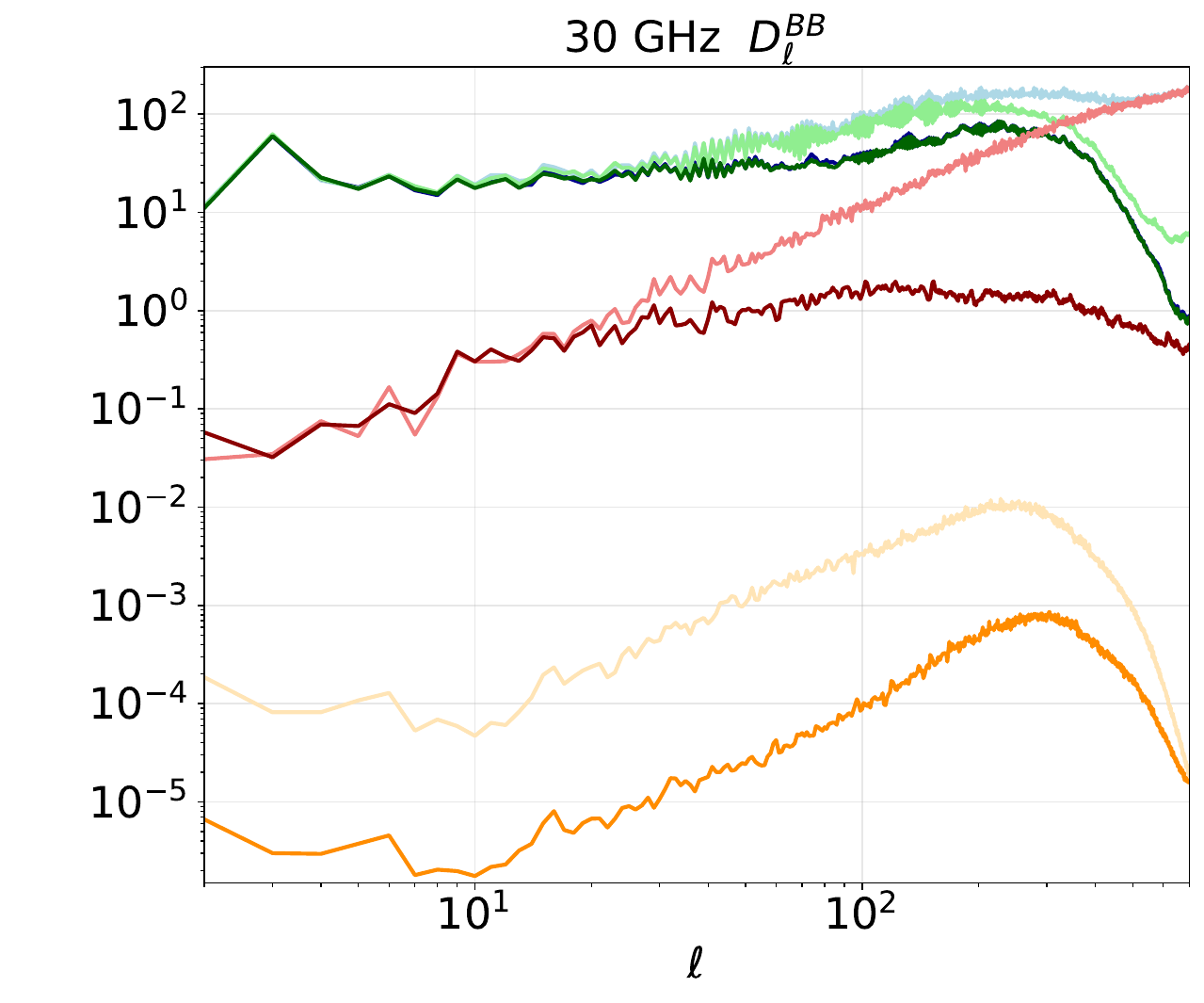}\\[4pt]
    \includegraphics[width=0.49\linewidth]{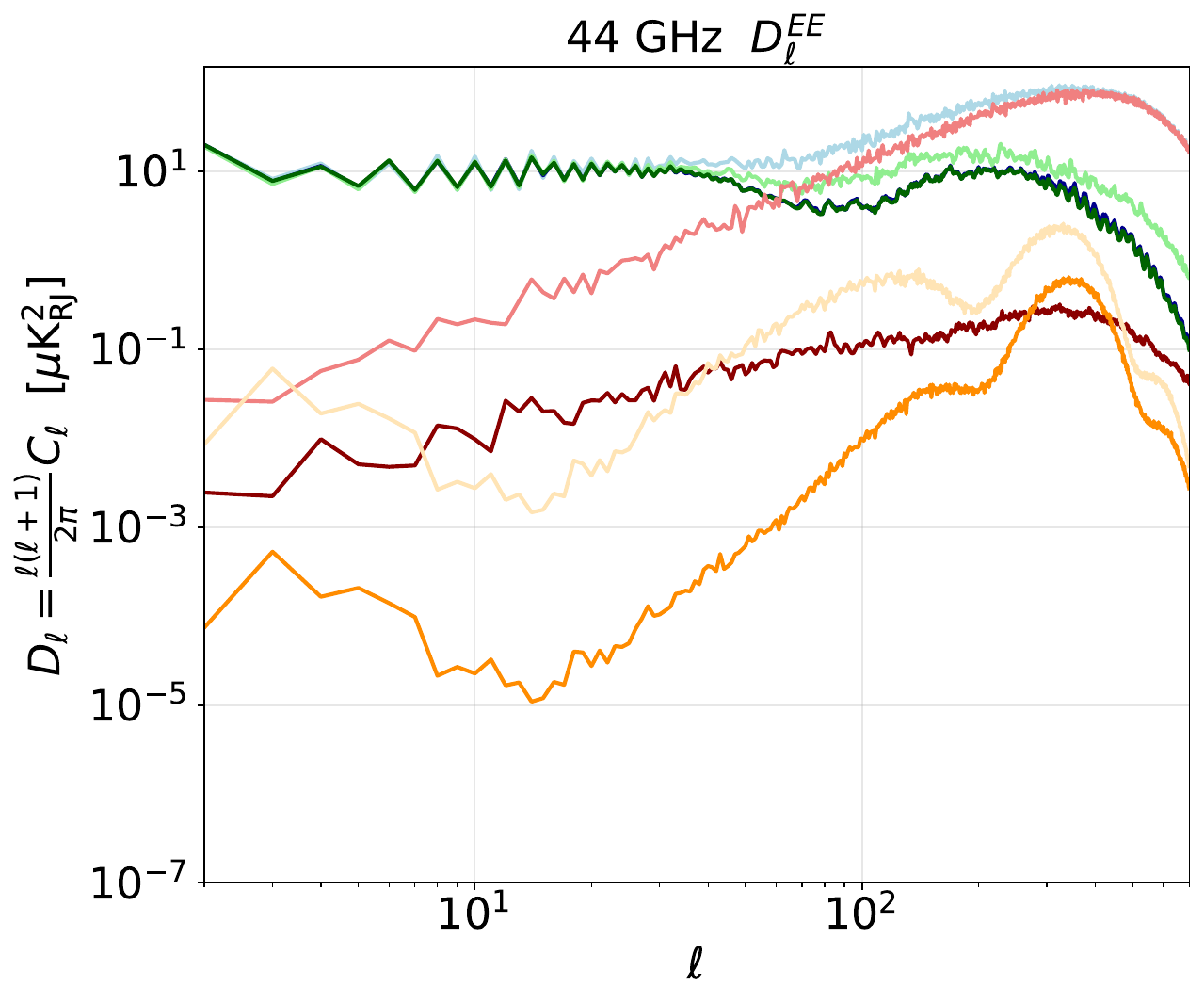}\hfill
    \includegraphics[width=0.49\linewidth]{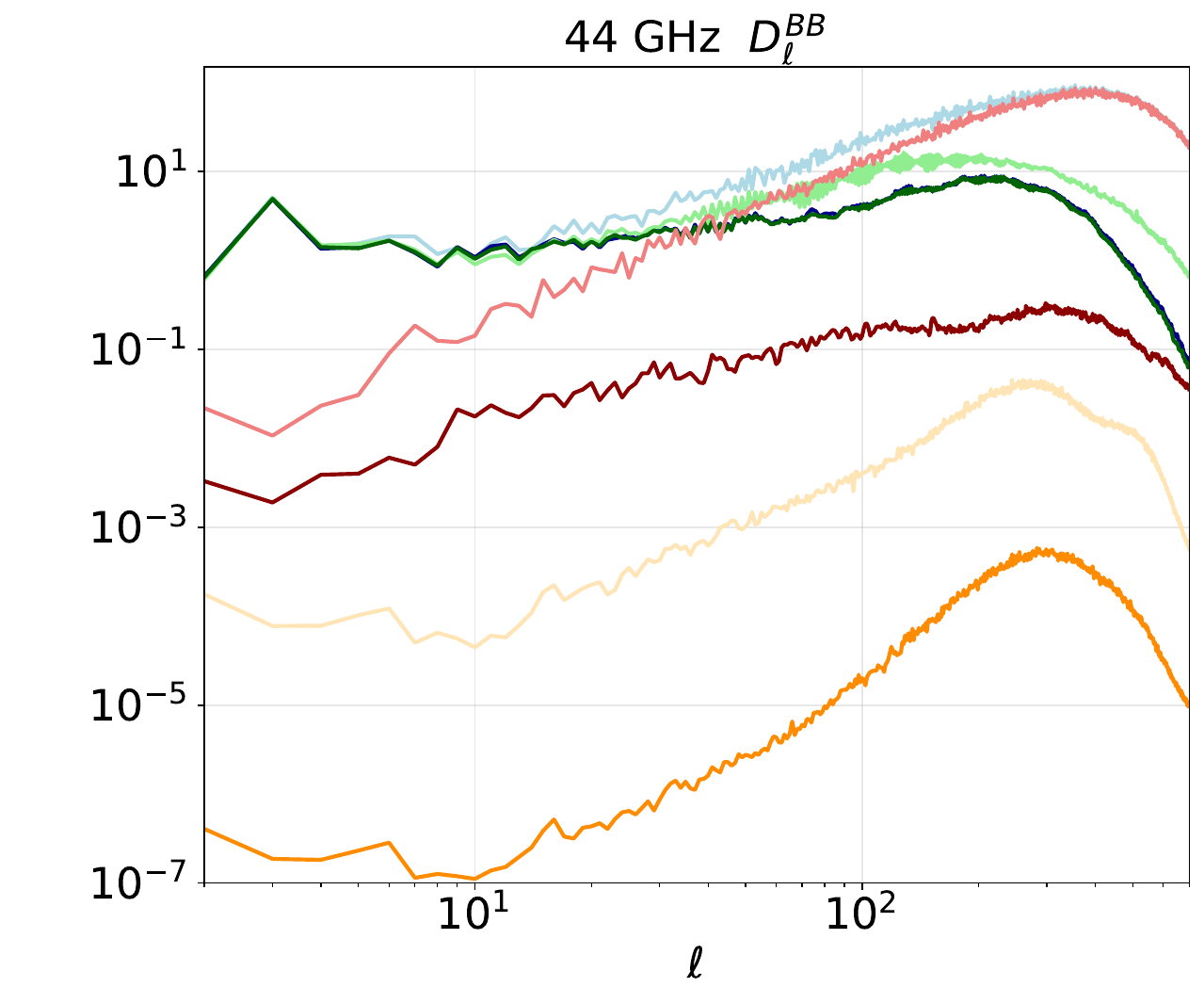}
    \caption{Angular power spectra for the modified NPIPE simulations at \(30\) and \(44\)\,GHz (NPIPE*), in which \(3\%\) of the sky around the Galactic centre is replaced with PR4 data. The GNILC reconstructions and individually projected components show that the foreground power is largely recovered, while CMB and noise contributions are significantly suppressed across the multipole range.}
    \label{fig_NPIPE_RWGal097OfPR4Data}
\end{figure}

We denote the modified simulations by an asterisk. Figure~\ref{fig_NPIPE_RWGal097OfPR4Data} compares their angular power spectra with the corresponding GNILC reconstructions at \(30\) and \(44\)\,GHz. The recovered foreground spectra closely follow the input foreground power over most of the multipole range, while the projected CMB and noise spectra are significantly suppressed across the full range of multipoles. A small residual deficit in the recovered foreground power remains at the highest multipoles.

This residual suppression may partly reflect the presence of CMB and instrumental noise in the data used for the Galactic-ridge replacement. Since the full PR4 maps are used in both the co-added simulations and the nominal foreground model maps within the replaced region, the latter also contain CMB, instrumental noise and residual systematics, and are therefore not strictly foreground-only in that region. GNILC may suppress these additional contributions along with the other noise and nuisance components, potentially contributing to the residual deficit at high multipoles.

These tests show that, once the signal-to-noise mismatch in the Galactic ridge between the NPIPE simulations and the actual PR4 observations  is mitigated, GNILC recovers the simulated foreground power over the relevant angular scales while suppressing CMB and noise contamination. The behaviour is robust across independent CMB and noise realizations, supporting the use of the GNILC pipeline for the reconstruction and uncertainty analysis presented in this work.

\acknowledgements

We thank Jos\'e Alberto Rubi\~no-Mart\'in, Unni Fuskeland, Hans Kristian Eriksen, and Jacques Delabrouille for helpful discussions through the completion of this work. We also thank the members of the RadioForegroundsPlus project and the Pan-Experiment Galactic Science group for useful feedback on our data products. We are grateful to Marcos L\'opez Caniego for providing us the masks of polarized point sources developed for \textit{Planck} PR4 data, and to Felice A. Martire for providing us the morphological masks developed in his work. This work received support from the EU Horizon RadioForegroundsPlus project HORIZON-CL4-2023-SPACE-01, with Grant Agreement number 101135036. We also acknowledge support by the Spanish Ministry of Science and Innovation (MCIN) and the Agencia Estatal de Investigación (AEI) through the project grants PID2022-139223OB-C21, PID2022-140670NA-I00, PID2025-169666NB-I00 and PID2025-173927NB-I00. The authors acknowledge financial support from the Consejería de Educación, Formación Profesional y Universidades del Gobierno de Cantabria, through the project ``Actividad estructural para el desarrollo de la investigación del Instituto de Física de Cantabria''. The Instituto de F\'isica de Cantabria (IFCA) has been accredited as Unidad de Excelencia María de Maeztu, a distinction awarded by the Spanish State Research Agency for the period 01/06/2026 - 31/05/2030. This publication is part of grant «Excelencia María de Maeztu» CEX2025-001620-M, funded by MICIU/AEI/10.13039/501100011033. We acknowledge the use of the publicly available HEALPix \citep{Gorski_2005} software package (\url{http://healpix.sourceforge.io}). Our analyses are based on observations from \textit{Planck} (\url{http://www.esa.int/Planck}), an ESA science mission with instruments and contributions directly funded by ESA Member States, NASA, and Canada.
We acknowledge the Santander Supercomputaci\'on support group at the University of Cantabria who provided access to the Altamira Supercomputer at the Instituto de F{\'\i}sica de Cantabria (IFCA, CSIC-UC), member of the Spanish Supercomputing Network, for performing our analyses. This research made use of data hosted at the National Energy Research Scientific Computing Center (NERSC), a U.S. Department of Energy Office of Science User Facility.

\section*{Tool use}

This work is based on \textit{Planck} PR4 (NPIPE) LFI and HFI frequency maps and simulations. We used \texttt{HEALPix} (\texttt{healpy}) for map manipulation and spherical-harmonic transforms, \texttt{NaMaster} for power-spectrum estimation, \texttt{PySM} for sky simulations, and \texttt{NumPy}, \texttt{SciPy}, \texttt{Astropy} and \texttt{Matplotlib} for numerical analysis and figures. Computations were performed on the Altamira supercomputer at IFCA. The methodology, analysis pipeline and scientific interpretation were developed by the authors. AI assistants (Claude, Anthropic; ChatGPT, OpenAI; Copilot, Microsoft) were used in a supporting role, mainly to cross-check existing code and calculations, to help with plotting scripts and code optimisation, to edit the text for language, and to format bibliographic entries and check references. All results were produced and verified by the authors, who take full responsibility for the content.

\bibliographystyle{JHEP.bst}
\bibliography{ref,Planck_bib}

@ARTICLE{planck2016-l04, 
author = {{\sorthelp{Planck Collaboration 2018D}}{Planck Collaboration IV}},
title = "{\textit{Planck} 2018 results. IV. Diffuse component separation}",
journal = {\aap},
archivePrefix = "arXiv",
eprint = {1807.06208},
year = 2020,
volume = 641,
pages = {A4},
doi = {10.1051/0004-6361/201833881}
}

@ARTICLE{planck2016-l11B,
author = {{\sorthelp{Planck Collaboration 2018L}}{Planck Collaboration XII}},
title = "{\textit{Planck} 2018 results. XII. Galactic astrophysics using
 polarized dust emission}",
journal = {\aap},
archivePrefix = "arXiv",
eprint = {1807.06212},
year = 2020,
volume = 641,
pages = {A12},
doi = {10.1051/0004-6361/201833885}
}

@ARTICLE{planck2014-a12,
author = {{\sorthelp{Planck Collaboration 2015J}}{Planck Collaboration X}},
title = "{\textit{Planck} 2015 results. X. Diffuse component separation:
 Foreground maps}",
journal = {\aap},
archivePrefix = "arXiv",
eprint = {1502.01588},
year = 2016,
volume = 594,
pages = {A10},
doi = {10.1051/0004-6361/201525967}
}

@ARTICLE{planck2014-a31,
author = {{\sorthelp{Planck Collaboration 2015Y}}{Planck Collaboration XXV}},
title = "{\textit{Planck} 2015 results. XXV. Diffuse, low-frequency Galactic
 foregrounds}",
journal = {\aap},
archivePrefix = "arXiv",
eprint = {1506.06660},
year = 2016,
volume = 594,
pages = {A25},
doi = {10.1051/0004-6361/201526803}
}

@ARTICLE{planck2014-a35,
author = {{\sorthelp{Planck Collaboration 2015ZA}}{Planck Collaboration XXVI}},
title = "{\textit{Planck} 2015 results. XXVI. The Second Planck Catalogue
 of Compact Sources}",
journal = {\aap},
archivePrefix = "arXiv",
eprint = {1507.02058},
year = 2016,
volume = 594,
pages = {A26},
doi = {10.1051/0004-6361/201526914}
}

@ARTICLE{planck2016-XLVIII,
author = {{\sorthelp{Planck Collaboration IntZW}}{Planck Collaboration Int.
 XLVIII}},
title = "{\textit{Planck} intermediate results. XLVIII. Disentangling Galactic
 dust emission and cosmic infrared background anisotropies}",
journal = {\aap},
archivePrefix = "arXiv",
eprint = {1605.09387},
year = 2016,
volume = 596,
pages = {A109},
doi = {10.1051/0004-6361/201629022}
}

@ARTICLE{planck2020-LVII,
author = {{\sorthelp{Planck Collaboration IntZZG}}{Planck Collaboration Int.
 LVII}},
title = "{\textit{Planck} intermediate results. LVII. NPIPE: Joint \Planck\ LFI
 and HFI data processing}",
journal = {\aap},
archivePrefix = "arXiv",
eprint = {2007.04997},
year = 2020,
volume = 643,
pages = {42},
doi = {10.1051/0004-6361/202038073},
}

@article{Martire_2022,
      author = {{Martire}, F.~A. and {Barreiro}, R.~B. and {Mart{\'\i}nez-Gonz{\'a}lez}, E.},
        title = "{Characterization of the polarized synchrotron emission from Planck and WMAP data}",
      journal = {\jcap},
         year = 2022,
        month = apr,
       volume = {2022},
       number = {4},
          eid = {003},
        pages = {003},
          doi = {10.1088/1475-7516/2022/04/003},
archivePrefix = {arXiv},
       eprint = {2110.12803},
 primaryClass = {astro-ph.CO},
       adsurl = {https://scixplorer.org/abs/2022JCAP...04..003M}
}

@article{Green2019,
  author  = {Green, D. A.},
  title   = {A revised catalogue of 294 Galactic supernova remnants},
  journal = {Journal of Astrophysics and Astronomy},
  year    = {2019},
  volume  = {40},
  number  = {4},
  pages   = {36},
  doi     = {10.1007/s12036-019-9601-6}
}

@misc{NED2019,
  author       = {{NASA/IPAC Extragalactic Database (NED)}},
  title        = {{NASA/IPAC Extragalactic Database (NED)}},
  publisher    = {IPAC},
  year         = {2019},
  doi          = {10.26132/NED1},
  howpublished = {\url{https://ned.ipac.caltech.edu}}
}

@ARTICLE{Martire_2023,
       author = {{Martire}, F.~A. and {Banday}, A.~J. and {Mart{\'\i}nez-Gonz{\'a}lez}, E. and {Barreiro}, R.~B.},
        title = "{Morphological analysis of the polarized synchrotron emission with WMAP and Planck}",
      journal = {\jcap},
         year = 2023,
        month = apr,
       volume = {2023},
       number = {4},
          eid = {049},
        pages = {049},
          doi = {10.1088/1475-7516/2023/04/049},
archivePrefix = {arXiv},
       eprint = {2301.08041},
 primaryClass = {astro-ph.CO},
       adsurl = {https://scixplorer.org/abs/2023JCAP...04..049M}
}

@article{Vansyngel2026,
    author = {Vansyngel, F. and Rubi{\~n}o-Mart{\'i}n, J. A. and de Ferra, P. and Barreiro, R. B. and others},
    title = {{QUIJOTE scientific results -- XII. Characterization of the polarized synchrotron emission at the power spectrum level in the QUIJOTE-MFI wide survey}},
    journal = {Monthly Notices of the Royal Astronomical Society},
    year = {2026},
    eprint = {2610.31469},
    archivePrefix = {arXiv},
    primaryClass = {astro-ph.CO},
    doi = {10.48550/arXiv.2610.31469},
    note = {Accepted for publication}
}

@article{Casas2026,
    author = {Casas, J. M. and Bonavera, L. and Gonz{\'a}lez-Nuevo, J. and Rubi{\~n}o-Mart{\'i}n, J. A. and G{\'e}nova-Santos, R. T. and Barreiro, R. B. and Cueli, M. M. and Crespo, D. and Fern{\'a}ndez-Fern{\'a}ndez, R. and Cano, J. A.},
    title = {{Spatial variations in polarized synchrotron emission in the QUIJOTE MFI data using neural networks}},
    journal = {Astronomy \& Astrophysics},
    volume = {713},
    pages = {A185},
    year = {2026},
    doi = {10.1051/0004-6361/202557312}
}

@ARTICLE{DiegoPalazuelos2023,
       author = {{Diego-Palazuelos}, P. and {Mart{\'\i}nez-Gonz{\'a}lez}, E. and {Vielva}, P. and {Barreiro}, R.~B. and {Tristram}, M. and {de la Hoz}, E. and {Eskilt}, J.~R. and {Minami}, Y. and {Sullivan}, R.~M. and {Banday}, A.~J. and et al.},
        title = "{Robustness of cosmic birefringence measurement against Galactic foreground emission and instrumental systematics}",
      journal = {\jcap},
         year = 2023,
        month = jan,
       volume = {2023},
       number = {1},
          eid = {044},
        pages = {044},
          doi = {10.1088/1475-7516/2023/01/044},
archivePrefix = {arXiv},
       eprint = {2210.07655},
 primaryClass = {astro-ph.CO},
       adsurl = {https://scixplorer.org/abs/2023JCAP...01..044D}
}

@article{Gorski_2005,
       author = {{G{\'o}rski}, K.~M. and {Hivon}, E. and {Banday}, A.~J. and {Wandelt}, B.~D. and {Hansen}, F.~K. and {Reinecke}, M. and {Bartelmann}, M.},
        title = "{HEALPix: A Framework for High-Resolution Discretization and Fast Analysis of Data Distributed on the Sphere}",
      journal = {\apj},
         year = 2005,
        month = apr,
       volume = {622},
       number = {2},
        pages = {759-771},
          doi = {10.1086/427976},
archivePrefix = {arXiv},
       eprint = {astro-ph/0409513},
 primaryClass = {astro-ph},
       adsurl = {https://scixplorer.org/abs/2005ApJ...622..759G}
}

@ARTICLE{1958BAN....14..215W,
       author = {{Westerhout}, G.},
        title = "{A survey of the continuous radiation from the Galactic System at a frequency of 1390 Mc/s}",
      journal = {{Bulletin of the Astronomical Institutes of the Netherlands}},
         year = 1958,
        month = dec,
       volume = {14},
        pages = {215},
       adsurl = {https://ui.adsabs.harvard.edu/abs/1958BAN....14..215W}
}

@article{PhysRevD.23.347,
  title = {Inflationary universe: A possible solution to the horizon and flatness problems},
  author = {Guth, Alan H.},
  journal = {Phys. Rev. D},
  volume = {23},
  issue = {2},
  pages = {347--356},
  numpages = {0},
  year = {1981},
  month = {Jan},
  publisher = {American Physical Society},
  doi = {10.1103/PhysRevD.23.347},
  url = {https://link.aps.org/doi/10.1103/PhysRevD.23.347}
}

@article{STAROBINSKY198099,
       author = {{Starobinsky}, A.~A.},
        title = "{A new type of isotropic cosmological models without singularity}",
      journal = {Physics Letters B},
         year = 1980,
        month = mar,
       volume = {91},
       number = {1},
        pages = {99-102},
          doi = {10.1016/0370-2693(80)90670-X},
       adsurl = {https://scixplorer.org/abs/1980PhLB...91...99S}
}

@article{10.1093/mnras/stag1432,
       author = {{Weymann-Despres}, Gilles and {Vacher}, L{\'e}o and {Jones}, Michael E. and {Taylor}, Angela C. and {Baccigalupi}, Carlo and {Banday}, A.~J. and {Grumitt}, Richard D.~P. and {Krachmalnicoff}, Nicoletta},
        title = "{Interpreting map-based E/B spectral properties of CMB foregrounds}",
      journal = {\mnras},
         year = 2026,
        month = sep,
       volume = {551},
       number = {2},
          eid = {stag1432},
        pages = {stag1432},
          doi = {10.1093/mnras/stag1432},
archivePrefix = {arXiv},
       eprint = {2603.02177},
 primaryClass = {astro-ph.CO},
       adsurl = {https://scixplorer.org/abs/2026MNRAS.551g1432W}
}

@article{10.1119/1.12972,
       author = {{Orear}, Jay},
        title = "{Least squares when both variables have uncertainties}",
      journal = {American Journal of Physics},
         year = 1982,
        month = oct,
       volume = {50},
       number = {10},
        pages = {912-916},
          doi = {10.1119/1.12972},
       adsurl = {https://scixplorer.org/abs/1982AmJPh..50..912O}
}

@article{10.1046/j.1365-8711.1998.01782.x,
       author = {{Sokoloff}, D.~D. and {Bykov}, A.~A. and {Shukurov}, A. and {Berkhuijsen}, E.~M. and {Beck}, R. and {Poezd}, A.~D.},
        title = "{Depolarization and Faraday effects in galaxies}",
      journal = {\mnras},
         year = 1998,
        month = aug,
       volume = {299},
       number = {1},
        pages = {189-206},
          doi = {10.1046/j.1365-8711.1998.01782.x},
       adsurl = {https://scixplorer.org/abs/1998MNRAS.299..189S}
}

@article{10.1093/mnras/133.1.67,
       author = {{Burn}, B.~J.},
        title = "{On the depolarization of discrete radio sources by Faraday dispersion}",
      journal = {\mnras},
         year = 1966,
        month = jan,
       volume = {133},
        pages = {67},
          doi = {10.1093/mnras/133.1.67},
       adsurl = {https://scixplorer.org/abs/1966MNRAS.133...67B}
}

@article{10.1093/mnras/sty1115,
       author = {{Kandel}, D. and {Lazarian}, A. and {Pogosyan}, D.},
        title = "{Statistical properties of Galactic CMB foregrounds: dust and synchrotron}",
      journal = {\mnras},
         year = 2018,
        month = jul,
       volume = {478},
       number = {1},
        pages = {530-540},
          doi = {10.1093/mnras/sty1115},
archivePrefix = {arXiv},
       eprint = {1711.03161},
 primaryClass = {astro-ph.GA},
       adsurl = {https://scixplorer.org/abs/2018MNRAS.478..530K}
}

@BOOK{1986rpa..book.....R,
       author = {{Rybicki}, George B. and {Lightman}, Alan P.},
        title = "{Radiative Processes in Astrophysics}",
         year = 1986,
       adsurl = {https://ui.adsabs.harvard.edu/abs/1986rpa..book.....R},
      publisher = {{Wiley} \& {Sons}}
}

@article{10.1093/mnras/278.4.925,
       author = {{Davies}, R.~D. and {Watson}, R.~A. and {Gutierrez}, C.~M.},
        title = "{Galactic synchrotron emission at high frequencies}",
      journal = {\mnras},
         year = 1996,
        month = feb,
       volume = {278},
       number = {4},
        pages = {925-939},
          doi = {10.1093/mnras/278.4.925},
       adsurl = {https://scixplorer.org/abs/1996MNRAS.278..925D}
}

@article{annurev:/content/journals/10.1146/annurev.aa.03.090165.001501,
       author = {{Ginzburg}, V.~L. and {Syrovatskii}, S.~I.},
        title = "{Cosmic Magnetobremsstrahlung (synchrotron Radiation)}",
      journal = {\araa},
         year = 1965,
        month = jan,
       volume = {3},
        pages = {297},
          doi = {10.1146/annurev.aa.03.090165.001501},
       adsurl = {https://scixplorer.org/abs/1965ARA&A...3..297G}
}

@article{LINDE1982389,
title = {A new inflationary universe scenario: A possible solution of the horizon, flatness, homogeneity, isotropy and primordial monopole problems},
journal = {Physics Letters B},
volume = {108},
number = {6},
pages = {389-393},
year = {1982},
issn = {0370-2693},
doi = {https://doi.org/10.1016/0370-2693(82)91219-9},
url = {https://www.sciencedirect.com/science/article/pii/0370269382912199},
author = {A.D. Linde}
}

@article{MUKHANOV1992203,
       author = {{Mukhanov}, V.~F. and {Feldman}, H.~A. and {Brandenberger}, R.~H.},
        title = "{Theory of cosmological perturbations}",
      journal = {\physrep},
         year = 1992,
        month = jun,
       volume = {215},
       number = {5-6},
        pages = {203-333},
          doi = {10.1016/0370-1573(92)90044-Z},
       adsurl = {https://scixplorer.org/abs/1992PhR...215..203M}
}

@article{PhysRevLett.78.2054,
       author = {{Seljak}, Uro{\v{s}} and {Zaldarriaga}, Matias},
        title = "{Signature of Gravity Waves in the Polarization of the Microwave Background}",
      journal = {\prl},
         year = 1997,
        month = mar,
       volume = {78},
       number = {11},
        pages = {2054-2057},
          doi = {10.1103/PhysRevLett.78.2054},
archivePrefix = {arXiv},
       eprint = {astro-ph/9609169},
 primaryClass = {astro-ph},
       adsurl = {https://scixplorer.org/abs/1997PhRvL..78.2054S}
}

@article{PhysRevD.55.1830,
       author = {{Zaldarriaga}, Matias and {Seljak}, Uro{\v{s}}},
        title = "{All-sky analysis of polarization in the microwave background}",
      journal = {\prd},
         year = 1997,
        month = feb,
       volume = {55},
       number = {4},
        pages = {1830-1840},
          doi = {10.1103/PhysRevD.55.1830},
archivePrefix = {arXiv},
       eprint = {astro-ph/9609170},
 primaryClass = {astro-ph},
       adsurl = {https://scixplorer.org/abs/1997PhRvD..55.1830Z}
}

@article{ refId0_Adak_2026,
       author = {{Adak}, D. and {Rubi{\~n}o-Mart{\'\i}n}, J.~A. and {G{\'e}nova-Santos}, R.~T. and {Remazeilles}, M. and {Almeida}, A. and {Aryan}, K. and {Ashdown}, M. and {Barreiro}, R.~B. and {Bose}, U. and {Cepeda-Arroita}, R. and et al.},
        title = "{QUIJOTE scientific results: XIX. New constraints on the synchrotron spectral index using a semi-blind component separation method}",
      journal = {\aap},
         year = 2026,
        month = mar,
       volume = {707},
          eid = {A282},
        pages = {A282},
          doi = {10.1051/0004-6361/202557772},
archivePrefix = {arXiv},
       eprint = {2510.17761},
 primaryClass = {astro-ph.CO},
       adsurl = {https://scixplorer.org/abs/2026A&A...707A.282A}
}

@article{ refId0_BeyondPlanck_Synchrotron,
       author = {{Svalheim}, T.~L. and {Andersen}, K.~J. and {Aurlien}, R. and {Banerji}, R. and {Bersanelli}, M. and {Bertocco}, S. and {Brilenkov}, M. and {Carbone}, M. and {Colombo}, L.~P.~L. and {Eriksen}, H.~K. and et al.},
        title = "{BEYONDPLANCK. XIV. Polarized foreground emission between 30 and 70 GHz}",
      journal = {\aap},
         year = 2023,
        month = jul,
       volume = {675},
          eid = {A14},
        pages = {A14},
          doi = {10.1051/0004-6361/202243160},
archivePrefix = {arXiv},
       eprint = {2011.08503},
 primaryClass = {astro-ph.CO},
       adsurl = {https://scixplorer.org/abs/2023A&A...675A..14S}
}

@article{Fuskeland_2014,
       author = {{Fuskeland}, U. and {Wehus}, I.~K. and {Eriksen}, H.~K. and {N{\ae}ss}, S.~K.},
        title = "{Spatial Variations in the Spectral Index of Polarized Synchrotron Emission in the 9 yr WMAP Sky Maps}",
      journal = {\apj},
         year = 2014,
        month = aug,
       volume = {790},
       number = {2},
          eid = {104},
        pages = {104},
          doi = {10.1088/0004-637X/790/2/104},
archivePrefix = {arXiv},
       eprint = {1404.5323},
 primaryClass = {astro-ph.CO},
       adsurl = {https://scixplorer.org/abs/2014ApJ...790..104F}
}

@misc{vinzl2026galacticsciencelitebirdsatellite,
       author = {{Vinzl}, S. and {Aumont}, J. and {Vacher}, L. and {G{\'e}nova-Santos}, R.~T. and {Adak}, D. and {Rizzieri}, A. and {Akamatsu}, H. and {Allys}, E. and {Anand}, A. and {Baccigalupi}, C. and et al.},
        title = "{Galactic Science with the LiteBIRD satellite: Spectral characterization of diffuse Galactic polarized emission at the angular power spectrum level}",
      journal = {arXiv e-prints},
         year = 2026,
        month = jul,
          eid = {arXiv:2607.20080},
        pages = {arXiv:2607.20080},
          doi = {10.48550/arXiv.2607.20080},
archivePrefix = {arXiv},
       eprint = {2607.20080},
 primaryClass = {astro-ph.GA},
       adsurl = {https://scixplorer.org/abs/2026arXiv260720080V}
}

@article{ refId0_Ritacco_2023,
	author = {{Ritacco, A.} and {Bizzarri, L.} and {Boulanger, F.} and {Pérault, M.} and {Aumont, J.} and {Bouchet, F.} and {Calvo, M.} and {Catalano, A.} and {Darson, D.} and {Désert, F.X.} and {Errard, J.} and {Feret, A.} and {Macías-Pérez, J.F.} and {Maffei, B.} and {Monfardini, A.} and {Montier, L.} and {Murgia, M.} and {Morfin, P.} and {Nati, F.} and {Pisano, G.} and {Ponthieu, N.} and {Puget, J. L.} and {Savorgnano, S.} and {Segret, B.} and {Schuster, K.} and {Treuttel, J.} and {Zannoni, M.}},
	title = {Polarization angle accuracy for future CMB experiments - The COSMOCal project and its prototype in the 1 mm band},
	DOI= "10.1051/epjconf/202429300044",
	url= "https://doi.org/10.1051/epjconf/202429300044",
	journal = {EPJ Web Conf.},
	year = 2024,
	volume = 293,
	pages = "00044",
}

@article{ refId0_Krachmalnicoff,
       author = {{Krachmalnicoff}, N. and {Carretti}, E. and {Baccigalupi}, C. and {Bernardi}, G. and {Brown}, S. and {Gaensler}, B.~M. and {Haverkorn}, M. and {Kesteven}, M. and {Perrotta}, F. and {Poppi}, S. and et al.},
        title = "{S-PASS view of polarized Galactic synchrotron at 2.3 GHz as a contaminant to CMB observations}",
      journal = {\aap},
         year = 2018,
        month = oct,
       volume = {618},
          eid = {A166},
        pages = {A166},
          doi = {10.1051/0004-6361/201832768},
archivePrefix = {arXiv},
       eprint = {1802.01145},
 primaryClass = {astro-ph.GA},
       adsurl = {https://scixplorer.org/abs/2018A&A...618A.166K}
}

@article{10.1093/mnras/stac1210,
       author = {{Harper}, S.~E. and {Dickinson}, C. and {Barr}, A. and {Cepeda-Arroita}, R. and {Grumitt}, R.~D.~P. and {Heilgendorff}, H.~M. and {Jew}, L. and {Jonas}, J.~L. and {Jones}, M.~E. and {Leahy}, J.~P. and et al.},
        title = "{The C-Band All-Sky Survey (C-BASS): template fitting of diffuse galactic microwave emission in the northern sky}",
      journal = {\mnras},
         year = 2022,
        month = jul,
       volume = {513},
       number = {4},
        pages = {5900-5919},
          doi = {10.1093/mnras/stac1210},
archivePrefix = {arXiv},
       eprint = {2202.10411},
 primaryClass = {astro-ph.GA},
       adsurl = {https://scixplorer.org/abs/2022MNRAS.513.5900H}
}

@article{10.1093/mnras/stac3020,
       author = {{de la Hoz}, E. and {Barreiro}, R.~B. and {Vielva}, P. and {Mart{\'\i}nez-Gonz{\'a}lez}, E. and {Rubi{\~n}o-Mart{\'\i}n}, J.~A. and {Casaponsa}, B. and {Guidi}, F. and {Ashdown}, M. and {G{\'e}nova-Santos}, R.~T. and {Artal}, E. and et al.},
        title = "{QUIJOTE scientific results - VIII. Diffuse polarized foregrounds from component separation with QUIJOTE-MFI}",
      journal = {\mnras},
         year = 2023,
        month = mar,
       volume = {519},
       number = {3},
        pages = {3504-3525},
          doi = {10.1093/mnras/stac3020},
archivePrefix = {arXiv},
       eprint = {2301.05117},
 primaryClass = {astro-ph.CO},
       adsurl = {https://scixplorer.org/abs/2023MNRAS.519.3504D}
}

@article{ refId0_Fuskeland_2021,
       author = {{Fuskeland}, U. and {Andersen}, K.~J. and {Aurlien}, R. and {Banerji}, R. and {Brilenkov}, M. and {Eriksen}, H.~K. and {Galloway}, M. and {Gjerl{\o}w}, E. and {N{\ae}ss}, S.~K. and {Svalheim}, T.~L. and et al.},
        title = "{Constraints on the spectral index of polarized synchrotron emission from WMAP and Faraday-corrected S-PASS data}",
      journal = {\aap},
         year = 2021,
        month = feb,
       volume = {646},
          eid = {A69},
        pages = {A69},
          doi = {10.1051/0004-6361/202037629},
archivePrefix = {arXiv},
       eprint = {1909.05923},
 primaryClass = {astro-ph.CO},
       adsurl = {https://scixplorer.org/abs/2021A&A...646A..69F}
}

@article{Kogut_2007,
       author = {{Kogut}, A. and {Dunkley}, J. and {Bennett}, C.~L. and {Dor{\'e}}, O. and {Gold}, B. and {Halpern}, M. and {Hinshaw}, G. and {Jarosik}, N. and {Komatsu}, E. and {Nolta}, M.~R. and et al.},
        title = "{Three-Year Wilkinson Microwave Anisotropy Probe (WMAP) Observations: Foreground Polarization}",
      journal = {\apj},
         year = 2007,
        month = aug,
       volume = {665},
       number = {1},
        pages = {355-362},
          doi = {10.1086/519754},
archivePrefix = {arXiv},
       eprint = {0704.3991},
 primaryClass = {astro-ph},
       adsurl = {https://scixplorer.org/abs/2007ApJ...665..355K}
}

@ARTICLE{Komatsu2022,
       author = {{Komatsu}, Eiichiro},
        title = "{New physics from the polarized light of the cosmic microwave background}",
      journal = {Nature Reviews Physics},
         year = 2022,
        month = jul,
       volume = {4},
       number = {7},
        pages = {452-469},
          doi = {10.1038/s42254-022-00452-4},
archivePrefix = {arXiv},
       eprint = {2202.13919},
 primaryClass = {astro-ph.CO},
       adsurl = {https://ui.adsabs.harvard.edu/abs/2022NatRP...4..452K}
}

@article{10.1093/ptep/ptaa130,
        author = {{Minami}, Yuto and {Komatsu}, Eiichiro},
        title = "{Simultaneous determination of the cosmic birefringence and miscalibrated polarization angles II: Including cross-frequency spectra}",
      journal = {Progress of Theoretical and Experimental Physics},
         year = 2020,
        month = oct,
       volume = {2020},
       number = {10},
          eid = {103E02},
        pages = {103E02},
          doi = {10.1093/ptep/ptaa130},
archivePrefix = {arXiv},
       eprint = {2006.15982},
 primaryClass = {astro-ph.CO},
       adsurl = {https://scixplorer.org/abs/2020PTEP.2020j3E02M}
}

@ARTICLE{PR3_Minami2020,
       author = {{Minami}, Yuto and {Komatsu}, Eiichiro},
        title = "{New Extraction of the Cosmic Birefringence from the Planck 2018 Polarization Data}",
      journal = {\prl},
         year = 2020,
        month = nov,
       volume = {125},
       number = {22},
          eid = {221301},
        pages = {221301},
          doi = {10.1103/PhysRevLett.125.221301},
archivePrefix = {arXiv},
       eprint = {2011.11254},
 primaryClass = {astro-ph.CO},
       adsurl = {https://ui.adsabs.harvard.edu/abs/2020PhRvL.125v1301M}
}

@ARTICLE{Diego-Palazuelos2022,
       author = {{Diego-Palazuelos}, P. and {Eskilt}, J.~R. and {Minami}, Y. and {Tristram}, M. and {Sullivan}, R.~M. and {Banday}, A.~J. and {Barreiro}, R.~B. and {Eriksen}, H.~K. and {G{\'o}rski}, K.~M. and {Keskitalo}, R. and {Komatsu}, E. and {Mart{\'\i}nez-Gonz{\'a}lez}, E. and {Scott}, D. and {Vielva}, P. and {Wehus}, I.~K.},
        title = "{Cosmic Birefringence from the Planck Data Release 4}",
      journal = {\prl},
         year = 2022,
        month = mar,
       volume = {128},
       number = {9},
          eid = {091302},
        pages = {091302},
          doi = {10.1103/PhysRevLett.128.091302},
archivePrefix = {arXiv},
       eprint = {2201.07682},
 primaryClass = {astro-ph.CO},
       adsurl = {https://ui.adsabs.harvard.edu/abs/2022PhRvL.128i1302D}
}

@ARTICLE{Eskilt2022b,
       author = {{Eskilt}, Johannes R. and {Komatsu}, Eiichiro},
        title = "{Improved constraints on cosmic birefringence from the WMAP and Planck cosmic microwave background polarization data}",
      journal = {\prd},
         year = 2022,
        month = sep,
       volume = {106},
       number = {6},
          eid = {063503},
        pages = {063503},
          doi = {10.1103/PhysRevD.106.063503},
archivePrefix = {arXiv},
       eprint = {2205.13962},
 primaryClass = {astro-ph.CO},
       adsurl = {https://ui.adsabs.harvard.edu/abs/2022PhRvD.106f3503E}
}

@ARTICLE{Eskilt2023,
       author = {{Eskilt}, J.~R. and {Watts}, D.~J. and {Aurlien}, R. and {Basyrov}, A. and {Bersanelli}, M. and {Brilenkov}, M. and {Colombo}, L.~P.~L. and {Eriksen}, H.~K. and {Fornazier}, K.~S.~F. and {Franceschet}, C. and {Fuskeland}, U. and {Galloway}, M. and {Gjerl{\o}w}, E. and {Hensley}, B. and {Hergt}, L.~T. and {Herman}, D. and {Ihle}, H.~T. and {Lee}, K. and {Lunde}, J.~G.~S. and {Nerval}, S.~K. and {Paradiso}, S. and {Patel}, S.~K. and {Rahman}, F. and {Regnier}, M. and {San}, M. and {Sanyal}, S. and {Stutzer}, N.-O. and {Thommesen}, H. and {Verma}, A. and {Wehus}, I.~K. and {Zhou}, Y.},
        title = "{COSMOGLOBE DR1 results. II. Constraints on isotropic cosmic birefringence from reprocessed WMAP and Planck LFI data}",
      journal = {\aap},
         year = 2023,
        month = nov,
       volume = {679},
          eid = {A144},
        pages = {A144},
          doi = {10.1051/0004-6361/202346829},
archivePrefix = {arXiv},
       eprint = {2305.02268},
 primaryClass = {astro-ph.CO},
       adsurl = {https://ui.adsabs.harvard.edu/abs/2023A&A...679A.144E}
}

@ARTICLE{Remazeilles2016,
       author = {{Remazeilles}, M. and {Dickinson}, C. and {Eriksen}, H.~K.~K. and {Wehus}, I.~K.},
        title = "{Sensitivity and foreground modelling for large-scale cosmic microwave background B-mode polarization satellite missions}",
      journal = {\mnras},
         year = 2016,
        month = may,
       volume = {458},
       number = {2},
        pages = {2032-2050},
          doi = {10.1093/mnras/stw441},
archivePrefix = {arXiv},
       eprint = {1509.04714},
 primaryClass = {astro-ph.CO},
       adsurl = {https://scixplorer.org/abs/2016MNRAS.458.2032R}
}

@ARTICLE{Remazeilles2025,
       author = {{Remazeilles}, Mathieu},
        title = "{Field-level constraints on cosmic birefringence from hybrid ILC maps combining E- and B-mode channels}",
      journal = {\jcap},
         year = 2025,
        month = dec,
       volume = {2025},
       number = {12},
          eid = {013},
        pages = {013},
          doi = {10.1088/1475-7516/2025/12/013},
archivePrefix = {arXiv},
       eprint = {2507.22109},
 primaryClass = {astro-ph.CO},
       adsurl = {https://ui.adsabs.harvard.edu/abs/2025JCAP...12..013R}
}

@ARTICLE{Diego-Palazuelos2025,
       author = {{Diego-Palazuelos}, P. and {Komatsu}, E.},
        title = "{Cosmic Birefringence from the Atacama Cosmology Telescope Data Release 6}",
      journal = {arXiv e-prints},
         year = 2025,
        month = sep,
          eid = {arXiv:2509.13654},
        pages = {arXiv:2509.13654},
          doi = {10.48550/arXiv.2509.13654},
archivePrefix = {arXiv},
       eprint = {2509.13654},
 primaryClass = {astro-ph.CO},
       adsurl = {https://ui.adsabs.harvard.edu/abs/2025arXiv250913654D}
}

@ARTICLE{Eskilt2026,
       author = {{Eskilt}, Johannes R.},
        title = "{Cosmic birefringence from a joint analysis of ACT and Planck}",
      journal = {\prd},
         year = 2026,
        month = aug,
       volume = {114},
       number = {4},
          eid = {043553},
        pages = {043553},
          doi = {10.1103/hcsm-39qw},
archivePrefix = {arXiv},
       eprint = {2608.06480},
 primaryClass = {astro-ph.CO},
       adsurl = {https://ui.adsabs.harvard.edu/abs/2026PhRvD.114d3553E}
}

@article{doi:10.1139/cjp-2012-0401,
       author = {{Pogosian}, Levon and {Vachaspati}, Tanmay and {Yadav}, Amit},
        title = "{Primordial magnetism in CMB B modes1}",
      journal = {Canadian Journal of Physics},
         year = 2013,
        month = jun,
       volume = {91},
       number = {6},
        pages = {451-454},
          doi = {10.1139/cjp-2012-0401},
archivePrefix = {arXiv},
       eprint = {1210.0308},
 primaryClass = {astro-ph.CO},
       adsurl = {https://scixplorer.org/abs/2013CaJPh..91..451P}
}

@article{PhysRevD.55.7368,
       author = {{Kamionkowski}, Marc and {Kosowsky}, Arthur and {Stebbins}, Albert},
        title = "{Statistics of cosmic microwave background polarization}",
      journal = {\prd},
         year = 1997,
        month = jun,
       volume = {55},
       number = {12},
        pages = {7368-7388},
          doi = {10.1103/PhysRevD.55.7368},
archivePrefix = {arXiv},
       eprint = {astro-ph/9611125},
 primaryClass = {astro-ph},
       adsurl = {https://scixplorer.org/abs/1997PhRvD..55.7368K}
}

@ARTICLE{4703509,
       author = {{Cardoso}, Jean-Fran{\c{c}}ois and {Le Jeune}, Maude and {Delabrouille}, Jacques and {Betoule}, Marc and {Patanchon}, Guillaume},
        title = "{Component Separation With Flexible Models{\textemdash}Application to Multichannel Astrophysical Observations}",
      journal = {IEEE Journal of Selected Topics in Signal Processing},
         year = 2008,
        month = nov,
       volume = {2},
       number = {5},
        pages = {735-746},
          doi = {10.1109/JSTSP.2008.2005346},
       adsurl = {https://scixplorer.org/abs/2008ISTSP...2..735C}
}

@article{10.1093/mnras/stac2825,
       author = {{de Belsunce}, Roger and {Gratton}, Steven and {Efstathiou}, George},
        title = "{Testing for spectral index variations in polarized CMB foregrounds}",
      journal = {\mnras},
         year = 2022,
        month = dec,
       volume = {517},
       number = {2},
        pages = {2855-2866},
          doi = {10.1093/mnras/stac2825},
archivePrefix = {arXiv},
       eprint = {2205.13968},
 primaryClass = {astro-ph.CO},
       adsurl = {https://scixplorer.org/abs/2022MNRAS.517.2855D}
}

@article{ refId0_Cosmoglobe_DR1,
       author = {{Watts}, D.~J. and {Fuskeland}, U. and {Aurlien}, R. and {Basyrov}, A. and {Bianchi}, L.~A. and {Brilenkov}, M. and {Eriksen}, H.~K. and {Fornazier}, K.~S.~F. and {Galloway}, M. and {Gjerl{\o}w}, E. and et al.},
        title = "{COSMOGLOBE DR1 results. III. First full-sky model of polarized synchrotron emission from all WMAP and Planck LFI data}",
      journal = {\aap},
         year = 2024,
        month = jun,
       volume = {686},
          eid = {A297},
        pages = {A297},
          doi = {10.1051/0004-6361/202348330},
archivePrefix = {arXiv},
       eprint = {2310.13740},
 primaryClass = {astro-ph.CO},
       adsurl = {https://scixplorer.org/abs/2024A&A...686A.297W}
}

@article{10.1093/mnras/staa1233,
        author = {{Jew}, Luke and {Grumitt}, R.~D.~P.},
        title = "{The spectral index of polarized diffuse Galactic emission between 30 and 44 GHz}",
      journal = {\mnras},
         year = 2020,
        month = jun,
       volume = {495},
       number = {1},
        pages = {578-593},
          doi = {10.1093/mnras/staa1233},
archivePrefix = {arXiv},
       eprint = {1907.11426},
 primaryClass = {astro-ph.CO},
       adsurl = {https://scixplorer.org/abs/2020MNRAS.495..578J}
}

@article{Ade_2019,
       author = {{Ade}, Peter and {Aguirre}, James and {Ahmed}, Zeeshan and {Aiola}, Simone and {Ali}, Aamir and {Alonso}, David and {Alvarez}, Marcelo A. and {Arnold}, Kam and {Ashton}, Peter and {Austermann}, Jason and et al.},
        title = "{The Simons Observatory: science goals and forecasts}",
      journal = {\jcap},
         year = 2019,
        month = feb,
       volume = {2019},
       number = {2},
          eid = {056},
        pages = {056},
          doi = {10.1088/1475-7516/2019/02/056},
archivePrefix = {arXiv},
       eprint = {1808.07445},
 primaryClass = {astro-ph.CO},
       adsurl = {https://scixplorer.org/abs/2019JCAP...02..056A}
}

@article{10.1093/ptep/ptac150,
       author = {{LiteBIRD Collaboration} and {Allys}, E. and {Arnold}, K. and {Aumont}, J. and {Aurlien}, R. and {Azzoni}, S. and {Baccigalupi}, C. and {Banday}, A.~J. and {Banerji}, R. and {Barreiro}, R.~B. and et al.},
        title = "{Probing cosmic inflation with the LiteBIRD cosmic microwave background polarization survey}",
      journal = {Progress of Theoretical and Experimental Physics},
         year = 2023,
        month = apr,
       volume = {2023},
       number = {4},
          eid = {042F01},
        pages = {042F01},
          doi = {10.1093/ptep/ptac150},
archivePrefix = {arXiv},
       eprint = {2202.02773},
 primaryClass = {astro-ph.IM},
       adsurl = {https://scixplorer.org/abs/2023PTEP.2023d2F01L}
}

@ARTICLE{PICO,
       author = {{Hanany}, Shaul and {Alvarez}, Marcelo and {Artis}, Emmanuel and {Ashton}, Peter and {Aumont}, Jonathan and {Aurlien}, Ragnhild and {Banerji}, Ranajoy and {Barreiro}, R. Belen and {Bartlett}, James G. and {Basak}, Soumen and et al.},
        title = "{PICO: Probe of Inflation and Cosmic Origins}",
      journal = {arXiv e-prints},
         year = 2019,
        month = feb,
          eid = {arXiv:1902.10541},
        pages = {arXiv:1902.10541},
          doi = {10.48550/arXiv.1902.10541},
archivePrefix = {arXiv},
       eprint = {1902.10541},
 primaryClass = {astro-ph.IM},
       adsurl = {https://scixplorer.org/abs/2019arXiv190210541H}
}

@ARTICLE{PICOBmode,
       author = {{Aurlien}, Ragnhild and {Remazeilles}, Mathieu and {Belkner}, Sebastian and {Carron}, Julien and {Delabrouille}, Jacques and {Eriksen}, Hans Kristian and {Flauger}, Raphael and {Fuskeland}, Unni and {Galloway}, Mathew and {G{\'o}rski}, Krzysztof M. and et al.},
        title = "{Foreground separation and constraints on primordial gravitational waves with the PICO space mission}",
      journal = {\jcap},
         year = 2023,
        month = jun,
       volume = {2023},
       number = {6},
          eid = {034},
        pages = {034},
          doi = {10.1088/1475-7516/2023/06/034},
archivePrefix = {arXiv},
       eprint = {2211.14342},
 primaryClass = {astro-ph.CO},
       adsurl = {https://scixplorer.org/abs/2023JCAP...06..034A}
}

@ARTICLE{FOSSIL,
       author = {{Aghanim}, N. and {Maffei}, B. and {Aumont}, J. and {Beelen}, A. and {Borgo}, B. and {Bozzo}, E. and {Chluba}, J. and {Coulon}, X. and {Couturier}, S. and {Cuttaia}, F. and et al.},
        title = "{FOSSIL: A future mission for CMB spectral distortion measurements}",
      journal = {arXiv e-prints},
         year = 2026,
        month = sep,
          eid = {arXiv:2609.17618},
        pages = {arXiv:2609.17618},
          doi = {10.48550/arXiv.2609.17618},
archivePrefix = {arXiv},
       eprint = {2609.17618},
 primaryClass = {astro-ph.CO},
       adsurl = {https://scixplorer.org/abs/2026arXiv260917618A}
}

@article{10.1111/j.1365-2966.2010.17624.x,
       author = {{Remazeilles}, Mathieu and {Delabrouille}, Jacques and {Cardoso}, Jean-Fran{\c{c}}ois},
        title = "{CMB and SZ effect separation with constrained Internal Linear Combinations}",
      journal = {\mnras},
         year = 2011,
        month = feb,
       volume = {410},
       number = {4},
        pages = {2481-2487},
          doi = {10.1111/j.1365-2966.2010.17624.x},
archivePrefix = {arXiv},
       eprint = {1006.5599},
 primaryClass = {astro-ph.CO},
       adsurl = {https://scixplorer.org/abs/2011MNRAS.410.2481R}
}

@article{ refId0_Miville_Deschenes_2008,
       author = {{Miville-Desch{\^e}nes}, M.-A. and {Ysard}, N. and {Lavabre}, A. and {Ponthieu}, N. and {Mac{\'\i}as-P{\'e}rez}, J.~F. and {Aumont}, J. and {Bernard}, J.~P.},
        title = "{Separation of anomalous and synchrotron emissions using WMAP polarization data}",
      journal = {\aap},
         year = 2008,
        month = nov,
       volume = {490},
       number = {3},
        pages = {1093-1102},
          doi = {10.1051/0004-6361:200809484},
archivePrefix = {arXiv},
       eprint = {0802.3345},
 primaryClass = {astro-ph},
       adsurl = {https://scixplorer.org/abs/2008A&A...490.1093M}
}

@article{Eriksen_2008,
       author = {{Eriksen}, H.~K. and {Jewell}, J.~B. and {Dickinson}, C. and {Banday}, A.~J. and {G{\'o}rski}, K.~M. and {Lawrence}, C.~R.},
        title = "{Joint Bayesian Component Separation and CMB Power Spectrum Estimation}",
      journal = {\apj},
         year = 2008,
        month = mar,
       volume = {676},
       number = {1},
        pages = {10-32},
          doi = {10.1086/525277},
archivePrefix = {arXiv},
       eprint = {0709.1058},
 primaryClass = {astro-ph},
       adsurl = {https://scixplorer.org/abs/2008ApJ...676...10E}
}

@ARTICLE{delahoz2020,
       author = {{de la Hoz}, E. and {Vielva}, P. and {Barreiro}, R.~B. and {Mart{\'\i}nez-Gonz{\'a}lez}, E.},
        title = "{On the detection of CMB B-modes from ground at low frequency}",
      journal = {\jcap},
         year = 2020,
        month = jun,
       volume = {2020},
       number = {6},
          eid = {006},
        pages = {006},
          doi = {10.1088/1475-7516/2020/06/006},
archivePrefix = {arXiv},
       eprint = {2002.12206},
 primaryClass = {astro-ph.CO},
       adsurl = {https://scixplorer.org/abs/2020JCAP...06..006D}
}

@article{10.1093/mnras/stac3439,
       author = {{Rubi{\~n}o-Mart{\'\i}n}, J.~A. and {Guidi}, F. and {G{\'e}nova-Santos}, R.~T. and {Harper}, S.~E. and {Herranz}, D. and {Hoyland}, R.~J. and {Lasenby}, A.~N. and {Poidevin}, F. and {Rebolo}, R. and {Ruiz-Granados}, B. and et al.},
        title = "{QUIJOTE scientific results - IV. A northern sky survey in intensity and polarization at 10-20 GHz with the multifrequency instrument}",
      journal = {\mnras},
         year = 2023,
        month = mar,
       volume = {519},
       number = {3},
        pages = {3383-3431},
          doi = {10.1093/mnras/stac3439},
archivePrefix = {arXiv},
       eprint = {2301.05113},
 primaryClass = {astro-ph.GA},
       adsurl = {https://scixplorer.org/abs/2023MNRAS.519.3383R}
}

@article{10.1111/j.1365-2966.2003.07069.x,
       author = {{Delabrouille}, J. and {Cardoso}, J.-F. and {Patanchon}, G.},
        title = "{Multidetector multicomponent spectral matching and applications for cosmic microwave background data analysis}",
      journal = {\mnras},
         year = 2003,
        month = dec,
       volume = {346},
       number = {4},
        pages = {1089-1102},
          doi = {10.1111/j.1365-2966.2003.07069.x},
archivePrefix = {arXiv},
       eprint = {astro-ph/0211504},
 primaryClass = {astro-ph},
       adsurl = {https://scixplorer.org/abs/2003MNRAS.346.1089D}
}

@article{10.1111/j.1365-2966.2011.19497.x,
       author = {{Remazeilles}, Mathieu and {Delabrouille}, Jacques and {Cardoso}, Jean-Fran{\c{c}}ois},
        title = "{Foreground component separation with generalized Internal Linear Combination}",
      journal = {\mnras},
         year = 2011,
        month = nov,
       volume = {418},
       number = {1},
        pages = {467-476},
          doi = {10.1111/j.1365-2966.2011.19497.x},
archivePrefix = {arXiv},
       eprint = {1103.1166},
 primaryClass = {astro-ph.CO},
       adsurl = {https://scixplorer.org/abs/2011MNRAS.418..467R}
}

@article{ refId0_NILC,
       author = {{Delabrouille}, J. and {Cardoso}, J.-F. and {Le Jeune}, M. and {Betoule}, M. and {Fay}, G. and {Guilloux}, F.},
        title = "{A full sky, low foreground, high resolution CMB map from WMAP}",
      journal = {\aap},
         year = 2009,
        month = jan,
       volume = {493},
       number = {3},
        pages = {835-857},
          doi = {10.1051/0004-6361:200810514},
archivePrefix = {arXiv},
       eprint = {0807.0773},
 primaryClass = {astro-ph},
       adsurl = {https://scixplorer.org/abs/2009A&A...493..835D}
}

@article{10.1093/mnras/stz2697,
       author = {{Jew}, Luke and {Taylor}, Angela C. and {Jones}, Michael E. and {Barr}, A. and {Chiang}, H.~C. and {Dickinson}, C. and {Grumitt}, R.~D.~P. and {Harper}, S.~E. and {Heilgendorff}, H.~M. and {Hill-Valler}, J. and et al.},
        title = "{The C-Band All-Sky Survey (C-BASS): Simulated parametric fitting in single pixels in total intensity and polarization}",
      journal = {\mnras},
         year = 2019,
        month = dec,
       volume = {490},
       number = {2},
        pages = {2958-2975},
          doi = {10.1093/mnras/stz2697},
archivePrefix = {arXiv},
       eprint = {1907.11642},
 primaryClass = {astro-ph.CO},
       adsurl = {https://scixplorer.org/abs/2019MNRAS.490.2958J}
}

@ARTICLE{Alonso2019,
       author = {{Alonso}, David and {Sanchez}, Javier and {Slosar}, An{\v{z}}e and {LSST Dark Energy Science Collaboration}},
        title = "{A unified pseudo-C$_{{\ensuremath{\ell}}}$ framework}",
      journal = {\mnras},
         year = 2019,
        month = apr,
       volume = {484},
       number = {3},
        pages = {4127-4151},
          doi = {10.1093/mnras/stz093},
archivePrefix = {arXiv},
       eprint = {1809.09603},
 primaryClass = {astro-ph.CO},
       adsurl = {https://ui.adsabs.harvard.edu/abs/2019MNRAS.484.4127A}
}

@ARTICLE{Caprini2004,
       author = {{Caprini}, Chiara and {Durrer}, Ruth and {Kahniashvili}, Tina},
        title = "{Cosmic microwave background and helical magnetic fields: The tensor mode}",
      journal = {\prd},
         year = 2004,
        month = mar,
       volume = {69},
       number = {6},
          eid = {063006},
        pages = {063006},
          doi = {10.1103/PhysRevD.69.063006},
archivePrefix = {arXiv},
       eprint = {astro-ph/0304556},
 primaryClass = {astro-ph},
       adsurl = {https://ui.adsabs.harvard.edu/abs/2004PhRvD..69f3006C}
}

@ARTICLE{Bracco2019,
       author = {{Bracco}, A. and {Candelaresi}, S. and {Del Sordo}, F. and {Brandenburg}, A.},
        title = "{Is there a left-handed magnetic field in the solar neighborhood?. Exploring helical magnetic fields in the interstellar medium through dust polarization power spectra}",
      journal = {\aap},
         year = 2019,
        month = jan,
       volume = {621},
          eid = {A97},
        pages = {A97},
          doi = {10.1051/0004-6361/201833961},
archivePrefix = {arXiv},
       eprint = {1807.10188},
 primaryClass = {astro-ph.GA},
       adsurl = {https://ui.adsabs.harvard.edu/abs/2019A&A...621A..97B}
}

@ARTICLE{Brandenburg2019,
       author = {{Brandenburg}, Axel and {Bracco}, Andrea and {Kahniashvili}, Tina and {Mandal}, Sayan and {Roper Pol}, Alberto and {Petrie}, Gordon J.~D. and {Singh}, Nishant K.},
        title = "{E and B Polarizations from Inhomogeneous and Solar Surface Turbulence}",
      journal = {\apj},
         year = 2019,
        month = jan,
       volume = {870},
       number = {2},
          eid = {87},
        pages = {87},
          doi = {10.3847/1538-4357/aaf383},
archivePrefix = {arXiv},
       eprint = {1807.11457},
 primaryClass = {astro-ph.SR},
       adsurl = {https://ui.adsabs.harvard.edu/abs/2019ApJ...870...87B}
}

@ARTICLE{Brandenburg2020,
       author = {{Brandenburg}, Axel and {Br{\"u}ggen}, Marcus},
        title = "{Hemispheric Handedness in the Galactic Synchrotron Polarization Foreground}",
      journal = {\apjl},
         year = 2020,
        month = jun,
       volume = {896},
       number = {1},
          eid = {L14},
        pages = {L14},
          doi = {10.3847/2041-8213/ab974a},
archivePrefix = {arXiv},
       eprint = {2003.14178},
 primaryClass = {astro-ph.GA},
       adsurl = {https://ui.adsabs.harvard.edu/abs/2020ApJ...896L..14B}
}

@ARTICLE{Vacher2023,
       author = {{Vacher}, L. and {Aumont}, J. and {Boulanger}, F. and {Montier}, L. and {Guillet}, V. and {Ritacco}, A. and {Chluba}, J.},
        title = "{Frequency dependence of the thermal dust E/B ratio and EB correlation: Insights from the spin-moment expansion}",
      journal = {\aap},
         year = 2023,
        month = apr,
       volume = {672},
          eid = {A146},
        pages = {A146},
          doi = {10.1051/0004-6361/202245292},
archivePrefix = {arXiv},
       eprint = {2210.14768},
 primaryClass = {astro-ph.CO},
       adsurl = {https://ui.adsabs.harvard.edu/abs/2023A&A...672A.146V}
}

@ARTICLE{Hu2003,
       author = {{Hu}, Wayne and {Hedman}, Matthew M. and {Zaldarriaga}, Matias},
        title = "{Benchmark parameters for CMB polarization experiments}",
      journal = {\prd},
         year = 2003,
        month = feb,
       volume = {67},
       number = {4},
          eid = {043004},
        pages = {043004},
          doi = {10.1103/PhysRevD.67.043004},
archivePrefix = {arXiv},
       eprint = {astro-ph/0210096},
 primaryClass = {astro-ph},
       adsurl = {https://ui.adsabs.harvard.edu/abs/2003PhRvD..67d3004H}
}

@ARTICLE{Shimon2008,
       author = {{Shimon}, Meir and {Keating}, Brian and {Ponthieu}, Nicolas and {Hivon}, Eric},
        title = "{CMB polarization systematics due to beam asymmetry: Impact on inflationary science}",
      journal = {\prd},
         year = 2008,
        month = apr,
       volume = {77},
       number = {8},
          eid = {083003},
        pages = {083003},
          doi = {10.1103/PhysRevD.77.083003},
archivePrefix = {arXiv},
       eprint = {0709.1513},
 primaryClass = {astro-ph},
       adsurl = {https://ui.adsabs.harvard.edu/abs/2008PhRvD..77h3003S}
}

@ARTICLE{Yadav2010,
       author = {{Yadav}, Amit P.~S. and {Su}, Meng and {Zaldarriaga}, Matias},
        title = "{Primordial B-mode diagnostics and self-calibrating the CMB polarization}",
      journal = {\prd},
         year = 2010,
        month = mar,
       volume = {81},
       number = {6},
          eid = {063512},
        pages = {063512},
          doi = {10.1103/PhysRevD.81.063512},
archivePrefix = {arXiv},
       eprint = {0912.3532},
 primaryClass = {astro-ph.CO},
       adsurl = {https://ui.adsabs.harvard.edu/abs/2010PhRvD..81f3512Y}
}

@ARTICLE{Keating2013,
       author = {{Keating}, Brian G. and {Shimon}, Meir and {Yadav}, Amit P.~S.},
        title = "{Self-calibration of Cosmic Microwave Background Polarization Experiments}",
      journal = {\apjl},
         year = 2013,
        month = jan,
       volume = {762},
       number = {2},
          eid = {L23},
        pages = {L23},
          doi = {10.1088/2041-8205/762/2/L23},
archivePrefix = {arXiv},
       eprint = {1211.5734},
 primaryClass = {astro-ph.CO},
       adsurl = {https://ui.adsabs.harvard.edu/abs/2013ApJ...762L..23K}
}

@ARTICLE{Bunn2003,
       author = {{Bunn}, Emory F. and {Zaldarriaga}, Matias and {Tegmark}, Max and {de Oliveira-Costa}, Angelica},
        title = "{E/B decomposition of finite pixelized CMB maps}",
      journal = {\prd},
         year = 2003,
        month = jan,
       volume = {67},
       number = {2},
          eid = {023501},
        pages = {023501},
          doi = {10.1103/PhysRevD.67.023501},
archivePrefix = {arXiv},
       eprint = {astro-ph/0207338},
 primaryClass = {astro-ph},
       adsurl = {https://ui.adsabs.harvard.edu/abs/2003PhRvD..67b3501B}
}

@ARTICLE{Smith2007_eb,
       author = {{Smith}, Kendrick M. and {Zaldarriaga}, Matias},
        title = "{General solution to the E-B mixing problem}",
      journal = {\prd},
         year = 2007,
        month = aug,
       volume = {76},
       number = {4},
          eid = {043001},
        pages = {043001},
          doi = {10.1103/PhysRevD.76.043001},
archivePrefix = {arXiv},
       eprint = {astro-ph/0610059},
 primaryClass = {astro-ph},
       adsurl = {https://ui.adsabs.harvard.edu/abs/2007PhRvD..76d3001S}
}

@ARTICLE{PySM2017,
       author = {{Thorne}, B. and {Dunkley}, J. and {Alonso}, D. and {N{\ae}ss}, S.},
        title = "{The Python Sky Model: software for simulating the Galactic microwave sky}",
      journal = {\mnras},
         year = 2017,
        month = aug,
       volume = {469},
       number = {3},
        pages = {2821-2833},
          doi = {10.1093/mnras/stx949},
archivePrefix = {arXiv},
       eprint = {1608.02841},
 primaryClass = {astro-ph.CO},
       adsurl = {https://ui.adsabs.harvard.edu/abs/2017MNRAS.469.2821T}
}

@ARTICLE{PySM2025,
       author = {{Pan-Experiment Galactic Science Group} and {Borrill}, Julian and {Clark}, Susan E. and {Delabrouille}, Jacques and {Frolov}, Andrei V. and {Ghosh}, Shamik and {Hensley}, Brandon S. and {Hicks}, Monica D. and {Krachmalnicoff}, Nicoletta and {Lau}, King and {Norton}, Myra M. and {Pryke}, Clement and {Puglisi}, Giuseppe and {Remazeilles}, Mathieu and {Russier}, Elisa and {Thorne}, Benjamin and {Yao}, Jian and {Zonca}, Andrea},
        title = "{Full-sky Models of Galactic Microwave Emission and Polarization at Subarcminute Scales for the Python Sky Model}",
      journal = {\apj},
         year = 2025,
        month = sep,
       volume = {991},
       number = {1},
          eid = {23},
        pages = {23},
          doi = {10.3847/1538-4357/adf212},
archivePrefix = {arXiv},
       eprint = {2502.20452},
 primaryClass = {astro-ph.CO},
       adsurl = {https://ui.adsabs.harvard.edu/abs/2025ApJ...991...23P}
}

@ARTICLE{Delabrouille2024,
       author = {{Delabrouille}, Jacques},
        title = "{Planck data revisited: Low-noise synchrotron polarization maps from the WMAP and Planck space missions}",
      journal = {\aap},
         year = 2024,
        month = sep,
       volume = {689},
          eid = {A353},
        pages = {A353},
          doi = {10.1051/0004-6361/202450007},
archivePrefix = {arXiv},
       eprint = {2403.18123},
 primaryClass = {astro-ph.CO},
       adsurl = {https://scixplorer.org/abs/2024A&A...689A.353D}
}

@ARTICLE{Ghosh2024,
       author = {{Ghosh}, Shamik and {Remazeilles}, Mathieu and {Delabrouille}, Jacques},
        title = "{Planck CO revisited: Improved CO line-emission maps from Planck space-mission observations}",
      journal = {\aap},
         year = 2024,
        month = aug,
       volume = {688},
          eid = {A54},
        pages = {A54},
          doi = {10.1051/0004-6361/202348932},
archivePrefix = {arXiv},
       eprint = {2312.07816},
 primaryClass = {astro-ph.GA},
       adsurl = {https://ui.adsabs.harvard.edu/abs/2024A&A...688A..54G}
}

@ARTICLE{Carones2024,
       author = {{Carones}, A. and {Remazeilles}, M.},
        title = "{Optimization of foreground moment deprojection for semi-blind CMB polarization reconstruction}",
      journal = {\jcap},
         year = 2024,
        month = jun,
       volume = {2024},
       number = {6},
          eid = {018},
        pages = {018},
          doi = {10.1088/1475-7516/2024/06/018},
archivePrefix = {arXiv},
       eprint = {2402.17579},
 primaryClass = {astro-ph.CO},
       adsurl = {https://ui.adsabs.harvard.edu/abs/2024JCAP...06..018C}
}

@ARTICLE{Carones2026,
       author = {{Carones}, Alessandro},
        title = "{Debiasing cosmological parameters from large-scale foreground contamination in Cosmic Microwave Background data}",
      journal = {\jcap},
         year = 2026,
        month = may,
       volume = {2026},
       number = {5},
          eid = {028},
        pages = {028},
          doi = {10.1088/1475-7516/2026/05/028},
archivePrefix = {arXiv},
       eprint = {2510.20785},
 primaryClass = {astro-ph.CO},
       adsurl = {https://ui.adsabs.harvard.edu/abs/2026JCAP...05..028C}
}

@ARTICLE{Mustafa2026,
       author = {{Mustafa}, A. and {Carones}, A. and {Krachmalnicoff}, N. and {Migliaccio}, M. and {Baccigalupi}, C.},
        title = "{Blind mitigation of foreground-induced biases on primordial B modes for ground-based CMB experiments}",
      journal = {\jcap},
         year = 2026,
        month = aug,
       volume = {2026},
       number = {8},
          eid = {014},
        pages = {014},
          doi = {10.1088/1475-7516/2026/08/014},
archivePrefix = {arXiv},
       eprint = {2603.11026},
 primaryClass = {astro-ph.CO},
       adsurl = {https://ui.adsabs.harvard.edu/abs/2026JCAP...08..014M}
}

@ARTICLE{Olivari2016,
       author = {{Olivari}, L.~C. and {Remazeilles}, M. and {Dickinson}, C.},
        title = "{Extracting H I cosmological signal with generalized needlet internal linear combination}",
      journal = {\mnras},
         year = 2016,
        month = mar,
       volume = {456},
       number = {3},
        pages = {2749-2765},
          doi = {10.1093/mnras/stv2884},
archivePrefix = {arXiv},
       eprint = {1509.00742},
 primaryClass = {astro-ph.CO},
       adsurl = {https://ui.adsabs.harvard.edu/abs/2016MNRAS.456.2749O}
}

@ARTICLE{Fornazier2022,
       author = {{Fornazier}, Karin S.~F. and {Abdalla}, Filipe B. and {Remazeilles}, Mathieu and {Vieira}, Jordany and {Marins}, Alessandro and {Abdalla}, Elcio and {Santos}, Larissa and {Delabrouille}, Jacques and {Mericia}, Eduardo and {Landim}, Ricardo G. and {Ferreira}, Elisa G.~M. and {Barosi}, Luciano and {Queiroz}, Amilcar R. and {Villela}, Thyrso and {Wang}, Bin and {Wuensche}, Carlos A. and {Costa}, Andre A. and {Liccardo}, Vincenzo and {Paiva Novaes}, Camila and {Peel}, Michael W. and {dos Santos}, Marcelo V. and {Zhang}, Jiajun},
        title = "{The BINGO project. V. Further steps in component separation and bispectrum analysis}",
      journal = {\aap},
         year = 2022,
        month = aug,
       volume = {664},
          eid = {A18},
        pages = {A18},
          doi = {10.1051/0004-6361/202141707},
archivePrefix = {arXiv},
       eprint = {2107.01637},
 primaryClass = {astro-ph.CO},
       adsurl = {https://ui.adsabs.harvard.edu/abs/2022A&A...664A..18F}
}

@ARTICLE{DeCaro2026,
       author = {{De Caro}, Bianca and {Carucci}, Isabella P. and {Camera}, Stefano and {Remazeilles}, Mathieu and {Carbone}, Carmelita},
        title = "{Needlets and foreground removal for SKAO hydrogen intensity maps}",
      journal = {\jcap},
         year = 2026,
        month = mar,
       volume = {2026},
       number = {3},
          eid = {045},
        pages = {045},
          doi = {10.1088/1475-7516/2026/03/045},
archivePrefix = {arXiv},
       eprint = {2509.02644},
 primaryClass = {astro-ph.IM},
       adsurl = {https://ui.adsabs.harvard.edu/abs/2026JCAP...03..045D}
}

@ARTICLE{Ruiz-Granda2026,
       author = {{Ruiz-Granda}, M. and {Mazumder}, A. and {Wolz}, L. and {Remazeilles}, M. and {Herranz}, D. and {Vielva}, P.},
        title = "{Generalised Visibility ILC: a new foreground mitigation strategy for interferometric HI intensity mapping in the low-redshift Universe}",
      journal = {arXiv e-prints},
         year = 2026,
        month = sep,
          eid = {arXiv:2609.19276},
        pages = {arXiv:2609.19276},
          doi = {10.48550/arXiv.2609.19276},
archivePrefix = {arXiv},
       eprint = {2609.19276},
 primaryClass = {astro-ph.CO},
       adsurl = {https://ui.adsabs.harvard.edu/abs/2026arXiv260919276R}
}

@article{Narcowich2006,
author = {Narcowich, F. J. and Petrushev, P. and Ward, J. D.},
title = {Localized Tight Frames on Spheres},
journal = {SIAM Journal on Mathematical Analysis},
volume = {38},
number = {2},
pages = {574-594},
year = {2006},
doi = {10.1137/040614359},
URL = { https://doi.org/10.1137/040614359},
eprint = { https://doi.org/10.1137/040614359}
}

@ARTICLE{Marinucci2008,
       author = {{Marinucci}, D. and {Pietrobon}, D. and {Balbi}, A. and {Baldi}, P. and {Cabella}, P. and {Kerkyacharian}, G. and {Natoli}, P. and {Picard}, D. and {Vittorio}, N.},
        title = "{Spherical needlets for cosmic microwave background data analysis}",
      journal = {\mnras},
         year = 2008,
        month = jan,
       volume = {383},
       number = {2},
        pages = {539-545},
          doi = {10.1111/j.1365-2966.2007.12550.x},
archivePrefix = {arXiv},
       eprint = {0707.0844},
 primaryClass = {astro-ph},
       adsurl = {https://ui.adsabs.harvard.edu/abs/2008MNRAS.383..539M}
}

@ARTICLE{Lopez-Caniego2006,
       author = {{L{\'o}pez-Caniego}, M. and {Herranz}, D. and {Gonz{\'a}lez-Nuevo}, J. and {Sanz}, J.~L. and {Barreiro}, R.~B. and {Vielva}, P. and {Arg{\"u}eso}, F. and {Toffolatti}, L.},
        title = "{Comparison of filters for the detection of point sources in Planck simulations}",
      journal = {\mnras},
         year = 2006,
        month = aug,
       volume = {370},
       number = {4},
        pages = {2047-2063},
          doi = {10.1111/j.1365-2966.2006.10639.x},
archivePrefix = {arXiv},
       eprint = {astro-ph/0606199},
 primaryClass = {astro-ph},
       adsurl = {https://ui.adsabs.harvard.edu/abs/2006MNRAS.370.2047L}
}

\end{document}